\documentclass[aps, pre, a4paper, floatfix, twocolumn, twoside, longbibliography, nofootinbib,  amssymb]{revtex4-2}

\usepackage[colorlinks=true, hypertexnames=false]{hyperref}
\PassOptionsToPackage{linktocpage}{hyperref} 
\hypersetup{
  colorlinks  = true, 
  urlcolor = magenta!80!black,
  linkcolor  = blue!60!black, 
  citecolor  = blue!60 
}

\usepackage[T1]{fontenc}
\usepackage[utf8]{inputenc}
\usepackage{epsfig}
\usepackage[english]{babel}
\usepackage[table]{xcolor}
\usepackage{graphicx}
\usepackage{amsmath}
\usepackage{mathtools}
\usepackage{relsize}
\usepackage[percent]{overpic}
\usepackage{bm}
\usepackage{hyperref}
\usepackage{siunitx}
\usepackage{accents}
\usepackage{mathtools}
\usepackage{grffile}
\usepackage[normalem]{ulem}
\usepackage{pgf}
\usepackage{tikz}
\usetikzlibrary{arrows.meta}
\usepackage{times}
\usepackage{subfigure}
\usepackage{nccmath}

\usepackage[capitalize]{cleveref}

\usepackage{dsfont}  

\usepackage{todonotes}

\usepackage{booktabs}
\usepackage{longtable}
\usepackage{siunitx}

\newcommand{\avg}[1]{{\left<#1\right>}}

\newcommand{\dd}{\mathrm{d}}

\newcommand{\relphantom}[1]{\mathrel{\phantom{#1}}}
\usepackage{mathtools}
\def\multiset#1#2{\ensuremath{\left(\kern-.3em\left(\genfrac{}{}{0pt}{}{#1}{#2}\right)\kern-.3em\right)}}

\usepackage{amsmath}

\newcommand{\A}{\bm{A}}

\newcommand{\bb}{\bm{b}}

\newcommand{\bl}{\bm{\lambda}}

\newcommand{\argmin}{\operatorname{arg\ min}}

\newcommand{\etal}{\textit{et al}}

\renewcommand{\eqref}[1]{Eq.~\ref{#1}}

\newcolumntype{P}[1]{>{\centering\arraybackslash}p{#1}}
\usepackage{algpseudocodex}
\usepackage{algorithm}
\makeatletter\def\ftype@algorithm{8}\makeatother
\makeatletter
\newcommand\fs@algruled{\fs@ruled\def\@fs@post{}}
\makeatother
\floatstyle{algruled}
\restylefloat{algorithm}
\newcommand{\algnote}[1]{\par\kern2pt\hrule\kern4pt{\small #1\par}}

\algnewcommand\Input{\State\textbf{Input:} }
\algrenewcommand\Output{\State\textbf{Output:} }
\algnewcommand\Continue{\State\textbf{continue}}

\usepackage[svgnames]{xcolor}

\makeatletter
\def\ns@split#1/#2/#3\ns@end{\def\ns@coll{#1}\def\ns@net{#2}}
\protected\def\ns#1{%
  \expandafter\ns@split\detokenize{#1}//\ns@end
  \ifx\ns@net\@empty
    \href{https://networks.skewed.de/net/\ns@coll}{\texttt{\detokenize{#1}}}%
  \else
    \href{https://networks.skewed.de/net/\ns@coll\#\ns@net}{\texttt{\detokenize{#1}}}%
  \fi}
\makeatother

\usepackage{multibib}
\newcites{supp}{References}
\makeatletter
\DeclareRobustCommand{\citesm}[1]{\citesupp{#1}}
\DeclareRobustCommand{\citemix}[2]{\nocitesupp{#1}{\@fileswfalse\cite{#2}}}
\def\NAT@bibsetnum#1{\setlength{\topsep}{\z@}\NATx@bibsetnum{#1}}
\newcommand{\supplementaryreferences}{%
  \immediate\write\@auxoutsupp{\string\citation{REVTEX42Control}}%
  \immediate\write\@auxoutsupp{\string\citation{apsrev42Control}}%
  \bibliographystylesupp{apsrev4-2}%
  \bibliographysupp{bib,missing}}
\makeatother

\begin{document}

\title{Tensorial block models are typically overparameterized for bipartite networks}

\author{Tiago P. \surname{Peixoto}}
\email{peixoto@c3s.uni-frankfurt.de}
\affiliation{Center for Critical Computational Studies, Goethe University Frankfurt, Frankfurt am Main, Germany }
\affiliation{Institute of Computer Science, Goethe University Frankfurt, Frankfurt am Main, Germany }
\affiliation{IT:U, Linz, Austria}
\affiliation{Department of Network and Data Science, Central European University, Vienna, Austria}
\affiliation{Complexity Science Hub, Vienna, Austria}

\begin{abstract}
  Bipartite networks---such as authors and papers, or people and events---are
  increasingly reinterpreted as hypergraphs and modeled with \emph{tensorial}
  stochastic block models (SBMs), where the probability of a hyperedge depends
  on the groups of its members. We construct a nonparametric Bayesian
  formulation of this model, with nested priors, and compare it by description
  length with the bipartite SBM, which also clusters the hyperedges. We show
  that the tensorial model is a special case of the bipartite one, competitive
  only when hyperedges far outnumber their possible group compositions, or
  repeat them rigidly. In $593$ empirical networks, it yields the shorter
  description only for a minority, even when both choices of hyperedges are
  considered. Models mixing both tensors and clustered factor nodes tie with
  those without tensors, but tensors then describe only $9\%$ of the edges, with
  compression differences typically below one percent. We conclude that
  tensorial models are typically overparameterized, and that the simpler
  bipartite SBM is arguably preferable.
\end{abstract}

\maketitle

\section{Introduction}\label{sec:intro}

Many network data sets record the membership of elements in collections: authors
in papers, actors in movies, people in events, species in habitats, words in
documents, or genes in pathways. The most direct representation of these data is
a bipartite network, where the elements and the collections form two disjoint
sets of nodes, and edges connect each element to the collections it belongs
to~\cite{newman_networks:_2010}. An entirely equivalent representation is a
hypergraph, where every collection becomes a hyperedge among the elements it
contains~\cite{ghoshal_random_2009-1}. The two objects are in one-to-one
correspondence, and the choice between them would be purely terminological if it
did not influence how the data are modeled, since the hypergraph representation
invites the use of tensors and other higher-order structures, in place of the
putatively lower-order ones of the bipartite representation. In recent years, a
large literature on ``higher-order networks'' has advocated the hypergraph point
of view as the more fundamental
one~\cite{battiston_networks_2020,bianconi_higher-order_2021,torres_why_2021,bick_what_2023,battiston_higher-order_2025},
despite it being structurally equivalent to bipartite networks, a special case
of multilayer networks, and its restricted expressibility for interacting
systems when compared to more general graph models~\cite{peixoto_graphs_2026}.
This point of view has brought with it a class of generative models that
emphasize hyperedges as indivisible units of association among their members,
even when their size, and hence also the number of parameters required to
represent them, grows arbitrarily~\cite{battiston_higher-order_2025}. However,
since there is no formal distinction between hypergraphs and bipartite graphs,
any comparison of the internal structures of their generative models needs to
rely on latent features, which have to be inferred rather than observed, and
selected according to the available statistical
evidence~\cite{peixoto_graphs_2026}.

For the task of community detection, the hypergraph point of view leads
naturally to what we call \emph{tensorial} stochastic block models
(SBMs)~\cite{ghoshdastidar_consistency_2014,ghoshdastidar_consistency_2017,chien_community_2018,chodrow_generative_2021-1,contisciani_inference_2022,ruggeri_community_2023}.
In these models the nodes on only one side of the bipartite network are divided
into groups, and the probability of observing a node on the other side that
connects to a given set of nodes on the first side depends on the groups of all
the members of this set via an affinity tensor, with one entry for every
combination of groups. At first, this may seem like a direct generalization of
the SBM~\cite{holland_stochastic_1983,karrer_stochastic_2011} for graphs, where
the affinity tensor reduces to the familiar matrix of connection probabilities
between groups. There is, however, an older, equally natural and, as we will
show, more general alternative, which treats the bipartite network
literally~\cite{larremore_efficiently_2014,gerlach_network_2018,yen_community_2020-1}:
the SBM is applied to the bipartite graph, so that the collections (the
hyperedges) are themselves nodes, which are clustered into groups in the same
manner as the elements. In this formulation, a hyperedge is not an indivisible
unit, but rather a node with its own connection pattern, and the composition of
each hyperedge results from the independent placement of its edges. Since it
makes no formal distinction between elements and collections, this formulation
also dispenses with the need to decide which kind of node should play the role
of the hyperedges, and which should be clustered. As we will show in this work,
this choice is consequential for the tensorial model, which is often more
compressive with the choice that runs against the conventional interpretation of
the data. Clustering both kinds of node at the same time is a well-established
problem known as co-clustering or
biclustering~\cite{hartigan_direct_1972,dhillon_co-clustering_2001,dhillon_information-theoretic_2003,madeira_biclustering_2004},
and its probabilistic version, the latent block
model~\cite{govaert_clustering_2003,choi_co-clustering_2014}, is a bipartite
SBM.

Which of the two generative models is more appropriate for a given data set is a
question that can be answered objectively by Bayesian model selection, or
equivalently, by the minimum description length (MDL)
principle~\cite{rissanen_modeling_1978,grunwald_minimum_2007,peixoto_bayesian_2019},
according to which the best model is the one that compresses the data the most,
accounting for the information necessary to describe the model itself. This
criterion has been used extensively to select between variants of the
SBM~\cite{peixoto_parsimonious_2013,peixoto_hierarchical_2014,peixoto_nonparametric_2017,peixoto_bayesian_2019},
and between SBMs and topic models for text~\cite{gerlach_network_2018}. However,
the tensorial SBMs proposed so far have not been formulated with a complete
description length, which is what allows such a comparison with bipartite
alternatives, and the choice of a tensorial parameterization is usually taken
for granted rather than supported by evidence, as has been pointed out in
Ref.~\cite{peixoto_graphs_2026}.

In this work we fill this gap, by constructing a nonparametric Bayesian version
of the degree-corrected tensorial SBM for hypergraphs of mixed order. We follow
closely the path that was taken for the SBM on
graphs~\cite{peixoto_nonparametric_2017}: we start from a Poisson formulation,
integrate out its continuous parameters, and reinterpret the resulting marginal
likelihood as the joint probability of a microcanonical model and its discrete
parameters, whose noninformative priors we then replace by deeper hierarchies.
In particular, we introduce a nested prior for the counts of hyperedges between
groups, which is itself a hierarchy of hypergraphs, in analogy with the nested
SBM~\cite{peixoto_hierarchical_2014,peixoto_nonparametric_2017}. With this prior
the mixing pattern is learned from the data, together with the partition of the
nodes, which obviates the need for tensorial SBMs that are constrained to
specific mixing patterns, such as assortative
ones~\cite{chodrow_generative_2021-1,contisciani_inference_2022}. With this
model in hand, we compare it with the nested degree-corrected SBM applied to the
same bipartite graph. Although tensorial models and other methods of hypergraph
clustering have been compared before with the clustering of the projected graph,
where pairs of members of every hyperedge are connected by individual
edges~\cite{kumar_hypergraph_2020,chodrow_generative_2021-1,contisciani_inference_2022,kritschgau_community_2024},
and the bipartite, unipartite and multilayer representations of hypergraphs have
been compared for descriptive~\cite{peixoto_descriptive_2023} flow-based
community detection~\cite{eriksson_how_2021}, to our knowledge no systematic
comparison exists with the clustering of the bipartite network itself by means
of generative models.

Our contributions are threefold. First, we establish the exact relationship
between the two models: the tensorial SBM is identical to a bipartite SBM where
each factor node is placed in its own group, together with a particular prior
for the composition of the hyperedges. Conversely, a bipartite SBM with
clustered factor nodes is not a tensorial SBM, but it corresponds, once the
groups of the factor nodes are marginalized, to a tensorial SBM whose affinity
tensor is restricted to a low-rank nonnegative decomposition, with a rank of at
most the number of factor groups. The tensorial SBM is therefore a special case
of the bipartite SBM, and not the opposite.

Second, we compare both models analytically, by showing that once the node
partition is fixed, they are simply two different codes for the same
object---the group composition of every hyperedge. The number of possible
compositions grows combinatorially with the order of the hyperedges, and our
asymptotic analysis shows that the tensorial code can only be competitive when
this number is small compared to the number of hyperedges, or when the
compositions of the hyperedges are rigidly repeated. A related analysis shows
that the number of groups that the tensorial SBM is able to resolve decreases
with the order of the hyperedges, a limitation that is essentially removed by
the nested prior when the compositions are concentrated in few types.

Third, we determine empirically which of these regimes is the relevant one in
practice, by fitting both models to a corpus of $593$ bipartite networks from a
variety of domains. When the hyperedges are chosen according to convention, the
tensorial SBM provides the shorter description for only a minority of the
networks, in agreement with the asymptotic analysis. The outcome depends on
which side of the network is taken to be the hyperedges, a choice that is rarely
considered in the literature on community detection with these models, and that
we find to be at least as consequential as that of the model itself. This choice
cannot be made freely, however, since inverting it, e.g.\ by taking each author
as a hyperedge of the papers they wrote, instead of each paper as a hyperedge of
its authors, changes what is being clustered. When both choices are considered
for every network, the tensorial SBM becomes the more compressive model more
often, but still only in a minority of the cases. A balance is reached only with
the mixed models that we introduce, which contain both tensorial and bipartite
components, and with which the models with a tensorial part are selected about
as often as those without one. However, even when a mixed model with a tensorial
part is selected, this part describes only a small portion of the data, since
only $11\%$ of the factor nodes, which contain $9\%$ of the edges of the
bipartite network, are then modeled as hyperedges of order above two.
Furthermore, although the preference for one of the models is often
statistically significant, its effect size is small, since the compression
gained by the better one is typically below one percent, and the partitions that
the models yield differ from each other about as much as independent fits of the
same model do. We conclude from this that the tensorial SBM is overparameterized
for bipartite data, which, without regularization, would lead to overfitting as
the number of groups increases, and which, with the regularization provided by
the Bayesian formulation, yields only marginal improvements at best, if at all.
Since the two kinds of model do not capture fundamentally different kinds of
structure, the relative simplicity of the bipartite SBM, both in its
specification and in its inference speed, in addition to the shorter
descriptions that it typically yields, should arguably become the deciding
factor.

This paper is organized as follows. In Sec.~\ref{sec:tensorial} we define the
tensorial SBM and its nested formulation, and in Sec.~\ref{sec:bipartite} we
review the bipartite SBM and establish the exact relationship between both
models. In Sec.~\ref{sec:comparison} we compare their description lengths
analytically, and determine the maximum number of groups that each of them can
resolve. In Sec.~\ref{sec:mixed} we combine both models into one, where only the
hyperedges up to a given order are treated tensorially, and in
Sec.~\ref{sec:inference} we describe the inference algorithm. In
Sec.~\ref{sec:empirical} we compare the models on empirical networks, where we
also discuss the role of the orientation of the bipartite data, and we finalize
in Sec.~\ref{sec:conclusion} with a conclusion. The derivations and the further
analyses that support the main text are given in the
\hyperref[sec:supplemental]{Supplemental Material}.

\section{The tensorial SBM}\label{sec:tensorial}

We consider $N$ nodes and a multi-hypergraph $\bl=\{\lambda_c\}$, where $c$ is a
multiset of nodes, i.e.\ an unordered collection of nodes where the same node
may appear more than once, and $\lambda_c\in\mathbb{N}$ is the number of
hyperedges with exactly these members. The order of a hyperedge is its
cardinality $d=|c|$, which can take any value $d\ge 0$, so that hyperedges of
different orders may coexist. We allow the same node to appear more than once in
a hyperedge, which is the hypergraph analogue of allowing self-loops in graphs,
and simplifies the theory considerably. We denote by $m_i(c)$ the number of
times node $i$ appears in $c$ (typically zero or one), by $M=\sum_c\lambda_c$
the total number of hyperedges, and by
\begin{equation}
  k^n_i = \sum_c\lambda_cm_i(c)
\end{equation}
the degree of node $i$, i.e.\ the number of hyperedges it belongs to (counting
repetitions). The total number of hyperedge ``stubs'' is
$K=\sum_ik^n_i=\sum_c\lambda_c|c|$.

Every such hypergraph corresponds to a bipartite graph, which we will call its
\emph{factor graph},\footnote{We note that this is an abuse of terminology,
since a factor graph~\cite{mezard_information_2009,krzakala_statistical_2015}
describes the factorization of a Hamiltonian or of a probability distribution,
whereas most empirical bipartite networks come without such an interpretation.}
with $N$ nodes on one side and $M$ factor nodes on the other, one for each
hyperedge, and with biadjacency matrix $A_{ij}=m_i(c_j)$, where $c_j$ is the
multiset of members of hyperedge $j$. The only information present in the factor
graph that is not in the hypergraph is the labeling of the factor nodes. There
are $M!/\prod_c\lambda_c!$ ways to label the hyperedges, and we can therefore
turn a model that generates a hypergraph $\bl$ into a model for factor graphs by
attaching the labels uniformly at random, i.e.
\begin{equation}\label{eq:labels}
  P(\A) = \frac{\prod_c\lambda_c!}{M!}P(\bl(\A)),
\end{equation}
and conversely, any model for factor graphs that is invariant to the permutation
of the factor labels yields a model for hypergraphs, which allows us to compare
both kinds of model on the same footing.

Given a partition $\bb^n=\{b^n_i\}$ of the nodes into $B_n$ groups, every
multiset $c$ of nodes has a \emph{type} $\rho(c)=\{b^n_i\mid i\in c\}$, i.e.\
the multiset of the groups of its members, which we will also call its
\emph{composition}, and which is described by the counts $m_r(\rho)$ of members
in group $r$. The number of possible types of order $d$ is the number of
multisets of size $d$ taken from $B_n$ elements,
\begin{equation}\label{eq:ntypes}
  \multiset{B_n}{d} = {B_n+d-1\choose d},
\end{equation}
which grows as $B_n^d/d!$ for $d\ll B_n$ and as $d^{B_n-1}/(B_n-1)!$ for $d\gg
B_n$. This combinatorial growth will play a central role in what follows.

\subsection{Poisson and microcanonical formulations}\label{sec:marginal}

The degree-corrected tensorial SBM generates the multiplicity of every multiset
of nodes independently according to a Poisson distribution,
\begin{equation}\label{eq:poisson}
  P(\bl|\bb^n,\bm\theta,\bm\omega) = \prod_c\frac{(\mu_c\theta_c\omega_{\rho(c)})^{\lambda_c}e^{-\mu_c\theta_c\omega_{\rho(c)}}}{\lambda_c!},
\end{equation}
where $\theta_c=\prod_{i\in c}\theta_i$ is the product of the propensities of
the members (with repetitions), with $\theta_i\ge 0$ the degree correction of
node $i$, and $\omega_\rho\ge 0$ are the entries of the affinity tensor (one
symmetric tensor $\bm\omega^{(d)}$ for each order $d$). The remaining term is a
symmetry factor,
\begin{equation}
  \mu_c = \prod_i\frac{1}{m_i(c)!},
\end{equation}
which equals one if no member is repeated, and which is the hypergraph analogue
of the factor $1/2$ that accompanies self-loops in the Poisson SBM for
graphs~\cite{karrer_stochastic_2011,peixoto_nonparametric_2017}. For hyperedges
of order three without repeated nodes, for example, the expected multiplicity is
simply $\theta_i\theta_j\theta_k\omega_{b^n_ib^n_jb^n_k}$, and for $d=2$ we
recover exactly the Poisson degree-corrected SBM~\cite{karrer_stochastic_2011}.

The likelihood of Eq.~\ref{eq:poisson} depends on the data only through the
degrees $\bm k^n$ and the number of hyperedges of each type,
\begin{equation}\label{eq:erho}
  e_\rho = \sum_c\lambda_c\delta_{\rho(c),\rho},
\end{equation}
which we will call the \emph{type counts}, the hypergraph analogue of the matrix
of edge counts between groups. In order to obtain a nonparametric model, we
integrate out the continuous parameters, with noninformative priors for the
degree corrections and for the affinities, as we describe in
App.~\ref{app:marginal}. Exactly as for
graphs~\cite{peixoto_nonparametric_2017}, we can write the resulting marginal
likelihood as the joint probability of a microcanonical model and its discrete
parameters,
\begin{equation}\label{eq:factorization}
  P(\bl|\bb^n) = P(\bl|\bm k^n,\bm e,\bb^n)P(\bm k^n|\bm e,\bb^n)P(\bm e),
\end{equation}
where\footnote{Since the degrees $\bm k^n$ and the type counts $\bm e$ are
  functions of the hypergraph $\bl$ and of the partition $\bb^n$, the sum over
  their values has a single term that is not zero, and we omit it. We use this
  notation throughout this work, so that whenever discrete parameters that are
  determined by the data appear on the right-hand side of an equation but not on
  the left, a marginalization with a single nonzero term is implied.}
\begin{equation}\label{eq:micro}
  P(\bl|\bm k^n,\bm e,\bb^n) = \frac{\Xi(\bl)}{\Omega(\bm e)}
\end{equation}
is the probability of a hypergraph generated with degrees $\bm k^n$ and type
counts $\bm e$ fixed exactly, with
\begin{align}
  \Omega(\bm e) &= \frac{\prod_re_r!\prod_\rho\mu_\rho^{e_\rho}}{\prod_\rho e_\rho!},\label{eq:omega}\\
  \Xi(\bl) &= \frac{\prod_ik^n_i!\prod_c\mu_c^{\lambda_c}}{\prod_c\lambda_c!}.\label{eq:xi}
\end{align}
Here $e_r=\sum_\rho m_r(\rho)e_\rho=\sum_ik^n_i\delta_{b^n_i,r}$ is the number
of stubs incident on group $r$, and $\mu_\rho=\prod_r1/m_r(\rho)!$ is the
symmetry factor of the type. The model of Eq.~\ref{eq:micro} is a configuration
model for hypergraphs~\cite{chodrow_configuration_2020} with block structure:
every node $i$ receives $k^n_i$ stubs, every type $\rho$ is assigned $e_\rho$
hyperedges, each with $m_r(\rho)$ empty slots reserved for group $r$, and the
$e_r$ stubs of every group are matched uniformly at random with the $e_r$ slots
reserved for it. If the stubs and slots are momentarily considered
distinguishable, $\Omega(\bm e)$ is the number of distinct matchings, after
discounting the permutations of the slots within each hyperedge and of the
hyperedges of the same type, and $\Xi(\bl)$ is the number of matchings that
result in hypergraph $\bl$. The remaining terms of Eq.~\ref{eq:factorization}
are noninformative priors for the degrees and for the type counts, the latter
being uniform over the histograms of the $E_d$ hyperedges of each order $d$
among the $\multiset{B_n}{d}$ possible types of that order
(Eq.~\ref{eq:e-uniform}). As with graphs, data generated by the Poisson model
with its parameters integrated out are therefore indistinguishable from data
generated by a microcanonical model with hard constraints, and noninformative
priors for its discrete parameters~\cite{peixoto_nonparametric_2017}. We obtain
the non-degree-corrected version of the model, where all nodes of the same group
are statistically equivalent, in the same way, and describe it in
App.~\ref{app:ndc}.

\subsection{Nested prior for the type counts}\label{sec:nested}

With the microcanonical formulation, we can replace the noninformative priors by
deeper Bayesian hierarchies, without having to compute any further integrals.
For the node partition and the degrees we use the same priors as for
graphs~\cite{peixoto_nonparametric_2017}, i.e.\ $P(\bb^n)$ and $P(\bm k^n|\bm
e,\bb^n)$ of Eqs.~\ref{eq:partition-prior} and~\ref{eq:degree-prior} in
App.~\ref{app:marginal}, where the degree distribution of each group is
described separately, and can have any form.

The prior for the type counts is more consequential, as we will now show. The
noninformative prior distributes its probability over all $\multiset{B_n}{d}$
types, and therefore assigns a cost of approximately
$E_d\log_2[e\multiset{B_n}{d}/E_d]$ bits to the type counts when
$\multiset{B_n}{d}\gg E_d$, which leads to the hypergraph version of the
resolution limit of the SBM~\cite{peixoto_parsimonious_2013}, but substantially
worse, since the number of types grows combinatorially with the order (see
Sec.~\ref{sec:resolution}). For graphs, this problem is alleviated by the nested
SBM~\cite{peixoto_hierarchical_2014,peixoto_nonparametric_2017}, where the
matrix of edge counts is itself regarded as a multigraph between the groups, and
generated by another SBM, and so on recursively. The same idea applies to
hypergraphs: the type counts $\bm e$ define a multi-hypergraph with the $B_n$
groups as nodes, where $e_\rho$ is the multiplicity of the hyperedge $\rho$. We
therefore introduce a hierarchy of partitions $\{\bb^n_l\}$, $l=0,\dots,L$,
where $\bb^n_0=\bb^n$ is the partition of the nodes, and $\bb^n_l$ for $l\ge 1$
divides the $B^n_{l-1}$ groups of level $l-1$ into $B^n_l$ groups, with
$B^n_0=B_n$ and $B^n_L=1$, and denote by $\bm e^l$ the type counts at level $l$,
obtained by replacing every group of level $l-1$ by its group at level $l$, with
$\bm e^0=\bm e$. Given the type counts at level $l+1$, we generate those at
level $l$ with the uniform non-degree-corrected tensorial SBM for
multi-hypergraphs, where all multi-hypergraphs that yield the same counts at the
level above occur with the same probability. A type $\rho'$ at level $l+1$ can
be the result of merging the groups of
\begin{equation}\label{eq:Omega-rho}
  \Omega_{\rho'}(\bm n^{l+1}) = \prod_r\multiset{n_r^{l+1}}{m_r(\rho')}
\end{equation}
different types at level $l$, where $n_r^{l+1}$ is the number of groups of level
$l$ that belong to group $r$ of level $l+1$, since for each group $r$ we must
choose a multiset of $m_r(\rho')$ of its subgroups. The $e^{l+1}_{\rho'}$
hyperedges of type $\rho'$ are distributed among these types uniformly, yielding
\begin{equation}\label{eq:nested}
  P(\bm e^l|\bm e^{l+1},\bb^n_{l+1}) = \prod_{\rho'}\multiset{\Omega_{\rho'}(\bm n^{l+1})}{e^{l+1}_{\rho'}}^{-1}.
\end{equation}
In other words, a type needs to be described only if the type of the level above
that contains it occurs, and the types that do not occur at any level cost
nothing. For $d=2$ this reduces exactly to the nested SBM prior, since
$\Omega_{\{r,s\}}=n_rn_s$ and $\Omega_{\{r,r\}}=n_r(n_r+1)/2$, and for a single
level, $L=1$, it reduces to the noninformative prior. At the top of the
hierarchy there is a single group, and the type counts are simply the numbers
$\{E_d\}$ of hyperedges of each order, for which we use a prior $P(\{E_d\})$
that is uniform over all order distributions compatible with $M$ hyperedges and
$K$ stubs (Eq.~\ref{eq:order-prior}). We generate the partitions at every level
in the same manner as the partition of the nodes.

Putting everything together, the joint probability of the nested tensorial SBM
is
\begin{multline}\label{eq:tensorial-joint}
  P(\bl,\{\bb^n_l\}) = \frac{\Xi(\bl)}{\Omega(\bm e)}P(\bm k^n|\bm e,\bb^n)P(\bb^n)\\
  \times\prod_{l=0}^{L-1}P(\bm e^l|\bm e^{l+1},\bb^n_{l+1})P(\bb^n_{l+1})\times P(\{E_d\}),
\end{multline}
which, like the nested SBM, admits group-level hypergraphs that are themselves
structured at multiple scales.

\begin{figure*}
  \centering
  \input{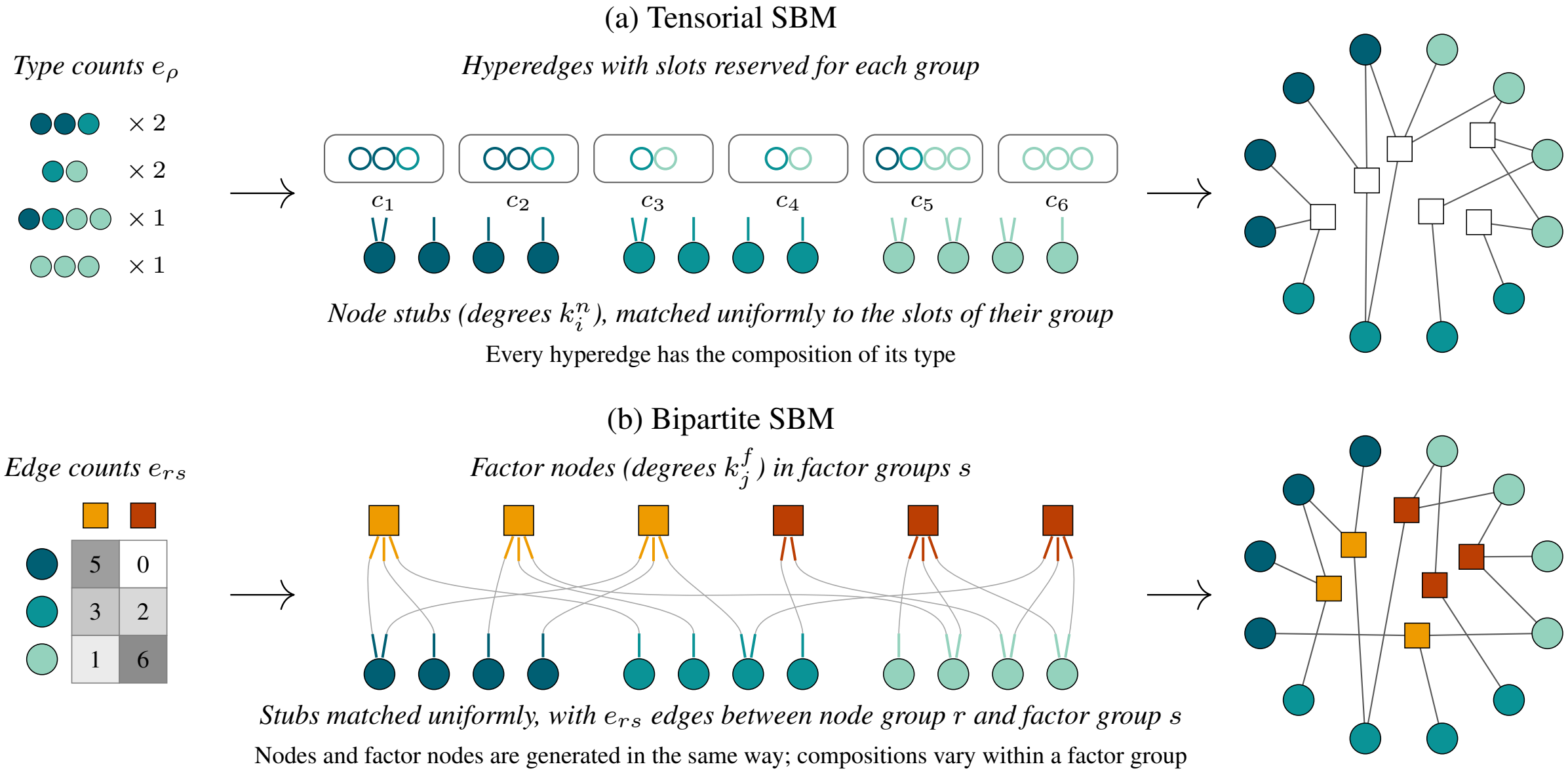}
  \caption{Generative processes of the tensorial and the bipartite SBMs, for an
    example with $N=12$ nodes in $B_n=3$ groups and $M=6$ factor nodes
    (squares). (a) Tensorial SBM: the type counts $e_\rho$ determine the
    composition of every hyperedge, i.e.\ the number of slots reserved for each
    group (open circles), which are filled uniformly with the stubs of the nodes
    of that group (Eq.~\ref{eq:micro}); the factor nodes are not clustered
    (white squares). (b) Bipartite SBM: the edge counts $e_{rs}$ between node
    groups and factor groups (colored squares) fix only the number of edges
    between the stubs of each node group and each factor group, which are
    otherwise matched uniformly, given the degrees $k^n_i$ and $k^f_j$
    (Eq.~\ref{eq:bip-micro}), with the nodes and the factor nodes treated in the
    same way. In both rows, the right column shows the resulting factor
    graph.\label{fig:generative}}
\end{figure*}

\subsection{Description length and model selection}\label{sec:dl}

The joint probability of Eq.~\ref{eq:tensorial-joint} gives us the central
quantity that we use in the remainder of this work, namely the description
length
\begin{equation}\label{eq:dl}
  \Sigma_T=-\log_2P(\bl,\{\bb^n_l\}),
\end{equation}
which has a direct
interpretation~\cite{rissanen_modeling_1978,grunwald_minimum_2007,mackay_information_2003}.
According to Shannon's source coding theorem~\cite{shannon_mathematical_1948},
an outcome that occurs with probability $P$ can be encoded with $-\log_2P$ bits,
and therefore $\Sigma_T$ is the number of bits that are needed to transmit the
data $\bl$ to a receiver who knows only the model class. Since the joint
probability is a product of the likelihood and the priors, the description
length is the sum of the corresponding terms,
\begin{equation}\label{eq:two-part}
  \Sigma_T = \underbrace{-\log_2P(\bl|\bm k^n,\bm e,\bb^n)}_{\text{data}\,|\,\text{parameters}}
  \;\underbrace{-\log_2P(\bm k^n,\{\bm e^l\},\{\bb^n_l\})}_{\text{parameters}},
\end{equation}
which amounts to a two-part code, where we first transmit the parameters of the
model, i.e.\ the hierarchical partition $\{\bb^n_l\}$, the type counts $\{\bm
e^l\}$ at every level and the degrees $\bm k^n$, which requires the number of
bits given by the second term of Eq.~\ref{eq:two-part}, and then the data $\bl$
itself, given these parameters, which requires the number of bits given by the
first term. A model with more groups constrains the data more, and hence
shortens the description of the data given the parameters, but it has more
parameters, whose own description becomes longer. The description length is
therefore reduced only when the additional parameters capture enough
regularities in the data to compensate for the information that is needed to
describe them, and a model that overfits, i.e.\ that incorporates random
fluctuations into its parameters, yields a longer description than a simpler
one.

As a criterion for model selection, the description length comes with formal
guarantees of consistency~\cite{barron_minimum_1991,grunwald_minimum_2007},
which we summarize in App.~\ref{app:mdl}, and it is equivalent to Bayesian model
selection. If the same data $\bl$ are described by two models $\mathcal{M}_1$
and $\mathcal{M}_2$, with partitions $\bb_1$ and $\bb_2$ and description lengths
$\Sigma_1$ and $\Sigma_2$, respectively, the posterior odds ratio between them
is
\begin{equation}\label{eq:odds}
  \Lambda = \frac{P(\bb_1,\mathcal{M}_1|\bl)}{P(\bb_2,\mathcal{M}_2|\bl)}
  = \frac{P(\bl,\bb_1|\mathcal{M}_1)P(\mathcal{M}_1)}{P(\bl,\bb_2|\mathcal{M}_2)P(\mathcal{M}_2)}
  = 2^{-(\Sigma_1-\Sigma_2)},
\end{equation}
where in the last step we assumed that both models are equally likely a priori,
$P(\mathcal{M}_1)=P(\mathcal{M}_2)$. The model with the shorter description is
therefore the one that is better supported by the data, with a confidence that
grows exponentially with the difference $\Sigma_1-\Sigma_2$. This comparison
requires only that both models describe exactly the same data, and it does not
require them to be nested or to have the same kind of parameters, which is what
allows us to compare the tensorial SBM with the alternative that we describe
next.

\section{The bipartite SBM}\label{sec:bipartite}

The alternative to the tensorial SBM is in fact the older and more established
approach, which consists of applying the degree-corrected SBM directly to the
bipartite
graph~\cite{larremore_efficiently_2014,gerlach_network_2018,yen_community_2020-1},
where both the $N$ nodes and the $M$ factor nodes are clustered (this model
makes no distinction between these node types, and we keep the same terminology
only for consistency), the former into $B_n$ groups according to
$\bb^n=\{b^n_i\}$ and the latter into $B_f$ groups according to
$\bb^f=\{b^f_j\}$. In its Poisson formulation, the edge multiplicities are
\begin{equation}\label{eq:bip-poisson}
  P(\A|\bb^n,\bb^f,\bm\theta,\bm\phi,\bm\omega) = \prod_{ij}\frac{(\theta_i\phi_j\omega_{b^n_ib^f_j})^{A_{ij}}e^{-\theta_i\phi_j\omega_{b^n_ib^f_j}}}{A_{ij}!},
\end{equation}
with $\phi_j$ being the degree correction of factor node $j$, and $\omega_{rs}$
a $B_n\times B_f$ affinity matrix. Integrating out the parameters as before
yields the microcanonical bipartite
DC-SBM~\cite{peixoto_nonparametric_2017,gerlach_network_2018},
\begin{equation}\label{eq:bip-micro}
  P(\A|\bm k^n,\bm k^f,\bm e,\bb^n,\bb^f) = \frac{\prod_ik^n_i!\prod_jk^f_j!\prod_{rs}e_{rs}!}{\prod_re_r!\prod_se_s!\prod_{ij}A_{ij}!},
\end{equation}
where $k^f_j=|c_j|$ is the degree of factor node $j$, i.e.\ the order of the
hyperedge, $e_{rs}=\sum_{ij}A_{ij}\delta_{b^n_i,r}\delta_{b^f_j,s}$ is the
number of edges between node group $r$ and factor group $s$, and
$e_r=\sum_se_{rs}$, $e_s=\sum_re_{rs}$. We obtain the full joint distribution of
the nested bipartite SBM as for graphs. We use the same priors for the degrees
and for the partitions as in the tensorial SBM, separately for the nodes and the
factor nodes, since we know \emph{a priori} which is
which~\cite{gerlach_network_2018}. For the edge counts we use the nested SBM
prior~\cite{peixoto_hierarchical_2014,peixoto_nonparametric_2017}, where at each
level only edges between the two kinds of group are allowed, i.e.
\begin{equation}\label{eq:bip-nested}
  P(\bm e^l|\bm e^{l+1},\bb^n_{l+1},\bb^f_{l+1}) = \prod_{rs}\multiset{n_r^{l+1}n_s^{l+1}}{e^{l+1}_{rs}}^{-1},
\end{equation}
where the hierarchy terminates when both kinds of node have been merged into a
single group each. We denote its description length by $\Sigma_B$. Since this
model is invariant to the permutation of factor labels, it can be compared with
the tensorial SBM using Eq.~\ref{eq:labels}.

In Fig.~\ref{fig:generative} we compare the generative processes of both models,
for a small example. In the tensorial SBM, the type counts determine the
composition of every hyperedge, and only its members are random. In the
bipartite SBM, on the other hand, the factor nodes are generated in exactly the
same way as the nodes, by matching their stubs given only the edge counts
between node groups and factor groups, so that the compositions of the factor
nodes of the same group vary. As we will see, this difference determines which
of the two models yields the shorter description of a given bipartite network.

\begin{figure*}
  \centering
  \input{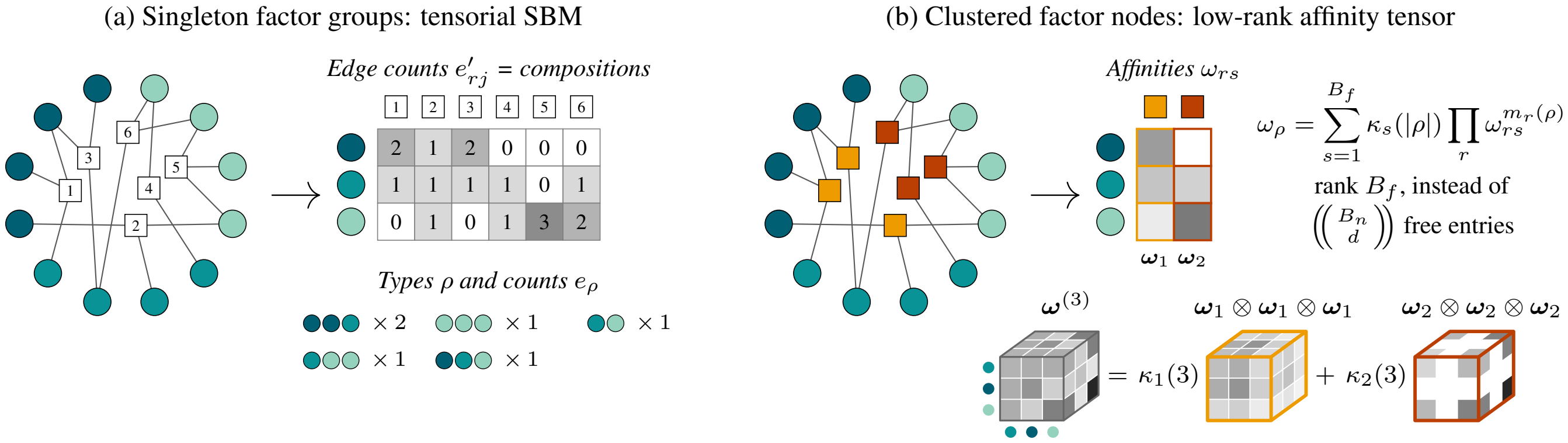}
  \caption{Relationship between the tensorial and the bipartite SBMs, for the
    bipartite network of Fig.~\ref{fig:generative}b, shown in both panels. (a)
    With every factor node in its own group (white squares, numbered), the edge
    counts $e'_{rj}$ of the bipartite SBM are the compositions of the
    hyperedges, which the tensorial SBM describes by the types $\rho$ and their
    counts $e_\rho$, assigned uniformly to the factor nodes
    (Eq.~\ref{eq:exact}). (b) With clustered factor nodes (colored squares), the
    affinity tensor of the tensorial SBM that is obtained when their groups are
    marginalized, shown for hyperedges of order $d=3$, is a nonnegative sum of
    $B_f=2$ symmetric rank-one tensors (Eqs.~\ref{eq:lowrank} and~\ref{eq:cpd}),
    built from the vectors $\bm\omega_s$ of the affinities $\omega_{rs}$ between
    node group $r$ and factor group $s$ (shown normalized for each factor
    group), with weights $\kappa_s(d)$.\label{fig:relations}}
\end{figure*}

\subsection{Exact representation of the tensorial SBM}\label{sec:exact}

At first sight, the bipartite and the tensorial SBMs may seem quite different:
the first one generates the edges of each factor node independently, whereas the
second generates each hyperedge as a whole, with a composition determined by its
type. Nevertheless, the second is a special case of the first, as long as the
factor nodes are clustered in a particular way. This is easiest to see in the
microcanonical formulation. We consider the bipartite SBM where every factor
node is placed in its own group, $b^f_j=j$, and $B_f=M$. In this case the edge
counts $e'_{rj}=\sum_iA_{ij}\delta_{b^n_i,r}=m_r(\rho(c_j))$ are simply the
composition of each hyperedge, and $e_s=k^f_j$, so that Eq.~\ref{eq:bip-micro}
becomes
\begin{equation}
  P(\A|\bm k^n,\bm e',\bb^n) = \frac{\prod_ik^n_i!}{\prod_re_r!\prod_{ij}A_{ij}!}\prod_{rj}e'_{rj}!.
\end{equation}
Comparing with Eqs.~\ref{eq:labels},~\ref{eq:micro},~\ref{eq:omega}
and~\ref{eq:xi}, and noting that $\prod_{ij}A_{ij}!=\prod_c\mu_c^{-\lambda_c}$
and $\prod_{rj}e'_{rj}!=\prod_\rho\mu_\rho^{-e_\rho}$, we obtain the exact
identity
\begin{equation}\label{eq:exact}
  \frac{\prod_c\lambda_c!}{M!}P(\bl|\bm k^n,\bm e,\bb^n) = P(\A|\bm k^n,\bm e',\bb^n)P(\bm e'|\bm e),
\end{equation}
with
\begin{equation}\label{eq:type-assignment}
  P(\bm e'|\bm e) = \frac{\prod_\rho e_\rho!}{M!},
\end{equation}
which is the probability of assigning the types to the labeled factor nodes
uniformly at random, given the type counts. In other words, the tensorial SBM
corresponds exactly to the bipartite SBM with singleton factor groups, where the
$B_n\times M$ matrix of edge counts $\bm e'$---the compositions of the
hyperedges---is sampled from the tensorial prior $P(\bm e')=P(\bm e'|\bm e)P(\bm
e)$, instead of the nested SBM prior of Eq.~\ref{eq:bip-nested}. Since the node
degree and node partition priors are the same in both models, and the factor
degrees are determined by $\bm e'$ when the factor nodes are in singleton
groups, the identity extends to the full joint distributions, conditioned on
this trivial factor partition. This is the hypergraph analogue of the
equivalence between probabilistic latent semantic
indexing~\cite{hofmann_probabilistic_1999} and the bipartite SBM in which each
document is placed in its own
group~\cite{ball_efficient_2011,gerlach_network_2018}. The same correspondence
holds without degree correction (App.~\ref{app:ndc}), and between the Poisson
formulations of both models, before their parameters are integrated out
(App.~\ref{app:poisson-exact}).

We emphasize that the converse does not hold, i.e.\ an arbitrary bipartite SBM
is not a tensorial SBM. If two or more factor nodes belong to the same group
$s$, the bipartite SBM fixes only the numbers of edges $e_{rs}$ between this
group and the node groups, which are matched at random with the stubs of the
factor nodes, so that their individual compositions, and with them the type
counts, become random variables. The tensorial SBM, on the other hand, generates
a single set of type counts with probability one, for any choice of its
parameters (see App.~\ref{app:lowrank} for an example). Therefore, the inclusion
between the two models is strict, i.e.\ every tensorial SBM is a bipartite SBM
with a particular partition of the factor nodes, but not the opposite.

\subsection{Clustered factor nodes as low-rank tensors}\label{sec:lowrank}

Although the bipartite SBM with clustered factor nodes is not itself a tensorial
SBM, it can be related to a restricted one if the factor nodes are themselves
generated at random, and their groups are then marginalized. As we show in
App.~\ref{app:lowrank}, if the factor nodes of each group $s$ are generated by a
Poisson process over their degree corrections, with an intensity $\nu_s(\phi)\ge
0$, the number of factor nodes with neighborhood $c$ that the bipartite SBM of
Eq.~\ref{eq:bip-poisson} generates is independently Poisson distributed with
average $\mu_c\theta_c\omega_{\rho(c)}$, with
\begin{equation}\label{eq:lowrank}
  \omega_\rho = \sum_{s=1}^{B_f}\kappa_s(|\rho|)\prod_r\omega_{rs}^{m_r(\rho)},
\end{equation}
where $\kappa_s(d)=\int\nu_s(\phi)\phi^de^{-\phi W_s}\,\dd\phi$, and
$W_s=\sum_r\omega_{rs}$. This is precisely the tensorial SBM of
Eq.~\ref{eq:poisson}, with an affinity tensor of a restricted form. The
canonical polyadic decomposition~\cite{kolda_tensor_2009} of a tensor of order
$d$ expresses it as a sum of rank-one tensors, i.e.\ of outer products of $d$
vectors, in the same way as a matrix is expressed as a sum of outer products of
pairs of vectors, with the smallest number of terms that is needed being the
rank of the tensor. Eq.~\ref{eq:lowrank} has exactly this form, since for the
hyperedges of order $d$ it amounts to
\begin{equation}\label{eq:cpd}
  \bm\omega^{(d)} = \sum_{s=1}^{B_f}\kappa_s(d)\,
  \underbrace{\bm\omega_s\otimes\dots\otimes\bm\omega_s}_{d\text{ times}},
\end{equation}
where $\bm\omega_s=(\omega_{1s},\dots,\omega_{B_ns})$ is the vector of
affinities of factor group $s$ with the node groups. Since the same vector
appears in every position, each term is symmetric, and since the weights
$\kappa_s(d)$ and the entries of the vectors are nonnegative, this is a
nonnegative decomposition, and the affinity tensor has a rank of at most $B_f$.
Equivalently, conditioned on its order $d$, the composition of a hyperedge is a
mixture of $B_f$ multinomial distributions,
\begin{equation}\label{eq:mixture}
  P(\rho|d) \propto \sum_s\kappa_s(d)W_s^d\frac{d!}{\prod_rm_r(\rho)!}\prod_rp_{rs}^{m_r(\rho)},
\end{equation}
with $p_{rs}=\omega_{rs}/W_s$, as opposed to an arbitrary distribution over the
$\multiset{B_n}{d}$ types.

The set of tensors of the form of Eq.~\ref{eq:lowrank} is a strict subset of all
nonnegative symmetric tensors, since, for example, it cannot represent a
structure with two groups where every hyperedge of order three has members of
both of them (App.~\ref{app:lowrank}). Hence, with clustered factor nodes, the
bipartite SBM is less expressive than the tensorial SBM with respect to the
compositions that it can generate. But it is also a much more economical one: it
has $B_n\times B_f$ affinity parameters, besides the weights $\kappa_s(d)$,
instead of $\sum_d\multiset{B_n}{d}$. The bipartite SBM can therefore
interpolate between a low-rank tensorial model (few factor groups) and the full
tensorial expressiveness (singleton factor groups), with the number of factor
groups determined by the data, according to the description length. We
illustrate both relationships in Fig.~\ref{fig:relations}. The bipartite
formulation is also much easier to generalize, e.g.\ to directed hyperedges, to
members with different roles, or to edge covariates, which amount to directed,
labeled or weighted edges of the factor graph, but multiply the number of
parameters of the tensorial model (App.~\ref{app:lowrank}).

The two relations above reverse the conclusion of Brusa and
Matias~\cite{brusa_model-based_2024}, who have given the counterpart of
Eq.~\ref{eq:lowrank} for Bernoulli models without degree correction, together
with an example of connection probabilities that cannot be written in this form.
They have concluded from this that the bipartite SBM is a particular case of the
tensorial SBM, but not the converse, since the latter is not constrained by a
finite clustering of the hyperedges. However, the bipartite SBM is not
constrained in this manner either, since every factor node can be placed in a
group of its own, and we then recover the tensorial SBM exactly, as we have seen
in Sec.~\ref{sec:exact}. Conversely, Eq.~\ref{eq:lowrank} holds only after the
groups of the factor nodes are marginalized, and not for a bipartite SBM with a
given partition of them, which no tensorial SBM reproduces in general. It is
therefore the tensorial SBM that is a special case of the bipartite SBM, namely
the one where the clustering of the factor nodes is forgone altogether.

\subsection{Other tensorial SBMs}\label{sec:related}

The tensorial SBM considered here places no restriction on the affinity tensor,
and is therefore the most general tensorial SBM with discrete group memberships.
We compare it in detail with the other formulations in the literature in
App.~\ref{app:related}, and summarize here the differences that matter for what
follows. The other models with a full affinity tensor select the number of
groups either with criteria that omit part of the
priors~\cite{kritschgau_community_2024,brusa_model-based_2024}, and that are
therefore suitable neither for this purpose nor for comparing model variants, or
by cross-validation~\cite{sales-pardo_hyperedge_2023}, a criterion that is in
general inconsistent in this
setting~\cite{yan_model_2014,valles-catala_consistencies_2018}. Most other
formulations avoid the combinatorial number of parameters of the full tensor by
restricting its form beforehand, i.e.\ by imposing symmetry under relabeling of
the groups~\cite{chodrow_generative_2021-1},
assortativity~\cite{contisciani_inference_2022}, or the reduction of each
hyperedge to the sum of its pairwise interactions~\cite{ruggeri_community_2023}.
From the point of view of Sec.~\ref{sec:lowrank}, these are low-dimensional
parameterizations of the affinity tensor, which mitigate its
overparameterization to some degree, but by imposing a particular form of mixing
a priori, instead of inferring it from data. The nested tensorial SBM, on the
other hand, does not need to be told about such patterns, since its hierarchy of
type counts can learn them from the data and use them to compress it, much like
the nested SBM learns assortative, disassortative or bipartite mixing in
networks without any of them being specified a
priori~\cite{peixoto_hierarchical_2014,peixoto_nonparametric_2017}. The
bipartite SBM, in turn, achieves parsimony with a nonnegative mixture of
rank-one tensors, Eq.~\ref{eq:lowrank}, whose number $B_f$ is itself inferred,
and without restricting the mixing pattern between the groups.

\section{Comparison of description lengths}\label{sec:comparison}

\subsection{Two codes for the hyperedge compositions}

We now compare the description lengths of both models in the general case, i.e.\
for the same (labeled) factor graph and the same node partition $\bb^n$, both of
them arbitrary, without assuming any particular mixing pattern. In the
following, $\Sigma_T$ denotes the description length of the labeled factor
graph, i.e.\ Eq.~\ref{eq:dl} with the term of Eq.~\ref{eq:labels} added, so that
it refers to the same data as $\Sigma_B$. Using Eqs.~\ref{eq:labels}
and~\ref{eq:exact}, we can write the tensorial SBM as
\begin{multline}
  P_T(\A,\bb^n) = P(\A|\bm k^n,\bm e',\bb^n)P(\bm k^n|\bm e,\bb^n)P(\bb^n)\\
  \times P(\bm e'|\bm e)P_T(\bm e),
\end{multline}
where $P_T(\bm e)$ includes the hierarchy of Eq.~\ref{eq:tensorial-joint}. For
the bipartite SBM, we can write Eq.~\ref{eq:bip-micro} in the same form,
\begin{equation}
  P(\A|\bm k^n,\bm k^f,\bm e,\bb^n,\bb^f) = P(\A|\bm k^n,\bm e',\bb^n)P(\bm e'|\bm k^f,\bm e,\bb^f),
\end{equation}
where
\begin{equation}\label{eq:hypergeometric}
  P(\bm e'|\bm k^f,\bm e,\bb^f) = \prod_s\frac{\prod_re_{rs}!}{e_s!}\prod_{j}\left[\frac{(k^f_j)!}{\prod_re'_{rj}!}\right]^{\delta_{b^f_j,s}}
\end{equation}
is the multivariate hypergeometric probability of the compositions of the factor
nodes in each group, obtained by distributing the $e_{rs}$ edges of factor group
$s$ uniformly among its factor nodes, given their degrees. Since the first three
terms are common to both models, we obtain
\begin{equation}\label{eq:delta}
  \Sigma_T - \Sigma_B = \Sigma_T(\bm e') - \Sigma_B(\bm e'),
\end{equation}
with
\begin{align}
  \Sigma_T(\bm e') &= -\log_2P(\bm e'|\bm e) - \log_2P_T(\bm e),\label{eq:sigma-t}\\
  \Sigma_B(\bm e') &= -\log_2P(\bm e'|\bm k^f,\bm e,\bb^f) - \log_2P(\bm k^f|\bm e,\bb^f)\nonumber\\
                   &\qquad - \log_2P(\bb^f) - \log_2P_B(\bm e).\label{eq:sigma-b}
\end{align}
Therefore, for a fixed node partition, the two models are simply two different
codes for the same object: the $B_n\times M$ matrix $\bm e'$ of hyperedge
compositions. The tensorial code describes it via the histogram of types,
followed by the uniform assignment of types to the hyperedges. The bipartite
code describes it via a partition of the hyperedges, their orders, the
group-level edge counts, and the random allocation of edges to the hyperedges in
each group.

\subsection{Asymptotic analysis}\label{sec:asymptotic}

To understand which code is shorter, we consider the case where the compositions
are sampled from the mixture of Eq.~\ref{eq:mixture}, i.e.\ every hyperedge
belongs to a latent factor group $s$, and its composition $\rho$ is a
multinomial sample from the group probabilities $\bm p_s$. We assume that the
numbers of nodes, hyperedges and groups are all large, i.e.\ $N\gg B_n$, $M\gg
B_f$, and, unless stated otherwise, $K\gg B_nB_f$, and to simplify the
expressions we consider hyperedges of a single order $d$. In this limit, as we
show in App.~\ref{app:asymptotics}, the two codes with the noninformative priors
amount to
\begin{align}
  \Sigma_B(\bm e') &\approx M\left[H(\rho) + H(s|\rho)\right] + B_nB_f\log_2\frac{eK}{B_nB_f},\label{eq:sigma-b-asymptotic}\\
  \Sigma_T(\bm e') &\approx MH(\rho) + R_T,\label{eq:sigma-t-asymptotic}
\end{align}
where $H(\rho)$ is the entropy of the distribution of the compositions,
$H(s|\rho)$ is the entropy of the factor group of a hyperedge, conditioned on
its composition, and $R_T$ is the redundancy of the tensorial code, i.e.\ the
number of bits by which it exceeds the entropy of the compositions, since their
distribution is not known in advance, and needs to be described together with
them, via the type counts. These expressions are not restricted to any
particular mixing pattern, and hold for compositions that are distributed over
the groups in an arbitrary manner. The bipartite code thus incurs a cost of
$MH(s|\rho)$ bits for committing to a single factor partition, when the
composition of a hyperedge does not determine its group unambiguously, whereas
the tensorial code incurs the redundancy $R_T$, which depends on how the number
of types $\multiset{B_n}{d}$ compares with the number of hyperedges, and
therefore on how $B_n$, $d$ and $M$ grow with respect to each other. We consider
the following limits, which we derive in App.~\ref{app:asymptotics}:
\begin{enumerate}
\item \emph{Fixed number of groups and order}, $N\to\infty$, with $M,K\propto
  N$: the number of types is constant, the redundancy is only logarithmic in
  $M$, and we have
  \begin{equation}\label{eq:limit-fixed}
    \Sigma_T - \Sigma_B \approx -MH(s|\rho) + O(\sqrt{M}).
  \end{equation}
  The tensorial model yields the shorter description, by an amount proportional
  to the number of hyperedges, whenever the factor groups overlap,
  $H(s|\rho)>0$. If instead the composition determines the factor group, the
  difference is due only to the description of the parameters and of the orders
  of the hyperedges, and is therefore sublinear in $M$.
\item \emph{Growing number of groups}, $B_n\propto N^\alpha$ with
  $0<\alpha\le1$, and fixed order: the number of types grows as $N^{\alpha d}$,
  and exceeds the number of hyperedges for $\alpha>1/d$, in which case
  \begin{equation}\label{eq:limit-groups}
    \begin{aligned}
      \Sigma_T - \Sigma_B \approx M\big[&\alpha d\log_2N\\
      &{}- \max\left(H(\rho),\log_2N\right)\\
      &{}- H(s|\rho)\big] + O(M).
    \end{aligned}
  \end{equation}
  If the compositions repeat, i.e.\ $H(\rho)\le\log_2N$, the bipartite model
  yields the shorter description, with a difference per hyperedge of $(\alpha
  d-1)\log_2N$, which grows logarithmically with the system size. The same is
  true for more diverse compositions, as long as they are far from being
  distributed uniformly among all types, in which case the tensorial code is
  close to optimal.
\item \emph{Growing order}, $d\to\infty$, with a fixed number of groups: the
  number of types eventually exceeds the number of hyperedges, whereas
  $H(s|\rho)$ vanishes, since the compositions concentrate around their means
  $d\bm p_s$. The tensorial code $\Sigma_T(\bm e')$ then grows per hyperedge as
  $(B_n-1)\log_2d$, whereas the bipartite code grows only as $[(g-1)/2]\log_2d$,
  where $g\le B_n$ is the number of groups over which $\bm p_s$ is distributed.
  Therefore, for sufficiently large order, the bipartite SBM always yields the
  shorter description.
\end{enumerate}
In all cases, the outcome changes when the number of types becomes comparable to
the number of hyperedges, $\multiset{B_n}{d}\approx M$. Therefore, the deciding
factor is not the order by itself, but its combination with the number of
groups, and for a fixed number of hyperedges the crossover order decreases with
the number of groups.

\subsection{Role of the nested prior}\label{sec:nested-role}

The three limits above were obtained with the noninformative prior, and the
nested prior of Eq.~\ref{eq:nested} changes them substantially, since the
hierarchy of type counts removes the cost of the types that do not occur, just
as the nested SBM does for the edge counts of
graphs~\cite{peixoto_hierarchical_2014,peixoto_nonparametric_2017}. The
redundancy is then no longer determined by the total number of types, but by the
number of types of the level below that are compatible with each type that
occurs at a given level of the hierarchy (Eq.~\ref{eq:Omega-rho}), and by how
often this type occurs. We identify two regimes. In the first one, every type
occurs many more times than it has compatible types, the hierarchy learns the
distribution of the latter, and the redundancy is sublinear in $M$, even if
$\multiset{B_n}{d}\gg M$. In the second one, the types occur fewer times than
they have compatible types, each hyperedge is assigned uniformly to one of the
compatible types at every level, and the redundancy is again proportional to
$M$, although the compositions repeat. Which of the two regimes applies depends
mostly on how the members of the hyperedges are distributed among the groups,
since for a hierarchy where every group contains $\sigma$ groups of the level
below, a type with all $d$ members in the same group has
$\multiset{\sigma}{d}\approx d^{\sigma-1}/(\sigma-1)!$ compatible types, which
grows polynomially with the order, whereas a type with all members in different
groups has $\sigma^d$ of them.

The three limits considered above then change as follows, as we show in
App.~\ref{app:asymptotics}:
\begin{enumerate}
\item \emph{Fixed number of groups and order}: the nested prior only replaces
  the number of types by the number of those that are compatible with the types
  that occur, and Eq.~\ref{eq:limit-fixed} holds as before.
\item \emph{Growing number of groups}: the term $M\alpha d\log_2N$ of
  Eq.~\ref{eq:limit-groups}, which is due to the total number of types, is no
  longer present, and instead of $B_n$ the relevant quantity is the number $g$
  of groups among which the members of the hyperedges of a factor group are
  distributed. If $g$ remains bounded as $B_n$ grows, the redundancy is in the
  first regime for every $\alpha<1$, so that the difference is again given by
  Eq.~\ref{eq:limit-fixed}, up to terms that are sublinear in $M$, and the
  threshold $\alpha=1/d$ disappears. If instead $g$ grows with $B_n$, the
  compositions eventually become unique, and the difference is again
  proportional to $M$ (Eq.~\ref{eq:limit-groups-nested-unique}), but with a
  value per hyperedge that does not grow with $\log_2N$, unless the
  probabilities $\bm p_s$ vary strongly among the groups that are merged at the
  lower levels of the hierarchy.
\item \emph{Growing order}: the compositions likewise become unique, and the
  lower levels of the hierarchy are in the second regime, which for a binary
  hierarchy gives
  \begin{equation}\label{eq:limit-order-nested}
    \Sigma_T-\Sigma_B \approx M\left(\frac{g-1}{2}+\ell\right)\log_2d,
  \end{equation}
  where $\ell\le L-\log_2g$ is the number of upper levels with types that occur
  fewer than $d$ times each. The nested prior thus reduces the cost per
  hyperedge from $(B_n-1)\log_2d$ to $(g-1+\ell)\log_2d$, which is still at
  least twice that of the bipartite code, and the bipartite SBM yields the
  shorter description for sufficiently large order, as before.
\end{enumerate}
The nested prior also benefits the bipartite model, but there it only affects
the cost of the edge counts, i.e.\ the last term of
Eq.~\ref{eq:sigma-b-asymptotic}, which is not proportional to $M$ unless
$B_nB_f$ is comparable to $K$, whereas for the tensorial model it changes the
cost of the compositions themselves. Therefore, with the nested prior, the
tensorial model is the shorter description when the hyperedges are of low order,
or when their compositions are concentrated in few groups and repeated many
times, and the bipartite one when hyperedges of high order mix many groups, or
have compositions that are seldom repeated.

The only situation where the tensorial model remains competitive at large
orders, even with diverse group memberships, is when the compositions are
\emph{rigidly repeated}, i.e.\ when the data contain only a small number of
distinct types, each occurring many times. With the nested prior, and provided
that each type occurs more often than the number of types that are compatible
with it, the redundancy is in the first regime, and is sublinear in $M$,
whereas, unless the members of every hyperedge belong to a single group, the
bipartite model spends $M\avg{-\log_2\text{Mult}(\rho|d,\bm p_s)}>0$ bits (see
App.~\ref{app:asymptotics}) to describe compositions that are in fact
deterministic, which grows with $d$. This is the scenario the tensorial SBM is
most suitable for: hyperedges that are indivisible units with fixed composition.

\begin{figure}
  \centering
  \input{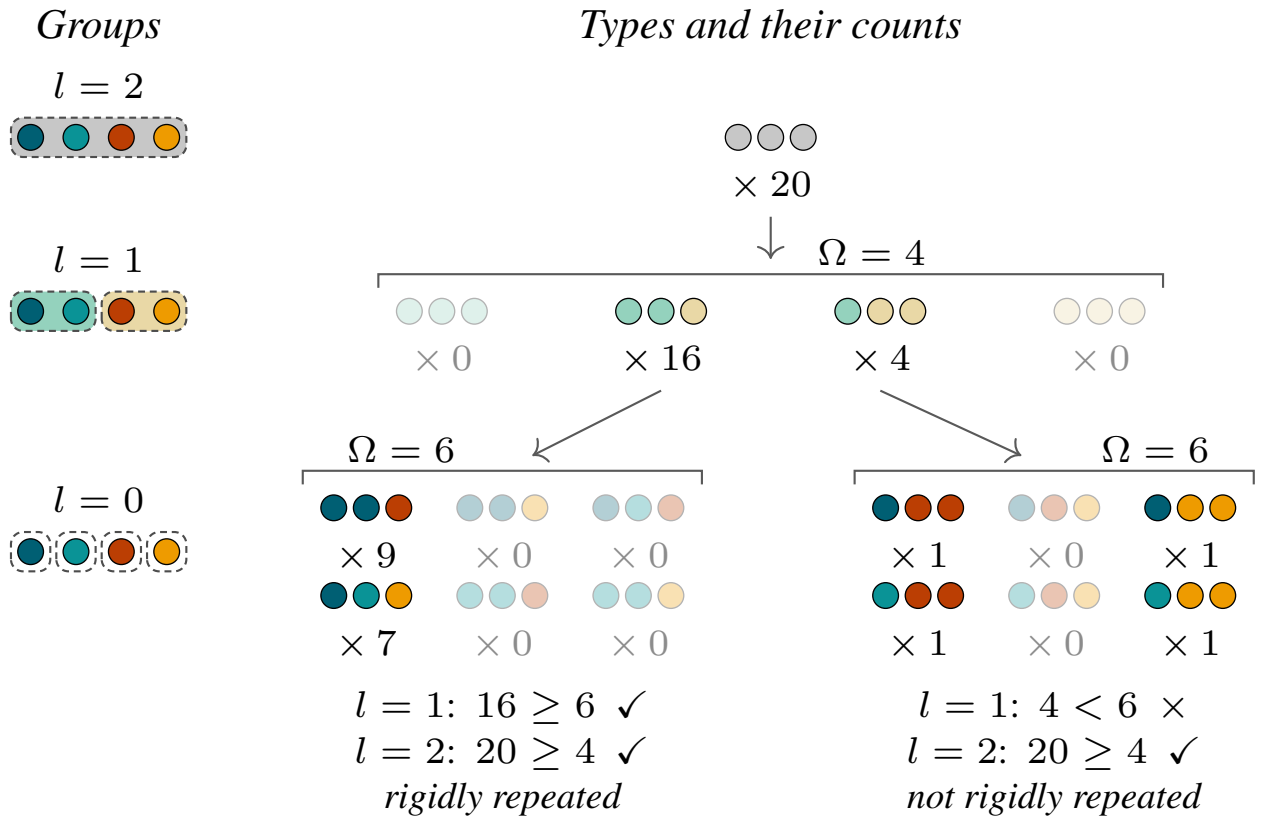}
  \caption{Condition for a rigidly repeated composition (Eq.~\ref{eq:rigid}),
  for an example with $20$ hyperedges of order $d=3$ and a hierarchy where
  $B_n=4$ groups (nodes of different colors) are merged into two groups at level
  $l=1$, and into a single one at level $l=2$. On the left, the groups of each
  level are shown as dashed boxes around the groups of level $l=0$ that they
  contain, and those of the upper levels are filled with the color that
  identifies them. On the right, the rows show the types at each level, where a
  type is a sequence of three nodes, one for each member of the hyperedge, with
  the color of the group of that level to which the member belongs, and with the
  number of hyperedges of that type below it. Each type that occurs is connected
  by a bracket to all the types of the level below that are compatible with it,
  whose number is $\Omega$ (Eq.~\ref{eq:Omega-rho}), including those that do not
  occur (faded). At the bottom, the condition is evaluated at every level for
  the hyperedges of the two types that occur at level $l=1$.\label{fig:rigid}}
\end{figure}

Whether the compositions are rigidly repeated in a given data set is an
empirical question, which the comparison of description lengths addresses. For
the purpose of examining it for the individual hyperedges as well, we adopt a
practical definition, rather than a strict one, since the two regimes are not
separated by a sharp boundary. We say that a hyperedge has a rigidly repeated
composition if, at every level of the hierarchy, its type occurs at least as
often as the number of types of the level below that are compatible with it,
i.e.\ if
\begin{equation}\label{eq:rigid}
  e^l_{\rho^l} \ge \Omega_{\rho^l}(\bm n^l)\quad\text{for every } l\in\{1,\dots,L\},
\end{equation}
where $\rho^l$ is the type of the hyperedge at level $l$, obtained by replacing
the group of each of its members by the group of level $l$ to which it belongs,
and $\Omega_{\rho^l}(\bm n^l)$ is given by Eq.~\ref{eq:Omega-rho}. We require
this at every level, and not only at the lowest one, because each level
contributes to the description length on its own, as seen in the term
$\ell\log_2d$ of Eq.~\ref{eq:limit-order-nested}, which is due to the upper
levels with types that occur too seldom. In Fig.~\ref{fig:rigid} we illustrate
this condition with a small example, where we compare the hyperedges of two
types that have the same number of compatible types. Those of the type that
occurs more often than this number have a rigidly repeated composition, whereas
those of the other one do not, although at the upper level the condition holds
for both. This condition marks the transition between the two regimes, since the
cost of describing the compatible types of a type that occurs is only
logarithmic in the number of times that it occurs when this number is much
larger than the one of the compatible types, and proportional to it when it is
much smaller (see Eq.~\ref{eq:red-nested-regimes} in
App.~\ref{app:asymptotics}). In Sec.~\ref{sec:mixed-empirical} we count the
hyperedges of empirical networks for which it is fulfilled.

\subsection{Maximum number of detectable groups}\label{sec:resolution}

The cost of the type counts also determines how many groups each model can
identify in the first place, when the planted structure is as clear as possible.
For the SBM of graphs with a noninformative prior for the edge counts, this
number is at most $B_n^{\text{max}}=O(\sqrt{N})$ for a sparse network of $N$
nodes, however well separated the groups are~\cite{peixoto_parsimonious_2013}, a
``resolution limit'' that the nested SBM increases to $B_n^{\text{max}}=O(N/\ln
N)$~\cite{peixoto_hierarchical_2014,peixoto_nonparametric_2017}. In
App.~\ref{app:resolution} we obtain the corresponding limits for the tensorial
and the bipartite SBMs, for a planted partition of the nodes into $B_n$ groups
of equal size, and $M$ hyperedges of a single order $d$, where all members of a
hyperedge belong to the same group, and are otherwise chosen at random. This is
the most favorable situation for the tensorial SBM, since only $B_n$ of the
$\multiset{B_n}{d}$ types occur, each of them $M/B_n$ times. Nevertheless, with
the noninformative priors the planted groups can be resolved by the tensorial
SBM only as long as the number of possible types per hyperedge remains below a
value that depends only on the order and the average degree. The maximum number
of groups therefore scales as $B_n^{\text{max}}\propto N^{1/d}$, and for
hyperedges of large order, $d\gg\ln M$, it is only proportional to the order,
however large the network is. The bipartite SBM, on the other hand, is limited
to $B_n^{\text{max}}\propto\sqrt{N}$ groups for every order, like the SBM of
graphs, in agreement with the scaling obtained in
Ref.~\cite{yen_community_2020-1} for bipartite networks. Therefore, for $d\ge3$
the number of groups that the tensorial SBM can resolve is a fraction of that of
the bipartite SBM that vanishes as $N^{1/d-1/2}$.

The nested priors essentially remove this limit, since, instead of a number of
groups that grows only as $N^{1/d}$, or not at all, the tensorial SBM can then
resolve a number that is almost proportional to the size of the network,
$B_n^{\text{max}}=O(N/\ln N)$, as the nested SBM does for
graphs~\cite{peixoto_hierarchical_2014,peixoto_nonparametric_2017}. The same
analysis yields half of this number for the bipartite SBM, to leading order,
since this model needs to describe a hierarchy of factor groups as well. This
happens because the nested prior never accounts for the possible types
individually, so that the description of the type counts is proportional to the
number of groups, and not to the number of types. Since the planted partition is
purely assortative, i.e.\ precisely the kind of structure that the restricted
tensorial SBMs encode a
priori~\cite{chodrow_generative_2021-1,contisciani_inference_2022}, this means
that the nested tensorial SBM obtains the same economy without being told that
the structure is assortative. The same holds for any other mixing pattern in
which the types that occur are few and are concentrated in few types of the
upper levels.

We emphasize, however, that these results hold only for a structure where a
small number of types occur, each of them many times, and not in general. In the
regime of diverse compositions, the redundancy $R_T$ of the tensorial code grows
with the number $g$ of groups among which the members of each hyperedge are
distributed, even with the nested prior (see App.~\ref{app:asymptotics}). Since
dividing a group increases this number for every hyperedge that has members in
it, the tensorial model penalizes the number of groups more strongly than the
bipartite model, and in this regime it may select fewer groups, even when more
groups are supported by the data. In other words, in this regime the
overparameterization of the tensorial SBM manifests itself not only in a longer
description length, but also as a loss of resolution, which is substantially but
not completely removed by the nested prior. Conversely, when the inferred number
of groups is small, the compositions are necessarily few and repeated, and the
tensorial model is favored whenever the factor groups overlap.

\section{Mixed tensorial and bipartite SBM}\label{sec:mixed}

The analysis of Sec.~\ref{sec:comparison} does not single out one of the two
models for a whole hypergraph, since its outcome depends on the order of the
hyperedges. For hyperedges of low order there are few possible types, each of
which is typically repeated many times, so that the tensorial SBM describes
their compositions at a negligible cost, without the constraint of a mixture.
For hyperedges of large order, on the other hand, the compositions are rarely
repeated, and according to Eq.~\ref{eq:limit-order-nested} the tensorial SBM
then requires at least twice as much information as the bipartite SBM to
describe them, even with the nested prior. Since most empirical hypergraphs
contain hyperedges of many different orders, it is possible that the tensorial
SBM is the better model only for the lower ones, in which case neither model
would be appropriate for the data as a whole.

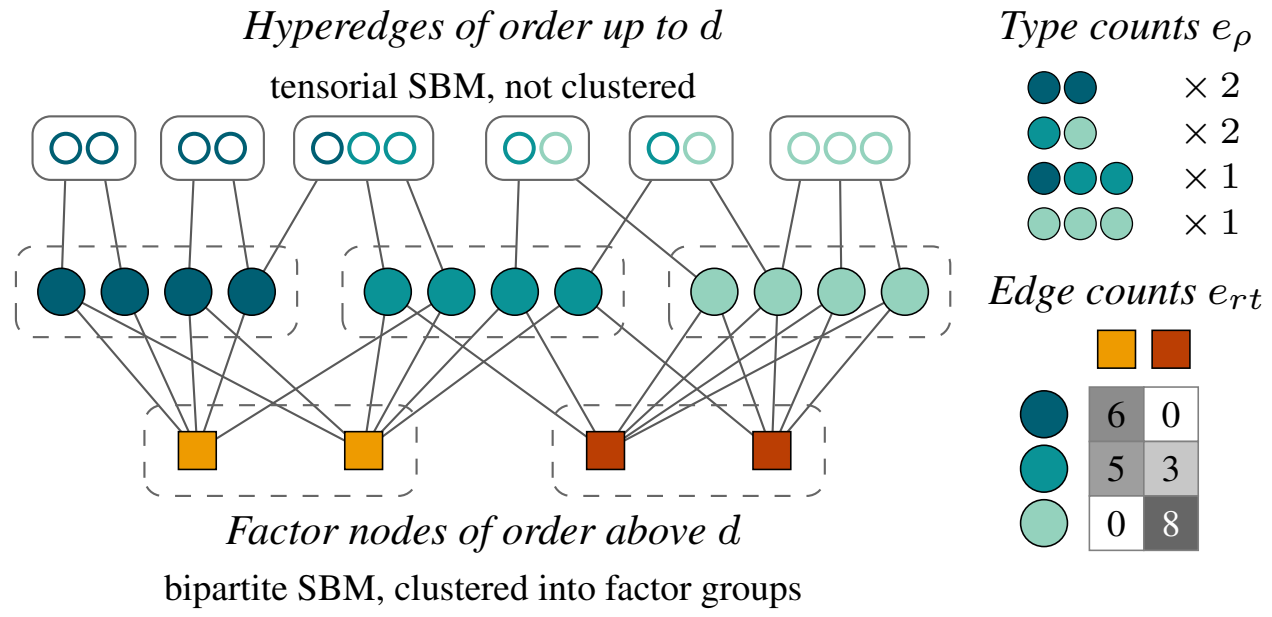
\begin{figure}
  \centering
\definecolor{gteal}{HTML}{005F73}
\definecolor{glagoon}{HTML}{0A9396}
\definecolor{gseafoam}{HTML}{94D2BD}
\definecolor{fsunset}{HTML}{EE9B00}
\definecolor{fterracotta}{HTML}{BB3E03}
\tikzset{
  vnode/.style={circle, draw=black, line width=0.3pt, minimum size=3.1mm, inner sep=0pt},
  fnode/.style={rectangle, draw=black, line width=0.3pt, minimum size=2.5mm, inner sep=0pt},
  slot/.style={circle, line width=0.75pt, minimum size=1.9mm, inner sep=0pt},
  hbox/.style={rounded corners=1.2mm, draw=black!60, line width=0.4pt, minimum width=1.2cm, minimum height=0.48cm},
  fedge/.style={draw=black!65, line width=0.4pt},
  stagearrow/.style={-{Computer Modern Rightarrow[scale=1.6]}, line width=0.45pt, draw=black},
  minorarrow/.style={-{Computer Modern Rightarrow}, line width=0.4pt, draw=black},
  hdr/.style={font=\footnotesize\itshape, anchor=base},
  lbl/.style={font=\scriptsize},
  ttl/.style={font=\small, anchor=north},
}
\begin{tikzpicture}
\draw[fedge] (0.300,0) -- (0.330,0.855);
\draw[fedge] (0.720,0) -- (0.570,0.855);
\draw[fedge] (1.140,0) -- (1.180,0.855);
\draw[fedge] (1.560,0) -- (1.420,0.855);
\draw[fedge] (1.560,0) -- (2.060,0.855);
\draw[fedge] (2.460,0) -- (2.300,0.855);
\draw[fedge] (2.880,0) -- (2.540,0.855);
\draw[fedge] (3.300,0) -- (3.330,0.855);
\draw[fedge] (4.620,0) -- (3.570,0.855);
\draw[fedge] (3.720,0) -- (4.280,0.855);
\draw[fedge] (5.040,0) -- (4.520,0.855);
\draw[fedge] (5.040,0) -- (5.210,0.855);
\draw[fedge] (5.460,0) -- (5.450,0.855);
\draw[fedge] (5.880,0) -- (5.690,0.855);
\draw[fedge] (0.300,0) -- (1.200,-1.05);
\draw[fedge] (0.720,0) -- (1.200,-1.05);
\draw[fedge] (1.140,0) -- (1.200,-1.05);
\draw[fedge] (1.560,0) -- (1.200,-1.05);
\draw[fedge] (2.880,0) -- (1.200,-1.05);
\draw[fedge] (0.300,0) -- (2.300,-1.05);
\draw[fedge] (1.140,0) -- (2.300,-1.05);
\draw[fedge] (2.460,0) -- (2.300,-1.05);
\draw[fedge] (2.880,0) -- (2.300,-1.05);
\draw[fedge] (3.300,0) -- (2.300,-1.05);
\draw[fedge] (3.720,0) -- (2.300,-1.05);
\draw[fedge] (2.460,0) -- (3.900,-1.05);
\draw[fedge] (3.300,0) -- (3.900,-1.05);
\draw[fedge] (4.620,0) -- (3.900,-1.05);
\draw[fedge] (5.040,0) -- (3.900,-1.05);
\draw[fedge] (5.460,0) -- (3.900,-1.05);
\draw[fedge] (5.880,0) -- (3.900,-1.05);
\draw[fedge] (3.720,0) -- (5.000,-1.05);
\draw[fedge] (4.620,0) -- (5.000,-1.05);
\draw[fedge] (5.040,0) -- (5.000,-1.05);
\draw[fedge] (5.460,0) -- (5.000,-1.05);
\draw[fedge] (5.880,0) -- (5.000,-1.05);
\draw[rounded corners=1.2mm, draw=black!60, line width=0.4pt, dashed] (0.85,-1.35) rectangle (2.65,-0.75);
\draw[rounded corners=1.2mm, draw=black!60, line width=0.4pt, dashed] (3.55,-1.35) rectangle (5.35,-0.75);
\draw[rounded corners=1.2mm, draw=black!60, line width=0.4pt, dashed] (0.000,-0.3) rectangle (1.860,0.3);
\draw[rounded corners=1.2mm, draw=black!60, line width=0.4pt, dashed] (2.160,-0.3) rectangle (4.020,0.3);
\draw[rounded corners=1.2mm, draw=black!60, line width=0.4pt, dashed] (4.320,-0.3) rectangle (6.180,0.3);
\node[vnode, fill=gteal] at (0.300,0) {};
\node[vnode, fill=gteal] at (0.720,0) {};
\node[vnode, fill=gteal] at (1.140,0) {};
\node[vnode, fill=gteal] at (1.560,0) {};
\node[vnode, fill=glagoon] at (2.460,0) {};
\node[vnode, fill=glagoon] at (2.880,0) {};
\node[vnode, fill=glagoon] at (3.300,0) {};
\node[vnode, fill=glagoon] at (3.720,0) {};
\node[vnode, fill=gseafoam] at (4.620,0) {};
\node[vnode, fill=gseafoam] at (5.040,0) {};
\node[vnode, fill=gseafoam] at (5.460,0) {};
\node[vnode, fill=gseafoam] at (5.880,0) {};
\node[hbox, minimum width=0.68cm, minimum height=0.42cm, fill=white] at (0.450,0.95) {};
\node[slot, draw=gteal] at (0.330,0.95) {};
\node[slot, draw=gteal] at (0.570,0.95) {};
\node[hbox, minimum width=0.68cm, minimum height=0.42cm, fill=white] at (1.300,0.95) {};
\node[slot, draw=gteal] at (1.180,0.95) {};
\node[slot, draw=gteal] at (1.420,0.95) {};
\node[hbox, minimum width=0.92cm, minimum height=0.42cm, fill=white] at (2.300,0.95) {};
\node[slot, draw=gteal] at (2.060,0.95) {};
\node[slot, draw=glagoon] at (2.300,0.95) {};
\node[slot, draw=glagoon] at (2.540,0.95) {};
\node[hbox, minimum width=0.68cm, minimum height=0.42cm, fill=white] at (3.450,0.95) {};
\node[slot, draw=glagoon] at (3.330,0.95) {};
\node[slot, draw=gseafoam] at (3.570,0.95) {};
\node[hbox, minimum width=0.68cm, minimum height=0.42cm, fill=white] at (4.400,0.95) {};
\node[slot, draw=glagoon] at (4.280,0.95) {};
\node[slot, draw=gseafoam] at (4.520,0.95) {};
\node[hbox, minimum width=0.92cm, minimum height=0.42cm, fill=white] at (5.450,0.95) {};
\node[slot, draw=gseafoam] at (5.210,0.95) {};
\node[slot, draw=gseafoam] at (5.450,0.95) {};
\node[slot, draw=gseafoam] at (5.690,0.95) {};
\node[fnode, fill=fsunset] at (1.200,-1.05) {};
\node[fnode, fill=fsunset] at (2.300,-1.05) {};
\node[fnode, fill=fterracotta] at (3.900,-1.05) {};
\node[fnode, fill=fterracotta] at (5.000,-1.05) {};
\node[hdr] at (3.090,1.67) {Hyperedges of order up to $d$};
\node[lbl] at (3.090,1.35) {tensorial SBM, not clustered};
\node[hdr] at (3.090,-1.67) {Factor nodes of order above $d$};
\node[lbl] at (3.090,-1.98) {bipartite SBM, clustered into factor groups};
\node[hdr] at (7.35,1.67) {Type counts $e_\rho$};
\node[slot, minimum size=2.1mm, fill=gteal, draw=black, line width=0.25pt] at (6.800,1.350) {};
\node[slot, minimum size=2.1mm, fill=gteal, draw=black, line width=0.25pt] at (7.040,1.350) {};
\node[lbl] at (7.8999999999999995,1.350) {$\times\,2$};
\node[slot, minimum size=2.1mm, fill=glagoon, draw=black, line width=0.25pt] at (6.800,1.050) {};
\node[slot, minimum size=2.1mm, fill=gseafoam, draw=black, line width=0.25pt] at (7.040,1.050) {};
\node[lbl] at (7.8999999999999995,1.050) {$\times\,2$};
\node[slot, minimum size=2.1mm, fill=gteal, draw=black, line width=0.25pt] at (6.800,0.750) {};
\node[slot, minimum size=2.1mm, fill=glagoon, draw=black, line width=0.25pt] at (7.040,0.750) {};
\node[slot, minimum size=2.1mm, fill=glagoon, draw=black, line width=0.25pt] at (7.280,0.750) {};
\node[lbl] at (7.8999999999999995,0.750) {$\times\,1$};
\node[slot, minimum size=2.1mm, fill=gseafoam, draw=black, line width=0.25pt] at (6.800,0.450) {};
\node[slot, minimum size=2.1mm, fill=gseafoam, draw=black, line width=0.25pt] at (7.040,0.450) {};
\node[slot, minimum size=2.1mm, fill=gseafoam, draw=black, line width=0.25pt] at (7.280,0.450) {};
\node[lbl] at (7.8999999999999995,0.450) {$\times\,1$};
\node[hdr] at (7.35,-0.080) {Edge counts $e_{rt}$};
\node[fnode, fill=fsunset] at (7.280,-0.380) {};
\node[fnode, fill=fterracotta] at (7.640,-0.380) {};
\node[vnode, fill=gteal] at (6.800,-0.810) {};
\fill[black!45] (7.100,-0.990) rectangle +(0.36,0.36);
\draw[black!50, line width=0.3pt] (7.100,-0.990) rectangle +(0.36,0.36);
\node[lbl] at (7.280,-0.810) {6};
\fill[black!0] (7.460,-0.990) rectangle +(0.36,0.36);
\draw[black!50, line width=0.3pt] (7.460,-0.990) rectangle +(0.36,0.36);
\node[lbl] at (7.640,-0.810) {0};
\node[vnode, fill=glagoon] at (6.800,-1.170) {};
\fill[black!38] (7.100,-1.350) rectangle +(0.36,0.36);
\draw[black!50, line width=0.3pt] (7.100,-1.350) rectangle +(0.36,0.36);
\node[lbl] at (7.280,-1.170) {5};
\fill[black!22] (7.460,-1.350) rectangle +(0.36,0.36);
\draw[black!50, line width=0.3pt] (7.460,-1.350) rectangle +(0.36,0.36);
\node[lbl] at (7.640,-1.170) {3};
\node[vnode, fill=gseafoam] at (6.800,-1.530) {};
\fill[black!0] (7.100,-1.710) rectangle +(0.36,0.36);
\draw[black!50, line width=0.3pt] (7.100,-1.710) rectangle +(0.36,0.36);
\node[lbl] at (7.280,-1.530) {0};
\fill[black!60] (7.460,-1.710) rectangle +(0.36,0.36);
\draw[black!50, line width=0.3pt] (7.460,-1.710) rectangle +(0.36,0.36);
\node[lbl, text=white] at (7.640,-1.530) {8};
\end{tikzpicture}\vspace{-1ex}
  \caption{Mixed SBM, for an example with $N=12$ nodes (circles) in $B_n=3$
    groups (colors and dashed boxes) and maximum order $d=3$. The factor nodes
    of degree up to $d$ (rounded boxes, top) are hyperedges of the tensorial
    SBM, shown with the slots reserved for each group (open circles), as in
    Fig.~\ref{fig:generative}a, which are not clustered, and are described by
    the counts $e_\rho$ of their types (top right). The factor nodes of larger
    degree (colored squares, bottom) are clustered into $B_f=2$ factor groups
    (dashed boxes), and are described by the edge counts $e_{rt}$ between node
    groups and factor groups (bottom right), as in the bipartite SBM of
    Fig.~\ref{fig:generative}b. Both parts share the node partition and its
    hierarchy.\label{fig:mixed}}
\end{figure}

We can account for this possibility with a model that combines both, where the
hyperedges of order up to a value $d$ are generated by the tensorial SBM, and
the remaining ones are factor nodes of the bipartite SBM, which are clustered
into groups. We call this model the \emph{mixed SBM}, and we illustrate it in
Fig.~\ref{fig:mixed}. Note that for this model $d$ denotes the maximum order of
the hyperedges of its tensorial part, and not the order of every hyperedge, as
in the previous sections. Both parts share the node partition $\bb^n$ and its
hierarchy, as well as the degrees of the nodes, which are not divided \emph{a
priori} between the two kinds of hyperedge. Its formulation follows directly
from the exact representation of Sec.~\ref{sec:exact}, which in the mixed SBM
applies only to the hyperedges of order up to $d$, whereas the other factor
nodes are divided into $B_f$ groups. At each level of the hierarchy, the type
counts of the first part are generated as in the nested tensorial SBM
(Eq.~\ref{eq:nested}), and the edge counts between the node groups and the
factor groups of the second part as in the nested bipartite SBM
(Eq.~\ref{eq:bip-nested}). In other words, the hierarchy of the node groups is
used at the same time to describe the compositions of the small hyperedges and
the connections of the large ones to the factor groups. We give the complete
likelihood and the priors in App.~\ref{app:biptensor}, which result in a
description length $\Sigma_X$ that refers to the same labeled factor graph as
$\Sigma_T$ and $\Sigma_B$, and can therefore be compared with them directly.

The maximum order $d$ interpolates between the two models. For $d<0$ no
hyperedge is treated tensorially, and we recover exactly the nested bipartite
SBM, $\Sigma_X=\Sigma_B$, whereas if $d$ is at least the largest order present
there are no factor groups, and we recover the nested tensorial SBM, up to the
description of the numbers of hyperedges of each order. For $d=1$ and $d=2$ the
model is not yet tensorial, since a hyperedge of order one involves a single
node, and those of order two are the edges of a graph among the nodes, so that
the model amounts to a SBM of this graph together with the factor nodes of
larger order (App.~\ref{app:biptensor}). Since $d$ is a single integer, it
requires a negligible amount of information to be described, and we can select
its value in the same manner as the partitions, by minimizing $\Sigma_X$. The
value obtained in this way is the order up to which, if any, the data support
hyperedges as indivisible units with their own affinities, and beyond which the
hyperedges are better described as nodes with their own group memberships.

\section{Inference algorithm}\label{sec:inference}

To find the partitions that minimize the description lengths of the models, we
use the agglomerative multilevel algorithm of
Ref.~\cite{peixoto_efficient_2014}, in its parallel version described in
Ref.~\cite{peixoto_scalable_inprep}. We have implemented this algorithm for the
models considered here, and made it available as part of the \texttt{graph-tool}
library~\cite{peixoto_graph-tool_2014}. The algorithm starts with every node in
its own group, and alternates between merges of groups, which reduce their
number by a constant factor, and sweeps of single-node moves, which allow
individual nodes to be reassigned after the merges, with the result being
further refined with the merge-split moves of
Ref.~\cite{peixoto_merge-split_2020}. The number of groups and the hierarchical
levels of the nested model are obtained as part of the same procedure, which we
describe in more detail in App.~\ref{app:algorithms}. For the bipartite SBM, we
apply the algorithm to the factor graph, and cluster both the nodes and the
factor nodes, with a running time of at most $O(K\log^2N)$, which is quasilinear
in the size of the data.

Because of the exact representation of Sec.~\ref{sec:exact}, we can infer the
tensorial SBM with the same algorithm, as a bipartite SBM in which the factor
nodes are kept permanently in singleton groups, so that only the nodes are moved
and merged, with the additional terms of the type histogram and its nested
prior. The same holds for the mixed SBM of Sec.~\ref{sec:mixed}, where only the
factor nodes of degree up to its maximum order are kept in singleton groups, and
the remaining ones are moved and merged as in the bipartite SBM. The only
difference between the tensorial and the bipartite SBM lies in the cost of the
elementary operation of the algorithm, i.e.\ moving a node from one group to
another. For the bipartite SBM, the change in the description length due to the
move of node $i$ can be computed in time $O(k^n_i)$, independently of the orders
of the hyperedges that contain it~\cite{peixoto_efficient_2014}. For the
tensorial SBM, every hyperedge that contains the node changes its type, and a
direct computation, which constructs the new types, has a cost that grows with
the order of the hyperedges. As we show in App.~\ref{app:move-cost}, this can be
avoided by identifying the types by keys that are linear in their
multiplicities, and hence updated in time $O(1)$. Evaluating a move then takes
essentially the same time as in the bipartite SBM, and only the moves that are
accepted require the compositions of the types to be modified. In practice, the
inference of the tensorial SBM is slower than that of the bipartite SBM by a
moderate factor. In our empirical analysis it took a median of three times
longer, less than nine times longer for $90\%$ of the networks, and up to two
orders of magnitude longer for a few networks with very large hyperedges.

This compares favorably with the running time of the other inference algorithms
for tensorial SBMs, which we review in App.~\ref{app:algorithms}. The algorithms
for the other models with a full affinity tensor have a running time that grows
exponentially with the
order~\cite{brusa_model-based_2024,sales-pardo_hyperedge_2023}, since they
consider all the types that a hyperedge could have. The models that restrict the
affinity tensor admit algorithms that are linear in the size of the
data~\cite{contisciani_inference_2022,ruggeri_community_2023}, but with a time
per iteration that grows with the number of groups. Furthermore, all these
algorithms require the number of groups as an input, and therefore need to be
repeated for different values of it, whereas our agglomerative algorithm finds
the number of groups, and the whole hierarchy, as part of a single run, in a
time that does not depend on it. We mention in passing that this improved
algorithmic complexity for the tensorial SBM is a direct consequence of adhering
closely to its description as a bipartite graph (Sec.~\ref{sec:exact}), where a
hyperedge is simply a factor node with its incident edges, so that the data are
represented with a size proportional to $K$, and the efficient algorithms that
exist for sparse graphs can be used with minimal modification.

\section{Empirical networks}\label{sec:empirical}

We compare the models on a corpus of $593$ bipartite networks from the
Netzschleuder repository~\cite{peixoto_netzschleuder_2020}, with at least $500$
non-isolated vertices on each side, which we list in App.~\ref{app:networks},
together with the statistics of the two sides of each of them. We first consider
how the comparison depends on which side of the network is taken to hold the
hyperedges (Sec.~\ref{sec:orientation}), and then compare the description
lengths of the tensorial and the bipartite SBM
(Sec.~\ref{sec:model-comparison}), and of the mixed SBM
(Sec.~\ref{sec:mixed-empirical}). After this, we evaluate how large the
differences between the models are, relative to the description lengths
themselves (Sec.~\ref{sec:small-differences}).

\subsection{The role of orientation}\label{sec:orientation}

A bipartite network does not determine which of its two kinds of node can be
modeled as hyperedges, since either side can be taken to hold the factor nodes,
and each choice yields a valid hypergraph, with the other side as its nodes. We
call this choice the \emph{orientation} of the network. The bipartite SBM treats
both sides in the same manner, as nodes that are clustered according to their
connections, and hence its description length does not depend on the
orientation. The tensorial SBM, on the other hand, is not symmetric with respect
to this choice, since only the nodes are divided into groups, whereas the
hyperedges are described only via the counts of their types, so that the two
orientations amount to two different models of the same data. Since, as we have
seen in Sec.~\ref{sec:comparison}, the number of bits that the tensorial SBM
requires to describe how the members of the hyperedges are distributed among the
groups depends on the order of the hyperedges, which is the degree of the factor
nodes, the two orientations can yield very different results whenever the
degrees of the two sides are differently distributed, as is the case for most of
the networks of the corpus. This asymmetry is due entirely to the group
structure, since with all nodes in a single group the tensorial SBM in either
orientation and the bipartite SBM amount to the same configuration model, with
description lengths that differ only by a negligible term, as we show in
App.~\ref{app:orientation}. Therefore, a comparison between the tensorial and
the bipartite SBM is not fully specified until the orientation is given.

\begin{figure*}
  \includegraphics[width=\textwidth]{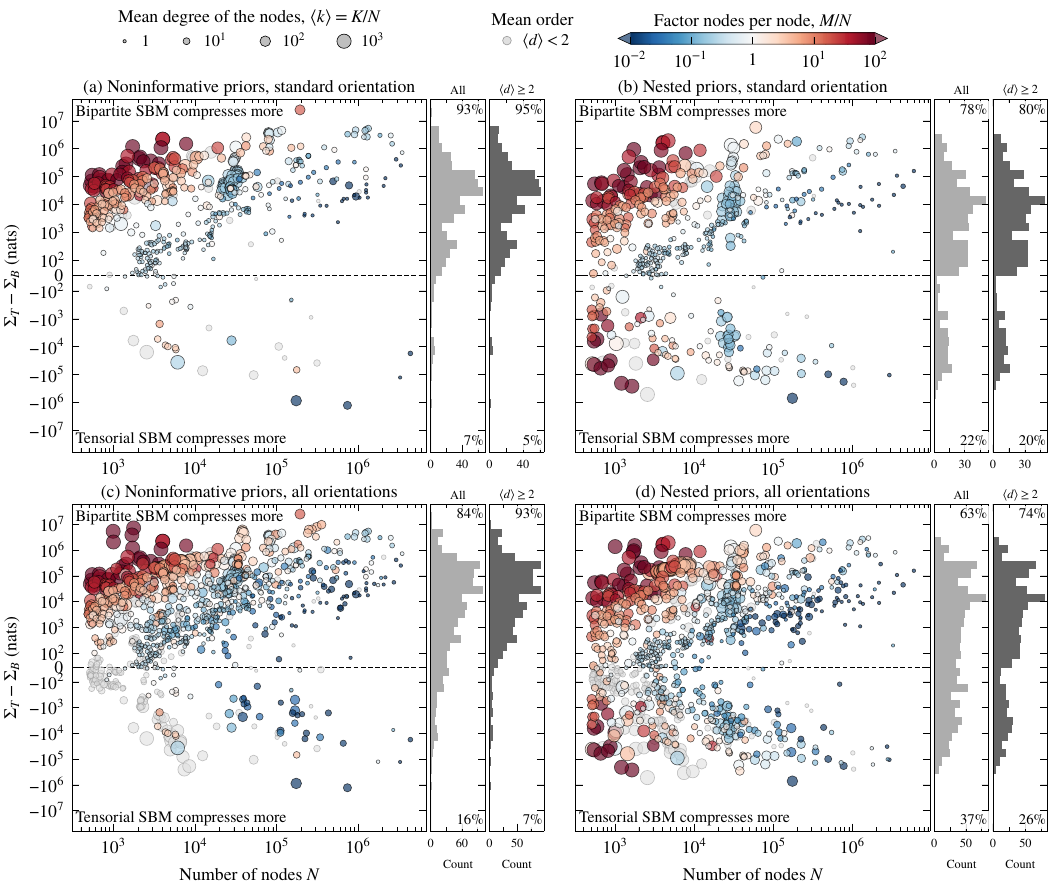}
  \caption{Difference of description length $\Sigma_T-\Sigma_B$ between the
    tensorial and the bipartite SBM, as a function of the number of nodes $N$,
    for the empirical networks of App.~\ref{app:networks}, with the tensorial
    SBM in the standard orientation of each network (top), and in all
    orientations, i.e.\ with every network shown twice, once in each orientation
    (bottom), and with both models using the noninformative priors (a,~c) and
    the nested priors (b,~d). The size of each symbol indicates the mean degree
    of the nodes, $\avg{k}=K/N$, and its color the number of factor nodes per
    node, $M/N$, both in the orientation that is shown. The cases where the mean
    order of the hyperedges is below two, $\avg{d}=K/M<2$, i.e.\ where more than
    half of them are of order one or two, are shown in gray. The histograms on
    the right show the distribution of the values of each panel, with the
    fractions of them above and below zero, for all cases (left) and without the
    cases shown in gray (right). The few cases where both models find a single
    group of nodes are not shown, nor counted in these fractions. Each network
    is represented by its deduplicated version whenever that yields the shorter
    description for every model (App.~\ref{app:dedup}).\label{fig:gap-vs-N}}
\end{figure*}

Although this choice is as consequential as the choice of model, as we show
below, it is almost never considered in the literature on community detection
with tensorial
models~\cite{chien_community_2018,chodrow_generative_2021-1,contisciani_inference_2022,ruggeri_community_2023,sales-pardo_hyperedge_2023},
where the hyperedges of each data set are fixed from the outset, without
justification, and the opposite orientation is not examined (we discuss the few
exceptions in App.~\ref{app:orientation}). For the purpose of comparing
orientations, we designate, for every network, a \emph{standard orientation},
i.e.\ the choice of hyperedges that corresponds to the most commonly adopted
reading of the data. For this we follow the conventions of the literature on
``higher-order
networks''~\cite{benson_simplicial_2018,battiston_networks_2020,chodrow_generative_2021-1},
which, although no general rule is precisely stated, consistently treats as a
hyperedge the group, container, event or record that brings several entities
together, with the nodes being the entities that recur across them: a paper is a
hyperedge of its authors, a bill of its sponsors, an email of its sender and
recipients, a shopping trip of the products bought, and so on (we give the
complete list of these choices in App.~\ref{app:orientation}). We emphasize,
however, that, as mentioned in Ref.~\cite{peixoto_graphs_2026}, each of these
readings can be inverted without becoming any less meaningful, since, for
example, an author is just as well a ``container'' of the papers they have
written, which then become the ``items'' that recur across the authors. We refer
to the opposite choice as the \emph{reversed} orientation, and we consider both
of them for every network.

\begin{figure*}
  \includegraphics[width=\textwidth]{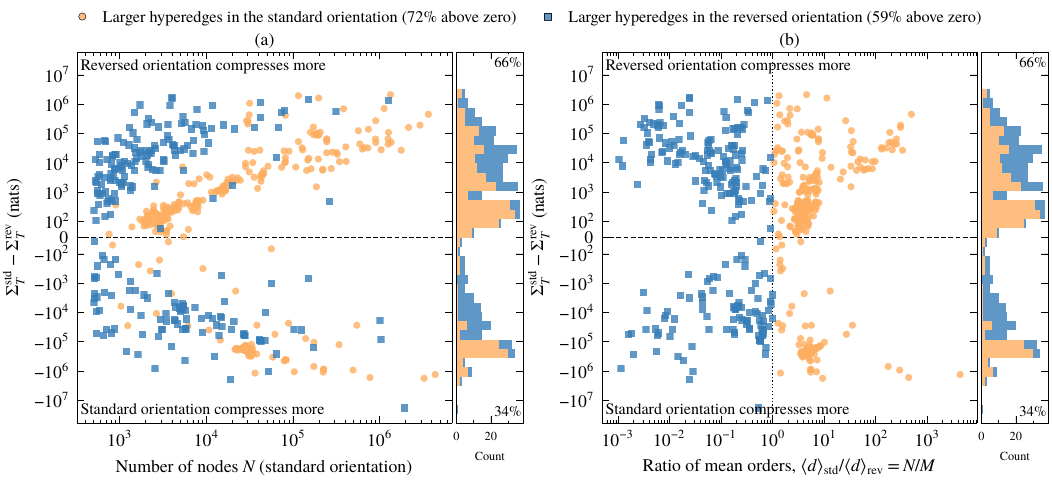}
  \caption{Difference of description length of the tensorial SBM between the
    standard and the reversed orientation of each network,
    $\Sigma_T^{\text{std}}-\Sigma_T^{\text{rev}}$, as a function of (a) the
    number of nodes $N$ in the standard orientation, and (b) the ratio between
    the mean degrees of the factor nodes in the standard and in the reversed
    orientation, which is the same as the ratio $N/M$ between the numbers of
    nodes and of factor nodes in the standard orientation. The symbols indicate
    which of the orientations has the larger mean degree of the factor nodes,
    the legend gives the fraction of the networks of each kind for which the
    difference is positive, i.e.\ for which the reversed orientation yields the
    shorter description, and the histograms on the right show the distribution
    of the values, as in Fig.~\ref{fig:gap-vs-N}.\label{fig:gap-orientation}}
\end{figure*}

\subsection{Model comparison}\label{sec:model-comparison}

For every network we fit the tensorial SBM and the bipartite SBM with the
algorithm of Sec.~\ref{sec:inference}, as well as the mixed SBM of
Sec.~\ref{sec:mixed} for maximum orders $d$ from one to eight, each of them both
with the noninformative and with the nested priors. Since the algorithm is
stochastic, and in general yields a different partition every time it is run, we
fit each model several times to every network, starting from different initial
states, and we keep the fit with the smallest description length. Since the
tensorial and the mixed SBM depend on which side of the network holds the
hyperedges, we fit them in both orientations of Sec.~\ref{sec:orientation}. In
the following we give the description lengths in nats, i.e.\ with natural
logarithms instead of the logarithms of base two of Sec.~\ref{sec:dl}. Many of
these networks contain vertices that are exact copies of each other, i.e.\ that
have the same neighbors, which can be described more parsimoniously by removing
the copies and recording how many there were. As we describe in
App.~\ref{app:dedup}, we fit every model also to the deduplicated version of
each network, and we use that version whenever it yields the shorter description
of the original network for every model, so that each network is compared in the
same version for all models.

In Fig.~\ref{fig:gap-vs-N} we show the difference $\Sigma_T-\Sigma_B$ between
the description lengths of both models, with the tensorial SBM in the standard
orientation. With the noninformative priors (Fig.~\ref{fig:gap-vs-N}a), the
bipartite SBM yields the shorter description for $93\%$ of the networks, in
agreement with the analysis of Sec.~\ref{sec:comparison}, according to which the
tensorial code must account for all the types that are possible, whether they
occur or not. The nested priors reduce the description length of both models for
most networks, and as we have seen in Sec.~\ref{sec:nested-role}, they remove
most of this cost, so that the outcome is less one-sided
(Fig.~\ref{fig:gap-vs-N}b), although the bipartite SBM still yields the shorter
description for $78\%$ of the networks. For the nested models, to which we refer
in the remainder of this section, the differences are large in absolute terms,
in either direction, since they typically amount to thousands of nats. However,
they are small in comparison with the description lengths themselves, as we show
in Sec.~\ref{sec:small-differences}. The sign of the difference shows no
appreciable dependence on the size of the network, although the magnitude of the
difference grows with the size, as expected of a quantity that is extensive.

We show the consequences of the choice of orientation in
Fig.~\ref{fig:gap-orientation}. The standard orientation is not the one that the
model prefers, since the reversed orientation yields the shorter description for
$66\%$ of the networks. Furthermore, the difference between the two orientations
is typically larger than the corresponding difference between the tensorial and
the bipartite SBM in Fig.~\ref{fig:gap-vs-N}b, i.e.\ the choice of orientation
is at least as consequential as the choice between the two models. Although we
could expect the orientation with the smaller hyperedges to be the better one,
which of the two orientations has the smaller hyperedges explains little of this
effect. Indeed, the reversed orientation is preferred more often when the
hyperedges of the standard orientation are the larger ones on average, i.e.\ to
the right of the vertical line in Fig.~\ref{fig:gap-orientation}b, but it is
still preferred for the majority of the networks where its own hyperedges are
the larger ones. As we show in App.~\ref{app:predict}, the outcome depends
instead on the values of the mean orders of both orientations.

We emphasize that, although the two orientations are models of the same data,
and can therefore be compared by their description lengths, they do not answer
the same question, since the tensorial SBM divides only the nodes into groups.
Inverting the orientation therefore changes what is being clustered, e.g.\ the
papers instead of their authors, so that the more compressive orientation cannot
replace the other one when it is the partition of a given kind of vertex that is
sought. The bipartite SBM does not require this choice, since it yields the
partitions of both kinds of vertex at once. For this reason, in the following we
do not select the more compressive orientation of each network, and consider
instead both of them as separate cases.

Since the standard orientation is only a convention, in
Figs.~\ref{fig:gap-vs-N}c and~d we repeat the comparison between the two models
for all orientations, i.e.\ with every network counted twice, once in each
orientation. With the nested priors, the tensorial SBM then yields the shorter
description in $37\%$ of the cases, instead of $22\%$, which means that in the
reversed orientation alone it does so for around half of the networks. The
bipartite SBM nevertheless remains the more compressive model in most cases when
both orientations are counted, and by a wide margin with the noninformative
priors. This increase is due for the most part to the networks where the mean
order of the hyperedges is below two, which are shown in gray in
Fig.~\ref{fig:gap-vs-N}. For these networks more than half of the hyperedges are
of order one or two, i.e.\ node covariates and the edges of a graph, so that
most of what the tensorial SBM describes does not involve a tensor. They are few
in the standard orientation, but numerous in the reversed one, where the
tensorial SBM yields the shorter description for most of them
(Fig.~\ref{fig:gap-vs-N}d). When they are left out, the tensorial SBM yields the
shorter description in only $26\%$ of the cases with all orientations, and in
$20\%$ in the standard one, as shown by the second histogram of each panel.
Therefore, the tensorial SBM tends to be the more compressive model where the
hyperedges are mostly of order two or below, and only for a minority of the
networks otherwise, whichever the orientation.

\subsection{Mixed models}\label{sec:mixed-empirical}

\begin{figure*}
  \includegraphics[width=\textwidth]{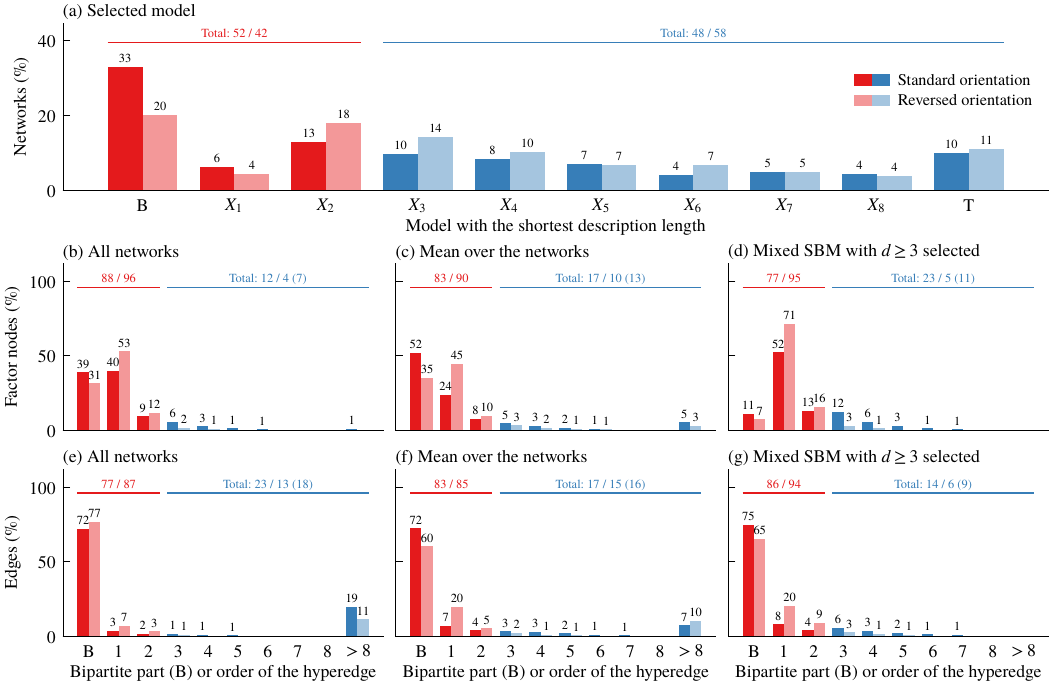}
  \caption{(a) Percentage of the networks for which each model yields the
    shortest description length, among the nested versions of the pure bipartite
    SBM ($B$), the mixed SBM with maximum order $d$ ($X_d$), and the pure
    tensorial SBM ($T$), for all orientations, i.e.\ with every network counted
    twice, once in each orientation, and with the mixed and the pure tensorial
    SBM fitted in that orientation. (b--g) Fraction of the factor nodes (b--d)
    and of the edges (e--g) of the bipartite networks, according to how they are
    described by the model that is selected for their network, i.e.\ as a factor
    node that is partitioned into groups (B), which is the case for all of them
    with the pure bipartite SBM and for those of degree above $d$ with the mixed
    SBM with maximum order $d$, or as a hyperedge of the order indicated, with
    all orders above eight counted together, and with an edge counted according
    to the factor node it belongs to. In (b) and (e) the factor nodes and the
    edges of all networks are summed, whereas in (c) and (f) the fractions are
    computed for each network separately, so that they add up to one for each of
    them, and then averaged over the networks, so that every network has the
    same weight. In (d) and (g) the factor nodes and the edges are summed as in
    (b) and (e), but only for the networks for which the model that is selected
    is a mixed SBM with a tensorial part, i.e.\ with $d\ge3$. In every panel,
    the two bars of each entry correspond to the standard and to the reversed
    orientation, in (a) each as a percentage of the networks in that
    orientation, and the entries that are not tensorial, i.e.\ the pure
    bipartite SBM and the mixed SBM with $d\le2$ in (a), and the partitioned
    factor nodes and the hyperedges of order one and two in (b--g), are shown in
    red. The totals of the entries that are not tensorial and of the tensorial
    ones are given above the bars, for the standard and the reversed
    orientation, respectively, and in (b--g) for the tensorial ones also for
    both orientations together (in parentheses).\label{fig:selected}}
\end{figure*}

The comparisons above involve only the two models in their pure form, whereas
the mixed SBM of Sec.~\ref{sec:mixed} lies between them, since it describes the
hyperedges of order up to $d$ as the pure tensorial SBM does, and keeps the
larger ones as factor nodes that are clustered, as in the pure bipartite SBM. We
now include it in the comparison, for the maximum orders $d$ from one to eight,
with every model both in the standard and in the reversed orientation. We note
that the mixed SBM with $d\le2$ is not tensorial, since it projects the factor
nodes of order two as edges (and those of order one as node covariates) on one
side of the network, resulting in a model that is no longer bipartite, but that
is also not a hypergraph model. It is therefore an alternative to the models
with a tensorial part in the same manner as the pure bipartite SBM.

When the mixed SBM is included for every maximum order that we have considered,
it becomes the model that is selected most often, as we show in
Fig.~\ref{fig:selected}a, where we count how often each of the models yields the
shortest description of all, in each orientation. A mixed SBM is selected for
the majority of the networks in both orientations, and more often in the
reversed one, most often with $d=2$ and progressively less often for larger
maximum orders, whereas the pure bipartite SBM is selected for $33\%$ and $20\%$
of them, respectively, and the pure tensorial SBM for only around $10\%$ in
either orientation. Altogether, the models with a tensorial part, i.e.\ the
mixed SBM with $d\ge3$ and the pure tensorial SBM, are selected for $48\%$ of
the networks in the standard orientation and for $58\%$ in the reversed one, and
the models without one for the remaining $52\%$ and $42\%$. With the whole
family of models the outcome is therefore close to a tie, whereas with the
noninformative priors a model with a tensorial part is preferred only for a
minority of the networks (App.~\ref{app:mixed-gap}). Among the models with a
tensorial part, the one that is selected is in most cases a mixed SBM, and not
the pure tensorial SBM, i.e.\ the tensorial part is most often selected when it
is restricted to the hyperedges of low order. Therefore, in most cases the
shortest description is given by neither of the pure models, but by one where
only the hyperedges of the lowest orders are projected on the nodes, in
agreement with the motivation of Sec.~\ref{sec:mixed}. This is also what we
should expect according to the argument of Ref.~\cite{peixoto_graphs_2026},
i.e.\ that the larger a group is, the more likely it is to possess an internal
structure, like a large collaboration that is divided into teams, which is lost
when the group is treated as an indivisible unit, but which can be captured to
some degree when it is a node that is itself clustered according to its members.

The picture changes when we count the factor nodes and the edges of the
bipartite networks instead of the networks themselves, according to how they are
described by the model that is selected for their network, as we show in
Figs.~\ref{fig:selected}b and e. A factor node is either partitioned into
groups, which is true for all of them with the pure bipartite SBM and for those
of degree above $d$ with the mixed SBM, or it is a hyperedge, which we separate
according to its order, and an edge is counted according to the factor node it
belongs to. A hyperedge of order one involves a single node, and therefore it
amounts only to a covariate of that node, without any information on how the
groups are connected, so that it is not tensorial, as is also the case for the
hyperedges of order two, which are the edges of a graph. When the factor nodes
of all cases are summed (Fig.~\ref{fig:selected}b), most of them are hyperedges
of order one, followed by those that are partitioned into groups, whereas the
hyperedges of order two are few, as are those of order above two. For the edges
the proportions are different (Fig.~\ref{fig:selected}e), since most of them
belong to partitioned factor nodes, and few to hyperedges of order one and two,
but those that belong to hyperedges of order above two are also a minority,
almost all of which are contributed by hyperedges of order above eight, which
occur only in the cases where the pure tensorial SBM is selected. Therefore,
even when every network is described by the model that compresses it the most,
only $12\%$ of all the factor nodes in the standard orientation, and $4\%$ in
the reversed one, with $23\%$ and $13\%$ of all the edges, respectively, are
described by a tensor. The same conclusion is reached when every network is
given the same weight, instead of every factor node or edge
(Figs.~\ref{fig:selected}c and f), in which case the hyperedges of order above
two amount on average to a somewhat larger fraction of the factor nodes of a
network, but one that remains a small minority.

More importantly, this remains true when a mixed SBM with a tensorial part is
the one that is selected, which is the case for most of the networks for which a
model with a tensorial part is selected (Fig.~\ref{fig:selected}a). In
Figs.~\ref{fig:selected}d and g we show the same fractions for the networks
where this is the case, for which the tensorial part consists only of hyperedges
of orders from three to eight. These amount to $23\%$ of the factor nodes of
these networks in the standard orientation, and to $5\%$ in the reversed one,
with $14\%$ and $6\%$ of their edges, respectively, i.e.\ to $11\%$ of the
factor nodes and $9\%$ of the edges when both orientations are taken together.
In other words, the mixed SBM that is selected in these cases is for the most
part a bipartite SBM, where the edges are mostly described by the clustering of
the factor nodes of large degree, and where the numerous factor nodes of degree
one are treated as node covariates, whereas the tensors of order above two
describe a minority of the data, whether it is measured by the factor nodes or
by the edges. Hence, the frequency with which the models with a tensorial part
are selected considerably overstates the role of the tensors in the description
of the data. We note that, unlike the number of networks, these sums are
dominated by the largest networks.

\begin{figure*}
  \includegraphics[width=\textwidth]{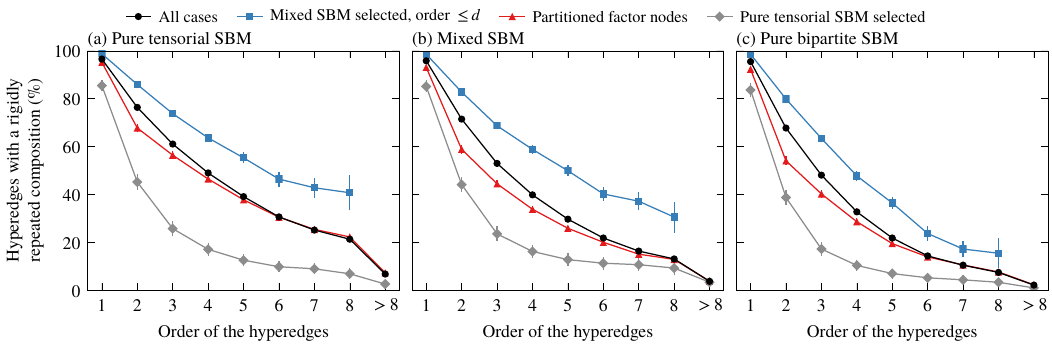}
  \caption{Fraction of the hyperedges of each order that have a rigidly repeated
  composition (Eq.~\ref{eq:rigid}), i.e.\ for which, at every level of the
  hierarchy of the node groups, the type of the hyperedge occurs at least as
  often as the number of types of the level below that are compatible with it,
  according to the node groups of the best fit of (a) the pure tensorial SBM,
  (b) the mixed SBM and (c) the pure bipartite SBM, with all orders above eight
  counted together. The fractions are averaged over all cases, i.e.\ networks in
  a given orientation, with at least $20$ hyperedges of that order (black), and
  separately over the cases where the model with the shortest description length
  describes the hyperedges of that order as hyperedges of a mixed SBM, whose
  maximum order $d$ is at least as large (blue), as factor nodes that are
  partitioned into groups, i.e.\ with the pure bipartite SBM or with a mixed SBM
  of smaller maximum order (red), and as hyperedges of the pure tensorial SBM
  (gray). The error bars correspond to the standard error of the mean, and the
  few cases where the model of the panel finds a single group are left
  out.\label{fig:regime}}
\end{figure*}

The inferred partitions allow us to verify directly the condition which,
according to Sec.~\ref{sec:nested-role}, determines whether the tensorial SBM
describes the compositions efficiently, i.e.\ whether they are rigidly repeated.
To this end, we count the hyperedges of each order that fulfill
Eq.~\ref{eq:rigid}, i.e.\ whose type occurs, at every level of the hierarchy, at
least as often as the number of types of the level below that are compatible
with it, according to the best fit of the pure tensorial SBM. Since the
description length of this model depends on the same condition, its node
partition could fulfill it more often than other partitions of the same nodes.
We therefore evaluate Eq.~\ref{eq:rigid} also with the hierarchical node
partitions of the mixed and of the pure bipartite SBM, as if all hyperedges were
described by the tensorial SBM with these groups. As we show in
Fig.~\ref{fig:regime}, the fraction of these hyperedges decreases steadily with
the order for all three partitions. Almost all hyperedges of order one have a
rigidly repeated composition, as do most of those of order two, on average,
whereas this is true for only a minority of those of orders from five to eight,
and for fewer than one in ten of those of order above eight. The fractions are
the largest for the partition of the pure tensorial SBM, as expected, and they
decrease faster with the order for the other two. Therefore, the scenario for
which the tensorial SBM is the most suitable is the typical one only for the
hyperedges of the lowest orders, and it is essentially absent for the large
ones, independently of the model with which the groups are inferred.

The same condition is also reflected in which orders the selected model
describes with tensors. For every order from two to eight, we compare two sets
of networks, according to the model that is selected for them. In the first set,
this model is a mixed SBM whose maximum order is at least as large, so that the
hyperedges of that order belong to its tensorial part. In the second, it is the
pure bipartite SBM or a mixed SBM of smaller maximum order, so that they are
factor nodes that are partitioned into groups. On average, the hyperedges of
that order have a rigidly repeated composition more often in the first set than
in the second. This is the case for all three partitions, although for the one
of the pure bipartite SBM the difference is small for the orders above five
(Fig.~\ref{fig:regime}c). In other words, the maximum order of the mixed SBM
tends to be placed where the compositions cease to be repeated, in agreement
with the motivation of Sec.~\ref{sec:mixed}. The cases where the pure tensorial
SBM is the one that is selected do not follow this pattern, however, since for
them the fraction of the hyperedges with a rigidly repeated composition is
smaller than for the other networks, and far smaller for the orders from two to
five, again for all three partitions. Hence, the selection of the pure tensorial
SBM for these networks is not due to the scenario for which, according to
Sec.~\ref{sec:nested-role}, it is the most suitable, and, as we show in
Sec.~\ref{sec:small-differences}, the description lengths of the models
typically differ by a small amount.

The same partitions show how the members of the larger hyperedges are
distributed among the groups, as we describe in App.~\ref{app:composition}. For
all three models, the number of distinct groups to which the members of a
hyperedge belong is typically far smaller than its order, by one or more orders
of magnitude for the networks with the largest hyperedges, so that many members
of a hyperedge share the same group. With the nested priors, the models also
identify comparable numbers of groups for most networks (App.~\ref{app:groups}),
as expected from Sec.~\ref{sec:resolution}, according to which the maximum
number of groups of neither model is limited by the order of the hyperedges. The
loss of resolution of the tensorial SBM that we have anticipated there for
diverse compositions is not observed as a systematic reduction of the number of
groups, nor as one that increases with the order of the hyperedges, but as a
minority of networks for which it is substantially smaller. Finally, the outcome
of the model selection is not specific to a kind of data
(App.~\ref{app:domain}), since the pure tensorial SBM yields a shorter
description than the pure bipartite SBM for a minority of the cases of each of
the four main domains of the corpus. In every domain, the hyperedges of order
above two are furthermore a small minority of the factor nodes.

\subsection{Relative differences between models are small}\label{sec:small-differences}

\begin{figure}
  \includegraphics[width=\columnwidth]{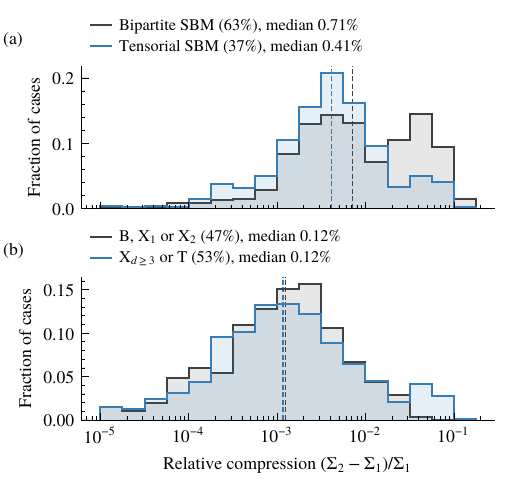}
  \caption{Distribution of the relative compression
    $(\Sigma_2-\Sigma_1)/\Sigma_1$ achieved by the better of two kinds of nested
    model over the other, where $\Sigma_1$ and $\Sigma_2$ are the shorter and
    the longer of the two description lengths, for all orientations, as in
    Fig.~\ref{fig:selected}a. (a) The pure bipartite SBM (B) against the pure
    tensorial SBM (T). (b) The best of the models without a tensorial part,
    i.e.\ the pure bipartite SBM and the mixed SBM with $d\le2$ (X$_1$ and
    X$_2$), against the best of the models with one, i.e.\ the mixed SBM with
    $d\ge3$ and the pure tensorial SBM. Each histogram corresponds to the cases
    in which one of the two sides is the better one, whose percentage of all
    cases is given in the legend, and shows the fraction of them in each
    interval. The vertical dashed lines mark the median of each histogram, also
    given in the legend.\label{fig:margin}}
\end{figure}

\begin{figure*}
  \includegraphics[width=\textwidth]{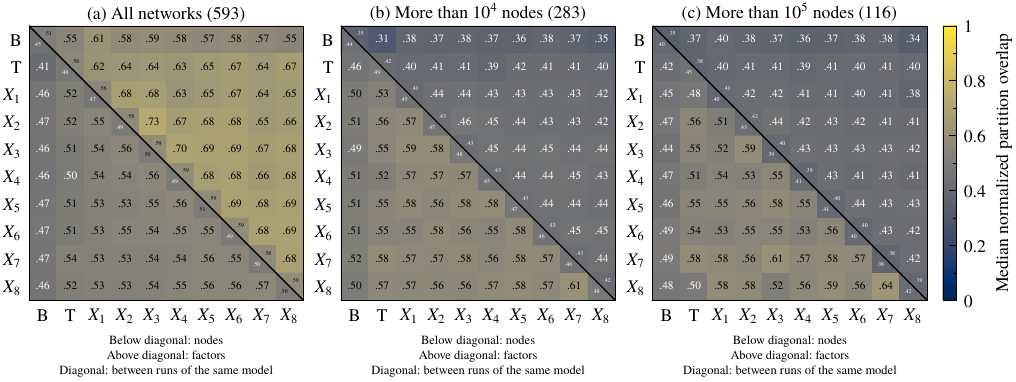}
  \caption{Median over the networks of the normalized maximum overlap,
    Eq.~\ref{eq:norm-overlap}, between the partitions inferred with the nested
    bipartite SBM (B), tensorial SBM (T) and mixed SBM with maximum order $d$
    ($X_d$), for (a) all the networks of Fig.~\ref{fig:gap-vs-N}, and for those
    with more than (b) $10^4$ and (c) $10^5$ nodes in the standard orientation,
    with the number of networks given in parentheses above each panel. Below the
    diagonal we compare the partitions of the nodes of the standard orientation,
    and above it those of its factor nodes, which the tensorial and the mixed
    SBM cluster as the nodes of the reversed orientation, so that every pair of
    models is compared only on vertices that both of them cluster. On the
    diagonal we show the overlap between independent fits of the same model, for
    the nodes (lower left) and the factor nodes (upper
    right).\label{fig:overlap}}
\end{figure*}

The differences between the models are small in relative terms, as we show in
Fig.~\ref{fig:margin}. When we compare only the bipartite and the tensorial SBM
for all orientations, the relative compression obtained by the better of the two
has a median of only $0.71\%$ when the bipartite SBM is the better one, and of
$0.41\%$ when the tensorial SBM is, as shown in Fig.~\ref{fig:margin}a. The two
distributions also differ in their form, since the one of the bipartite SBM has
a second mode at a relative compression of several percent, which is absent from
the one of the tensorial SBM. An advantage of this size is therefore found far
more often when the bipartite SBM is the better one, so that the wrong choice
between the two is more costly when it is the tensorial SBM that is chosen. When
we compare instead the best model without a tensorial part with the best model
with one (Fig.~\ref{fig:margin}b), the differences are smaller still, with a
median of $0.12\%$ and similar distributions for both sides, and exceed one
percent only in a small minority of the cases. This is expected of models that
share most of their description, i.e.\ the partition of the nodes and their
degrees, and differ only in how the composition of the hyperedges is encoded,
and it is also a consequence of how little of each network is in fact described
by a tensor, as we have seen in Fig.~\ref{fig:selected}.

This is the standard, and important, distinction between \emph{statistical
significance} and \emph{effect size}. According to Eq.~\ref{eq:odds}, a
difference of $\Delta\Sigma$ bits between two description lengths amounts to a
posterior odds ratio of $2^{\Delta\Sigma}$, so that, e.g., for a network that is
described with $10^5$ bits, a relative difference of only $0.1\%$ already
corresponds to odds of $2^{100}\approx 10^{30}$ in favor of one of the models.
The preference for a model is therefore often statistically significant, but
this tells us only how confident we can be that one model is better than the
other, and not by how much. The latter is the effect size, which we measure by
the relative compression, and which is equally often very small.

The partitions that the models yield also differ from each other about as much
as independent fits of the same model do. In order to compare them, we compute
the maximum overlap~\cite{peixoto_revealing_2021} $w$ between the partitions
inferred with every pair of models, i.e.\ the fraction of vertices that are
assigned to the same group after the group labels are matched optimally, for
each side of the network separately. Since this fraction is large even for
unrelated partitions when they are composed of only a few groups, or of groups
of very different sizes, we normalize it as
\begin{equation}\label{eq:norm-overlap}
  \hat w = \frac{w-w^*}{1-w^*},
\end{equation}
where $w^*$ is the average overlap of two random partitions with the same group
sizes, which we obtain by shuffling the group labels of one of the partitions
among the vertices, so that $\hat w=1$ for identical partitions and $\hat
w\approx 0$ for unrelated ones. In Fig.~\ref{fig:overlap} we show the median of
$\hat w$ over the networks. Over all of them, the partitions of the pure
tensorial SBM and of the mixed SBM for the different values of $d$ agree with
each other only moderately, with a median normalized overlap of around $0.5$ for
the nodes, and between $0.6$ and $0.7$ for the factor nodes, and they agree with
those of the pure bipartite SBM to a slightly smaller extent in both cases.
However, these values must be compared with the variability of the inference
itself, since independent fits of the same model agree with each other only to a
similar extent, as shown on the diagonal of Fig.~\ref{fig:overlap}a. The
partitions obtained with different models are therefore about as similar to each
other as those obtained with independent fits of the same model, i.e.\ the
differences between the models lie within the variability of the inference
itself, and the only systematic difference we observe is that the partitions of
the bipartite SBM are somewhat further from those of the other models than these
are from each other. The same holds for the larger networks, as shown in
Figs.~\ref{fig:overlap}b and~c, where the agreement on the nodes is similar, but
the one on the factor nodes decreases, both between different models and between
fits of the same model.

Finally, we have examined whether the outcome of the model selection can be
anticipated from summary statistics of a network, without fitting the models, by
training classifiers on the sizes, the density and the degree statistics of the
networks, as we describe in App.~\ref{app:predict}. The comparison between the
pure tensorial and the pure bipartite SBM is anticipated to some extent, with a
balanced accuracy of $0.75$, which is due mostly to the mean order of the
hyperedges, since, as we have seen in Fig.~\ref{fig:gap-vs-N}, the tensorial SBM
tends to be the more compressive one where the mean order is below two. For
larger hyperedges, it is the more compressive one only for a minority of the
networks, which is not explained by the rigid repetition of the compositions,
since this is essentially absent for the hyperedges of large order
(Fig.~\ref{fig:regime}). Whether a model with a tensorial part of order above
two is selected, which is the outcome that concerns the tensors themselves, is
anticipated with an accuracy of only $0.65$, and none of the outcomes is
determined reliably by a simple rule on the statistics of the network.
Therefore, the choice between the models needs to be made by fitting them and
comparing their description lengths. This limited predictability is what we
should expect if the models provide nearly equivalent descriptions of the same
structure, since the tensors then describe only a small portion of each network,
and the differences of description length are small.

In view of these results, the choice between the models can often be of little
practical consequence, since their description lengths differ by less than one
percent for most networks, the tensors describe only a small minority of the
factor nodes and of the edges even where a mixed SBM with a tensorial part is
selected, and the partitions that the models yield differ between models about
as much as between independent fits of the same model. The tensorial SBM is,
however, substantially more complex than the bipartite SBM, both in its
specification, since it requires an affinity tensor, a prior for the types of
the hyperedges and a choice of orientation, none of which are needed by the
bipartite SBM, and in its inference, which is slower in practice, as we
discussed in Sec.~\ref{sec:inference}. Therefore, even for the minority of the
networks for which the tensorial SBM is the more compressive model, the
improvement that it offers seems hardly worthy of the additional effort.

\section{Conclusion}\label{sec:conclusion}

We have presented a nonparametric Bayesian formulation of the degree-corrected
tensorial SBM for hypergraphs of mixed order, which corresponds to a
microcanonical hypergraph configuration model with discrete priors, and which is
equivalent to the Poisson formulation with its parameters integrated out. Its
central ingredient is a nested prior for the type counts, i.e.\ a hierarchy of
multi-hypergraphs between groups, which replaces the noninformative priors, and
which reduces exactly to the nested SBM in the case of graphs. This formulation
places the tensorial SBM on equal footing with the bipartite SBM applied to the
factor graph, and therefore enables a direct comparison between them. To our
knowledge, this is the first systematic comparison of this kind, the absence of
which has been noted before only in Ref.~\cite{peixoto_graphs_2026}, since
previous works have evaluated tensorial models and other methods of hypergraph
clustering mostly against the clustering of the projected
graph~\cite{kumar_hypergraph_2020,chodrow_generative_2021-1,contisciani_inference_2022,kritschgau_community_2024},
which discards the identity of the hyperedges, instead of against the bipartite
network, which preserves all of the information in the data.

We have shown that the tensorial SBM is exactly a bipartite SBM in which each
factor node is placed in its own group, together with a particular prior for the
compositions of the hyperedges, while clustering the factor nodes corresponds to
a nonnegative low-rank decomposition of the affinity tensor. The tensorial SBM
is therefore a special case of the bipartite SBM, and not a generalization of
it, contrary to what has been claimed before~\cite{brusa_model-based_2024}. For
a fixed node partition, both models amount to two different codes for the group
compositions of the hyperedges. The tensorial code needs to account for a number
of possible compositions that grows combinatorially with the order, whereas the
bipartite code generates the compositions from a mixture with a small number of
components, which is determined by the data. As a result, unless the
compositions of the hyperedges are rigidly repeated, the tensorial SBM yields a
longer description of the data as soon as the number of possible types is
comparable to the number of hyperedges, with a difference that increases with
the order. Without regularization, e.g.\ with maximum-likelihood inference, this
overparameterization would lead to overfitting as the number of groups
increases, whereas the Bayesian formulation prevents it by penalizing every
additional group. With the noninformative prior for the type counts, this
penalty grows with the order $d$ of the hyperedges to the extent that at most
$O(N^{1/d})$ groups can be resolved, as opposed to $O(\sqrt{N})$ with the
bipartite SBM. The nested prior removes this limit when only few types occur,
each of them many times, in which case both models can resolve $O(N/\ln N)$
groups, and the tensorial SBM learns the mixing pattern from the data, without
it being imposed beforehand. When the compositions are diverse, however, the
penalty remains, and the tensorial SBM may detect fewer groups than are
supported by the data, although in the empirical networks we observe this only
for a minority of them.

Our analysis of $593$ empirical networks shows which of these regimes is the
relevant one in practice. When the hyperedges are chosen according to
convention, the tensorial SBM is overparameterized, since with the nested priors
it yields a shorter description than the bipartite SBM for only around one fifth
of the networks, and for even fewer with the noninformative priors. This outcome
depends on the orientation of the network, i.e.\ on which of its two sides is
taken to hold the hyperedges, a choice that is rarely considered in the
literature on community detection with these models, although we find it to be
at least as consequential as the choice of model. The orientation cannot be
chosen freely, however, since the tensorial SBM divides only the nodes into
groups, and therefore inverting it changes what is being clustered.

A balance between the two kinds of model is reached only with the mixed SBM,
where the hyperedges up to a maximum order are treated tensorially and the
remaining ones are kept as factor nodes that are divided into groups. The best
of the models with a tensorial part of order above two then yields a shorter
description than the best of those without one for around half of the networks,
and a mixed SBM is selected in most of the cases, most often with a small
maximum order, while the pure tensorial SBM is selected in only $10\%$ of them.
This agrees with how the compositions are distributed, since they are rigidly
repeated, in the sense of Eq.~\ref{eq:rigid}, for most of the hyperedges of the
lowest orders, but for fewer than one in ten of those of order above eight. Most
importantly, even when a mixed SBM with a tensorial part is selected, the
tensors describe only a small portion of the network, since for the networks
where this is the case the hyperedges that it describes with tensors amount to
only $11\%$ of the factor nodes, and to $9\%$ of the edges, whereas most of the
edges belong to factor nodes that are divided into groups, as in the bipartite
SBM, and a large part of the factor nodes are hyperedges of order one, which
amount only to node covariates.

The differences between the models are also small in effect size, even where
they are statistically significant, since the relative compression obtained by
the better one is typically below one percent, and the partitions that they
yield differ from each other about as much as independent fits of the same model
do. The comparison between the two pure models is furthermore not symmetric,
since the advantage of the bipartite SBM, where it is the more compressive one,
is of several percent far more often than that of the tensorial SBM, so that the
bipartite SBM is also the safer choice when only one of them is used. The
tensorial SBM is the more compressive of the two pure models for the large
majority of the networks only where most of the hyperedges are of order one or
two, for which it does not involve a tensor at all. Furthermore, we have found
no simple property of a network that predicts which model compresses it best, so
that the choice needs to be made by fitting the models and comparing their
description lengths. The results above indicate that the models are not
capturing fundamentally different kinds of structure, but instead yield nearly
equivalent descriptions of the same data, even when one of them is the more
compressive in a statistically significant way. In this situation, the relative
simplicity of the bipartite SBM, both in its specification and in its inference
speed, should arguably become the deciding factor, with the tensorial SBM being
seldom worth the additional effort.

These results provide a concrete inferential counterpart to the more general
argument that hypergraph formulations are special cases of graph-based ones, not
generalizations, which should be adopted only when they are supported by
evidence~\cite{peixoto_graphs_2026}. Nothing in our analysis prevents the
tensorial SBM from being the better model for a particular data set, as it is
for a minority of the networks that we have analyzed, and the comparison of
description lengths provides a principled way of deciding when this is the case.
But the tensorial parameterization should not be adopted as a default for
bipartite data. It rests on the tacit assumption that every hyperedge is an
indivisible unit, whose probability depends on the joint composition of all of
its members, and therefore that each combination of groups needs to be described
separately. This is a far more demanding assumption than it may appear, since
the number of such combinations grows combinatorially with the order of the
hyperedges, and with it the amount of data that is required to support it. This
is nothing other than the ``curse of
dimensionality''~\cite{bellman_adaptive_1961,hastie_elements_2009}, which is
well known to affect the joint distribution of several discrete variables, whose
number of parameters grows exponentially with the number of
variables~\cite{bengio_neural_2003}, so that the corresponding contingency
tables are sparse, and the maximum-likelihood estimates of their models may not
even exist~\cite{fienberg_maximum_2012}. The common remedy is to approximate
tensors of high order by decompositions of low rank, i.e.\ by combinations of
few tensors of lower order~\cite{kolda_tensor_2009,cichocki_tensor_2016}, as
done by latent class models, where the variables are independent given a latent
class~\cite{goodman_exploratory_1974}, which amounts to a nonnegative
decomposition of low rank of the tensor of
probabilities~\cite{dunson_nonparametric_2009,johndrow_tensor_2017}. The
clustering of the hyperedges in the bipartite SBM, which amounts to a low-rank
decomposition of the affinity tensor, is precisely a structure of this kind, in
accordance with the more general observation that the higher the order of a
representation is, the more structured, and hence decomposable, it needs to be
in order to be of any use~\cite{peixoto_graphs_2026}.

More generally, our results show that whether a data set is a ``higher-order''
network is not a property of the data, but a modeling hypothesis, which can be
tested against alternatives like any other. The same set of incidences can be
described as a hypergraph in either of its orientations, as a bipartite network,
or as a mixture of both, and none of these descriptions discards any
information. Which of them is the most appropriate is therefore a matter of
evidence, and not of representation. For this reason, we argue that the
bipartite SBM should serve as the baseline against which tensorial models are
evaluated, in place of the projected graph, and that the description length
provides the means to perform this evaluation without bias towards either of
them.

\begin{acknowledgments}
  The author gratefully acknowledges the computing time provided at the NHR
  Center NHR@SW at Johannes Gutenberg University Mainz (project number
  p0029329). This is funded by the Federal Ministry of Education and Research,
  and the state governments participating on the basis of the resolutions of the
  GWK for national high performance computing at universities
  (\url{www.nhr-verein.de/unsere-partner}).
\end{acknowledgments}

\bibliography{bib,missing}

\begin{thebibliography}{63}%
\makeatletter
\providecommand \@ifxundefined [1]{%
 \@ifx{#1\undefined}
}%
\providecommand \@ifnum [1]{%
 \ifnum #1\expandafter \@firstoftwo
 \else \expandafter \@secondoftwo
 \fi
}%
\providecommand \@ifx [1]{%
 \ifx #1\expandafter \@firstoftwo
 \else \expandafter \@secondoftwo
 \fi
}%
\providecommand \natexlab [1]{#1}%
\providecommand \enquote  [1]{``#1''}%
\providecommand \bibnamefont  [1]{#1}%
\providecommand \bibfnamefont [1]{#1}%
\providecommand \citenamefont [1]{#1}%
\providecommand \href@noop [0]{\@secondoftwo}%
\providecommand \href [0]{\begingroup \@sanitize@url \@href}%
\providecommand \@href[1]{\@@startlink{#1}\@@href}%
\providecommand \@@href[1]{\endgroup#1\@@endlink}%
\providecommand \@sanitize@url [0]{\catcode `\\12\catcode `\$12\catcode
  `\&12\catcode `\#12\catcode `\^12\catcode `\_12\catcode `\%12\relax}%
\providecommand \@@startlink[1]{}%
\providecommand \@@endlink[0]{}%
\providecommand \url  [0]{\begingroup\@sanitize@url \@url }%
\providecommand \@url [1]{\endgroup\@href {#1}{\urlprefix }}%
\providecommand \urlprefix  [0]{URL }%
\providecommand \Eprint [0]{\href }%
\providecommand \doibase [0]{https://doi.org/}%
\providecommand \selectlanguage [0]{\@gobble}%
\providecommand \bibinfo  [0]{\@secondoftwo}%
\providecommand \bibfield  [0]{\@secondoftwo}%
\providecommand \translation [1]{[#1]}%
\providecommand \BibitemOpen [0]{}%
\providecommand \bibitemStop [0]{}%
\providecommand \bibitemNoStop [0]{.\EOS\space}%
\providecommand \EOS [0]{\spacefactor3000\relax}%
\providecommand \BibitemShut  [1]{\csname bibitem#1\endcsname}%
\let\auto@bib@innerbib\@empty
\bibitem [{\citenamefont {Newman}(2010)}]{newman_networks:_2010}%
  \BibitemOpen
  \bibfield  {author} {\bibinfo {author} {\bibfnamefont {M.}~\bibnamefont
  {Newman}},\ }\href@noop {} {\emph {\bibinfo {title} {Networks: {{An
  Introduction}}}}}\ (\bibinfo  {publisher} {Oxford University Press},\
  \bibinfo {year} {2010})\BibitemShut {NoStop}%
\bibitem [{\citenamefont {Ghoshal}\ \emph {et~al.}(2009)\citenamefont
  {Ghoshal}, \citenamefont {Zlati{\'c}}, \citenamefont {Caldarelli},\ and\
  \citenamefont {Newman}}]{ghoshal_random_2009-1}%
  \BibitemOpen
  \bibfield  {author} {\bibinfo {author} {\bibfnamefont {G.}~\bibnamefont
  {Ghoshal}}, \bibinfo {author} {\bibfnamefont {V.}~\bibnamefont {Zlati{\'c}}},
  \bibinfo {author} {\bibfnamefont {G.}~\bibnamefont {Caldarelli}},\ and\
  \bibinfo {author} {\bibfnamefont {M.~E.~J.}\ \bibnamefont {Newman}},\
  }\bibfield  {title} {\bibinfo {title} {Random hypergraphs and their
  applications},\ }\href {https://doi.org/10.1103/PhysRevE.79.066118}
  {\bibfield  {journal} {\bibinfo  {journal} {Physical Review E}\ }\textbf
  {\bibinfo {volume} {79}},\ \bibinfo {pages} {066118} (\bibinfo {year}
  {2009})}\BibitemShut {NoStop}%
\bibitem [{\citenamefont {Battiston}\ \emph {et~al.}(2020)\citenamefont
  {Battiston}, \citenamefont {Cencetti}, \citenamefont {Iacopini},
  \citenamefont {Latora}, \citenamefont {Lucas}, \citenamefont {Patania},
  \citenamefont {Young},\ and\ \citenamefont
  {Petri}}]{battiston_networks_2020}%
  \BibitemOpen
  \bibfield  {author} {\bibinfo {author} {\bibfnamefont {F.}~\bibnamefont
  {Battiston}}, \bibinfo {author} {\bibfnamefont {G.}~\bibnamefont {Cencetti}},
  \bibinfo {author} {\bibfnamefont {I.}~\bibnamefont {Iacopini}}, \bibinfo
  {author} {\bibfnamefont {V.}~\bibnamefont {Latora}}, \bibinfo {author}
  {\bibfnamefont {M.}~\bibnamefont {Lucas}}, \bibinfo {author} {\bibfnamefont
  {A.}~\bibnamefont {Patania}}, \bibinfo {author} {\bibfnamefont {J.-G.}\
  \bibnamefont {Young}},\ and\ \bibinfo {author} {\bibfnamefont
  {G.}~\bibnamefont {Petri}},\ }\bibfield  {title} {\bibinfo {title} {Networks
  beyond pairwise interactions: {{Structure}} and dynamics},\ }\href
  {https://doi.org/10.1016/j.physrep.2020.05.004} {\bibfield  {journal}
  {\bibinfo  {journal} {Physics Reports}\ }\bibinfo {series} {Networks beyond
  Pairwise Interactions: {{Structure}} and Dynamics},\ \textbf {\bibinfo
  {volume} {874}},\ \bibinfo {pages} {1} (\bibinfo {year} {2020})}\BibitemShut
  {NoStop}%
\bibitem [{\citenamefont {Bianconi}(2021)}]{bianconi_higher-order_2021}%
  \BibitemOpen
  \bibfield  {author} {\bibinfo {author} {\bibfnamefont {G.}~\bibnamefont
  {Bianconi}},\ }\bibfield  {title} {\bibinfo {title} {Higher-{{Order
  Networks}}},\ }\bibfield  {journal} {\bibinfo  {journal} {Elements in the
  Structure and Dynamics of Complex Networks}\ }\href
  {https://doi.org/10.1017/9781108770996} {10.1017/9781108770996} (\bibinfo
  {year} {2021})\BibitemShut {NoStop}%
\bibitem [{\citenamefont {Torres}\ \emph {et~al.}(2021)\citenamefont {Torres},
  \citenamefont {Blevins}, \citenamefont {Bassett},\ and\ \citenamefont
  {{Eliassi-Rad}}}]{torres_why_2021}%
  \BibitemOpen
  \bibfield  {author} {\bibinfo {author} {\bibfnamefont {L.}~\bibnamefont
  {Torres}}, \bibinfo {author} {\bibfnamefont {A.~S.}\ \bibnamefont {Blevins}},
  \bibinfo {author} {\bibfnamefont {D.}~\bibnamefont {Bassett}},\ and\ \bibinfo
  {author} {\bibfnamefont {T.}~\bibnamefont {{Eliassi-Rad}}},\ }\bibfield
  {title} {\bibinfo {title} {The {{Why}}, {{How}}, and {{When}} of
  {{Representations}} for {{Complex Systems}}},\ }\href
  {https://doi.org/10.1137/20M1355896} {\bibfield  {journal} {\bibinfo
  {journal} {SIAM Review}\ }\textbf {\bibinfo {volume} {63}},\ \bibinfo {pages}
  {435} (\bibinfo {year} {2021})}\BibitemShut {NoStop}%
\bibitem [{\citenamefont {Bick}\ \emph {et~al.}(2023)\citenamefont {Bick},
  \citenamefont {Gross}, \citenamefont {Harrington},\ and\ \citenamefont
  {Schaub}}]{bick_what_2023}%
  \BibitemOpen
  \bibfield  {author} {\bibinfo {author} {\bibfnamefont {C.}~\bibnamefont
  {Bick}}, \bibinfo {author} {\bibfnamefont {E.}~\bibnamefont {Gross}},
  \bibinfo {author} {\bibfnamefont {H.~A.}\ \bibnamefont {Harrington}},\ and\
  \bibinfo {author} {\bibfnamefont {M.~T.}\ \bibnamefont {Schaub}},\ }\bibfield
   {title} {\bibinfo {title} {What {{Are Higher-Order Networks}}?},\ }\href
  {https://doi.org/10.1137/21M1414024} {\bibfield  {journal} {\bibinfo
  {journal} {SIAM Review}\ }\textbf {\bibinfo {volume} {65}},\ \bibinfo {pages}
  {686} (\bibinfo {year} {2023})}\BibitemShut {NoStop}%
\bibitem [{\citenamefont {Battiston}\ \emph {et~al.}(2025)\citenamefont
  {Battiston}, \citenamefont {Capraro}, \citenamefont {Karimi}, \citenamefont
  {Lehmann}, \citenamefont {Migliano}, \citenamefont {Sadekar}, \citenamefont
  {S{\'a}nchez},\ and\ \citenamefont {Perc}}]{battiston_higher-order_2025}%
  \BibitemOpen
  \bibfield  {author} {\bibinfo {author} {\bibfnamefont {F.}~\bibnamefont
  {Battiston}}, \bibinfo {author} {\bibfnamefont {V.}~\bibnamefont {Capraro}},
  \bibinfo {author} {\bibfnamefont {F.}~\bibnamefont {Karimi}}, \bibinfo
  {author} {\bibfnamefont {S.}~\bibnamefont {Lehmann}}, \bibinfo {author}
  {\bibfnamefont {A.~B.}\ \bibnamefont {Migliano}}, \bibinfo {author}
  {\bibfnamefont {O.}~\bibnamefont {Sadekar}}, \bibinfo {author} {\bibfnamefont
  {A.}~\bibnamefont {S{\'a}nchez}},\ and\ \bibinfo {author} {\bibfnamefont
  {M.}~\bibnamefont {Perc}},\ }\bibfield  {title} {\bibinfo {title}
  {Higher-order interactions shape collective human behaviour},\ }\href
  {https://doi.org/10.1038/s41562-025-02373-5} {\bibfield  {journal} {\bibinfo
  {journal} {Nature Human Behaviour}\ }\textbf {\bibinfo {volume} {9}},\
  \bibinfo {pages} {2441} (\bibinfo {year} {2025})}\BibitemShut {NoStop}%
\bibitem [{\citenamefont {Peixoto}\ \emph {et~al.}(2026)\citenamefont
  {Peixoto}, \citenamefont {Peel}, \citenamefont {Gross},\ and\ \citenamefont
  {Domenico}}]{peixoto_graphs_2026}%
  \BibitemOpen
  \bibfield  {author} {\bibinfo {author} {\bibfnamefont {T.~P.}\ \bibnamefont
  {Peixoto}}, \bibinfo {author} {\bibfnamefont {L.}~\bibnamefont {Peel}},
  \bibinfo {author} {\bibfnamefont {T.}~\bibnamefont {Gross}},\ and\ \bibinfo
  {author} {\bibfnamefont {M.~D.}\ \bibnamefont {Domenico}},\ }\href
  {https://doi.org/10.48550/arXiv.2602.16937} {\bibinfo {title} {Graphs are
  maximally expressive for higher-order interactions}} (\bibinfo {year}
  {2026}),\ \Eprint {https://arxiv.org/abs/2602.16937} {arXiv:2602.16937
  [physics]} \BibitemShut {NoStop}%
\bibitem [{\citenamefont {Ghoshdastidar}\ and\ \citenamefont
  {Dukkipati}(2014)}]{ghoshdastidar_consistency_2014}%
  \BibitemOpen
  \bibfield  {author} {\bibinfo {author} {\bibfnamefont {D.}~\bibnamefont
  {Ghoshdastidar}}\ and\ \bibinfo {author} {\bibfnamefont {A.}~\bibnamefont
  {Dukkipati}},\ }\bibfield  {title} {\bibinfo {title} {Consistency of spectral
  partitioning of uniform hypergraphs under planted partition model},\ }in\
  \href@noop {} {\emph {\bibinfo {booktitle} {Advances in Neural Information
  Processing Systems}}},\ Vol.~\bibinfo {volume} {27}\ (\bibinfo  {publisher}
  {Curran Associates, Inc.},\ \bibinfo {year} {2014})\ pp.\ \bibinfo {pages}
  {397--405}\BibitemShut {NoStop}%
\bibitem [{\citenamefont {Ghoshdastidar}\ and\ \citenamefont
  {Dukkipati}(2017)}]{ghoshdastidar_consistency_2017}%
  \BibitemOpen
  \bibfield  {author} {\bibinfo {author} {\bibfnamefont {D.}~\bibnamefont
  {Ghoshdastidar}}\ and\ \bibinfo {author} {\bibfnamefont {A.}~\bibnamefont
  {Dukkipati}},\ }\bibfield  {title} {\bibinfo {title} {Consistency of spectral
  hypergraph partitioning under planted partition model},\ }\href
  {https://doi.org/10.1214/16-AOS1453} {\bibfield  {journal} {\bibinfo
  {journal} {The Annals of Statistics}\ }\textbf {\bibinfo {volume} {45}},\
  \bibinfo {pages} {289} (\bibinfo {year} {2017})}\BibitemShut {NoStop}%
\bibitem [{\citenamefont {Chien}\ \emph {et~al.}(2018)\citenamefont {Chien},
  \citenamefont {Lin},\ and\ \citenamefont {Wang}}]{chien_community_2018}%
  \BibitemOpen
  \bibfield  {author} {\bibinfo {author} {\bibfnamefont {I.}~\bibnamefont
  {Chien}}, \bibinfo {author} {\bibfnamefont {C.-Y.}\ \bibnamefont {Lin}},\
  and\ \bibinfo {author} {\bibfnamefont {I.-H.}\ \bibnamefont {Wang}},\
  }\bibfield  {title} {\bibinfo {title} {Community {{Detection}} in
  {{Hypergraphs}}: {{Optimal Statistical Limit}} and {{Efficient
  Algorithms}}},\ }in\ \href {https://proceedings.mlr.press/v84/chien18a.html}
  {\emph {\bibinfo {booktitle} {Proceedings of the {{Twenty-First International
  Conference}} on {{Artificial Intelligence}} and {{Statistics}}}}}\ (\bibinfo
  {publisher} {PMLR},\ \bibinfo {year} {2018})\ pp.\ \bibinfo {pages}
  {871--879}\BibitemShut {NoStop}%
\bibitem [{\citenamefont {Chodrow}\ \emph {et~al.}(2021)\citenamefont
  {Chodrow}, \citenamefont {Veldt},\ and\ \citenamefont
  {Benson}}]{chodrow_generative_2021-1}%
  \BibitemOpen
  \bibfield  {author} {\bibinfo {author} {\bibfnamefont {P.~S.}\ \bibnamefont
  {Chodrow}}, \bibinfo {author} {\bibfnamefont {N.}~\bibnamefont {Veldt}},\
  and\ \bibinfo {author} {\bibfnamefont {A.~R.}\ \bibnamefont {Benson}},\
  }\bibfield  {title} {\bibinfo {title} {Generative hypergraph clustering:
  {{From}} blockmodels to modularity},\ }\href
  {https://doi.org/10.1126/sciadv.abh1303} {\bibfield  {journal} {\bibinfo
  {journal} {Science Advances}\ }\textbf {\bibinfo {volume} {7}},\ \bibinfo
  {pages} {eabh1303} (\bibinfo {year} {2021})}\BibitemShut {NoStop}%
\bibitem [{\citenamefont {Contisciani}\ \emph {et~al.}(2022)\citenamefont
  {Contisciani}, \citenamefont {Battiston},\ and\ \citenamefont
  {De~Bacco}}]{contisciani_inference_2022}%
  \BibitemOpen
  \bibfield  {author} {\bibinfo {author} {\bibfnamefont {M.}~\bibnamefont
  {Contisciani}}, \bibinfo {author} {\bibfnamefont {F.}~\bibnamefont
  {Battiston}},\ and\ \bibinfo {author} {\bibfnamefont {C.}~\bibnamefont
  {De~Bacco}},\ }\bibfield  {title} {\bibinfo {title} {Inference of hyperedges
  and overlapping communities in hypergraphs},\ }\href
  {https://doi.org/10.1038/s41467-022-34714-7} {\bibfield  {journal} {\bibinfo
  {journal} {Nature Communications}\ }\textbf {\bibinfo {volume} {13}},\
  \bibinfo {pages} {7229} (\bibinfo {year} {2022})}\BibitemShut {NoStop}%
\bibitem [{\citenamefont {Ruggeri}\ \emph {et~al.}(2023)\citenamefont
  {Ruggeri}, \citenamefont {Contisciani}, \citenamefont {Battiston},\ and\
  \citenamefont {De~Bacco}}]{ruggeri_community_2023}%
  \BibitemOpen
  \bibfield  {author} {\bibinfo {author} {\bibfnamefont {N.}~\bibnamefont
  {Ruggeri}}, \bibinfo {author} {\bibfnamefont {M.}~\bibnamefont
  {Contisciani}}, \bibinfo {author} {\bibfnamefont {F.}~\bibnamefont
  {Battiston}},\ and\ \bibinfo {author} {\bibfnamefont {C.}~\bibnamefont
  {De~Bacco}},\ }\bibfield  {title} {\bibinfo {title} {Community detection in
  large hypergraphs},\ }\href {https://doi.org/10.1126/sciadv.adg9159}
  {\bibfield  {journal} {\bibinfo  {journal} {Science Advances}\ }\textbf
  {\bibinfo {volume} {9}},\ \bibinfo {pages} {eadg9159} (\bibinfo {year}
  {2023})}\BibitemShut {NoStop}%
\bibitem [{\citenamefont {Holland}\ \emph {et~al.}(1983)\citenamefont
  {Holland}, \citenamefont {Laskey},\ and\ \citenamefont
  {Leinhardt}}]{holland_stochastic_1983}%
  \BibitemOpen
  \bibfield  {author} {\bibinfo {author} {\bibfnamefont {P.~W.}\ \bibnamefont
  {Holland}}, \bibinfo {author} {\bibfnamefont {K.~B.}\ \bibnamefont
  {Laskey}},\ and\ \bibinfo {author} {\bibfnamefont {S.}~\bibnamefont
  {Leinhardt}},\ }\bibfield  {title} {\bibinfo {title} {Stochastic blockmodels:
  {{First}} steps},\ }\href {https://doi.org/16/0378-8733(83)90021-7}
  {\bibfield  {journal} {\bibinfo  {journal} {Social Networks}\ }\textbf
  {\bibinfo {volume} {5}},\ \bibinfo {pages} {109} (\bibinfo {year}
  {1983})}\BibitemShut {NoStop}%
\bibitem [{\citenamefont {Karrer}\ and\ \citenamefont
  {Newman}(2011)}]{karrer_stochastic_2011}%
  \BibitemOpen
  \bibfield  {author} {\bibinfo {author} {\bibfnamefont {B.}~\bibnamefont
  {Karrer}}\ and\ \bibinfo {author} {\bibfnamefont {M.~E.~J.}\ \bibnamefont
  {Newman}},\ }\bibfield  {title} {\bibinfo {title} {Stochastic blockmodels and
  community structure in networks},\ }\href
  {https://doi.org/10.1103/PhysRevE.83.016107} {\bibfield  {journal} {\bibinfo
  {journal} {Physical Review E}\ }\textbf {\bibinfo {volume} {83}},\ \bibinfo
  {pages} {016107} (\bibinfo {year} {2011})}\BibitemShut {NoStop}%
\bibitem [{\citenamefont {Larremore}\ \emph {et~al.}(2014)\citenamefont
  {Larremore}, \citenamefont {Clauset},\ and\ \citenamefont
  {Jacobs}}]{larremore_efficiently_2014}%
  \BibitemOpen
  \bibfield  {author} {\bibinfo {author} {\bibfnamefont {D.~B.}\ \bibnamefont
  {Larremore}}, \bibinfo {author} {\bibfnamefont {A.}~\bibnamefont {Clauset}},\
  and\ \bibinfo {author} {\bibfnamefont {A.~Z.}\ \bibnamefont {Jacobs}},\
  }\bibfield  {title} {\bibinfo {title} {Efficiently inferring community
  structure in bipartite networks},\ }\href
  {https://doi.org/10.1103/PhysRevE.90.012805} {\bibfield  {journal} {\bibinfo
  {journal} {Physical Review E}\ }\textbf {\bibinfo {volume} {90}},\ \bibinfo
  {pages} {012805} (\bibinfo {year} {2014})}\BibitemShut {NoStop}%
\bibitem [{\citenamefont {Gerlach}\ \emph {et~al.}(2018)\citenamefont
  {Gerlach}, \citenamefont {Peixoto},\ and\ \citenamefont
  {Altmann}}]{gerlach_network_2018}%
  \BibitemOpen
  \bibfield  {author} {\bibinfo {author} {\bibfnamefont {M.}~\bibnamefont
  {Gerlach}}, \bibinfo {author} {\bibfnamefont {T.~P.}\ \bibnamefont
  {Peixoto}},\ and\ \bibinfo {author} {\bibfnamefont {E.~G.}\ \bibnamefont
  {Altmann}},\ }\bibfield  {title} {\bibinfo {title} {A network approach to
  topic models},\ }\href {https://doi.org/10.1126/sciadv.aaq1360} {\bibfield
  {journal} {\bibinfo  {journal} {Science Advances}\ }\textbf {\bibinfo
  {volume} {4}},\ \bibinfo {pages} {eaaq1360} (\bibinfo {year}
  {2018})}\BibitemShut {NoStop}%
\bibitem [{\citenamefont {Yen}\ and\ \citenamefont
  {Larremore}(2020)}]{yen_community_2020-1}%
  \BibitemOpen
  \bibfield  {author} {\bibinfo {author} {\bibfnamefont {T.-C.}\ \bibnamefont
  {Yen}}\ and\ \bibinfo {author} {\bibfnamefont {D.~B.}\ \bibnamefont
  {Larremore}},\ }\bibfield  {title} {\bibinfo {title} {Community detection in
  bipartite networks with stochastic block models},\ }\href
  {https://doi.org/10.1103/PhysRevE.102.032309} {\bibfield  {journal} {\bibinfo
   {journal} {Physical Review E}\ }\textbf {\bibinfo {volume} {102}},\ \bibinfo
  {pages} {032309} (\bibinfo {year} {2020})}\BibitemShut {NoStop}%
\bibitem [{\citenamefont {Hartigan}(1972)}]{hartigan_direct_1972}%
  \BibitemOpen
  \bibfield  {author} {\bibinfo {author} {\bibfnamefont {J.~A.}\ \bibnamefont
  {Hartigan}},\ }\bibfield  {title} {\bibinfo {title} {Direct clustering of a
  data matrix},\ }\href {https://doi.org/10.1080/01621459.1972.10481214}
  {\bibfield  {journal} {\bibinfo  {journal} {Journal of the American
  Statistical Association}\ }\textbf {\bibinfo {volume} {67}},\ \bibinfo
  {pages} {123} (\bibinfo {year} {1972})}\BibitemShut {NoStop}%
\bibitem [{\citenamefont {Dhillon}(2001)}]{dhillon_co-clustering_2001}%
  \BibitemOpen
  \bibfield  {author} {\bibinfo {author} {\bibfnamefont {I.~S.}\ \bibnamefont
  {Dhillon}},\ }\bibfield  {title} {\bibinfo {title} {Co-clustering documents
  and words using bipartite spectral graph partitioning},\ }in\ \href
  {https://doi.org/10.1145/502512.502550} {\emph {\bibinfo {booktitle}
  {Proceedings of the Seventh {{ACM SIGKDD}} International Conference on
  Knowledge Discovery and Data Mining}}}\ (\bibinfo  {publisher} {ACM},\
  \bibinfo {year} {2001})\ pp.\ \bibinfo {pages} {269--274}\BibitemShut
  {NoStop}%
\bibitem [{\citenamefont {Dhillon}\ \emph {et~al.}(2003)\citenamefont
  {Dhillon}, \citenamefont {Mallela},\ and\ \citenamefont
  {Modha}}]{dhillon_information-theoretic_2003}%
  \BibitemOpen
  \bibfield  {author} {\bibinfo {author} {\bibfnamefont {I.~S.}\ \bibnamefont
  {Dhillon}}, \bibinfo {author} {\bibfnamefont {S.}~\bibnamefont {Mallela}},\
  and\ \bibinfo {author} {\bibfnamefont {D.~S.}\ \bibnamefont {Modha}},\
  }\bibfield  {title} {\bibinfo {title} {Information-theoretic co-clustering},\
  }in\ \href {https://doi.org/10.1145/956750.956764} {\emph {\bibinfo
  {booktitle} {Proceedings of the Ninth {{ACM SIGKDD}} International Conference
  on Knowledge Discovery and Data Mining}}}\ (\bibinfo  {publisher} {ACM},\
  \bibinfo {year} {2003})\ pp.\ \bibinfo {pages} {89--98}\BibitemShut {NoStop}%
\bibitem [{\citenamefont {Madeira}\ and\ \citenamefont
  {Oliveira}(2004)}]{madeira_biclustering_2004}%
  \BibitemOpen
  \bibfield  {author} {\bibinfo {author} {\bibfnamefont {S.~C.}\ \bibnamefont
  {Madeira}}\ and\ \bibinfo {author} {\bibfnamefont {A.~L.}\ \bibnamefont
  {Oliveira}},\ }\bibfield  {title} {\bibinfo {title} {Biclustering algorithms
  for biological data analysis: A survey},\ }\href
  {https://doi.org/10.1109/TCBB.2004.2} {\bibfield  {journal} {\bibinfo
  {journal} {IEEE/ACM Transactions on Computational Biology and
  Bioinformatics}\ }\textbf {\bibinfo {volume} {1}},\ \bibinfo {pages} {24}
  (\bibinfo {year} {2004})}\BibitemShut {NoStop}%
\bibitem [{\citenamefont {Govaert}\ and\ \citenamefont
  {Nadif}(2003)}]{govaert_clustering_2003}%
  \BibitemOpen
  \bibfield  {author} {\bibinfo {author} {\bibfnamefont {G.}~\bibnamefont
  {Govaert}}\ and\ \bibinfo {author} {\bibfnamefont {M.}~\bibnamefont
  {Nadif}},\ }\bibfield  {title} {\bibinfo {title} {Clustering with block
  mixture models},\ }\href {https://doi.org/10.1016/S0031-3203(02)00074-2}
  {\bibfield  {journal} {\bibinfo  {journal} {Pattern Recognition}\ }\textbf
  {\bibinfo {volume} {36}},\ \bibinfo {pages} {463} (\bibinfo {year}
  {2003})}\BibitemShut {NoStop}%
\bibitem [{\citenamefont {Choi}\ and\ \citenamefont
  {Wolfe}(2014)}]{choi_co-clustering_2014}%
  \BibitemOpen
  \bibfield  {author} {\bibinfo {author} {\bibfnamefont {D.}~\bibnamefont
  {Choi}}\ and\ \bibinfo {author} {\bibfnamefont {P.~J.}\ \bibnamefont
  {Wolfe}},\ }\bibfield  {title} {\bibinfo {title} {Co-clustering separately
  exchangeable network data},\ }\href {https://doi.org/10.1214/13-AOS1173}
  {\bibfield  {journal} {\bibinfo  {journal} {The Annals of Statistics}\
  }\textbf {\bibinfo {volume} {42}},\ \bibinfo {pages} {29} (\bibinfo {year}
  {2014})}\BibitemShut {NoStop}%
\bibitem [{\citenamefont {Rissanen}(1978)}]{rissanen_modeling_1978}%
  \BibitemOpen
  \bibfield  {author} {\bibinfo {author} {\bibfnamefont {J.}~\bibnamefont
  {Rissanen}},\ }\bibfield  {title} {\bibinfo {title} {Modeling by shortest
  data description},\ }\href {https://doi.org/10.1016/0005-1098(78)90005-5}
  {\bibfield  {journal} {\bibinfo  {journal} {Automatica}\ }\textbf {\bibinfo
  {volume} {14}},\ \bibinfo {pages} {465} (\bibinfo {year} {1978})}\BibitemShut
  {NoStop}%
\bibitem [{\citenamefont {Gr{\"u}nwald}(2007)}]{grunwald_minimum_2007}%
  \BibitemOpen
  \bibfield  {author} {\bibinfo {author} {\bibfnamefont {P.~D.}\ \bibnamefont
  {Gr{\"u}nwald}},\ }\href@noop {} {\emph {\bibinfo {title} {The {{Minimum
  Description Length Principle}}}}}\ (\bibinfo  {publisher} {The MIT Press},\
  \bibinfo {year} {2007})\BibitemShut {NoStop}%
\bibitem [{\citenamefont {Peixoto}(2019)}]{peixoto_bayesian_2019}%
  \BibitemOpen
  \bibfield  {author} {\bibinfo {author} {\bibfnamefont {T.~P.}\ \bibnamefont
  {Peixoto}},\ }\bibfield  {title} {\bibinfo {title} {Bayesian {{Stochastic
  Blockmodeling}}},\ }in\ \href {https://doi.org/10.1002/9781119483298.ch11}
  {\emph {\bibinfo {booktitle} {Advances in {{Network Clustering}} and
  {{Blockmodeling}}}}}\ (\bibinfo  {publisher} {John Wiley \& Sons, Ltd},\
  \bibinfo {year} {2019})\ pp.\ \bibinfo {pages} {289--332},\ \Eprint
  {https://arxiv.org/abs/1705.10225} {arXiv:1705.10225} \BibitemShut {NoStop}%
\bibitem [{\citenamefont {Peixoto}(2013)}]{peixoto_parsimonious_2013}%
  \BibitemOpen
  \bibfield  {author} {\bibinfo {author} {\bibfnamefont {T.~P.}\ \bibnamefont
  {Peixoto}},\ }\bibfield  {title} {\bibinfo {title} {Parsimonious {{Module
  Inference}} in {{Large Networks}}},\ }\href
  {https://doi.org/10.1103/PhysRevLett.110.148701} {\bibfield  {journal}
  {\bibinfo  {journal} {Physical Review Letters}\ }\textbf {\bibinfo {volume}
  {110}},\ \bibinfo {pages} {148701} (\bibinfo {year} {2013})},\ \Eprint
  {https://arxiv.org/abs/1212.4794} {arXiv:1212.4794} \BibitemShut {NoStop}%
\bibitem [{\citenamefont
  {Peixoto}(2014{\natexlab{a}})}]{peixoto_hierarchical_2014}%
  \BibitemOpen
  \bibfield  {author} {\bibinfo {author} {\bibfnamefont {T.~P.}\ \bibnamefont
  {Peixoto}},\ }\bibfield  {title} {\bibinfo {title} {Hierarchical {{Block
  Structures}} and {{High-Resolution Model Selection}} in {{Large Networks}}},\
  }\href {https://doi.org/10.1103/PhysRevX.4.011047} {\bibfield  {journal}
  {\bibinfo  {journal} {Physical Review X}\ }\textbf {\bibinfo {volume} {4}},\
  \bibinfo {pages} {011047} (\bibinfo {year} {2014}{\natexlab{a}})},\ \Eprint
  {https://arxiv.org/abs/1310.4377} {arXiv:1310.4377} \BibitemShut {NoStop}%
\bibitem [{\citenamefont {Peixoto}(2017)}]{peixoto_nonparametric_2017}%
  \BibitemOpen
  \bibfield  {author} {\bibinfo {author} {\bibfnamefont {T.~P.}\ \bibnamefont
  {Peixoto}},\ }\bibfield  {title} {\bibinfo {title} {Nonparametric
  {{Bayesian}} inference of the microcanonical stochastic block model},\ }\href
  {https://doi.org/10.1103/PhysRevE.95.012317} {\bibfield  {journal} {\bibinfo
  {journal} {Physical Review E}\ }\textbf {\bibinfo {volume} {95}},\ \bibinfo
  {pages} {012317} (\bibinfo {year} {2017})}\BibitemShut {NoStop}%
\bibitem [{\citenamefont {Kumar}\ \emph {et~al.}(2020)\citenamefont {Kumar},
  \citenamefont {Vaidyanathan}, \citenamefont {Ananthapadmanabhan},
  \citenamefont {Parthasarathy},\ and\ \citenamefont
  {Ravindran}}]{kumar_hypergraph_2020}%
  \BibitemOpen
  \bibfield  {author} {\bibinfo {author} {\bibfnamefont {T.}~\bibnamefont
  {Kumar}}, \bibinfo {author} {\bibfnamefont {S.}~\bibnamefont {Vaidyanathan}},
  \bibinfo {author} {\bibfnamefont {H.}~\bibnamefont {Ananthapadmanabhan}},
  \bibinfo {author} {\bibfnamefont {S.}~\bibnamefont {Parthasarathy}},\ and\
  \bibinfo {author} {\bibfnamefont {B.}~\bibnamefont {Ravindran}},\ }\bibfield
  {title} {\bibinfo {title} {Hypergraph clustering by iteratively reweighted
  modularity maximization},\ }\href
  {https://doi.org/10.1007/s41109-020-00300-3} {\bibfield  {journal} {\bibinfo
  {journal} {Applied Network Science}\ }\textbf {\bibinfo {volume} {5}},\
  \bibinfo {pages} {52} (\bibinfo {year} {2020})}\BibitemShut {NoStop}%
\bibitem [{\citenamefont {Kritschgau}\ \emph {et~al.}(2024)\citenamefont
  {Kritschgau}, \citenamefont {Kaiser}, \citenamefont {Alvarado~Rodriguez},
  \citenamefont {Amburg}, \citenamefont {Bolkema}, \citenamefont {Grubb},
  \citenamefont {Lan}, \citenamefont {Maleki}, \citenamefont {Chodrow},\ and\
  \citenamefont {Kay}}]{kritschgau_community_2024}%
  \BibitemOpen
  \bibfield  {author} {\bibinfo {author} {\bibfnamefont {J.}~\bibnamefont
  {Kritschgau}}, \bibinfo {author} {\bibfnamefont {D.}~\bibnamefont {Kaiser}},
  \bibinfo {author} {\bibfnamefont {O.}~\bibnamefont {Alvarado~Rodriguez}},
  \bibinfo {author} {\bibfnamefont {I.}~\bibnamefont {Amburg}}, \bibinfo
  {author} {\bibfnamefont {J.}~\bibnamefont {Bolkema}}, \bibinfo {author}
  {\bibfnamefont {T.}~\bibnamefont {Grubb}}, \bibinfo {author} {\bibfnamefont
  {F.}~\bibnamefont {Lan}}, \bibinfo {author} {\bibfnamefont {S.}~\bibnamefont
  {Maleki}}, \bibinfo {author} {\bibfnamefont {P.}~\bibnamefont {Chodrow}},\
  and\ \bibinfo {author} {\bibfnamefont {B.}~\bibnamefont {Kay}},\ }\bibfield
  {title} {\bibinfo {title} {Community detection in hypergraphs via mutual
  information maximization},\ }\href
  {https://doi.org/10.1038/s41598-024-55934-5} {\bibfield  {journal} {\bibinfo
  {journal} {Scientific Reports}\ }\textbf {\bibinfo {volume} {14}},\ \bibinfo
  {pages} {6933} (\bibinfo {year} {2024})}\BibitemShut {NoStop}%
\bibitem [{\citenamefont {Peixoto}(2023)}]{peixoto_descriptive_2023}%
  \BibitemOpen
  \bibfield  {author} {\bibinfo {author} {\bibfnamefont {T.~P.}\ \bibnamefont
  {Peixoto}},\ }\bibfield  {title} {\bibinfo {title} {Descriptive vs.
  {{Inferential Community Detection}} in {{Networks}}: {{Pitfalls}}, {{Myths}}
  and {{Half-Truths}}},\ }\bibfield  {journal} {\bibinfo  {journal} {Elements
  in the Structure and Dynamics of Complex Networks}\ }\href
  {https://doi.org/10.1017/9781009118897} {10.1017/9781009118897} (\bibinfo
  {year} {2023}),\ \Eprint {https://arxiv.org/abs/2112.00183}
  {arXiv:2112.00183} \BibitemShut {NoStop}%
\bibitem [{\citenamefont {Eriksson}\ \emph {et~al.}(2021)\citenamefont
  {Eriksson}, \citenamefont {Edler}, \citenamefont {Rojas}, \citenamefont {{de
  Domenico}},\ and\ \citenamefont {Rosvall}}]{eriksson_how_2021}%
  \BibitemOpen
  \bibfield  {author} {\bibinfo {author} {\bibfnamefont {A.}~\bibnamefont
  {Eriksson}}, \bibinfo {author} {\bibfnamefont {D.}~\bibnamefont {Edler}},
  \bibinfo {author} {\bibfnamefont {A.}~\bibnamefont {Rojas}}, \bibinfo
  {author} {\bibfnamefont {M.}~\bibnamefont {{de Domenico}}},\ and\ \bibinfo
  {author} {\bibfnamefont {M.}~\bibnamefont {Rosvall}},\ }\bibfield  {title}
  {\bibinfo {title} {How choosing random-walk model and network representation
  matters for flow-based community detection in hypergraphs},\ }\href
  {https://doi.org/10.1038/s42005-021-00634-z} {\bibfield  {journal} {\bibinfo
  {journal} {Communications Physics}\ }\textbf {\bibinfo {volume} {4}},\
  \bibinfo {pages} {133} (\bibinfo {year} {2021})}\BibitemShut {NoStop}%
\bibitem [{\citenamefont {Mezard}\ and\ \citenamefont
  {Montanari}(2009)}]{mezard_information_2009}%
  \BibitemOpen
  \bibfield  {author} {\bibinfo {author} {\bibfnamefont {M.}~\bibnamefont
  {Mezard}}\ and\ \bibinfo {author} {\bibfnamefont {A.}~\bibnamefont
  {Montanari}},\ }\href@noop {} {\emph {\bibinfo {title} {Information,
  {{Physics}}, and {{Computation}}}}}\ (\bibinfo  {publisher} {Oxford
  University Press},\ \bibinfo {year} {2009})\BibitemShut {NoStop}%
\bibitem [{\citenamefont {Krzakala}\ \emph {et~al.}(2015)\citenamefont
  {Krzakala}, \citenamefont {{Ricci-Tersenghi}}, \citenamefont {Zdeborova},
  \citenamefont {Zecchina}, \citenamefont {Tramel},\ and\ \citenamefont
  {Cugliandolo}}]{krzakala_statistical_2015}%
  \BibitemOpen
  \bibfield  {author} {\bibinfo {author} {\bibfnamefont {F.}~\bibnamefont
  {Krzakala}}, \bibinfo {author} {\bibfnamefont {F.}~\bibnamefont
  {{Ricci-Tersenghi}}}, \bibinfo {author} {\bibfnamefont {L.}~\bibnamefont
  {Zdeborova}}, \bibinfo {author} {\bibfnamefont {R.}~\bibnamefont {Zecchina}},
  \bibinfo {author} {\bibfnamefont {E.~W.}\ \bibnamefont {Tramel}},\ and\
  \bibinfo {author} {\bibfnamefont {L.~F.}\ \bibnamefont {Cugliandolo}},\
  }\href
  {https://books.google.com/books?hl=de&lr=&id=kY9yCwAAQBAJ&oi=fnd&pg=PP1&dq=F.+Krzakala,+F.+Ricci-Tersenghi,+L.+Zdeborov%C3%A1,+R.+Zecchina,+E.W.+Tramel+and+L.F.+Cugliandolo,+Sta-+tistical+Physics,+Optimization,+Inference+and+Message-passing+Algorithms,+Oxford+University+Press,+Oxford,+2015.&ots=R6KohEe8PE&sig=XF3tY_kUM46oevBKhrGjXXJM-VY}
  {\emph {\bibinfo {title} {Statistical {{Physics}}, {{Optimization}},
  {{Inference}}, and {{Message-Passing Algorithms}}: {{Lecture Notes}} of the
  {{Les Houches School}} of {{Physics}}: {{Special Issue}}, {{October}}
  2013}}}\ (\bibinfo  {publisher} {Oxford University Press},\ \bibinfo {year}
  {2015})\BibitemShut {NoStop}%
\bibitem [{\citenamefont {Chodrow}(2020)}]{chodrow_configuration_2020}%
  \BibitemOpen
  \bibfield  {author} {\bibinfo {author} {\bibfnamefont {P.~S.}\ \bibnamefont
  {Chodrow}},\ }\bibfield  {title} {\bibinfo {title} {Configuration models of
  random hypergraphs},\ }\bibfield  {journal} {\bibinfo  {journal} {Journal of
  Complex Networks}\ }\textbf {\bibinfo {volume} {8}},\ \href
  {https://doi.org/10.1093/comnet/cnaa018} {10.1093/comnet/cnaa018} (\bibinfo
  {year} {2020})\BibitemShut {NoStop}%
\bibitem [{\citenamefont {MacKay}(2003)}]{mackay_information_2003}%
  \BibitemOpen
  \bibfield  {author} {\bibinfo {author} {\bibfnamefont {D.~J.~C.}\
  \bibnamefont {MacKay}},\ }\href@noop {} {\emph {\bibinfo {title} {Information
  {{Theory}}, {{Inference}} and {{Learning Algorithms}}}}},\ \bibinfo {edition}
  {first edition}\ ed.\ (\bibinfo  {publisher} {Cambridge University Press},\
  \bibinfo {year} {2003})\BibitemShut {NoStop}%
\bibitem [{\citenamefont {Shannon}(1948)}]{shannon_mathematical_1948}%
  \BibitemOpen
  \bibfield  {author} {\bibinfo {author} {\bibfnamefont {C.~E.}\ \bibnamefont
  {Shannon}},\ }\bibfield  {title} {\bibinfo {title} {A mathematical theory of
  communication},\ }\href {https://doi.org/10.1002/j.1538-7305.1948.tb01338.x}
  {\bibfield  {journal} {\bibinfo  {journal} {The Bell System Technical
  Journal}\ }\textbf {\bibinfo {volume} {27}},\ \bibinfo {pages} {379}
  (\bibinfo {year} {1948})}\BibitemShut {NoStop}%
\bibitem [{\citenamefont {Barron}\ and\ \citenamefont
  {Cover}(1991)}]{barron_minimum_1991}%
  \BibitemOpen
  \bibfield  {author} {\bibinfo {author} {\bibfnamefont {A.~R.}\ \bibnamefont
  {Barron}}\ and\ \bibinfo {author} {\bibfnamefont {T.~M.}\ \bibnamefont
  {Cover}},\ }\bibfield  {title} {\bibinfo {title} {Minimum complexity density
  estimation},\ }\href {https://doi.org/10.1109/18.86996} {\bibfield  {journal}
  {\bibinfo  {journal} {IEEE Transactions on Information Theory}\ }\textbf
  {\bibinfo {volume} {37}},\ \bibinfo {pages} {1034} (\bibinfo {year}
  {1991})}\BibitemShut {NoStop}%
\bibitem [{\citenamefont {Hofmann}(1999)}]{hofmann_probabilistic_1999}%
  \BibitemOpen
  \bibfield  {author} {\bibinfo {author} {\bibfnamefont {T.}~\bibnamefont
  {Hofmann}},\ }\bibfield  {title} {\bibinfo {title} {Probabilistic latent
  semantic indexing},\ }in\ \href {https://doi.org/10.1145/312624.312649}
  {\emph {\bibinfo {booktitle} {Proceedings of the 22nd Annual International
  ACM SIGIR Conference on Research and Development in Information
  Retrieval}}},\ \bibinfo {series and number} {SIGIR '99}\ (\bibinfo
  {publisher} {ACM},\ \bibinfo {year} {1999})\ pp.\ \bibinfo {pages}
  {50--57}\BibitemShut {NoStop}%
\bibitem [{\citenamefont {Ball}\ \emph {et~al.}(2011)\citenamefont {Ball},
  \citenamefont {Karrer},\ and\ \citenamefont {Newman}}]{ball_efficient_2011}%
  \BibitemOpen
  \bibfield  {author} {\bibinfo {author} {\bibfnamefont {B.}~\bibnamefont
  {Ball}}, \bibinfo {author} {\bibfnamefont {B.}~\bibnamefont {Karrer}},\ and\
  \bibinfo {author} {\bibfnamefont {M.~E.~J.}\ \bibnamefont {Newman}},\
  }\bibfield  {title} {\bibinfo {title} {Efficient and principled method for
  detecting communities in networks},\ }\href
  {https://doi.org/10.1103/PhysRevE.84.036103} {\bibfield  {journal} {\bibinfo
  {journal} {Physical Review E}\ }\textbf {\bibinfo {volume} {84}},\ \bibinfo
  {pages} {036103} (\bibinfo {year} {2011})}\BibitemShut {NoStop}%
\bibitem [{\citenamefont {Kolda}\ and\ \citenamefont
  {Bader}(2009)}]{kolda_tensor_2009}%
  \BibitemOpen
  \bibfield  {author} {\bibinfo {author} {\bibfnamefont {T.~G.}\ \bibnamefont
  {Kolda}}\ and\ \bibinfo {author} {\bibfnamefont {B.~W.}\ \bibnamefont
  {Bader}},\ }\bibfield  {title} {\bibinfo {title} {Tensor decompositions and
  applications},\ }\href {https://doi.org/10.1137/07070111X} {\bibfield
  {journal} {\bibinfo  {journal} {SIAM Review}\ }\textbf {\bibinfo {volume}
  {51}},\ \bibinfo {pages} {455} (\bibinfo {year} {2009})}\BibitemShut
  {NoStop}%
\bibitem [{\citenamefont {Brusa}\ and\ \citenamefont
  {Matias}(2024)}]{brusa_model-based_2024}%
  \BibitemOpen
  \bibfield  {author} {\bibinfo {author} {\bibfnamefont {L.}~\bibnamefont
  {Brusa}}\ and\ \bibinfo {author} {\bibfnamefont {C.}~\bibnamefont {Matias}},\
  }\bibfield  {title} {\bibinfo {title} {Model-based clustering in simple
  hypergraphs through a stochastic blockmodel},\ }\href
  {https://doi.org/10.1111/sjos.12754} {\bibfield  {journal} {\bibinfo
  {journal} {Scandinavian Journal of Statistics}\ }\textbf {\bibinfo {volume}
  {51}},\ \bibinfo {pages} {1661} (\bibinfo {year} {2024})}\BibitemShut
  {NoStop}%
\bibitem [{\citenamefont {{Sales-Pardo}}\ \emph {et~al.}(2023)\citenamefont
  {{Sales-Pardo}}, \citenamefont {{Marin{\'e}-Tena}},\ and\ \citenamefont
  {Guimer{\`a}}}]{sales-pardo_hyperedge_2023}%
  \BibitemOpen
  \bibfield  {author} {\bibinfo {author} {\bibfnamefont {M.}~\bibnamefont
  {{Sales-Pardo}}}, \bibinfo {author} {\bibfnamefont {A.}~\bibnamefont
  {{Marin{\'e}-Tena}}},\ and\ \bibinfo {author} {\bibfnamefont
  {R.}~\bibnamefont {Guimer{\`a}}},\ }\bibfield  {title} {\bibinfo {title}
  {Hyperedge prediction and the statistical mechanisms of higher-order and
  lower-order interactions in complex networks},\ }\href
  {https://doi.org/10.1073/pnas.2303887120} {\bibfield  {journal} {\bibinfo
  {journal} {Proceedings of the National Academy of Sciences}\ }\textbf
  {\bibinfo {volume} {120}},\ \bibinfo {pages} {e2303887120} (\bibinfo {year}
  {2023})}\BibitemShut {NoStop}%
\bibitem [{\citenamefont {Yan}\ \emph {et~al.}(2014)\citenamefont {Yan},
  \citenamefont {Shalizi}, \citenamefont {Jensen}, \citenamefont {Krzakala},
  \citenamefont {Moore}, \citenamefont {Zdeborov{\'a}}, \citenamefont {Zhang},\
  and\ \citenamefont {Zhu}}]{yan_model_2014}%
  \BibitemOpen
  \bibfield  {author} {\bibinfo {author} {\bibfnamefont {X.}~\bibnamefont
  {Yan}}, \bibinfo {author} {\bibfnamefont {C.}~\bibnamefont {Shalizi}},
  \bibinfo {author} {\bibfnamefont {J.~E.}\ \bibnamefont {Jensen}}, \bibinfo
  {author} {\bibfnamefont {F.}~\bibnamefont {Krzakala}}, \bibinfo {author}
  {\bibfnamefont {C.}~\bibnamefont {Moore}}, \bibinfo {author} {\bibfnamefont
  {L.}~\bibnamefont {Zdeborov{\'a}}}, \bibinfo {author} {\bibfnamefont
  {P.}~\bibnamefont {Zhang}},\ and\ \bibinfo {author} {\bibfnamefont
  {Y.}~\bibnamefont {Zhu}},\ }\bibfield  {title} {\bibinfo {title} {Model
  selection for degree-corrected block models},\ }\href
  {https://doi.org/10.1088/1742-5468/2014/05/P05007} {\bibfield  {journal}
  {\bibinfo  {journal} {Journal of Statistical Mechanics: Theory and
  Experiment}\ }\textbf {\bibinfo {volume} {2014}},\ \bibinfo {pages} {P05007}
  (\bibinfo {year} {2014})}\BibitemShut {NoStop}%
\bibitem [{\citenamefont {{Vall{\`e}s-Catal{\`a}}}\ \emph
  {et~al.}(2018)\citenamefont {{Vall{\`e}s-Catal{\`a}}}, \citenamefont
  {Peixoto}, \citenamefont {{Sales-Pardo}},\ and\ \citenamefont
  {Guimer{\`a}}}]{valles-catala_consistencies_2018}%
  \BibitemOpen
  \bibfield  {author} {\bibinfo {author} {\bibfnamefont {T.}~\bibnamefont
  {{Vall{\`e}s-Catal{\`a}}}}, \bibinfo {author} {\bibfnamefont {T.~P.}\
  \bibnamefont {Peixoto}}, \bibinfo {author} {\bibfnamefont {M.}~\bibnamefont
  {{Sales-Pardo}}},\ and\ \bibinfo {author} {\bibfnamefont {R.}~\bibnamefont
  {Guimer{\`a}}},\ }\bibfield  {title} {\bibinfo {title} {Consistencies and
  inconsistencies between model selection and link prediction in networks},\
  }\href {https://doi.org/10.1103/PhysRevE.97.062316} {\bibfield  {journal}
  {\bibinfo  {journal} {Physical Review E}\ }\textbf {\bibinfo {volume} {97}},\
  \bibinfo {pages} {062316} (\bibinfo {year} {2018})},\ \Eprint
  {https://arxiv.org/abs/1705.07967} {arXiv:1705.07967} \BibitemShut {NoStop}%
\bibitem [{\citenamefont
  {Peixoto}(2014{\natexlab{b}})}]{peixoto_efficient_2014}%
  \BibitemOpen
  \bibfield  {author} {\bibinfo {author} {\bibfnamefont {T.~P.}\ \bibnamefont
  {Peixoto}},\ }\bibfield  {title} {\bibinfo {title} {Efficient {{Monte Carlo}}
  and greedy heuristic for the inference of stochastic block models},\ }\href
  {https://doi.org/10.1103/PhysRevE.89.012804} {\bibfield  {journal} {\bibinfo
  {journal} {Physical Review E}\ }\textbf {\bibinfo {volume} {89}},\ \bibinfo
  {pages} {012804} (\bibinfo {year} {2014}{\natexlab{b}})},\ \Eprint
  {https://arxiv.org/abs/1310.4378} {arXiv:1310.4378} \BibitemShut {NoStop}%
\bibitem [{\citenamefont {Peixoto}(2026)}]{peixoto_scalable_inprep}%
  \BibitemOpen
  \bibfield  {author} {\bibinfo {author} {\bibfnamefont {T.~P.}\ \bibnamefont
  {Peixoto}},\ }\href@noop {} {\bibinfo {title} {Scalable stochastic
  blockmodeling}} (\bibinfo {year} {2026}),\ \bibinfo {note} {in
  preparation}\BibitemShut {NoStop}%
\bibitem [{\citenamefont
  {Peixoto}(2014{\natexlab{c}})}]{peixoto_graph-tool_2014}%
  \BibitemOpen
  \bibfield  {author} {\bibinfo {author} {\bibfnamefont {T.~P.}\ \bibnamefont
  {Peixoto}},\ }\bibfield  {title} {\bibinfo {title} {The graph-tool python
  library},\ }\bibfield  {journal} {\bibinfo  {journal} {figshare}\ }\href
  {https://doi.org/10.6084/m9.figshare.1164194} {10.6084/m9.figshare.1164194}
  (\bibinfo {year} {2014}{\natexlab{c}}),\ \bibinfo {note} {available at
  \url{https://graph-tool.skewed.de}.}\BibitemShut {Stop}%
\bibitem [{\citenamefont
  {Peixoto}(2020{\natexlab{a}})}]{peixoto_merge-split_2020}%
  \BibitemOpen
  \bibfield  {author} {\bibinfo {author} {\bibfnamefont {T.~P.}\ \bibnamefont
  {Peixoto}},\ }\bibfield  {title} {\bibinfo {title} {Merge-split {{Markov}}
  chain {{Monte Carlo}} for community detection},\ }\href
  {https://doi.org/10.1103/PhysRevE.102.012305} {\bibfield  {journal} {\bibinfo
   {journal} {Physical Review E}\ }\textbf {\bibinfo {volume} {102}},\ \bibinfo
  {pages} {012305} (\bibinfo {year} {2020}{\natexlab{a}})},\ \Eprint
  {https://arxiv.org/abs/2003.07070} {arXiv:2003.07070} \BibitemShut {NoStop}%
\bibitem [{\citenamefont
  {Peixoto}(2020{\natexlab{b}})}]{peixoto_netzschleuder_2020}%
  \BibitemOpen
  \bibfield  {author} {\bibinfo {author} {\bibfnamefont {T.~P.}\ \bibnamefont
  {Peixoto}},\ }\href {https://networks.skewed.de} {\bibinfo {title} {The
  {{Netzschleuder}} network catalogue and repository.}} (\bibinfo {year}
  {2020}{\natexlab{b}})\BibitemShut {NoStop}%
\bibitem [{\citenamefont {Benson}\ \emph {et~al.}(2018)\citenamefont {Benson},
  \citenamefont {Abebe}, \citenamefont {Schaub}, \citenamefont {Jadbabaie},\
  and\ \citenamefont {Kleinberg}}]{benson_simplicial_2018}%
  \BibitemOpen
  \bibfield  {author} {\bibinfo {author} {\bibfnamefont {A.~R.}\ \bibnamefont
  {Benson}}, \bibinfo {author} {\bibfnamefont {R.}~\bibnamefont {Abebe}},
  \bibinfo {author} {\bibfnamefont {M.~T.}\ \bibnamefont {Schaub}}, \bibinfo
  {author} {\bibfnamefont {A.}~\bibnamefont {Jadbabaie}},\ and\ \bibinfo
  {author} {\bibfnamefont {J.}~\bibnamefont {Kleinberg}},\ }\bibfield  {title}
  {\bibinfo {title} {Simplicial closure and higher-order link prediction},\
  }\href {https://doi.org/10.1073/pnas.1800683115} {\bibfield  {journal}
  {\bibinfo  {journal} {Proceedings of the National Academy of Sciences}\
  }\textbf {\bibinfo {volume} {115}},\ \bibinfo {pages} {E11221} (\bibinfo
  {year} {2018})}\BibitemShut {NoStop}%
\bibitem [{\citenamefont {Peixoto}(2021)}]{peixoto_revealing_2021}%
  \BibitemOpen
  \bibfield  {author} {\bibinfo {author} {\bibfnamefont {T.~P.}\ \bibnamefont
  {Peixoto}},\ }\bibfield  {title} {\bibinfo {title} {Revealing {{Consensus}}
  and {{Dissensus}} between {{Network Partitions}}},\ }\href
  {https://doi.org/10.1103/PhysRevX.11.021003} {\bibfield  {journal} {\bibinfo
  {journal} {Physical Review X}\ }\textbf {\bibinfo {volume} {11}},\ \bibinfo
  {pages} {021003} (\bibinfo {year} {2021})},\ \Eprint
  {https://arxiv.org/abs/2005.13977} {arXiv:2005.13977} \BibitemShut {NoStop}%
\bibitem [{\citenamefont {Bellman}(1961)}]{bellman_adaptive_1961}%
  \BibitemOpen
  \bibfield  {author} {\bibinfo {author} {\bibfnamefont {R.~E.}\ \bibnamefont
  {Bellman}},\ }\href {https://doi.org/10.1515/9781400874668} {\emph {\bibinfo
  {title} {Adaptive Control Processes: A Guided Tour}}}\ (\bibinfo  {publisher}
  {Princeton University Press},\ \bibinfo {address} {Princeton, NJ},\ \bibinfo
  {year} {1961})\BibitemShut {NoStop}%
\bibitem [{\citenamefont {Hastie}\ \emph {et~al.}(2009)\citenamefont {Hastie},
  \citenamefont {Tibshirani},\ and\ \citenamefont
  {Friedman}}]{hastie_elements_2009}%
  \BibitemOpen
  \bibfield  {author} {\bibinfo {author} {\bibfnamefont {T.}~\bibnamefont
  {Hastie}}, \bibinfo {author} {\bibfnamefont {R.}~\bibnamefont {Tibshirani}},\
  and\ \bibinfo {author} {\bibfnamefont {J.}~\bibnamefont {Friedman}},\ }\href
  {https://doi.org/10.1007/978-0-387-84858-7} {\emph {\bibinfo {title} {The
  {{Elements}} of {{Statistical Learning}}}}},\ Springer {{Series}} in
  {{Statistics}}\ (\bibinfo  {publisher} {Springer},\ \bibinfo {address} {New
  York, NY},\ \bibinfo {year} {2009})\BibitemShut {NoStop}%
\bibitem [{\citenamefont {Bengio}\ \emph {et~al.}(2003)\citenamefont {Bengio},
  \citenamefont {Ducharme}, \citenamefont {Vincent},\ and\ \citenamefont
  {Jauvin}}]{bengio_neural_2003}%
  \BibitemOpen
  \bibfield  {author} {\bibinfo {author} {\bibfnamefont {Y.}~\bibnamefont
  {Bengio}}, \bibinfo {author} {\bibfnamefont {R.}~\bibnamefont {Ducharme}},
  \bibinfo {author} {\bibfnamefont {P.}~\bibnamefont {Vincent}},\ and\ \bibinfo
  {author} {\bibfnamefont {C.}~\bibnamefont {Jauvin}},\ }\bibfield  {title}
  {\bibinfo {title} {A neural probabilistic language model},\ }\href
  {https://www.jmlr.org/papers/v3/bengio03a.html} {\bibfield  {journal}
  {\bibinfo  {journal} {Journal of Machine Learning Research}\ }\textbf
  {\bibinfo {volume} {3}},\ \bibinfo {pages} {1137} (\bibinfo {year}
  {2003})}\BibitemShut {NoStop}%
\bibitem [{\citenamefont {Fienberg}\ and\ \citenamefont
  {Rinaldo}(2012)}]{fienberg_maximum_2012}%
  \BibitemOpen
  \bibfield  {author} {\bibinfo {author} {\bibfnamefont {S.~E.}\ \bibnamefont
  {Fienberg}}\ and\ \bibinfo {author} {\bibfnamefont {A.}~\bibnamefont
  {Rinaldo}},\ }\bibfield  {title} {\bibinfo {title} {Maximum likelihood
  estimation in log-linear models},\ }\href {https://doi.org/10.1214/12-AOS986}
  {\bibfield  {journal} {\bibinfo  {journal} {The Annals of Statistics}\
  }\textbf {\bibinfo {volume} {40}},\ \bibinfo {pages} {996} (\bibinfo {year}
  {2012})}\BibitemShut {NoStop}%
\bibitem [{\citenamefont {Cichocki}\ \emph {et~al.}(2016)\citenamefont
  {Cichocki}, \citenamefont {Lee}, \citenamefont {Oseledets}, \citenamefont
  {Phan}, \citenamefont {Zhao},\ and\ \citenamefont
  {Mandic}}]{cichocki_tensor_2016}%
  \BibitemOpen
  \bibfield  {author} {\bibinfo {author} {\bibfnamefont {A.}~\bibnamefont
  {Cichocki}}, \bibinfo {author} {\bibfnamefont {N.}~\bibnamefont {Lee}},
  \bibinfo {author} {\bibfnamefont {I.}~\bibnamefont {Oseledets}}, \bibinfo
  {author} {\bibfnamefont {A.-H.}\ \bibnamefont {Phan}}, \bibinfo {author}
  {\bibfnamefont {Q.}~\bibnamefont {Zhao}},\ and\ \bibinfo {author}
  {\bibfnamefont {D.~P.}\ \bibnamefont {Mandic}},\ }\bibfield  {title}
  {\bibinfo {title} {Tensor networks for dimensionality reduction and
  large-scale optimization: {{Part}} 1 low-rank tensor decompositions},\ }\href
  {https://doi.org/10.1561/2200000059} {\bibfield  {journal} {\bibinfo
  {journal} {Foundations and Trends in Machine Learning}\ }\textbf {\bibinfo
  {volume} {9}},\ \bibinfo {pages} {249} (\bibinfo {year} {2016})}\BibitemShut
  {NoStop}%
\bibitem [{\citenamefont {Goodman}(1974)}]{goodman_exploratory_1974}%
  \BibitemOpen
  \bibfield  {author} {\bibinfo {author} {\bibfnamefont {L.~A.}\ \bibnamefont
  {Goodman}},\ }\bibfield  {title} {\bibinfo {title} {Exploratory latent
  structure analysis using both identifiable and unidentifiable models},\
  }\href {https://doi.org/10.1093/biomet/61.2.215} {\bibfield  {journal}
  {\bibinfo  {journal} {Biometrika}\ }\textbf {\bibinfo {volume} {61}},\
  \bibinfo {pages} {215} (\bibinfo {year} {1974})}\BibitemShut {NoStop}%
\bibitem [{\citenamefont {Dunson}\ and\ \citenamefont
  {Xing}(2009)}]{dunson_nonparametric_2009}%
  \BibitemOpen
  \bibfield  {author} {\bibinfo {author} {\bibfnamefont {D.~B.}\ \bibnamefont
  {Dunson}}\ and\ \bibinfo {author} {\bibfnamefont {C.}~\bibnamefont {Xing}},\
  }\bibfield  {title} {\bibinfo {title} {Nonparametric {{Bayes}} modeling of
  multivariate categorical data},\ }\href
  {https://doi.org/10.1198/jasa.2009.tm08439} {\bibfield  {journal} {\bibinfo
  {journal} {Journal of the American Statistical Association}\ }\textbf
  {\bibinfo {volume} {104}},\ \bibinfo {pages} {1042} (\bibinfo {year}
  {2009})}\BibitemShut {NoStop}%
\bibitem [{\citenamefont {Johndrow}\ \emph {et~al.}(2017)\citenamefont
  {Johndrow}, \citenamefont {Bhattacharya},\ and\ \citenamefont
  {Dunson}}]{johndrow_tensor_2017}%
  \BibitemOpen
  \bibfield  {author} {\bibinfo {author} {\bibfnamefont {J.~E.}\ \bibnamefont
  {Johndrow}}, \bibinfo {author} {\bibfnamefont {A.}~\bibnamefont
  {Bhattacharya}},\ and\ \bibinfo {author} {\bibfnamefont {D.~B.}\ \bibnamefont
  {Dunson}},\ }\bibfield  {title} {\bibinfo {title} {Tensor decompositions and
  sparse log-linear models},\ }\href {https://doi.org/10.1214/15-AOS1414}
  {\bibfield  {journal} {\bibinfo  {journal} {The Annals of Statistics}\
  }\textbf {\bibinfo {volume} {45}},\ \bibinfo {pages} {1} (\bibinfo {year}
  {2017})}\BibitemShut {NoStop}%
\end{thebibliography}%


\begin{thebibliography}{28}%
\makeatletter
\providecommand \@ifxundefined [1]{%
 \@ifx{#1\undefined}
}%
\providecommand \@ifnum [1]{%
 \ifnum #1\expandafter \@firstoftwo
 \else \expandafter \@secondoftwo
 \fi
}%
\providecommand \@ifx [1]{%
 \ifx #1\expandafter \@firstoftwo
 \else \expandafter \@secondoftwo
 \fi
}%
\providecommand \natexlab [1]{#1}%
\providecommand \enquote  [1]{``#1''}%
\providecommand \bibnamefont  [1]{#1}%
\providecommand \bibfnamefont [1]{#1}%
\providecommand \citenamefont [1]{#1}%
\providecommand \href@noop [0]{\@secondoftwo}%
\providecommand \href [0]{\begingroup \@sanitize@url \@href}%
\providecommand \@href[1]{\@@startlink{#1}\@@href}%
\providecommand \@@href[1]{\endgroup#1\@@endlink}%
\providecommand \@sanitize@url [0]{\catcode `\\12\catcode `\$12\catcode
  `\&12\catcode `\#12\catcode `\^12\catcode `\_12\catcode `\%12\relax}%
\providecommand \@@startlink[1]{}%
\providecommand \@@endlink[0]{}%
\providecommand \url  [0]{\begingroup\@sanitize@url \@url }%
\providecommand \@url [1]{\endgroup\@href {#1}{\urlprefix }}%
\providecommand \urlprefix  [0]{URL }%
\providecommand \Eprint [0]{\href }%
\providecommand \doibase [0]{https://doi.org/}%
\providecommand \selectlanguage [0]{\@gobble}%
\providecommand \bibinfo  [0]{\@secondoftwo}%
\providecommand \bibfield  [0]{\@secondoftwo}%
\providecommand \translation [1]{[#1]}%
\providecommand \BibitemOpen [0]{}%
\providecommand \bibitemStop [0]{}%
\providecommand \bibitemNoStop [0]{.\EOS\space}%
\providecommand \EOS [0]{\spacefactor3000\relax}%
\providecommand \BibitemShut  [1]{\csname bibitem#1\endcsname}%
\let\auto@bib@innerbib\@empty
\bibitem [{\citenamefont {Barron}\ \emph {et~al.}(1998)\citenamefont {Barron},
  \citenamefont {Rissanen},\ and\ \citenamefont {Yu}}]{barron_minimum_1998}%
  \BibitemOpen
  \bibfield  {author} {\bibinfo {author} {\bibfnamefont {A.}~\bibnamefont
  {Barron}}, \bibinfo {author} {\bibfnamefont {J.}~\bibnamefont {Rissanen}},\
  and\ \bibinfo {author} {\bibfnamefont {B.}~\bibnamefont {Yu}},\ }\bibfield
  {title} {\bibinfo {title} {The minimum description length principle in coding
  and modeling},\ }\href {https://doi.org/10.1109/18.720554} {\bibfield
  {journal} {\bibinfo  {journal} {IEEE Transactions on Information Theory}\
  }\textbf {\bibinfo {volume} {44}},\ \bibinfo {pages} {2743} (\bibinfo {year}
  {1998})}\BibitemShut {NoStop}%
\bibitem [{\citenamefont {Kass}\ and\ \citenamefont
  {Raftery}(1995)}]{kass_bayes_1995}%
  \BibitemOpen
  \bibfield  {author} {\bibinfo {author} {\bibfnamefont {R.~E.}\ \bibnamefont
  {Kass}}\ and\ \bibinfo {author} {\bibfnamefont {A.~E.}\ \bibnamefont
  {Raftery}},\ }\bibfield  {title} {\bibinfo {title} {Bayes {{Factors}}},\
  }\href {https://doi.org/10.1080/01621459.1995.10476572} {\bibfield  {journal}
  {\bibinfo  {journal} {Journal of the American Statistical Association}\
  }\textbf {\bibinfo {volume} {90}},\ \bibinfo {pages} {773} (\bibinfo {year}
  {1995})}\BibitemShut {NoStop}%
\bibitem [{\citenamefont {Turnbull}\ \emph {et~al.}(2024)\citenamefont
  {Turnbull}, \citenamefont {Lunag{\'o}mez}, \citenamefont {Nemeth},\ and\
  \citenamefont {Airoldi}}]{turnbull_latent_2024}%
  \BibitemOpen
  \bibfield  {author} {\bibinfo {author} {\bibfnamefont {K.}~\bibnamefont
  {Turnbull}}, \bibinfo {author} {\bibfnamefont {S.}~\bibnamefont
  {Lunag{\'o}mez}}, \bibinfo {author} {\bibfnamefont {C.}~\bibnamefont
  {Nemeth}},\ and\ \bibinfo {author} {\bibfnamefont {E.}~\bibnamefont
  {Airoldi}},\ }\bibfield  {title} {\bibinfo {title} {Latent space modeling of
  hypergraph data},\ }\href {https://doi.org/10.1080/01621459.2023.2270750}
  {\bibfield  {journal} {\bibinfo  {journal} {Journal of the American
  Statistical Association}\ }\textbf {\bibinfo {volume} {119}},\ \bibinfo
  {pages} {2634} (\bibinfo {year} {2024})}\BibitemShut {NoStop}%
\bibitem [{\citenamefont {Matias}(2026)}]{matias_statistical_2026}%
  \BibitemOpen
  \bibfield  {author} {\bibinfo {author} {\bibfnamefont {C.}~\bibnamefont
  {Matias}},\ }\href {https://doi.org/10.48550/arXiv.2603.28273} {\bibinfo
  {title} {A statistical perspective on higher-order interactions modeling}}
  (\bibinfo {year} {2026}),\ \Eprint {https://arxiv.org/abs/2603.28273}
  {arXiv:2603.28273 [stat.AP]} \BibitemShut {NoStop}%
\bibitem [{\citenamefont {Vazquez}(2008)}]{vazquez_population_2008}%
  \BibitemOpen
  \bibfield  {author} {\bibinfo {author} {\bibfnamefont {A.}~\bibnamefont
  {Vazquez}},\ }\bibfield  {title} {\bibinfo {title} {Population stratification
  using a statistical model on hypergraphs},\ }\href
  {https://doi.org/10.1103/PhysRevE.77.066106} {\bibfield  {journal} {\bibinfo
  {journal} {Physical Review E}\ }\textbf {\bibinfo {volume} {77}},\ \bibinfo
  {pages} {066106} (\bibinfo {year} {2008})}\BibitemShut {NoStop}%
\bibitem [{\citenamefont {Vazquez}(2009)}]{vazquez_finding_2009}%
  \BibitemOpen
  \bibfield  {author} {\bibinfo {author} {\bibfnamefont {A.}~\bibnamefont
  {Vazquez}},\ }\bibfield  {title} {\bibinfo {title} {Finding hypergraph
  communities: a {{Bayesian}} approach and variational solution},\ }\href
  {https://doi.org/10.1088/1742-5468/2009/07/P07006} {\bibfield  {journal}
  {\bibinfo  {journal} {Journal of Statistical Mechanics: Theory and
  Experiment}\ }\textbf {\bibinfo {volume} {2009}},\ \bibinfo {pages} {P07006}
  (\bibinfo {year} {2009})}\BibitemShut {NoStop}%
\bibitem [{\citenamefont {Ng}\ and\ \citenamefont
  {Murphy}(2022)}]{ng_model-based_2022}%
  \BibitemOpen
  \bibfield  {author} {\bibinfo {author} {\bibfnamefont {T.~L.~J.}\
  \bibnamefont {Ng}}\ and\ \bibinfo {author} {\bibfnamefont {T.~B.}\
  \bibnamefont {Murphy}},\ }\bibfield  {title} {\bibinfo {title} {Model-based
  clustering for random hypergraphs},\ }\href
  {https://doi.org/10.1007/s11634-021-00454-7} {\bibfield  {journal} {\bibinfo
  {journal} {Advances in Data Analysis and Classification}\ }\textbf {\bibinfo
  {volume} {16}},\ \bibinfo {pages} {691} (\bibinfo {year} {2022})}\BibitemShut
  {NoStop}%
\bibitem [{\citenamefont {Wang}\ and\ \citenamefont
  {Zeng}(2019)}]{wang_multiway_2019}%
  \BibitemOpen
  \bibfield  {author} {\bibinfo {author} {\bibfnamefont {M.}~\bibnamefont
  {Wang}}\ and\ \bibinfo {author} {\bibfnamefont {Y.}~\bibnamefont {Zeng}},\
  }\bibfield  {title} {\bibinfo {title} {Multiway clustering via tensor block
  models},\ }in\ \href@noop {} {\emph {\bibinfo {booktitle} {Advances in Neural
  Information Processing Systems}}},\ Vol.~\bibinfo {volume} {32}\ (\bibinfo
  {publisher} {Curran Associates, Inc.},\ \bibinfo {year} {2019})\ pp.\
  \bibinfo {pages} {715--725}\BibitemShut {NoStop}%
\bibitem [{\citenamefont {Blondel}\ \emph {et~al.}(2008)\citenamefont
  {Blondel}, \citenamefont {Guillaume}, \citenamefont {Lambiotte},\ and\
  \citenamefont {Lefebvre}}]{blondel_fast_2008}%
  \BibitemOpen
  \bibfield  {author} {\bibinfo {author} {\bibfnamefont {V.~D.}\ \bibnamefont
  {Blondel}}, \bibinfo {author} {\bibfnamefont {J.-L.}\ \bibnamefont
  {Guillaume}}, \bibinfo {author} {\bibfnamefont {R.}~\bibnamefont
  {Lambiotte}},\ and\ \bibinfo {author} {\bibfnamefont {E.}~\bibnamefont
  {Lefebvre}},\ }\bibfield  {title} {\bibinfo {title} {Fast unfolding of
  communities in large networks},\ }\href
  {https://doi.org/10.1088/1742-5468/2008/10/P10008} {\bibfield  {journal}
  {\bibinfo  {journal} {Journal of Statistical Mechanics: Theory and
  Experiment}\ }\textbf {\bibinfo {volume} {2008}},\ \bibinfo {pages} {P10008}
  (\bibinfo {year} {2008})}\BibitemShut {NoStop}%
\bibitem [{\citenamefont {Zhang}\ and\ \citenamefont
  {Tan}(2023)}]{zhang_exact_2023}%
  \BibitemOpen
  \bibfield  {author} {\bibinfo {author} {\bibfnamefont {Q.}~\bibnamefont
  {Zhang}}\ and\ \bibinfo {author} {\bibfnamefont {V.~Y.~F.}\ \bibnamefont
  {Tan}},\ }\bibfield  {title} {\bibinfo {title} {Exact recovery in the general
  hypergraph stochastic block model},\ }\href
  {https://doi.org/10.1109/TIT.2022.3205959} {\bibfield  {journal} {\bibinfo
  {journal} {IEEE Transactions on Information Theory}\ }\textbf {\bibinfo
  {volume} {69}},\ \bibinfo {pages} {453} (\bibinfo {year} {2023})}\BibitemShut
  {NoStop}%
\bibitem [{\citenamefont {Dumitriu}\ and\ \citenamefont
  {Wang}(2026)}]{dumitriu_optimal_2026}%
  \BibitemOpen
  \bibfield  {author} {\bibinfo {author} {\bibfnamefont {I.}~\bibnamefont
  {Dumitriu}}\ and\ \bibinfo {author} {\bibfnamefont {H.-X.}\ \bibnamefont
  {Wang}},\ }\bibfield  {title} {\bibinfo {title} {Optimal and exact recovery
  on the general nonuniform hypergraph stochastic block model},\ }\href
  {https://doi.org/10.1214/25-AOS2524} {\bibfield  {journal} {\bibinfo
  {journal} {The Annals of Statistics}\ }\textbf {\bibinfo {volume} {54}},\
  \bibinfo {pages} {48} (\bibinfo {year} {2026})}\BibitemShut {NoStop}%
\bibitem [{\citenamefont {Yuan}\ \emph {et~al.}(2022)\citenamefont {Yuan},
  \citenamefont {Liu}, \citenamefont {Feng},\ and\ \citenamefont
  {Shang}}]{yuan_testing_2022}%
  \BibitemOpen
  \bibfield  {author} {\bibinfo {author} {\bibfnamefont {M.}~\bibnamefont
  {Yuan}}, \bibinfo {author} {\bibfnamefont {R.}~\bibnamefont {Liu}}, \bibinfo
  {author} {\bibfnamefont {Y.}~\bibnamefont {Feng}},\ and\ \bibinfo {author}
  {\bibfnamefont {Z.}~\bibnamefont {Shang}},\ }\bibfield  {title} {\bibinfo
  {title} {Testing community structure for hypergraphs},\ }\href
  {https://doi.org/10.1214/21-AOS2099} {\bibfield  {journal} {\bibinfo
  {journal} {The Annals of Statistics}\ }\textbf {\bibinfo {volume} {50}},\
  \bibinfo {pages} {147} (\bibinfo {year} {2022})}\BibitemShut {NoStop}%
\bibitem [{\citenamefont {Li}\ \emph {et~al.}(2026)\citenamefont {Li},
  \citenamefont {Schaub},\ and\ \citenamefont {Peel}}]{li_higher-order_2026}%
  \BibitemOpen
  \bibfield  {author} {\bibinfo {author} {\bibfnamefont {J.}~\bibnamefont
  {Li}}, \bibinfo {author} {\bibfnamefont {M.~T.}\ \bibnamefont {Schaub}},\
  and\ \bibinfo {author} {\bibfnamefont {L.}~\bibnamefont {Peel}},\ }\bibfield
  {title} {\bibinfo {title} {Higher-order trade-offs in hypergraph community
  detection},\ }\href {https://doi.org/10.1126/sciadv.aef2184} {\bibfield
  {journal} {\bibinfo  {journal} {Science Advances}\ }\textbf {\bibinfo
  {volume} {12}},\ \bibinfo {pages} {eaef2184} (\bibinfo {year}
  {2026})}\BibitemShut {NoStop}%
\bibitem [{\citenamefont {Chodrow}\ \emph {et~al.}(2023)\citenamefont
  {Chodrow}, \citenamefont {Eikmeier},\ and\ \citenamefont
  {Haddock}}]{chodrow_nonbacktracking_2023}%
  \BibitemOpen
  \bibfield  {author} {\bibinfo {author} {\bibfnamefont {P.}~\bibnamefont
  {Chodrow}}, \bibinfo {author} {\bibfnamefont {N.}~\bibnamefont {Eikmeier}},\
  and\ \bibinfo {author} {\bibfnamefont {J.}~\bibnamefont {Haddock}},\
  }\bibfield  {title} {\bibinfo {title} {Nonbacktracking spectral clustering of
  nonuniform hypergraphs},\ }\href {https://doi.org/10.1137/22M1494713}
  {\bibfield  {journal} {\bibinfo  {journal} {SIAM Journal on Mathematics of
  Data Science}\ }\textbf {\bibinfo {volume} {5}},\ \bibinfo {pages} {251}
  (\bibinfo {year} {2023})}\BibitemShut {NoStop}%
\bibitem [{\citenamefont {Badalyan}\ \emph {et~al.}(2024)\citenamefont
  {Badalyan}, \citenamefont {Ruggeri},\ and\ \citenamefont
  {De~Bacco}}]{badalyan_structure_2024}%
  \BibitemOpen
  \bibfield  {author} {\bibinfo {author} {\bibfnamefont {A.}~\bibnamefont
  {Badalyan}}, \bibinfo {author} {\bibfnamefont {N.}~\bibnamefont {Ruggeri}},\
  and\ \bibinfo {author} {\bibfnamefont {C.}~\bibnamefont {De~Bacco}},\
  }\bibfield  {title} {\bibinfo {title} {Structure and inference in hypergraphs
  with node attributes},\ }\href {https://doi.org/10.1038/s41467-024-51388-5}
  {\bibfield  {journal} {\bibinfo  {journal} {Nature Communications}\ }\textbf
  {\bibinfo {volume} {15}},\ \bibinfo {pages} {7073} (\bibinfo {year}
  {2024})}\BibitemShut {NoStop}%
\bibitem [{\citenamefont {Peixoto}\ and\ \citenamefont
  {Kirkley}(2023)}]{peixoto_implicit_2023}%
  \BibitemOpen
  \bibfield  {author} {\bibinfo {author} {\bibfnamefont {T.~P.}\ \bibnamefont
  {Peixoto}}\ and\ \bibinfo {author} {\bibfnamefont {A.}~\bibnamefont
  {Kirkley}},\ }\bibfield  {title} {\bibinfo {title} {Implicit models, latent
  compression, intrinsic biases, and cheap lunches in community detection},\
  }\href {https://doi.org/10.1103/PhysRevE.108.024309} {\bibfield  {journal}
  {\bibinfo  {journal} {Physical Review E}\ }\textbf {\bibinfo {volume}
  {108}},\ \bibinfo {pages} {024309} (\bibinfo {year} {2023})}\BibitemShut
  {NoStop}%
\bibitem [{\citenamefont {Ke}\ \emph {et~al.}(2026)\citenamefont {Ke},
  \citenamefont {Shi},\ and\ \citenamefont {Xia}}]{ke_community_2026}%
  \BibitemOpen
  \bibfield  {author} {\bibinfo {author} {\bibfnamefont {Z.~T.}\ \bibnamefont
  {Ke}}, \bibinfo {author} {\bibfnamefont {F.}~\bibnamefont {Shi}},\ and\
  \bibinfo {author} {\bibfnamefont {D.}~\bibnamefont {Xia}},\ }\bibfield
  {title} {\bibinfo {title} {Community detection for hypergraph networks via
  regularized tensor power iteration},\ }\href
  {https://doi.org/10.1016/j.slads.2026.100047} {\bibfield  {journal} {\bibinfo
   {journal} {Statistical Learning and Data Science}\ ,\ \bibinfo {pages}
  {100047}} (\bibinfo {year} {2026})}\BibitemShut {NoStop}%
\bibitem [{\citenamefont {Ruggeri}\ \emph {et~al.}(2024)\citenamefont
  {Ruggeri}, \citenamefont {Lonardi},\ and\ \citenamefont
  {De~Bacco}}]{ruggeri_message-passing_2024}%
  \BibitemOpen
  \bibfield  {author} {\bibinfo {author} {\bibfnamefont {N.}~\bibnamefont
  {Ruggeri}}, \bibinfo {author} {\bibfnamefont {A.}~\bibnamefont {Lonardi}},\
  and\ \bibinfo {author} {\bibfnamefont {C.}~\bibnamefont {De~Bacco}},\
  }\bibfield  {title} {\bibinfo {title} {Message-passing on hypergraphs:
  detectability, phase transitions and higher-order information},\ }\href
  {https://doi.org/10.1088/1742-5468/ad343b} {\bibfield  {journal} {\bibinfo
  {journal} {Journal of Statistical Mechanics: Theory and Experiment}\ }\textbf
  {\bibinfo {volume} {2024}},\ \bibinfo {pages} {043403} (\bibinfo {year}
  {2024})}\BibitemShut {NoStop}%
\bibitem [{\citenamefont {Aksoy}\ \emph {et~al.}(2020)\citenamefont {Aksoy},
  \citenamefont {Joslyn}, \citenamefont {Ortiz~Marrero}, \citenamefont
  {Praggastis},\ and\ \citenamefont {Purvine}}]{aksoy_hypernetwork_2020}%
  \BibitemOpen
  \bibfield  {author} {\bibinfo {author} {\bibfnamefont {S.~G.}\ \bibnamefont
  {Aksoy}}, \bibinfo {author} {\bibfnamefont {C.}~\bibnamefont {Joslyn}},
  \bibinfo {author} {\bibfnamefont {C.}~\bibnamefont {Ortiz~Marrero}}, \bibinfo
  {author} {\bibfnamefont {B.}~\bibnamefont {Praggastis}},\ and\ \bibinfo
  {author} {\bibfnamefont {E.}~\bibnamefont {Purvine}},\ }\bibfield  {title}
  {\bibinfo {title} {Hypernetwork science via high-order hypergraph walks},\
  }\href {https://doi.org/10.1140/epjds/s13688-020-00231-0} {\bibfield
  {journal} {\bibinfo  {journal} {EPJ Data Science}\ }\textbf {\bibinfo
  {volume} {9}},\ \bibinfo {pages} {16} (\bibinfo {year} {2020})}\BibitemShut
  {NoStop}%
\bibitem [{\citenamefont {Kuhn}\ \emph {et~al.}(2016)\citenamefont {Kuhn},
  \citenamefont {Letunic}, \citenamefont {Jensen},\ and\ \citenamefont
  {Bork}}]{kuhn_sider_2016}%
  \BibitemOpen
  \bibfield  {author} {\bibinfo {author} {\bibfnamefont {M.}~\bibnamefont
  {Kuhn}}, \bibinfo {author} {\bibfnamefont {I.}~\bibnamefont {Letunic}},
  \bibinfo {author} {\bibfnamefont {L.~J.}\ \bibnamefont {Jensen}},\ and\
  \bibinfo {author} {\bibfnamefont {P.}~\bibnamefont {Bork}},\ }\bibfield
  {title} {\bibinfo {title} {The {{SIDER}} database of drugs and side
  effects},\ }\href {https://doi.org/10.1093/nar/gkv1075} {\bibfield  {journal}
  {\bibinfo  {journal} {Nucleic Acids Research}\ }\textbf {\bibinfo {volume}
  {44}},\ \bibinfo {pages} {D1075} (\bibinfo {year} {2016})}\BibitemShut
  {NoStop}%
\bibitem [{\citenamefont {Yang}\ \emph {et~al.}(2015)\citenamefont {Yang},
  \citenamefont {Zhang}, \citenamefont {Zheng},\ and\ \citenamefont
  {Yu}}]{yang_modeling_2015}%
  \BibitemOpen
  \bibfield  {author} {\bibinfo {author} {\bibfnamefont {D.}~\bibnamefont
  {Yang}}, \bibinfo {author} {\bibfnamefont {D.}~\bibnamefont {Zhang}},
  \bibinfo {author} {\bibfnamefont {V.~W.}\ \bibnamefont {Zheng}},\ and\
  \bibinfo {author} {\bibfnamefont {Z.}~\bibnamefont {Yu}},\ }\bibfield
  {title} {\bibinfo {title} {Modeling user activity preference by leveraging
  user spatial temporal characteristics in {{LBSNs}}},\ }\href
  {https://doi.org/10.1109/TSMC.2014.2327053} {\bibfield  {journal} {\bibinfo
  {journal} {IEEE Transactions on Systems, Man, and Cybernetics: Systems}\
  }\textbf {\bibinfo {volume} {45}},\ \bibinfo {pages} {129} (\bibinfo {year}
  {2015})}\BibitemShut {NoStop}%
\bibitem [{\citenamefont {Opsahl}(2013)}]{opsahl_triadic_2013}%
  \BibitemOpen
  \bibfield  {author} {\bibinfo {author} {\bibfnamefont {T.}~\bibnamefont
  {Opsahl}},\ }\bibfield  {title} {\bibinfo {title} {Triadic closure in
  two-mode networks: Redefining the global and local clustering coefficients},\
  }\href {https://doi.org/10.1016/j.socnet.2011.07.001} {\bibfield  {journal}
  {\bibinfo  {journal} {Social Networks}\ }\textbf {\bibinfo {volume} {35}},\
  \bibinfo {pages} {159} (\bibinfo {year} {2013})}\BibitemShut {NoStop}%
\bibitem [{\citenamefont {Massa}\ and\ \citenamefont
  {Avesani}(2007)}]{massa_trust-aware_2007}%
  \BibitemOpen
  \bibfield  {author} {\bibinfo {author} {\bibfnamefont {P.}~\bibnamefont
  {Massa}}\ and\ \bibinfo {author} {\bibfnamefont {P.}~\bibnamefont
  {Avesani}},\ }\bibfield  {title} {\bibinfo {title} {Trust-aware recommender
  systems},\ }in\ \href {https://doi.org/10.1145/1297231.1297235} {\emph
  {\bibinfo {booktitle} {Proceedings of the 2007 {{ACM}} Conference on
  Recommender Systems}}}\ (\bibinfo  {publisher} {ACM},\ \bibinfo {year}
  {2007})\ pp.\ \bibinfo {pages} {17--24}\BibitemShut {NoStop}%
\bibitem [{\citenamefont {{David (dcaribou)}}(2026)}]{dcaribou_football_2026}%
  \BibitemOpen
  \bibfield  {author} {\bibinfo {author} {\bibnamefont {{David (dcaribou)}}},\
  }\href
  {https://www.kaggle.com/datasets/davidcariboo/player-scores/versions/679}
  {\bibinfo {title} {Football data from {{Transfermarkt}}}},\ \bibinfo
  {howpublished} {Kaggle, data set, version 679} (\bibinfo {year}
  {2026})\BibitemShut {NoStop}%
\bibitem [{\citenamefont {Cerezo}\ \emph {et~al.}(2025)\citenamefont {Cerezo},
  \citenamefont {Sollis}, \citenamefont {Ji}, \citenamefont {Lewis},
  \citenamefont {Abid}, \citenamefont {Bircan}, \citenamefont {Hall},
  \citenamefont {Hayhurst}, \citenamefont {John}, \citenamefont {Mosaku},
  \citenamefont {Ramachandran}, \citenamefont {Foreman}, \citenamefont
  {Ibrahim}, \citenamefont {McLaughlin}, \citenamefont {Pendlington},
  \citenamefont {Stefancsik}, \citenamefont {Lambert}, \citenamefont {McMahon},
  \citenamefont {Morales}, \citenamefont {Keane}, \citenamefont {Inouye},
  \citenamefont {Parkinson},\ and\ \citenamefont
  {Harris}}]{cerezo_nhgri-ebi_2025}%
  \BibitemOpen
  \bibfield  {author} {\bibinfo {author} {\bibfnamefont {M.}~\bibnamefont
  {Cerezo}}, \bibinfo {author} {\bibfnamefont {E.}~\bibnamefont {Sollis}},
  \bibinfo {author} {\bibfnamefont {Y.}~\bibnamefont {Ji}}, \bibinfo {author}
  {\bibfnamefont {E.}~\bibnamefont {Lewis}}, \bibinfo {author} {\bibfnamefont
  {A.}~\bibnamefont {Abid}}, \bibinfo {author} {\bibfnamefont {K.~O.}\
  \bibnamefont {Bircan}}, \bibinfo {author} {\bibfnamefont {P.}~\bibnamefont
  {Hall}}, \bibinfo {author} {\bibfnamefont {J.}~\bibnamefont {Hayhurst}},
  \bibinfo {author} {\bibfnamefont {S.}~\bibnamefont {John}}, \bibinfo {author}
  {\bibfnamefont {A.}~\bibnamefont {Mosaku}}, \bibinfo {author} {\bibfnamefont
  {S.}~\bibnamefont {Ramachandran}}, \bibinfo {author} {\bibfnamefont
  {A.}~\bibnamefont {Foreman}}, \bibinfo {author} {\bibfnamefont
  {A.}~\bibnamefont {Ibrahim}}, \bibinfo {author} {\bibfnamefont
  {J.}~\bibnamefont {McLaughlin}}, \bibinfo {author} {\bibfnamefont
  {Z.}~\bibnamefont {Pendlington}}, \bibinfo {author} {\bibfnamefont
  {R.}~\bibnamefont {Stefancsik}}, \bibinfo {author} {\bibfnamefont {S.~A.}\
  \bibnamefont {Lambert}}, \bibinfo {author} {\bibfnamefont {A.}~\bibnamefont
  {McMahon}}, \bibinfo {author} {\bibfnamefont {J.}~\bibnamefont {Morales}},
  \bibinfo {author} {\bibfnamefont {T.}~\bibnamefont {Keane}}, \bibinfo
  {author} {\bibfnamefont {M.}~\bibnamefont {Inouye}}, \bibinfo {author}
  {\bibfnamefont {H.}~\bibnamefont {Parkinson}},\ and\ \bibinfo {author}
  {\bibfnamefont {L.~W.}\ \bibnamefont {Harris}},\ }\bibfield  {title}
  {\bibinfo {title} {The {{NHGRI-EBI GWAS Catalog}}: standards for reusability,
  sustainability and diversity},\ }\href {https://doi.org/10.1093/nar/gkae1070}
  {\bibfield  {journal} {\bibinfo  {journal} {Nucleic Acids Research}\ }\textbf
  {\bibinfo {volume} {53}},\ \bibinfo {pages} {D998} (\bibinfo {year}
  {2025})}\BibitemShut {NoStop}%
\bibitem [{\citenamefont
  {Fowler}(2006{\natexlab{a}})}]{fowler_connecting_2006}%
  \BibitemOpen
  \bibfield  {author} {\bibinfo {author} {\bibfnamefont {J.~H.}\ \bibnamefont
  {Fowler}},\ }\bibfield  {title} {\bibinfo {title} {Connecting the
  {{Congress}}: A study of cosponsorship networks},\ }\href
  {https://doi.org/10.1093/pan/mpl002} {\bibfield  {journal} {\bibinfo
  {journal} {Political Analysis}\ }\textbf {\bibinfo {volume} {14}},\ \bibinfo
  {pages} {456} (\bibinfo {year} {2006}{\natexlab{a}})}\BibitemShut {NoStop}%
\bibitem [{\citenamefont
  {Fowler}(2006{\natexlab{b}})}]{fowler_legislative_2006}%
  \BibitemOpen
  \bibfield  {author} {\bibinfo {author} {\bibfnamefont {J.~H.}\ \bibnamefont
  {Fowler}},\ }\bibfield  {title} {\bibinfo {title} {Legislative cosponsorship
  networks in the {{US House}} and {{Senate}}},\ }\href
  {https://doi.org/10.1016/j.socnet.2005.11.003} {\bibfield  {journal}
  {\bibinfo  {journal} {Social Networks}\ }\textbf {\bibinfo {volume} {28}},\
  \bibinfo {pages} {454} (\bibinfo {year} {2006}{\natexlab{b}})}\BibitemShut
  {NoStop}%
\bibitem [{\citenamefont {Breiman}(2001)}]{breiman_random_2001}%
  \BibitemOpen
  \bibfield  {author} {\bibinfo {author} {\bibfnamefont {L.}~\bibnamefont
  {Breiman}},\ }\bibfield  {title} {\bibinfo {title} {Random forests},\ }\href
  {https://doi.org/10.1023/A:1010933404324} {\bibfield  {journal} {\bibinfo
  {journal} {Machine Learning}\ }\textbf {\bibinfo {volume} {45}},\ \bibinfo
  {pages} {5} (\bibinfo {year} {2001})}\BibitemShut {NoStop}%
\end{thebibliography}%

\clearpage

\setcounter{section}{0}%
\setcounter{equation}{0}%
\setcounter{figure}{0}%
\setcounter{table}{0}%
\renewcommand{\thesection}{S\arabic{section}}%
\renewcommand{\theequation}{S\arabic{equation}}%
\renewcommand{\thefigure}{S\arabic{figure}}%
\renewcommand{\thetable}{S\arabic{table}}%

\onecolumngrid
\begin{center}
  \phantomsection\label{sec:supplemental}%
  \pdfbookmark[0]{Supplemental Material}{supplemental}%
  {\large\bfseries Supplemental Material}
\end{center}
\vspace{1ex}
\twocolumngrid

\section{Marginal likelihood and priors of the tensorial SBM}\label{app:marginal}

In this section we obtain the marginal likelihood of the tensorial SBM of
Eq.~\ref{eq:poisson}, and give the priors of its microcanonical formulation
(Sec.~\ref{sec:marginal}). We note first that the model of Eq.~\ref{eq:poisson}
is identical to the one obtained by sampling the number of hyperedges for every
\emph{ordered} tuple $(i_1,\dots,i_d)$ from a Poisson distribution with average
$\theta_{i_1}\cdots\theta_{i_d}\omega_{b^n_{i_1}\dots b^n_{i_d}}/d!$, and then
forgetting the order, because a multiset $c$ of order $d$ corresponds to
$d!\mu_c$ ordered tuples.

Collecting the terms in Eq.~\ref{eq:poisson}, the likelihood depends on the data
only through the degrees $\bm k^n$ and the type counts $e_\rho$ of
Eq.~\ref{eq:erho}. To see this, we use the multinomial theorem to sum the
expected multiplicities over all multisets of a given type,
\begin{equation}\label{eq:multinomial}
  \sum_c\mu_c\theta_c\delta_{\rho(c),\rho} = \mu_\rho\prod_r\Theta_r^{m_r(\rho)},
\end{equation}
where $\Theta_r=\sum_i\theta_i\delta_{b^n_i,r}$, and
$\mu_\rho=\prod_r1/m_r(\rho)!$ is the symmetry factor of the type. With this,
the likelihood becomes
\begin{multline}\label{eq:poisson-collected}
  P(\bl|\bb^n,\bm\theta,\bm\omega) = \\
  \prod_i\theta_i^{k^n_i}
  \prod_\rho\omega_\rho^{e_\rho}e^{-\mu_\rho\omega_\rho\prod_r\Theta_r^{m_r(\rho)}}
  \prod_c\frac{\mu_c^{\lambda_c}}{\lambda_c!}.
\end{multline}
Like in the case of graphs, the parameters are defined only up to a
multiplicative constant in each group, since $\theta_i\to\alpha_{b^n_i}\theta_i$
and $\omega_\rho\to\omega_\rho\prod_r\alpha_r^{-m_r(\rho)}$ leave the likelihood
unchanged. Following Ref.~\cite{peixoto_nonparametric_2017}, we choose the
parameterization
\begin{equation}\label{eq:theta-norm}
  \Theta_r = 1,
\end{equation}
so that $\mu_\rho\omega_\rho$ is the expected number of hyperedges of type
$\rho$, and $\theta_i$ is the probability with which node $i$ is chosen to fill
a slot of a hyperedge reserved for group $b^n_i$.

In order to obtain a nonparametric model, we need to integrate out the
continuous parameters. We use a noninformative prior for the degree corrections,
uniform on the simplex of Eq.~\ref{eq:theta-norm},
\begin{equation}
  P(\bm\theta|\bb^n) = \prod_r(n_r-1)!\,\delta\left(\textstyle\sum_i\theta_i\delta_{b^n_i,r}-1\right),
\end{equation}
with $n_r$ being the number of nodes in group $r$. For the affinities we use an
exponential prior,
\begin{equation}
  P(\omega_\rho) = \frac{\mu_\rho}{\bar\omega_{|\rho|}}e^{-\mu_\rho\omega_\rho/\bar\omega_{|\rho|}},
\end{equation}
so that the expected number of hyperedges of every type of order $d$ is the same
value $\bar\omega_d$, which we take to be nonzero only for a finite set of
orders $d\le D$. Integrating Eq.~\ref{eq:poisson-collected} with these priors
involves only Dirichlet and Gamma integrals, and yields
\begin{multline}\label{eq:marginal}
  P(\bl|\bb^n) = \prod_{d\le D}\frac{\bar\omega_d^{E_d}}{(\bar\omega_d+1)^{E_d+\multiset{B_n}{d}}}
  \times\prod_r\frac{(n_r-1)!}{(e_r+n_r-1)!}\\
  \times\frac{\prod_ik^n_i!\prod_\rho e_\rho!\prod_c\mu_c^{\lambda_c}}{\prod_\rho\mu_\rho^{e_\rho}\prod_c\lambda_c!},
\end{multline}
where $E_d=\sum_\rho e_\rho\delta_{|\rho|,d}$ is the number of hyperedges of
order $d$, and $e_r=\sum_\rho m_r(\rho)e_\rho=\sum_ik^n_i\delta_{b^n_i,r}$ is
the number of stubs incident on group $r$. In detail, inserting
Eq.~\ref{eq:theta-norm} into Eq.~\ref{eq:poisson-collected}, the integral over
the degree corrections of group $r$ is a Dirichlet integral,
\begin{equation}
  (n_r-1)!\int\prod_{i\in r}\theta_i^{k^n_i}\,\delta\left(\textstyle\sum_{i\in r}\theta_i-1\right)\dd\bm\theta
  = \frac{(n_r-1)!\prod_{i\in r}k^n_i!}{(e_r+n_r-1)!},
\end{equation}
and the integral over each affinity is a Gamma integral,
\begin{multline}
  \int_0^\infty\omega^{e_\rho}e^{-\mu_\rho\omega}\frac{\mu_\rho}{\bar\omega_d}e^{-\mu_\rho\omega/\bar\omega_d}\,\dd\omega
  = \frac{e_\rho!}{\mu_\rho^{e_\rho}}\frac{\bar\omega_d^{e_\rho}}{(\bar\omega_d+1)^{e_\rho+1}},
\end{multline}
with $d=|\rho|$. Taking the product over all groups and all types, and noting
that there are $\multiset{B_n}{d}$ types of order $d$, yields
Eq.~\ref{eq:marginal}. Since
$(n_r-1)!/(e_r+n_r-1)!=\multiset{n_r}{e_r}^{-1}/e_r!$, we can rearrange this as
Eq.~\ref{eq:factorization}.

The identity of Eq.~\ref{eq:multinomial} follows by noting that every multiset
$c$ of type $\rho$ is the union of multisets $c_r$ of size $m_r(\rho)$ of nodes
of group $r$, with $\mu_c=\prod_r\mu_{c_r}$, and that
\begin{equation}
  \sum_{c_r}\mu_{c_r}\prod_{i\in c_r}\theta_i = \frac{\Theta_r^{m_r(\rho)}}{m_r(\rho)!},
\end{equation}
by the multinomial theorem.

For $d=2$, the quantities $\Omega(\bm e)$ and $\Xi(\bl)$ of the microcanonical
likelihood of Eq.~\ref{eq:micro} reduce to Eqs.~2 and~3 of
Ref.~\cite{peixoto_nonparametric_2017}, since in this case
$e_\rho!\mu_\rho^{-e_\rho}=e_{rr}!!$ for $\rho=\{r,r\}$, and
$\lambda_c!\mu_c^{-\lambda_c}=A_{ii}!!$ for self-loops. The remaining terms of
Eq.~\ref{eq:factorization} are
\begin{equation}\label{eq:k-uniform}
  P(\bm k^n|\bm e,\bb^n) = \prod_r\multiset{n_r}{e_r}^{-1},
\end{equation}
a uniform distribution of degree sequences in each group, and
\begin{equation}\label{eq:e-canonical}
  P(\bm e) = \prod_{d\le D}\frac{\bar\omega_d^{E_d}}{(\bar\omega_d+1)^{E_d+\multiset{B_n}{d}}}
  = \prod_{d\le D}P(\bm e^{(d)}|E_d)P(E_d),
\end{equation}
where
\begin{equation}\label{eq:e-uniform}
  P(\bm e^{(d)}|E_d) = \multiset{\multiset{B_n}{d}}{E_d}^{-1}
\end{equation}
is a uniform distribution over the histograms of $E_d$ hyperedges among the
$\multiset{B_n}{d}$ possible types of order $d$, and
\begin{equation}\label{eq:negbin}
  P(E_d) = \multiset{\multiset{B_n}{d}}{E_d}\frac{\bar\omega_d^{E_d}}{(\bar\omega_d+1)^{E_d+\multiset{B_n}{d}}}
\end{equation}
is a negative binomial distribution for the total number of hyperedges of order
$d$, with mean $\avg{E_d}=\bar\omega_d\multiset{B_n}{d}$.

With the microcanonical formulation, we replace the noninformative priors of
Eqs.~\ref{eq:k-uniform} and~\ref{eq:e-uniform} by deeper Bayesian hierarchies
(Sec.~\ref{sec:nested}). For the node partition and the degrees we use the same
priors as for graphs~\cite{peixoto_nonparametric_2017},
\begin{equation}\label{eq:partition-prior}
  P(\bb^n) = \frac{\prod_rn_r!}{N!}{N-1\choose B_n-1}^{-1}\frac{1}{N},
\end{equation}
and
\begin{equation}\label{eq:degree-prior}
  P(\bm k^n|\bm e,\bb^n) = \prod_r\frac{\prod_k\eta_k^r!}{n_r!}q(e_r,n_r)^{-1},
\end{equation}
where $\eta_k^r$ is the number of nodes of degree $k$ in group $r$, and $q(m,n)$
is the number of partitions of the integer $m$ into at most $n$ parts. With this
prior, the degree distribution of each group is described separately by the
counts $\eta_k^r$, and can have any form, which, when compared to the
noninformative prior, has been shown to yield a substantially better compression
for the broad degree distributions that are typically found in empirical
networks~\cite{peixoto_nonparametric_2017}.

At the top of the hierarchy of the nested prior of Eq.~\ref{eq:nested}, which
for a single level, $L=1$, reduces to Eq.~\ref{eq:e-uniform}, there is a single
group, and the type counts are simply the numbers $\{E_d\}$ of hyperedges of
each order. For these we use the same kind of prior as for the degrees,
\begin{equation}\label{eq:order-prior}
  P(\{E_d\}) = q(K, M)^{-1},
\end{equation}
which is uniform over all order distributions compatible with $M$ hyperedges and
$K$ stubs, and avoids the need to choose a maximum order $D$. We generate the
partitions at every level with Eq.~\ref{eq:partition-prior}, replacing $N\to
B^n_{l-1}$ and $B_n\to B^n_l$.

\section{Non-degree-corrected tensorial SBM}\label{app:ndc}

Without degree correction, all nodes of the same group are equivalent, which
corresponds to setting $\theta_i=1/n_{b^n_i}$ in Eq.~\ref{eq:poisson}, in
accordance with Eq.~\ref{eq:theta-norm}. The likelihood of
Eq.~\ref{eq:poisson-collected} then becomes
\begin{equation}
  P(\bl|\bb^n,\bm\omega) = \prod_rn_r^{-e_r}
  \prod_\rho\omega_\rho^{e_\rho}e^{-\mu_\rho\omega_\rho}
  \prod_c\frac{\mu_c^{\lambda_c}}{\lambda_c!},
\end{equation}
and integrating over the affinities with the same exponential prior yields
\begin{equation}\label{eq:ndc-factorization}
  P(\bl|\bb^n) = P(\bl|\bm e,\bb^n)P(\bm e),
\end{equation}
with $P(\bm e)$ given by Eq.~\ref{eq:e-canonical}, and the microcanonical
likelihood
\begin{equation}\label{eq:ndc-micro}
  P(\bl|\bm e,\bb^n) = \frac{\Xi'(\bl)}{\Omega'(\bm e)},
\end{equation}
where
\begin{align}
  \Omega'(\bm e) &= \frac{\prod_rn_r^{e_r}\prod_\rho\mu_\rho^{e_\rho}}{\prod_\rho e_\rho!},\label{eq:ndc-omega}\\
  \Xi'(\bl) &= \frac{\prod_c\mu_c^{\lambda_c}}{\prod_c\lambda_c!}.\label{eq:ndc-xi}
\end{align}
This model generates a hypergraph by assigning $e_\rho$ hyperedges to every type
$\rho$, each with $m_r(\rho)$ slots reserved for group $r$, and filling every
slot independently with one of the $n_r$ nodes of its group, chosen uniformly at
random. If the slots and the hyperedges of the same type are considered
distinguishable, there are $\prod_rn_r^{e_r}$ equiprobable outcomes. A hyperedge
of type $\rho$ is filled with the multiset $c$ in
$\mu_c/\mu_\rho=\prod_rm_r(\rho)!/\prod_im_i(c)!$ distinct ways, i.e.\ the
number of arrangements of the members of $c$ into the slots of each group. There
are, furthermore, $e_\rho!/\prod_c\lambda_c!$ ways to assign the multisets of
type $\rho$ to its distinguishable hyperedges, so that the probability of $\bl$
is $\prod_\rho
e_\rho!\prod_c(\mu_c/\mu_\rho)^{\lambda_c}/(\prod_c\lambda_c!\prod_rn_r^{e_r})$,
in agreement with Eq.~\ref{eq:ndc-micro}. For $d=2$ we recover the
microcanonical non-degree-corrected SBM of
Ref.~\cite{peixoto_nonparametric_2017}.

The degree-corrected model contains this one as a special case: we obtain
Eq.~\ref{eq:ndc-micro} by multiplying Eq.~\ref{eq:micro} with the multinomial
distribution of degrees $P(\bm k^n|\bm
e,\bb^n)=\prod_re_r!/(n_r^{e_r}\prod_{i\in r}k^n_i!)$, which results from
filling the slots uniformly, instead of the uniform prior of
Eq.~\ref{eq:k-uniform} (the degrees being determined by $\bl$). The full joint
distribution of the nested model is given by Eq.~\ref{eq:tensorial-joint}, with
$\Xi(\bl)P(\bm k^n|\bm e,\bb^n)/\Omega(\bm e)$ replaced by
$\Xi'(\bl)/\Omega'(\bm e)$, since no prior for the degrees is required.

The exact representation of Sec.~\ref{sec:exact} also holds in this case. The
microcanonical non-degree-corrected bipartite
SBM~\cite{peixoto_nonparametric_2017} is
\begin{equation}\label{eq:ndc-bip}
  P(\A|\bm e,\bb^n,\bb^f) = \frac{\prod_{rs}e_{rs}!}{\prod_rn_r^{e_r}\prod_sn_s^{e_s}\prod_{ij}A_{ij}!},
\end{equation}
where $n_s$ is the number of factor nodes in group $s$. With every factor node
in its own group we have $n_s=1$, and therefore
\begin{equation}
  \frac{\prod_c\lambda_c!}{M!}P(\bl|\bm e,\bb^n) = P(\A|\bm e',\bb^n)P(\bm e'|\bm e),
\end{equation}
with $P(\bm e'|\bm e)$ given by Eq.~\ref{eq:type-assignment}, exactly as in
Eq.~\ref{eq:exact}.

\section{Description length as a criterion for model selection}\label{app:mdl}

In the two-part code of Eq.~\ref{eq:two-part}, the term that corresponds to the
parameters is given by the product of the priors of
Eq.~\ref{eq:tensorial-joint},
\begin{multline}
  P(\bm k^n,\{\bm e^l\},\{\bb^n_l\}) = P(\bm k^n|\bm e,\bb^n)P(\bb^n)\\
  \times\prod_{l=0}^{L-1}P(\bm e^l|\bm e^{l+1},\bb^n_{l+1})P(\bb^n_{l+1})\times P(\{E_d\}),
\end{multline}
i.e.\ of the priors for the degrees, for the partition of the nodes, for the
type counts and the partition at every level of the hierarchy, and for the
number of hyperedges of each order, whereas the term that corresponds to the
data given the parameters is given by the likelihood of Eq.~\ref{eq:micro}.

As a criterion for model selection, the description length comes with formal
guarantees, which have been established for independent samples and a countable
set of candidate models. In this setting, the selection of the model with the
shortest description is statistically consistent, in the sense that if the data
are generated by one of the candidates, it is eventually identified as the
amount of data increases, and otherwise the selected model approaches the true
distribution at a rate that is bounded by the best compromise, among the
candidates, between the complexity of a model per observation and its divergence
from the true distribution~\cite{barron_minimum_1991,grunwald_minimum_2007}.
Furthermore, the corresponding code is universal, in the sense that its length
exceeds the one obtained with any single model of the class by an amount that
grows more slowly than the amount of
data~\citemix{barron_minimum_1998}{barron_minimum_1998,grunwald_minimum_2007}.
More generally, a substantially shorter description cannot be obtained by
chance, since the probability that data generated by one model are compressed by
another with at least $k$ fewer bits than the true model itself requires is at
most $2^{-k}$~\cite{grunwald_minimum_2007}. This criterion is also equivalent to
Bayesian model selection. The posterior distribution of the hierarchical
partition is
\begin{equation}\label{eq:posterior}
  P(\{\bb^n_l\}|\bl) = \frac{P(\bl,\{\bb^n_l\})}{P(\bl)}
  = \frac{2^{-\Sigma_T}}{P(\bl)},
\end{equation}
where the evidence $P(\bl)=\sum_{\{\bb^n_l\}}P(\bl,\{\bb^n_l\})$ does not depend
on the partition, so that the partition with the shortest description is the
most likely one a posteriori. The same reasoning applies to the comparison of
different models, for which the posterior odds ratio of Eq.~\ref{eq:odds}, when
both models are equally likely a priori, is the Bayes
factor~\citesm{kass_bayes_1995} between the two hypotheses, each of which
consists of a model class together with its
partition~\cite{peixoto_bayesian_2019}.

\section{Exact representation in the Poisson formulation}\label{app:poisson-exact}

The exact representation of Sec.~\ref{sec:exact} was obtained for the
microcanonical models, but it holds in the same manner for the Poisson
formulations of Eqs.~\ref{eq:poisson} and~\ref{eq:bip-poisson}, with continuous
parameters. To see this, we first note that the tensorial SBM of
Eq.~\ref{eq:poisson} generates a hypergraph in two stages. With the
parameterization of Eq.~\ref{eq:theta-norm}, we can use Eq.~\ref{eq:multinomial}
to write its likelihood as
\begin{equation}\label{eq:poisson-two-stage}
  P(\bl|\bb^n,\bm\theta,\bm\omega) = P(\bl|\bm e,\bb^n,\bm\theta)P(\bm e|\bm\omega),
\end{equation}
with
\begin{align}
  P(\bm e|\bm\omega) &= \prod_\rho\frac{(\mu_\rho\omega_\rho)^{e_\rho}e^{-\mu_\rho\omega_\rho}}{e_\rho!},\label{eq:poisson-types}\\
  P(\bl|\bm e,\bb^n,\bm\theta) &= \frac{\prod_\rho e_\rho!}{\prod_c\lambda_c!}\prod_c\left(\frac{\mu_c\theta_c}{\mu_{\rho(c)}}\right)^{\lambda_c},\label{eq:poisson-fill}
\end{align}
i.e.\ the number of hyperedges of each type $\rho$ is sampled independently from
a Poisson distribution with average $\mu_\rho\omega_\rho$, and each of them is
then independently filled with the multiset of nodes $c$ of that type with
probability $\mu_c\theta_c/\mu_\rho$, which amounts to filling every slot
reserved for group $r$ with a node $i$ of that group, chosen with probability
$\theta_i$.

We now consider the bipartite SBM of Eq.~\ref{eq:bip-poisson} where every factor
node is placed in its own group, $b^f_j=j$. In this case the degree correction
of the factor nodes is redundant, and we can set $\phi_j=1$, so that the
affinities $\omega_{rj}$ form a $B_n\times M$ matrix, with one column for each
factor node. Since the multiset of neighbors of factor node $j$ is $c_j$, with
$A_{ij}=m_i(c_j)$, the likelihood is
\begin{align}
  P(\A|\bb^n,\bm\theta,\bm\omega) &= \prod_{ij}\frac{(\theta_i\omega_{b^n_ij})^{A_{ij}}e^{-\theta_i\omega_{b^n_ij}}}{A_{ij}!}\nonumber\\
  &= \prod_j\mu_{c_j}\theta_{c_j}\prod_r\omega_{rj}^{e'_{rj}}e^{-\omega_{rj}},
\end{align}
where we used Eq.~\ref{eq:theta-norm}, and $e'_{rj}=m_r(\rho(c_j))$ is the
composition of hyperedge $j$, as in Sec.~\ref{sec:exact}. This can be written in
the same manner as Eq.~\ref{eq:poisson-two-stage},
\begin{equation}
  P(\A|\bb^n,\bm\theta,\bm\omega) = P(\A|\bm e',\bb^n,\bm\theta)P(\bm e'|\bm\omega),
\end{equation}
with
\begin{align}
  P(\bm e'|\bm\omega) &= \prod_{rj}\frac{\omega_{rj}^{e'_{rj}}e^{-\omega_{rj}}}{e'_{rj}!},\label{eq:poisson-comp}\\
  P(\A|\bm e',\bb^n,\bm\theta) &= \prod_j\frac{\mu_{c_j}\theta_{c_j}}{\mu_{\rho(c_j)}},
\end{align}
i.e.\ the composition of every factor node is sampled from independent Poisson
distributions with averages $\omega_{rj}$, and its slots are then filled in
exactly the same way as in the tensorial SBM. Comparing with
Eq.~\ref{eq:poisson-fill}, and using Eq.~\ref{eq:labels}, we obtain
\begin{equation}\label{eq:exact-poisson}
  \frac{\prod_c\lambda_c!}{M!}P(\bl|\bm e,\bb^n,\bm\theta) = P(\A|\bm e',\bb^n,\bm\theta)P(\bm e'|\bm e),
\end{equation}
with $P(\bm e'|\bm e)$ given by Eq.~\ref{eq:type-assignment}, which is the same
identity as Eq.~\ref{eq:exact}, with the propensities $\bm\theta$ in the place
of the degrees $\bm k^n$. Therefore, also in the Poisson formulation, both
models generate a hypergraph in the same manner once the compositions of the
hyperedges are given, and they differ only in how these compositions are
generated. In the tensorial SBM they are obtained from the type counts, $P(\bm
e'|\bm e)P(\bm e|\bm\omega)$, with one parameter $\omega_\rho$ for each type
according to Eq.~\ref{eq:poisson-types}, whereas in the bipartite SBM with
singleton factor groups they are generated directly, with one parameter
$\omega_{rj}$ for each entry of the composition matrix according to
Eq.~\ref{eq:poisson-comp}. The latter amounts to $B_nM$ parameters for the same
number of observations, and is therefore meaningful only when these are
integrated out, as done in the main text, or when the factor nodes are
clustered, in which case we obtain the low-rank decomposition of
Sec.~\ref{sec:lowrank}. The identity of Eq.~\ref{eq:exact-poisson} holds for any
choice of propensities, including $\theta_i=1/n_{b^n_i}$, which corresponds to
the models without degree correction of App.~\ref{app:ndc}.

\section{Bipartite SBM with clustered factor nodes}\label{app:lowrank}

As stated in Sec.~\ref{sec:exact}, an arbitrary bipartite SBM is not a tensorial
SBM. According to Eq.~\ref{eq:exact}, a tensorial SBM is a bipartite SBM with
singleton factor groups where the type counts $\bm e$ are fixed, and where all
assignments of the corresponding compositions to the factor nodes are equally
likely. If, on the other hand, two or more factor nodes belong to the same group
$s$, the bipartite SBM fixes only the numbers of edges $e_{rs}$ between this
group and the node groups, which are matched at random with the stubs of the
factor nodes, so that their individual compositions, and with them the type
counts, become random variables, with the distribution that we give in
Eq.~\ref{eq:hypergeometric}. For example, a factor group with two factor nodes
of degree two, and with two edges to each of two node groups $r$ and $t$,
generates either the compositions $\{r,r\}$ and $\{t,t\}$, with probability
$1/3$, or the composition $\{r,t\}$ twice, with probability $2/3$, whereas the
tensorial SBM generates a single set of type counts with probability one, for
any choice of its parameters. The same is true of the Poisson formulations,
since in Eq.~\ref{eq:poisson} the type counts are independent Poisson variables,
so that the number of hyperedges fluctuates, whereas Eq.~\ref{eq:bip-poisson}
generates the edges of a given number $M$ of factor nodes, each with its own
group and degree correction. Therefore, there is in general no tensorial SBM
that reproduces the ensemble of a bipartite SBM, and the inclusion between the
two models is strict, i.e.\ every tensorial SBM is a bipartite SBM with a
particular partition of the factor nodes, but not the opposite.

The relation of Eq.~\ref{eq:lowrank} between the bipartite SBM with clustered
factor nodes and a restricted tensorial SBM is obtained with the Poisson
formulation. We consider a factor node $j$ in group $s$ with degree correction
$\phi_j=\phi$. According to Eq.~\ref{eq:bip-poisson}, the probability that its
neighborhood is precisely the multiset $c$ is
\begin{align}
  \prod_i\frac{(\theta_i\phi\omega_{b^n_is})^{m_i(c)}e^{-\theta_i\phi\omega_{b^n_is}}}{m_i(c)!}
  = \mu_c\theta_c\,\phi^{|c|}e^{-\phi W_s}\prod_r\omega_{rs}^{m_r(\rho(c))},
\end{align}
where $W_s=\sum_r\omega_{rs}$, and we used Eq.~\ref{eq:theta-norm}. In order to
obtain a model for hypergraphs, where the number of hyperedges is not fixed
beforehand,\footnote{The fact that models of the bipartite network assume a
fixed number of hyperedges has been raised as a limitation of
them~\citesm{turnbull_latent_2024,matias_statistical_2026}, which does not apply
to the construction that follows. We mention in passing that microcanonical
models of graphs also take the number of edges to be fixed, which is not
considered a limitation, since canonical and microcanonical models are in fact
fully equivalent when their parameters are
marginalized~\cite{peixoto_nonparametric_2017}, as demonstrated previously in
Sec.~\ref{sec:marginal}.} we also need to specify how many factor nodes there
are in each group, and what their degree corrections are. We assume that the
factor nodes of group $s$ are generated by a Poisson process over their degree
corrections, i.e.\ the number of factor nodes of group $s$ with a degree
correction in the interval $[\phi,\phi+\dd\phi]$ is independently Poisson
distributed with average $\nu_s(\phi)\,\dd\phi$, where the intensity
$\nu_s(\phi)\ge 0$ is a free function that is part of the specification of the
model. Since each of these factor nodes has the neighborhood $c$ independently
with the probability above, the number of factor nodes with neighborhood $c$ is
a sum of independent Poisson variables, one for each group $s$ and each interval
of the degree correction, and since the sum of independent Poisson variables is
also distributed according to a Poisson, it is independently Poisson distributed
with average $\mu_c\theta_c\omega_{\rho(c)}$, with $\omega_\rho$ given by
Eq.~\ref{eq:lowrank}. In the canonical polyadic decomposition of
Eq.~\ref{eq:cpd}, a rank-one tensor is the outer product $\bm
u_1\otimes\dots\otimes\bm u_d$ of $d$ vectors, with entries $(\bm
u_1\otimes\dots\otimes\bm u_d)_{r_1\dots r_d}=u_{1r_1}\cdots u_{dr_d}$.

The set of tensors of the form of Eq.~\ref{eq:lowrank} is a strict subset of all
nonnegative symmetric tensors. For example, for $B_n=2$ and $d=3$, a mixture of
multinomials assigns probabilities $(q_3,q_2,q_1,q_0)$ to the types $\{1,1,1\}$,
$\{1,1,2\}$, $\{1,2,2\}$ and $\{2,2,2\}$ that must obey $q_2^2\le3q_1q_3$ and
$q_1^2\le3q_0q_2$, as follows from the Cauchy--Schwarz inequality,\footnote{If
the component $s$ of the mixture has weight $\pi_s$ and places a member in the
first group with probability $p_s$, then $q_m={3\choose
m}\sum_s\pi_sp_s^m(1-p_s)^{3-m}$, and the Cauchy--Schwarz inequality, i.e.\
$(\sum_su_sv_s)^2\le\sum_su_s^2\sum_sv_s^2$ for any two real vectors $\bm u$ and
$\bm v$, applied to $u_s=\sqrt{\pi_s}p_s^{3/2}$ and
$v_s=\sqrt{\pi_s}p_s^{1/2}(1-p_s)$, gives $(q_2/3)^2\le q_3q_1/3$. The second
inequality follows by exchanging the two groups.} and therefore cannot represent
a structure where every hyperedge has members of both groups, i.e.\ where only
hyperedges of types $\{1,1,2\}$ and $\{1,2,2\}$ exist.

The bipartite formulation is also much easier to generalize. Consider, for
example, \emph{directed} hyperedges, where the members of each hyperedge are
divided into sources and targets, such as reactants and products in a chemical
reaction, or senders and recipients of an email. In the bipartite representation
this amounts simply to a directed factor graph, with edges pointing from the
sources to the factor node and from the factor node to the targets, which can be
modeled with the directed version of the SBM without any further
change~\cite{peixoto_nonparametric_2017}. In the tensorial formulation, on the
other hand, the type of a hyperedge becomes a \emph{pair} of multisets of
groups, so that the number of possible types of a hyperedge with $d_+$ sources
and $d_-$ targets becomes $\multiset{B_n}{d_+}\multiset{B_n}{d_-}$. A separate
affinity tensor is then needed for every combination of $d_+$ and $d_-$, which
exacerbates the overparameterization discussed in Sec.~\ref{sec:comparison}. The
same is true for other generalizations, such as members with different roles
inside the hyperedges, or edge covariates, which are straightforwardly
incorporated as edge labels or weights of the factor graph, but multiply the
number of parameters of the tensorial model.

\section{Other tensorial SBMs}\label{app:related}

The tensorial SBM considered in the main text places no restriction on the
affinity tensor, and is therefore the most general tensorial SBM with discrete
group memberships. The closest formulation in the literature is the
degree-corrected microcanonical model of Kritschgau
\etal.~\cite{kritschgau_community_2024}, whose likelihood is the inverse of
$\Omega(\bm e)$ of Eq.~\ref{eq:omega}, and is therefore a distribution over
configurations, i.e.\ matchings of stubs, and not over hypergraphs. Its
description length furthermore omits the prior for the degrees---an omission
that, unlike the first, depends on the partition, and hence renders the
description incomplete in a manner that can affect the results significantly. A
similarly unrestricted formulation is the hypergraph SBM of Brusa and
Matias~\cite{brusa_model-based_2024}, a Bernoulli model for simple hypergraphs
(without repeated members)\footnote{Of the $593$ empirical networks of
Sec.~\ref{sec:empirical}, in their standard orientation, only $11$ are simple
hypergraphs, i.e.\ have neither hyperedges with repeated members, which occur in
$324$ of them, nor repeated hyperedges, which occur in $573$. The removal of the
duplicated vertices described in App.~\ref{app:dedup} eliminates only the
repeated hyperedges of order two or larger, and leaves $23$ of the networks as
simple hypergraphs afterwards. If the repeated hyperedges of order one are
disregarded, this number increases to $269$, which is still a minority.
Therefore, a description as a simple hypergraph (or as a more constrained
variant, such as a simplicial complex) requires discarding the multiplicities of
most networks.} and without degree correction, which has a full symmetric tensor
of $\multiset{B_n}{d}$ connection probabilities for every order $d$, and where
the number of groups is selected with the integrated classification likelihood,
a criterion that omits complete priors for the partition and for the model
parameters, where the latter are penalized only with an asymptotic formula. A
Bernoulli model with the singleton factor groups of Sec.~\ref{sec:exact}, where
every hyperedge has its own probability of containing a node of each group, has
been proposed by Vazquez~\citesm{vazquez_population_2008,vazquez_finding_2009}
for the clustering of hypergraphs. It was formulated without an affinity tensor,
as a model where only the nodes are clustered, although
Ref.~\citesm{vazquez_finding_2009} also considers a second model where both
sides of the bipartite network are clustered, with one probability for every
pair of groups, i.e.\ a Bernoulli bipartite SBM. Conversely, Ng and
Murphy~\citesm{ng_model-based_2022} have used a mixture of the kind of
Eq.~\ref{eq:mixture} to cluster the hyperedges alone, in a latent class model
where every node, instead of every group, has its own probability of belonging
to the hyperedges of each class. A full tensor is also the basis of the ``tensor
block models'' of the statistics literature~\citesm{wang_multiway_2019}, which
describe a data tensor of fixed order via a tensor of block means, with a
separate clustering for each of its modes, and with the number of clusters
selected by the Bayesian information criterion.\footnote{\label{fn:bic}The
Bayesian information criterion is not a reliable criterion for the SBM, since
its derivation assumes that the likelihood is asymptotically normal around its
maximum, which is not the case in the sparse regime, as Yan
\etal.~\cite{yan_model_2014} have shown for the degree-corrected SBM, where the
likelihood ratio does not follow the classical $\chi^2$ distribution. As these
authors point out, the same problem applies to the Akaike information criterion.
Furthermore, the same authors have noted that leave-$k$-out cross-validation
does not converge on the true model even for independent data, which renders
cross-validation inconsistent for these
models~\cite{yan_model_2014,valles-catala_consistencies_2018}.} These models
contain the uniform tensorial SBM without degree correction as the special case
of a symmetric tensor with the same partition for all of its modes, and for two
modes they amount to the co-clustering of a matrix, i.e.\ to a bipartite SBM,
likewise without degree correction.

Most other formulations avoid the combinatorial number of parameters of the full
tensor by restricting its form beforehand. Chodrow
\etal.~\cite{chodrow_generative_2021-1} define the degree-corrected Poisson
model of Eq.~\ref{eq:poisson} with a general affinity function, but restrict it
for the inference to the case where the affinity of a hyperedge depends on its
type only through its partition vector, i.e.\ the sorted list of the
multiplicities $m_r(\rho)$, regardless of which groups are involved. The number
of affinity parameters for hyperedges of order $d$ is then at most the number of
integer partitions of $d$. It is reduced to only two parameters in the
``all-or-nothing'' variant, which distinguishes only between hyperedges with all
members in the same group and all others, and which leads approximately to a
hypergraph modularity that is optimized with a Louvain-type
algorithm~\citesm{blondel_fast_2008}. The same authors have remarked that
bipartite generative models, although appropriate for many data sets, assume
that the members of a hyperedge are independent when conditioned on the model
parameters, which they consider to be violated by ``all-or-nothing''
interactions. However, this independence holds only when conditioned on the
factor group, so that the members become indeed correlated once it is
marginalized, and in fact the ``all-or-nothing'' affinity is itself exactly of
the form of Eq.~\ref{eq:cpd} when it is assortative, with one factor group
connected only to each node group, and one further factor group connected
equally to all of them.\footnote{For the hyperedges of order $d$, the
``all-or-nothing'' affinity is $\omega_\rho=\omega_{\mathrm{in}}$ if all members
of the type $\rho$ belong to the same group, and
$\omega_\rho=\omega_{\mathrm{out}}$ otherwise, i.e.
  \begin{equation*}
    \omega_\rho = \omega_{\mathrm{out}} +
    (\omega_{\mathrm{in}}-\omega_{\mathrm{out}})\sum_{t=1}^{B_n}\delta_{m_t(\rho),d}.
  \end{equation*}
  This is Eq.~\ref{eq:lowrank} with $B_f=B_n+1$ factor groups, namely one group
  $s_t$ for every node group $t$, with $\omega_{rs_t}=\delta_{rt}$ and
  $\kappa_{s_t}(d)=\omega_{\mathrm{in}}-\omega_{\mathrm{out}}$, for which
  \begin{equation*}
    \prod_r\omega_{rs_t}^{m_r(\rho)}=\delta_{m_t(\rho),d},
  \end{equation*}
  and one further group $s_0$ with $\omega_{rs_0}=1$ for all $r$ and
  $\kappa_{s_0}(d)=\omega_{\mathrm{out}}$, for which the same product is equal
  to one for every type. Since the weights $\kappa_s(d)$ cannot be negative,
  this requires $\omega_{\mathrm{in}}\ge\omega_{\mathrm{out}}$. According to
  Eq.~\ref{eq:mixture}, a hyperedge then either takes all of its members from
  the same group, or takes each of them from a group that is chosen
  independently and uniformly at random, and although the members are
  independent in both cases, they are correlated when it is not known which of
  the two is the case.} Affinities that depend only on the partition vector have
  also been used to derive the optimal rate of misclassification for uniform
  hypergraphs~\cite{chien_community_2018}, whereas sharp thresholds of exact
  recovery have been obtained for general affinity tensors, both for
  uniform~\citesm{zhang_exact_2023} and for
  nonuniform~\citesm{dumitriu_optimal_2026} hypergraphs. For the
  ``all-or-nothing'' affinity, thresholds have also been derived for testing the
  existence of communities~\citesm{yuan_testing_2022} and, heuristically, for
  their detection in hypergraphs of mixed order~\citesm{li_higher-order_2026}.
  The large number of parameters of the full tensor has also been noted in the
  context of spectral clustering~\citesm{chodrow_nonbacktracking_2023}.

To deal with the same problem of overparameterization, Contisciani
\etal.~\cite{contisciani_inference_2022} consider instead mixed memberships
$u_{ik}\ge 0$ and a Poisson model with mean
\begin{equation}
  \avg{\lambda_c}=\sum_kw_{|c|k}\prod_{i\in c}u_{ik}
\end{equation}
for every hyperedge $c$, which amounts to a diagonal affinity tensor with
$D\times B_n$ parameters, and can only express assortative structures. Seen as a
tensor over the nodes, this mean is a nonnegative sum of $B_n$ rank-one terms,
one for each community, and is therefore of low rank in the same manner as
Eq.~\ref{eq:cpd}, although the model is not a bipartite SBM, since the nodes are
not divided into groups. Ruggeri \etal.~\cite{ruggeri_community_2023} use
instead a mean that is a sum over the pairs of members,
\begin{equation}
  \avg{\lambda_c}=\frac{1}{Z_{|c|}}\sum_{i<j\in c}\bm u_i^\top\bm w\,\bm u_j,
\end{equation}
where $\bm u_i$ is the vector of memberships of node $i$, $\bm w$ is a single
$B_n\times B_n$ affinity matrix shared by all orders, and $Z_d$ is a
normalization that depends only on the order. Further variants incorporate node
attributes~\citesm{badalyan_structure_2024}, or combine higher- and lower-order
mechanisms of hyperedge formation~\cite{sales-pardo_hyperedge_2023}. The latter
is a Bernoulli model with mixed memberships that are shared by the hyperedges of
all orders, and it does not restrict the form of the mixing, since it has a full
tensor of connection probabilities for every order. However, it has no degree
correction, the number of groups is selected by cross-validation, a criterion
that is in general inconsistent in this
setting~\cite{yan_model_2014,valles-catala_consistencies_2018} (see
footnote~\ref{fn:bic}), with the parameters being obtained by
expectation-maximization with noninformative priors, and, as its authors point
out, the growth of the number of entries of the tensor with the order limits its
use to hyperedges of small order, which is related to the combinatorial growth
we consider in this work.

From the point of view of Sec.~\ref{sec:lowrank}, the restricted models above,
i.e.\ all except those of
Refs.~\citemix{vazquez_population_2008,vazquez_finding_2009,ng_model-based_2022,wang_multiway_2019}{kritschgau_community_2024,brusa_model-based_2024,vazquez_population_2008,vazquez_finding_2009,ng_model-based_2022,wang_multiway_2019,sales-pardo_hyperedge_2023},
are low-dimensional parameterizations of the affinity tensor, which mitigate to
some degree the overparameterization of the full tensorial SBM that we analyze
below. However, they achieve this by imposing a particular form of mixing a
priori---symmetry under relabeling of the groups, assortativity, or the
reduction of each hyperedge to the sum of its pairwise interactions---instead of
inferring it from data. We recall that the nested tensorial SBM that we consider
in the main text assumes no such constraints, and instead infers them from the
data. The bipartite SBM, in turn, achieves parsimony with a nonnegative mixture
of rank-one tensors, Eq.~\ref{eq:lowrank}, whose number $B_f$ is itself
inferred, and without restricting the mixing pattern between the groups.

Furthermore, the models above differ in how the number of groups is determined,
which is an important problem in this context, since this number controls the
number of parameters of the model, and therefore whether it underfits or
overfits the data. Apart from
Refs.~\cite{kritschgau_community_2024,brusa_model-based_2024}, they either take
the number of groups as an input, or determine it by other means. As already
mentioned, cross-validation~\cite{sales-pardo_hyperedge_2023} is in general
inconsistent in this
setting~\cite{yan_model_2014,valles-catala_consistencies_2018}, and so are the
Akaike~\citesm{vazquez_population_2008} and the
Bayesian~\citesm{wang_multiway_2019} information criteria (see
footnote~\ref{fn:bic}), and the remaining approaches are a variational Bayesian
procedure that empties the superfluous groups~\citesm{vazquez_finding_2009} and
a greedy heuristic~\cite{chodrow_generative_2021-1}. In contrast, the MDL
criterion that we use comes with the guarantees of consistency discussed in
Sec.~\ref{sec:dl}, and unlike the approaches above, it yields a description
length that can be compared with alternative models.\footnote{As already
mentioned, Ref.~\cite{kritschgau_community_2024} computes only an incomplete
description length, which is suitable neither for appropriately selecting the
number of groups nor for comparing model variants, and
Ref.~\cite{brusa_model-based_2024} likewise omits complete priors for the
partition and for the model parameters, with the same consequences.}

If the data happen to contain one of these specific mixing patterns, a
nonparametric version of the corresponding restricted model could yield a
shorter description than both the full tensorial and the bipartite SBMs, since
it does not need to describe the mixing patterns that it excludes. Importantly,
we could also incorporate the same restrictions in the bipartite SBM, e.g.\ as
constraints on the edge counts between the node and factor groups.

Crucially, as we already mentioned, the nested tensorial SBM does not need to be
told about such patterns, since its hierarchy of type counts can learn them from
the data and use them to compress it, much like the nested SBM learns
assortative, disassortative or bipartite mixing in networks without any of them
being specified a
priori~\cite{peixoto_hierarchical_2014,peixoto_nonparametric_2017}. As we will
see in App.~\ref{app:resolution}, for an assortative structure this makes the
description of the type counts proportional to the number of groups, instead of
the number of possible types, which essentially obviates the need for a model
that is designed specifically for this pattern. We therefore expect the gains of
using a model restricted to a particular mixing pattern to be marginal, even
when that pattern is present in the data, as has largely been verified for
graphs with a large corpus of empirical networks~\citesm{peixoto_implicit_2023}.

\section{Maximum number of detectable groups}\label{app:resolution}

In this section we determine how many groups each of the two models can identify
in the first place (Sec.~\ref{sec:resolution}), when the planted structure is as
clear as possible. This is important to characterize the consequences of
overparameterization, and how hierarchical Bayesian models can mitigate them, as
is the case of the nested SBM. For the SBM of graphs with a noninformative prior
for the edge counts, this number is at most $B_n^{\text{max}}=O(\sqrt{N})$ for a
sparse network of $N$ nodes, however well separated the groups
are~\cite{peixoto_parsimonious_2013}, a ``resolution limit'' that the nested SBM
increases to $B_n^{\text{max}}=O(N/\ln
N)$~\cite{peixoto_hierarchical_2014,peixoto_nonparametric_2017}. Here we obtain
the corresponding limits for the tensorial and the bipartite SBMs, following the
analysis of Ref.~\cite{peixoto_nonparametric_2017}.

\subsection{Uniform priors}\label{sec:resolution-uniform}

We consider a planted partition of the $N$ nodes into $B_n$ groups of equal
size, and $M$ hyperedges of a single order $d$, with $M/B_n$ of them inside each
group, i.e.\ all members of a hyperedge belong to the same group, and are
otherwise chosen at random, so that the average degree is $\avg{k}=K/N$, with
$K=dM$. Since the nodes of the same group are statistically equivalent in this
structure, we consider in this section the non-degree-corrected versions of both
models (App.~\ref{app:ndc}), where no prior for the degrees is
needed.\footnote{Including the degree correction changes none of the
leading-order results obtained below, since the description of the degrees
contributes only with terms of lower order, which make the expressions longer.}
This is the most favorable situation for the tensorial SBM, since only $B_n$ of
the $\multiset{B_n}{d}$ types occur, each of them $M/B_n$ times (we consider
more diverse compositions in Sec.~\ref{sec:comparison}). For the bipartite SBM,
the factor nodes are divided into $B_n$ groups as well, one for each group of
nodes. We compare the planted partition with the alternatives where the planted
groups are merged into $q\le B_n$ larger groups of equal size (together with the
corresponding factor groups, for the bipartite SBM). A merged partition has the
same form as the planted one, with $B_n$ replaced by $q$, so that the
description length becomes a function $\Sigma(q)$ of a single variable. If its
minimum lies at a value $q<B_n$, the planted partition is not the one that is
inferred, which is sufficient to establish the limit
$B_n^{\text{max}}=\argmin_q\Sigma(q)$, although other partitions could yield an
even shorter description~\cite{peixoto_nonparametric_2017}.

We begin with the terms that do not depend on the prior for the type counts. For
the partition into $q$ groups, the only types that occur are those with all $d$
members in the same group, with $e_\rho=M/q$ and $\mu_\rho=1/d!$, and every
group has $n_r=N/q$ nodes and $e_r=K/q$ slots, so that Eq.~\ref{eq:ndc-omega}
becomes $\Omega'(\bm e)=(N/q)^K/[(M/q)!^q\,d!^M]$. We include the partition
prior of Eq.~\ref{eq:partition-prior}, and using Stirling's approximation for
$N\gg q$ and $M\gg q$, we obtain
\begin{equation}\label{eq:res-fit}
  -\log_2\left[P(\bl|\bm e,\bb^n)P(\bb^n)\right] \approx
  -(K-M-N)\log_2q,
\end{equation}
up to terms that do not depend on $q$ or are of lower order. This expression has
a simple interpretation: with $q$ groups, each of the $K$ slots of the
hyperedges is filled only with one of the $N/q$ nodes of its own group, instead
of any of the $N$ nodes, which saves $\log_2q$ bits per slot, whereas we need
$\log_2q$ bits to describe the group of each of the $N$ nodes and the type of
each of the $M$ hyperedges. A division into groups can therefore reduce the
description length only if $K>M+N$, i.e.\ $\avg{k}(1-1/d)>1$, which we assume in
the following. For the bipartite SBM we obtain the same expression, since the
likelihood of Eq.~\ref{eq:ndc-bip} saves $K\log_2q$ bits, and the partitions of
the nodes and of the factor nodes require $N\log_2q$ and $M\log_2q$ bits,
respectively, in agreement with the exact representation of
Sec.~\ref{sec:exact}. Therefore, the two models differ only in the priors for
the type counts and for the edge counts.

With the noninformative priors, Eq.~\ref{eq:e-uniform} for the tensorial SBM and
its analogue for the $q\times q$ matrix of edge counts of the bipartite SBM, we
have
\begin{align}
  \Sigma_T(q) &\approx -(K-M-N)\log_2q + \log_2\multiset{T_d(q)}{M},\label{eq:res-flat-t}\\
  \Sigma_B(q) &\approx -(K-M-N)\log_2q + \log_2\multiset{q^2}{K},\label{eq:res-flat-b}
\end{align}
where $T_d(q)=\multiset{q}{d}$ is the number of types. The last terms grow with
$q$ whether or not the additional types and pairs of groups are occupied, and
eventually exceed the first one, which increases only logarithmically. Setting
the derivative of Eq.~\ref{eq:res-flat-t} to zero, with
$\partial\ln\multiset{T}{M}/\partial T\approx\ln(1+M/T)$, yields the condition
\begin{equation}\label{eq:res-stationary}
  K-M-N = q\,T_d'(q)\ln\left[1+\frac{M}{T_d(q)}\right]
\end{equation}
for the minimum $q=B_n^{\text{max}}$. If the order is small compared with the
number of groups, we have $T_d(q)\approx q^d/d!$ and $qT_d'(q)=d\,T_d(q)$, and
therefore
\begin{equation}\label{eq:bmax-flat-t}
  B_n^{\text{max}} = (d!\,xM)^{1/d},
\end{equation}
where $x$ is the solution of
\begin{equation}\label{eq:res-x}
  x\ln\left(1+\frac{1}{x}\right) = 1-\frac{1}{d}-\frac{1}{\avg{k}}.
\end{equation}
In other words, the planted groups can be resolved only as long as the number of
possible types per hyperedge, $T_d(B_n)/M$, remains below a value $x$ that
depends only on the order and the average degree. The maximum number of groups
then scales as $B_n^{\text{max}}\propto N^{1/d}$, and for $d=2$ we recover
exactly the result of
Refs.~\cite{peixoto_parsimonious_2013,peixoto_nonparametric_2017} for graphs.
Crucially, this means that under this encoding it becomes rapidly impossible to
resolve the groups as the order of the hyperedges increases, even moderately.

Proceeding in the same way with Eq.~\ref{eq:res-flat-b}, we obtain for the
bipartite SBM
\begin{equation}\label{eq:bmax-flat-b}
  B_n^{\text{max}} = \sqrt{x'K},
\end{equation}
where $x'$ solves Eq.~\ref{eq:res-x} with half of its right-hand side. The
bipartite SBM is therefore limited to $B_n^{\text{max}}\propto\sqrt{N}$ groups
for every order, like the SBM of graphs, in agreement with the scaling obtained
in Ref.~\cite{yen_community_2020-1} for bipartite networks. For $d=2$ the
tensorial SBM resolves more groups, by a constant factor $\sqrt{x/x'}$, since it
does not need to cluster the edges. For $d\ge3$, however, the number of groups
that it can resolve is a fraction of that of the bipartite SBM that vanishes as
$N^{1/d-1/2}$.

Eq.~\ref{eq:bmax-flat-t} requires $B_n^{\text{max}}\gg d$, which is the case
only if $d\ll\ln M$. For hyperedges of larger order, the number of types exceeds
the number of hyperedges already for a number of groups comparable to the order.
In this case we have $\ln(1+M/T_d)\approx M/T_d$ and $qT_d'(q)/T_d(q)\approx
q\ln(1+d/q)$ in Eq.~\ref{eq:res-stationary}, which gives
\begin{equation}\label{eq:bmax-flat-large}
  B_n^{\text{max}} = xd,
\end{equation}
with the same $x$ of Eq.~\ref{eq:res-x}. Since this value does not depend on the
size of the network, for $d\gg\ln M$ the tensorial SBM with the noninformative
prior cannot resolve more than a number of groups proportional to the order of
the hyperedges, however large the network is.

\subsection{Nested priors}\label{sec:resolution-nested}

We move now to the nested priors, for which we consider, as in
Ref.~\cite{peixoto_nonparametric_2017}, a regular hierarchy where the number of
groups decreases by a factor $\sigma$ at each level, $B^n_l=q/\sigma^l$, so that
it has $\log_\sigma q$ levels. Each group of level $l$ then contains
$M\sigma^l/q$ hyperedges, all of the type with $d$ members in that group, which
is compatible with $\multiset{\sigma}{d}$ types of the level below, according to
Eq.~\ref{eq:Omega-rho}. Since the types that do not occur contribute nothing to
Eq.~\ref{eq:nested}, the prior for the type counts and the partitions of the
upper levels is
\begin{align}\label{eq:res-nested}
  P(\{\bm e^l\},\{\bb^n_l\}) &= \prod_{l=1}^{\log_\sigma q}\multiset{\multiset{\sigma}{d}}{M\sigma^l/q}^{-q/\sigma^l}\nonumber\\
  &\relphantom{=} \times\frac{\sigma!^{q/\sigma^l}}{(q/\sigma^{l-1})!}{q/\sigma^{l-1}-1\choose q/\sigma^l-1}^{-1}\frac{\sigma^{l-1}}{q},
\end{align}
where the second row is the partition prior of Eq.~\ref{eq:partition-prior} for
the groups of level $l-1$. For $M/q\gg\multiset{\sigma}{d}$, its leading terms
are
\begin{align}\label{eq:res-nested-asymptotic}
  -\log_2P(\{\bm e^l\},\{\bb^n_l\}) &\approx \frac{\sigma}{\sigma-1}\,q\log_2q\nonumber\\
  &\relphantom{=} + \frac{\multiset{\sigma}{d}-1}{\sigma-1}\,q\log_2\frac{M}{q},
\end{align}
plus terms of order $q$. The first term is the information needed to describe
the hierarchy itself, i.e.\ to which group of the level above each group
belongs, and the second is the cost of the type counts. In contrast to
Eq.~\ref{eq:res-flat-t}, the total number of types $T_d(q)$ no longer appears,
and both terms are proportional to the number of groups, up to logarithmic
factors. To the same order, we need to include the remaining terms of the
partition prior of the nodes, which were omitted from Eq.~\ref{eq:res-fit},
namely the number of group sizes, $\log_2{N-1\choose q-1}\approx q\log_2(N/q)$,
and the corrections to Stirling's approximation of the factorials of the group
sizes and of the type counts in Eq.~\ref{eq:ndc-omega}, i.e.\
$-(q/2)\log_2(N/q)$ and $-(q/2)\log_2(M/q)$, respectively. Adding these and
Eq.~\ref{eq:res-fit}, and minimizing with respect to $q$, we obtain, for $\ln
N\gg\multiset{\sigma}{d}$,
\begin{equation}\label{eq:bmax-nested-t}
  B_n^{\text{max}} \approx \frac{(\sigma-1)(K-M-N)}{\sigma\ln N + \left[\multiset{\sigma}{d}-\sigma-1\right]\ln\ln N}.
\end{equation}
The second term of the denominator is due to the type counts and to the
hierarchy of the node groups, and it appears as $\ln\ln N$ because at the limit
the numbers of nodes and of hyperedges per group, $N/B_n^{\text{max}}$ and
$M/B_n^{\text{max}}$, grow only as $\ln N$. To leading order, i.e.\ for
$\sigma\ln N\gg\multiset{\sigma}{d}\ln\ln N$, this amounts to
\begin{equation}\label{eq:bmax-nested-leading}
  B_n^{\text{max}} \approx \frac{\sigma-1}{\sigma}\left[\avg{k}\left(1-\frac{1}{d}\right)-1\right]\frac{N}{\ln N}.
\end{equation}
For the bipartite SBM with the prior of Eq.~\ref{eq:bip-nested}, the same
analysis yields half of this number of groups to leading order,\footnote{The
multiset coefficients of Eq.~\ref{eq:res-nested} are replaced by
$\multiset{\sigma^2}{K\sigma^l/q}$, and the partition prior appears twice, for
the nodes and for the factor nodes, the latter with $M$ in place of $N$, whereas
the correction to Stirling's approximation in the likelihood of
Eq.~\ref{eq:ndc-bip} is $-(q/2)\log_2(K/q)$. This yields
Eq.~\ref{eq:bmax-nested-t} with $\sigma$ replaced by $2\sigma$ in the first term
of the denominator, and with the coefficient of $\ln\ln N$ replaced by
$\sigma^2-3\sigma/2-3/2$.} since this model needs to describe a hierarchy of
factor groups as well.

Comparing Eq.~\ref{eq:bmax-nested-leading} with Eqs.~\ref{eq:bmax-flat-t}
and~\ref{eq:bmax-flat-large}, we see that the nested prior essentially removes
the resolution limit of the tensorial SBM. Instead of a number of groups that
grows only as $N^{1/d}$, or not at all, the model can resolve a number that is
almost proportional to the size of the network, as the nested SBM does for
graphs~\cite{peixoto_hierarchical_2014,peixoto_nonparametric_2017}, with groups
that need to contain only $O(\ln N)$ nodes. In particular, the order of the
hyperedges no longer determines how the limit scales with the size of the
network. It appears in Eq.~\ref{eq:bmax-nested-t} via the factor $1-1/d$ of
Eq.~\ref{eq:bmax-nested-leading}, which in fact increases with $d$, since a
larger hyperedge contains more evidence for the group it belongs to, and via the
number $\multiset{\sigma}{d}$ of types that are compatible with each type that
occurs. The latter grows only polynomially with the order, as
$d^{\sigma-1}/(\sigma-1)!$ (or $d+1$ for $\sigma=2$), and multiplies a term of
lower order. This happens because the nested prior never accounts for the
$\multiset{q}{d}$ possible types individually. A type is described only if the
type of the level above that contains it occurs, so that the overwhelming
majority of the types, which do not occur at any level, cost nothing, and the
description of the type counts in Eq.~\ref{eq:res-nested-asymptotic} is
proportional to the number of groups, and not to the number of types.

This is the property that we anticipated in App.~\ref{app:related}, since the
planted partition considered here is purely assortative, i.e.\ precisely the
kind of structure that the restricted tensorial SBMs encode a priori, by
allowing only the diagonal entries of the affinity tensor, or by distinguishing
only the hyperedges with all members in the same
group~\cite{chodrow_generative_2021-1,contisciani_inference_2022}. The nested
tensorial SBM obtains the same economy without being told that the structure is
assortative, since its hierarchy learns from the data which types are relevant.
The same argument holds for any other mixing pattern in which the types that
occur are few and are concentrated in few types of the upper levels, whether it
is assortative or not. The nested prior therefore essentially obviates the need
for SBMs that are designed for particular mixing patterns as a remedy for the
combinatorial number of parameters of the affinity tensor.

We emphasize, however, that these results hold only for the particular structure
that we have considered, and not in general. They hinge on the fact that this
structure is perfectly assortative, so that only a small number of types occur,
one for each group, each of them many times. They do not describe the situation
where the compositions of the hyperedges are diverse, where many more types
occur at every level of the hierarchy, and for which, as we show in
Sec.~\ref{sec:nested-role}, the description of the type counts requires a number
of bits that is proportional to the number of hyperedges, and that grows with
their order and with the number of groups among which the members of each
hyperedge are distributed, even with the nested prior.

\section{Asymptotic description lengths}\label{app:asymptotics}

Here we derive the expressions of Sec.~\ref{sec:comparison} for the description
lengths $\Sigma_T(\bm e')$ and $\Sigma_B(\bm e')$ of Eqs.~\ref{eq:sigma-t}
and~\ref{eq:sigma-b}, when the compositions are sampled from the mixture of
Eq.~\ref{eq:mixture}. We use Stirling's approximation for every factorial and
binomial coefficient involving a diverging count, and we consider hyperedges of
a single order $d$ (for mixed orders, both codes contain the same entropy
$MH(d)$ for the orders, and the remaining terms are sums over the orders). The
central quantity is the number of types,
\begin{equation}\label{eq:ntypes-asymptotic}
  \log_2\multiset{B_n}{d} \approx
  \begin{cases}
    d\log_2\dfrac{eB_n}{d}, & d\ll B_n,\\[2ex]
    (B_n-1)\log_2\dfrac{ed}{B_n-1}, & d\gg B_n,
  \end{cases}
\end{equation}
which we compare with the number of hyperedges, using
$\log_2\multiset{T}{M}\approx\min(T,M)\log_2[e\max(T,M)/\min(T,M)]$ when either
argument is much larger than the other.

\subsection{Noninformative priors}

We begin with the bipartite code, which describes the factor group of every
hyperedge, and then its composition given this group. For the factor partition
we obtain $MH(s)$ bits, and for the hypergeometric allocation of
Eq.~\ref{eq:hypergeometric} we obtain $MH(\rho|s)$ bits. The latter follows from
its negative logarithm,
$\sum_s[\log_2(e_s!/\prod_re_{rs}!)]-\sum_j\log_2[k^f_j!/\prod_re'_{rj}!]$,
which, with Stirling's approximation, amounts to the average of
$-\log_2\text{Mult}(\rho|d,\bm p_s)$ over the hyperedges. To these we add the
cost of the edge counts with the noninformative prior,
$\log_2\multiset{B_nB_f}{K}\approx B_nB_f\log_2(eK/B_nB_f)$, and terms of order
$O(\sqrt{K})$ for the factor degrees~\cite{peixoto_nonparametric_2017}. Since
$H(s)+H(\rho|s)=H(\rho)+H(s|\rho)$, this amounts to
Eq.~\ref{eq:sigma-b-asymptotic}.

The tensorial code, on the other hand, describes the compositions directly. With
the noninformative prior, Eqs.~\ref{eq:type-assignment} and~\ref{eq:e-uniform}
give
\begin{equation}\label{eq:laplace}
  \Sigma_T(\bm e') = \log_2\frac{M!}{\prod_\rho e_\rho!} + \log_2\multiset{\multiset{B_n}{d}}{M} + O(\sqrt{K}),
\end{equation}
i.e.\ the description length of a sequence of categorical variables with
$\multiset{B_n}{d}$ categories according to a uniform Dirichlet mixture, where
the last term comes from Eq.~\ref{eq:order-prior}. This exceeds the entropy of
the compositions, which is the smallest value that any code can achieve, by a
redundancy
\begin{equation}\label{eq:redundancy}
  R_T = \Sigma_T(\bm e') - MH(\rho),
\end{equation}
with $H(\rho)=-\sum_\rho\pi_\rho\log_2\pi_\rho$, where $\pi_\rho$ is the
probability of a hyperedge having type $\rho$. This is the number of additional
bits that are spent because the distribution $\pi_\rho$ is not known in advance,
and needs to be described together with the compositions, via the type counts.
The redundancy depends on how the number of types $\multiset{B_n}{d}$ compares
with the number of hyperedges, and we identify two regimes, namely one where the
types are fewer than the hyperedges, in which the redundancy grows only
logarithmically with the number of hyperedges, and one where the types outnumber
the hyperedges, in which it is proportional to their number. According to
Eq.~\ref{eq:ntypes-asymptotic}, the number of types grows as a power of $B_n$
when the groups outnumber the members of a hyperedge, and as a power of the
order in the opposite case.

In the first regime, $\multiset{B_n}{d}\ll M$, every type that occurs does so
many times, so that $\log_2(M!/\prod_\rho e_\rho!)\approx
MH(\rho)-(S/2)\log_2M$, and we have
\begin{equation}\label{eq:red-small}
  R_T\approx \multiset{B_n}{d}\log_2\frac{eM}{\multiset{B_n}{d}} - \frac{S}{2}\log_2M,
\end{equation}
where $S\le\multiset{B_n}{d}$ is the number of types with nonzero probability,
i.e.\ the code is optimal up to the cost of describing the count of each type,
which is sublinear in $M$. In the second regime, $\multiset{B_n}{d}\gg M$, we
have instead
\begin{equation}\label{eq:red-large}
  R_T\approx M\log_2\frac{e\multiset{B_n}{d}}{M} + \log_2\frac{M!}{\prod_\rho e_\rho!} - MH(\rho),
\end{equation}
where the last two terms cancel if the compositions repeat often, i.e.\ if
$2^{H(\rho)}\ll M$, and amount to $M[\log_2(M/e)-H(\rho)]$ if all of them are
distinct. In either case the redundancy is proportional to the number of
hyperedges, i.e.\ every hyperedge incurs a cost for the excess of types, whether
or not the compositions repeat. The first term of Eq.~\ref{eq:red-large} is the
same cost that limits the number of groups in App.~\ref{app:resolution}, i.e.\
the last term of Eq.~\ref{eq:res-flat-t}. If all compositions are distinct, we
have $\Sigma_T(\bm e')\approx M\log_2\multiset{B_n}{d}$, independently of the
actual distribution of compositions, i.e.\ the code is essentially uniform over
all types. Between these two cases, the term $\log_2(M!/\prod_\rho e_\rho!)$ is
approximately $M\min[H(\rho),\log_2(M/e)]$, so that
\begin{equation}\label{eq:red-large-max}
  R_T \approx M\left[\log_2\multiset{B_n}{d} - \max\left(H(\rho),\log_2\frac{M}{e}\right)\right],
\end{equation}
which vanishes if the compositions are distributed uniformly among all types,
for which the code is optimal.

Combining both codes, we obtain
\begin{equation}\label{eq:delta-asymptotic}
  \Sigma_T - \Sigma_B \approx R_T - MH(s|\rho) - B_nB_f\log_2\frac{eK}{B_nB_f}.
\end{equation}
This expression summarizes the trade-off between both models. The term
$MH(s|\rho)$ is the cost that the bipartite SBM incurs by committing to a single
factor partition, when the composition of a hyperedge does not determine its
group unambiguously. (The bipartite model can reduce this cost by merging factor
groups that are hard to distinguish, but at the expense of describing the
compositions with a misspecified mixture, so that $H(s|\rho)$ should be
understood as the smallest combined cost of both effects.) This favors the
tensorial model when factor groups overlap, and in particular when the hyperedge
order is small, since a composition of few elements carries little information
about its factor group---for graphs, with $d=2$, the bipartite model needs to
cluster the edges themselves. On the other hand, the redundancy $R_T$ favors the
bipartite model, and is controlled by how the number of types compares with the
number of hyperedges, i.e.\ by $\log_2\multiset{B_n}{d}/\log_2M$. Which of the
two terms dominates therefore depends on how $B_n$, $d$ and $M$ grow with
respect to each other, and the three limits of Sec.~\ref{sec:asymptotic} are
obtained from Eq.~\ref{eq:delta-asymptotic} as follows:
\begin{enumerate}
\item \emph{Fixed number of groups and order}: the number of types is constant,
  so that Eq.~\ref{eq:red-small} applies, and both $R_T$ and the last term of
  Eq.~\ref{eq:delta-asymptotic} are of order $O(\log M)$. The largest of the
  remaining terms are those of the orders, i.e.\ $\log_2q(K,M)$ for the
  tensorial code (Eq.~\ref{eq:order-prior}) and $\sum_s\log_2q(e_s,n_s)$ for the
  factor degrees of the bipartite code (Eq.~\ref{eq:degree-prior}). Since $\ln
  q(m,n)\approx\pi\sqrt{2m/3}$ for
  $n\gg\sqrt{m}$~\cite{peixoto_nonparametric_2017}, these amount to
  $\pi\sqrt{2K/3}/\ln2$ and $\sum_s\pi\sqrt{2e_s/3}/\ln2$ bits, respectively,
  and the latter is the larger one if there is more than one factor group, which
  gives Eq.~\ref{eq:limit-fixed}. If $H(s|\rho)=0$, these are the leading terms
  that remain, followed by those of order $O(\log M)$. Besides $R_T$ and the
  cost of the edge counts, which are proportional to the number of types and to
  the number of edge counts, respectively, the latter include further terms of
  the bipartite code that we omitted from Eq.~\ref{eq:sigma-b-asymptotic},
  namely $-\sum_s[(g_s-1)/2]\log_2e_s$ from the hypergeometric allocation, where
  $g_s$ is the number of node groups with edges to factor group $s$, and
  $[(B_f+1)/2]\log_2M$ from the partition of the factor nodes
  (Eq.~\ref{eq:partition-prior}).
\item \emph{Growing number of groups}: from Eq.~\ref{eq:ntypes-asymptotic}, the
  number of types grows as $N^{\alpha d}$. Therefore Eq.~\ref{eq:red-small}
  applies for $\alpha<1/d$, and Eq.~\ref{eq:red-large} for $\alpha>1/d$, in
  which case Eq.~\ref{eq:red-large-max} gives Eq.~\ref{eq:limit-groups}, up to
  terms of order $O(M)$, with $\log_2\multiset{B_n}{d}\approx\alpha d\log_2N$
  and $\log_2M\approx\log_2N$. With a fixed number of factor groups, the members
  of the hyperedges of at least one of them are distributed among a number of
  node groups that grows with $B_n$, so that $H(\rho)$ grows as well, and can
  exceed $\log_2N$. For example, if every factor group is connected uniformly to
  its own $B_n/B_f$ node groups, we have
  $H(\rho)\approx\log_2B_f+d\log_2(B_n/B_f)-\log_2d!$ and $H(s|\rho)=0$, whereas
  $\log_2\multiset{B_n}{d}\approx d\log_2B_n-\log_2d!$, so that
  $\Sigma_T-\Sigma_B\approx M(d-1)\log_2B_f$, which does not grow with
  $\log_2N$. The difference per hyperedge grows logarithmically only if the
  probabilities $\bm p_s$ are sufficiently heterogeneous, so that $\alpha
  d\log_2N-H(\rho)$ grows with $N$. The threshold $\alpha=1/d$ is the resolution
  limit of App.~\ref{app:resolution}, since the condition
  $\multiset{B_n}{d}\approx M$ corresponds, up to the factor $x$ of
  Eq.~\ref{eq:res-x}, to the maximum number of groups $B_n^{\text{max}}\propto
  N^{1/d}$ of Eq.~\ref{eq:bmax-flat-t}. The bipartite model, on the other hand,
  requires only $B_nB_f\lesssim K$, which for as many factor groups as node
  groups amounts to the limit $B_n^{\text{max}}\propto\sqrt{N}$ of
  Eq.~\ref{eq:bmax-flat-b}.
\item \emph{Growing order}: the number of types grows only polynomially, as
  $d^{B_n-1}/(B_n-1)!$, so that Eq.~\ref{eq:red-large} applies when
  $d\gtrsim[(B_n-1)!M]^{1/(B_n-1)}$. At the same time, the multinomial
  compositions concentrate around their means $d\bm p_s$, so that $H(s|\rho)$
  vanishes exponentially fast with $d$. Once the compositions are distinct, the
  tensorial code $\Sigma_T(\bm e')\approx M\log_2\multiset{B_n}{d}$ grows per
  hyperedge as $(B_n-1)\log_2d$, whereas the bipartite code grows only as
  $H(s)+H(\rho|s)\approx H(s)+[(g-1)/2]\log_2d$, where $g\le B_n$ is the number
  of groups over which $\bm p_s$ is distributed, and the difference between
  them, given by Eq.~\ref{eq:red-large-max}, grows as $[B_n-1-(g-1)/2]\log_2d$.
\end{enumerate}

\subsection{Nested priors}

With the nested prior of Eq.~\ref{eq:nested}, the redundancy of the tensorial
code is no longer determined by the total number of types, and is given instead
by
\begin{equation}\label{eq:red-nested}
  R_T \approx \sum_{l=1}^{L}\sum_{\rho'}\log_2\multiset{\Omega_{\rho'}}{e^l_{\rho'}}
  + \log_2\frac{M!}{\prod_\rho e_\rho!} - MH(\rho),
\end{equation}
where the second sum is over the types that occur at level $l$, the last two
terms are the same as in Eq.~\ref{eq:red-large}, and we have omitted the
description of the hierarchy of the node groups, which requires
$O(B_n\log_2B_n)$ bits, since it does not depend on the number of hyperedges,
and is also required by the bipartite SBM, in addition to the hierarchy of its
factor groups. According to the first term of this expression, each type that
occurs requires the description of all the $\Omega_{\rho'}$ types of the level
below that are compatible with it (Eq.~\ref{eq:Omega-rho}), whether they occur
or not. The cost of this description depends on the number of times
$m=e^l_{\rho'}$ that the type occurs,
\begin{equation}\label{eq:red-nested-regimes}
  \log_2\multiset{\Omega}{m} \approx
  \begin{cases}
    (\Omega-1)\log_2\dfrac{em}{\Omega}, & m\gg\Omega,\\[2ex]
    m\log_2\dfrac{e\Omega}{m}, & m\ll\Omega,
  \end{cases}
\end{equation}
where $e$ is the base of the natural logarithm, as in Eqs.~\ref{eq:red-small}
and~\ref{eq:red-large}. In the first regime the counts of the compatible types
are described individually, at a cost that is only logarithmic in $m$, which
means that the hierarchy learns their distribution, as it does for the upper
levels. In the second regime each hyperedge is assigned uniformly to one of the
compatible types, at a cost per hyperedge.

If every type that occurs is in the first regime, the last two terms of
Eq.~\ref{eq:red-nested} amount to $-(S/2)\log_2M$, as in Eq.~\ref{eq:red-small},
and from the concavity of the logarithm we obtain
\begin{equation}\label{eq:red-nested-dense}
  R_T \lesssim \sum_{l=1}^{L}S_l(\bar\Omega_l-1)\log_2\frac{eM}{S_l\bar\Omega_l},
\end{equation}
where $S_l$ is the number of types that occur at level $l$, and $\bar\Omega_l$
is the number of types that are compatible with each of them, taken to be the
same for all. This is sublinear in $M$ even if $\multiset{B_n}{d}\gg M$. If the
number $S_l$ of types that occur decreases geometrically with the level, the sum
is dominated by its first terms, and we have
$R_T=O(S\bar\Omega\log_2[M/S\bar\Omega])$, where $S$ is the number of distinct
compositions present in the data, without a factor $L$ for the depth of the
hierarchy. This is the case of the planted partition of
App.~\ref{app:resolution}, where $S_l=B_n/\sigma^l$ and
$\bar\Omega_l=\multiset{\sigma}{d}$, for which Eq.~\ref{eq:red-nested-dense} is
the second term of Eq.~\ref{eq:res-nested-asymptotic}.

If instead the types occur fewer times than they have compatible types,
Eq.~\ref{eq:red-nested} is dominated by the types with
$e^l_{\rho'}\ll\Omega_{\rho'}$, each of which contributes $\log_2(e\Omega/m)$
bits per hyperedge at every level, and the redundancy is again proportional to
$M$, although the compositions repeat. Which of the two regimes applies depends
mostly on how the members of the hyperedges are distributed among the groups.
The number of compatible types is given by Eq.~\ref{eq:Omega-rho}, and for a
hierarchy where every group contains $\sigma$ groups of the level below, a type
with all $d$ members in the same group has $\multiset{\sigma}{d}\approx
d^{\sigma-1}/(\sigma-1)!$ compatible types, which grows polynomially with the
order, whereas a type with all members in different groups has $\sigma^d$ of
them, so that for the latter the first regime is reached only if every
composition is repeated a number of times that is exponential in the order.

With these expressions, the three limits change as stated in
Sec.~\ref{sec:nested-role}, as follows:
\begin{enumerate}
\item \emph{Fixed number of groups and order}: every type that occurs does so
  many more times than it has compatible types, and
  Eq.~\ref{eq:red-nested-dense} applies. The nested prior then only replaces the
  number of parameters $\multiset{B_n}{d}$ of Eq.~\ref{eq:red-small} by
  $\sum_lS_l(\bar\Omega_l-1)$, which is the same number if all types occur, and
  a smaller one if only few of them do.
\item \emph{Growing number of groups}: only the types that are compatible with
  those that occur are counted, so that the relevant quantity is the number $g$
  of groups among which the members of the hyperedges of a factor group are
  distributed. If $g$ remains bounded as $B_n$ grows (which requires the number
  of factor groups to grow as well), the number of distinct compositions is
  $S=O(B_ng^{d-1})\ll M$, and each of them is compatible with at most $\sigma^d$
  types, for a hierarchy where every group contains $\sigma$ groups of the level
  below. Eq.~\ref{eq:red-nested-dense} then applies, and since its sum is
  dominated by the first terms, it amounts to
  \begin{equation}\label{eq:red-nested-groups}
    R_T = O\left(B_n\log_2\frac{M}{B_n}\right),
  \end{equation}
  with a prefactor that depends only on $g$, $d$ and $\sigma$, which is
  sublinear in $M$ for every $\alpha<1$, and gives
  \begin{equation}\label{eq:limit-groups-nested}
    \Sigma_T-\Sigma_B \approx -MH(s|\rho) + O\left(B_n\log_2\frac{M}{B_n}\right),
  \end{equation}
  as in Eq.~\ref{eq:limit-fixed}. If instead $g$ grows with $B_n$, the
  compositions become typically unique when $g\gtrsim M^{1/d}$, and the lower
  levels of the hierarchy are in the second regime of
  Eq.~\ref{eq:red-nested-regimes}. For $d\ll g$ the members of a hyperedge
  belong mostly to different groups, so that a type that occurs only once at
  level $l$ is compatible with $\sigma^d$ types of the level below, and
  contributes $d\log_2\sigma$ bits to the first term of Eq.~\ref{eq:red-nested},
  i.e.\ each of its members is assigned uniformly to one of the $\sigma$
  subgroups of its group. According to the mixture of Eq.~\ref{eq:mixture}, the
  entropy of this assignment is instead $\log_2\sigma-D_l$ per member, with
  \begin{equation}
    D_l = \avg{\sum_rp^l_{rs}\sum_{u\in r}\frac{p^{l-1}_{us}}{p^l_{rs}}\log_2\frac{\sigma p^{l-1}_{us}}{p^l_{rs}}}_s,
  \end{equation}
  where $p^l_{rs}$ is the probability that a member of a hyperedge of factor
  group $s$ belongs to group $r$ of level $l$, with $p^0_{rs}=p_{rs}$, the
  second sum is over the groups of level $l-1$ that belong to $r$, and the
  average is taken over the factor groups of the hyperedges. Since the
  compositions are unique, the last two terms of Eq.~\ref{eq:red-nested} amount
  to $\log_2M!-MH(\rho)$, and subtract this entropy. This happens at the $l^*$
  lower levels for which the number of types that are possible for a factor
  group, $(g/\sigma^l)^d/d!$, exceeds the number $M/B_f$ of its hyperedges,
  i.e.\ $\sigma^{l^*}\approx g/(d!M/B_f)^{1/d}$. The first level above these,
  where each type occurs about as often as it has compatible types, contributes
  a number of bits per hyperedge that does not depend on $N$, and the remaining
  ones are in the first regime, which gives
  \begin{equation}\label{eq:red-nested-groups-unique}
    R_T \approx Md\sum_{l=1}^{l^*}D_l + O(M),
  \end{equation}
  and hence
  \begin{equation}\label{eq:limit-groups-nested-unique}
    \Sigma_T-\Sigma_B \approx M\left[d\sum_{l=1}^{l^*}D_l - H(s|\rho)\right] + O(M),
  \end{equation}
  where the remainder is of the same order as the first term unless $d$ or $l^*$
  is large. Since $\sum_{l=1}^LD_l=\log_2B_n-\avg{H(\bm p_s)}_s$, where $H(\bm
  p_s)$ is the entropy of the group of a member, the nested prior restricts to
  the lower levels a divergence that the noninformative prior incurs at all of
  them, as can be seen from Eq.~\ref{eq:red-large}, which for unique
  compositions amounts to $M[\log_2\multiset{B_n}{d}-H(\rho)]\approx
  Md[\log_2B_n-\avg{H(\bm p_s)}_s]-MH(s)$ if $H(s|\rho)=0$. If the members of
  the hyperedges of each factor group are distributed uniformly among $g$ groups
  that are merged with each other first, we have $D_l=0$ at the lower levels,
  and the redundancy per hyperedge does not grow with $\log_2N$. It does so only
  if the probabilities $\bm p_s$ vary strongly among the groups that are merged
  at these levels.
\item \emph{Growing order}: the compositions become typically unique when
  $d\gtrsim M^{2/(g-1)}$, since the multinomial compositions have an entropy
  $H(\rho|s)\approx[(g-1)/2]\log_2d$. The lower levels are then in the second
  regime of Eq.~\ref{eq:red-nested-regimes}, and at each of them the $n$ members
  that a hyperedge has in a group are divided among its subgroups uniformly,
  e.g.\ with one of $n+1$ equally likely outcomes for two subgroups, instead of
  the binomial distribution of the mixture. For a binary hierarchy, this
  requires $\log_2d$ bits for each of the $g-1$ divisions that separate the $g$
  groups, instead of the $(1/2)\log_2d$ bits of the entropy $H(\rho|s)$, which
  are subtracted by the last terms of Eq.~\ref{eq:red-nested}. The same happens
  at the upper levels, where all members of a hyperedge are in the same group,
  if the types of that level occur fewer than $d$ times each, since such a type
  is compatible with $d+1$ types of the level below, although only two of them
  occur. Therefore, we obtain
  \begin{equation}\label{eq:red-nested-order}
    R_T \approx M\left(\frac{g-1}{2}+\ell\right)\log_2d,
  \end{equation}
  where the number $\ell$ of such upper levels is $\ell=0$ if $d\ll M/B_f$ and
  $\ell=\log_2(B_n/g)$ if $d\gg M$. Since $H(s|\rho)$ vanishes in this limit,
  and the edge counts of the bipartite code are not proportional to $M$, this is
  also the difference $\Sigma_T-\Sigma_B$ of Eq.~\ref{eq:limit-order-nested}.
  This is true even if the hyperedges are confined to single groups, $g=1$, as
  in App.~\ref{app:resolution}, unless each type occurs more often than $d$
  times, in which case $\ell=0$ and Eq.~\ref{eq:red-nested-dense} applies.
\end{enumerate}

\section{Description length of the mixed SBM}\label{app:biptensor}

Here we give the complete formulation of the mixed SBM of Sec.~\ref{sec:mixed},
where the hyperedges of order up to $d$ are generated by the tensorial SBM, and
the remaining ones are partitioned factor nodes of the bipartite SBM.

We begin with the likelihood, and indicate the hyperedges of order up to $d$
(including those of order zero) by
\begin{equation}\label{eq:tb-indicator}
  z_j = \sum_{k=0}^{d}\delta_{k^f_j,k},
\end{equation}
so that $z_j=1$ if hyperedge $j$ belongs to the tensorial part, and $z_j=0$
otherwise. We denote by $M_T=\sum_jz_j$ the number of hyperedges of the
tensorial part, and by $M^*=M-M_T$ the number of the others, whose factor nodes
are clustered into $B_f$ groups according to $\bb^f$, labeled by $t$. Using the
exact representation of Sec.~\ref{sec:exact}, both parts are generated by the
bipartite SBM of the whole factor graph, where the hyperedges of order up to $d$
occupy singleton factor groups, followed by the uniform assignment of their
types, given the type counts $\bm e$. For the degree-corrected version this
yields
\begin{align}
  P(\A|\bm k^n,\bm k^f,\bm e',\bb^n,\bb^f) &= \frac{\prod_ik^n_i!\prod_j(k^f_j!)^{1-z_j}}{\prod_re_r!\prod_te_t!}\nonumber\\
  &\relphantom{=}\times\frac{\prod_{rt}e_{rt}!\prod_{jr}(e'_{rj}!)^{z_j}}{\prod_{ij}A_{ij}!},\label{eq:tb-micro}
\end{align}
where the exponents select the factor nodes of order larger than $d$ in the
first row, and the hyperedges of order up to $d$ in the second, and $e'_{rj}$ is
the number of members of hyperedge $j$ in node group $r$. The number of edges
between node group $r$ and factor group $t$ is $e_{rt}$, with
$e_t=\sum_re_{rt}$, and $e_r$ is the total number of stubs of node group $r$,
which belong to hyperedges of any order. The types are then assigned to the
hyperedges uniformly at random, given their counts, with probability
\begin{equation}\label{eq:tb-assign}
  P(\bm e'|\bm e) = \frac{\prod_\rho e_\rho!}{M_T!},
\end{equation}
as in Eq.~\ref{eq:type-assignment}. We obtain the non-degree-corrected version
as in App.~\ref{app:ndc}, by replacing
$\prod_ik^n_i!\prod_j(k^f_j!)^{1-z_j}/(\prod_re_r!\prod_te_t!)$ in
Eq.~\ref{eq:tb-micro} by $1/(\prod_rn_r^{e_r}\prod_tn_t^{e_t})$, where $n_r$ and
$n_t$ are the numbers of nodes and of factor nodes in each group.

As for the priors, since the stubs of each node group are matched uniformly with
the slots of the hyperedges and with the edges of the factor groups, the degree
$k^n_i$ of a node is not split \emph{a priori} between both parts. It has
therefore the same meaning as in the other two models, and we use the degree
prior of Eq.~\ref{eq:degree-prior} for the nodes and for the factor nodes of
order larger than $d$, whereas the hyperedges, in singleton groups, require
none, and neither does the non-degree-corrected version. We generate the node
partition and the factor partition separately with Eq.~\ref{eq:partition-prior},
as in the bipartite SBM. For the type counts and the edge counts we use a common
hierarchy, with partitions $\bb^n_l$ and $\bb^f_l$ of the node groups and of the
factor groups of level $l-1$. At each level, we generate the type counts with
Eq.~\ref{eq:nested}, as in the tensorial SBM, and the edge counts between node
groups and factor groups with Eq.~\ref{eq:bip-nested}, as in the bipartite SBM,
which results in
\begin{align}
  P(\bm e^l|\bm e^{l+1}) &= \prod_{\rho'}\multiset{\Omega_{\rho'}(\bm n^{l+1})}{e^{l+1}_{\rho'}}^{-1}\nonumber\\
  &\relphantom{=}\times\prod_{rt}\multiset{n^{l+1}_rn^{l+1}_t}{e^{l+1}_{rt}}^{-1},\label{eq:tb-nested}
\end{align}
where $\rho'$ runs over the types of the hyperedges of order up to $d$, and $r$
and $t$ over the node groups and factor groups, respectively, and where we
omitted the conditioning on the partitions. The hierarchy terminates when the
nodes and the factor nodes have been merged into a single group each, where the
type counts are the numbers $E_k$ of hyperedges of each order $k\le d$, and the
single edge count is the number $K^*=\sum_j(1-z_j)k^f_j$ of incidences of the
factor nodes. Without a hierarchy, the type counts are uniform given the numbers
$E_k$, as in the tensorial SBM, and the edge counts are uniform given $K^*$,
which gives
\begin{equation}\label{eq:tb-flat}
  P(\bm e) = \prod_{k=0}^{d}\multiset{\multiset{B_n}{k}}{E_k}^{-1}\multiset{B_nB_f}{K^*}^{-1},
\end{equation}
where $B_n$ and $B_f$ are the numbers of nonempty groups of each kind.

What remains to be described are the orders and the labels of the hyperedges.
The numbers $E_0,\dots,E_d$ and $M^*$ determine the counts at the top of the
hierarchy, since $K^*=K-\sum_{k=0}^{d}kE_k$, and we encode them uniformly among
the $\multiset{d+2}{M}={M+d+1\choose d+1}$ compositions of $M$ into $d+2$ parts.
The factor graph also contains the labels of the hyperedges, which are chosen
uniformly among the $M$ labels, in ${M\choose M_T}$ ways, since the assignment
of Eq.~\ref{eq:tb-assign} refers to the hyperedges as distinguishable factor
nodes. Putting everything together, the joint probability is
\begin{align}
  P(\A,\{\bb^n_l\},\{\bb^f_l\}) &= {M+d+1\choose d+1}^{-1}{M\choose M_T}^{-1}\nonumber\\
  &\relphantom{=}\times P(\A|\bm k^n,\bm k^f,\bm e',\bb^n,\bb^f)P(\bm e'|\bm e)\nonumber\\
  &\relphantom{=}\times P(\bm k^n|\bm e,\bb^n)P(\bm k^f|\bm e,\bb^f)P(\bb^n)P(\bb^f)\nonumber\\
  &\relphantom{=}\times\prod_{l=0}^{L-1}P(\bm e^l|\bm e^{l+1})P(\bb^n_{l+1})P(\bb^f_{l+1}),\label{eq:tb-joint}
\end{align}
without the degree priors in the non-degree-corrected version, and the
description length of the mixed SBM is
\begin{equation}\label{eq:tb-dl}
  \Sigma_X = -\log_2P(\A,\{\bb^n_l\},\{\bb^f_l\}),
\end{equation}
which refers to the same labeled factor graph as $\Sigma_T$ and $\Sigma_B$.

The mixed SBM contains the other two models as special cases. For $d<0$ there
are no hyperedges, the two encoding terms vanish, and we recover exactly the
nested bipartite SBM, $\Sigma_X=\Sigma_B$. If $d$ is at least the largest order,
there are no factor nodes, and we recover the nested tensorial SBM, except that
the order distribution is encoded with $\log_2{M+d+1\choose d+1}$ bits instead
of the $\log_2q(K,M)$ bits of Eq.~\ref{eq:order-prior}. Since for $k\le 2$ the
tensorial SBM reduces to the SBM of a graph, for $d=2$ the hyperedges of order
two contribute to Eq.~\ref{eq:tb-micro} in the same way as the edges of a
multigraph among the nodes. Those of order one contribute as the edges between
the nodes and a single extra vertex, alone in its group. We can therefore
formulate the same model as the nested SBM of the multigraph that contains the
nodes, the extra vertex and the factor nodes of order larger than two. In this
case, the nested prior of Eq.~\ref{eq:tb-nested} reduces to the one of the
nested SBM for each kind of pair of groups.

Finally, in our implementation we compute the tensorial part of the mixed SBM in
the same way as in the tensorial SBM, with the incremental updates of the type
counts and of the uniform term described in App.~\ref{app:move-cost}. We keep
the edge counts between node groups and factor groups, which appear in the
second product of Eq.~\ref{eq:tb-nested}, separately for each group, so that the
change of this term when a group changes size visits only the factor groups
adjacent to it, and not its hyperedges. The cost of moving a node is therefore
the sum of its costs in both models, since it changes both the types of the
hyperedges of order up to $d$ that contain it and the edge counts with the
factor groups, and these hyperedges cost nothing beyond their cost in the
tensorial SBM. Moving a factor node of order larger than $d$ between factor
groups, on the other hand, leaves the tensorial part unchanged, and costs the
same as in the bipartite SBM.

\section{Inference algorithm and its running time}\label{app:algorithms}

The agglomerative algorithm of Sec.~\ref{sec:inference} alternates between
merges of groups and sweeps of single-node moves. Since every such
merge-and-sweep step can be performed in time $O(E)$ for a graph with $E$ edges,
and the number of groups decreases geometrically, a whole sequence of merges
takes time $O(E\log N)$. The number of groups at which the merges should stop
can be determined in two ways. In the simplest one, the merge-and-sweep steps
are repeated until the number of groups no longer changes, so that a single
sequence of merges is performed. The alternative is a bisection
search~\cite{peixoto_efficient_2014}, where the description length is treated as
a function of the number of groups, and its minimum is bracketed by an interval
that is successively narrowed, as in a golden-section search. The partition for
each number of groups that is considered is obtained by merging the groups of
the closest partition already found that has more of them, followed by the same
sweeps of single-node moves. Since the number of values that need to be
considered is logarithmic in the size of the initial interval, the search runs
in time $O(E\log^2N)$, i.e.\ it is slower by a logarithmic factor, but it does
not rely on the merges stopping by themselves at the best number of groups,
since it compares the description lengths obtained with different numbers of
groups directly. We obtain the hierarchical levels of the nested model in the
same manner~\cite{peixoto_efficient_2014,peixoto_scalable_inprep}. For the
bipartite SBM, we apply the algorithm to the factor graph, with $E=K$ edges.

The running time of our algorithm is at most $O(K\log^2N)$ for the bipartite
SBM, and thus quasilinear in the size of the data. For the tensorial SBM the
same bound holds for the evaluation of the moves, and only the update of the
types of the moves that are accepted has a cost that depends on the orders of
the hyperedges, which per sweep is at most that of Eq.~\ref{eq:sweep-cost} (see
App.~\ref{app:move-cost}). This compares favorably with the running time of the
other inference algorithms for tensorial SBMs, in particular because the
evaluation of the moves depends neither on the number of groups nor on the
orders of the hyperedges, but only on their sum $K$, just as the time required
for the inference of the SBM for graphs does not depend on the degrees of the
nodes, but only on the total number of edges. The algorithms for the other
models with a full affinity tensor, in particular, have a running time that
grows exponentially with the order, since they consider all the types that a
hyperedge could have. The variational expectation-maximization algorithm of
Ref.~\cite{brusa_model-based_2024} has a complexity of $O(NB_n^D{N\choose D})$,
since it must also consider all the hyperedges that could exist up to the
maximum order $D$, and has been used on hypergraphs with at most $200$ nodes and
$D\le4$. The expectation-maximization algorithm of
Ref.~\cite{sales-pardo_hyperedge_2023}, for the model with mixed memberships
discussed in App.~\ref{app:related}, avoids the latter by taking as data only a
sample of the hyperedges that do not exist, but still requires $O(B_n^d)$
operations per iteration for every hyperedge of order $d$ that is observed to
exist or not, and has been used on hypergraphs with $\sim10^3$ nodes and orders
of at most five. The algorithms for uniform hypergraphs that are based on
spectral and tensor decompositions have running times that are likewise
polynomial in the number of nodes, with an exponent that is given by the order,
or by the decomposition of dense matrices, e.g.\ $O(dB_nN^d+N^2B_n^{d-1})$ per
iteration for the regularized tensor power iteration of
Ref.~\citesm{ke_community_2026}, and $O(N^3\log N+NB_nM+B_nN^2)$ for the
two-step algorithm of Ref.~\cite{chien_community_2018}, where the order is
assumed to be constant, and its contribution is omitted from the stated
complexity. The models that restrict the affinity tensor admit algorithms that
are linear in the size of the data, i.e.\ the expectation-maximization
algorithms of Refs.~\cite{contisciani_inference_2022,ruggeri_community_2023}
require a time per iteration of $O(NDB_n)$ and $O(NB_n+M)$, respectively, where
the latter does not include the orders of the hyperedges, which are omitted from
the stated complexity, and for the same kind of model as the latter, each
message of belief propagation can be updated in time $O(B_n^2d)$ for a hyperedge
of order $d$~\citesm{ruggeri_message-passing_2024}, instead of the
$O(B_n^{d-1})$ of a direct computation. We emphasize that all these algorithms
require the number of groups as an input, and therefore need to be repeated for
different values of $B_n$, each time with a running time that itself grows with
$B_n$, in addition to the number of iterations and of restarts from different
initial conditions, which are not included in the complexities above. Our
agglomerative algorithm, on the other hand, finds the number of groups (and the
whole hierarchy) as part of a single run, in a time that does not depend on
$B_n$. With the tensorial SBM, the update of the types of the accepted moves,
which is the only operation whose time depends on the order of the hyperedges,
results for most networks only in a moderate factor in practice, as discussed in
Sec.~\ref{sec:inference}.

The dependence on the number of groups is the most consequential difference in
practice, even with respect to the algorithms that are linear in the size of the
data. The method of Ref.~\cite{ruggeri_community_2023}, which is the most
scalable of the ones mentioned previously, has been used on hypergraphs with up
to $\sim10^6$ nodes and hyperedges, but with a number of groups that is either
selected from a grid of values up to $30$, according to the quality of the
prediction of hyperedges, i.e.\ by a criterion that, as mentioned in
App.~\ref{app:related}, is in general inconsistent in this
setting~\cite{yan_model_2014,valles-catala_consistencies_2018}, or set
beforehand to the number of node labels that are available, of up to $100$, for
the networks with more than $5\times10^4$ nodes, whereas the method of
Ref.~\cite{contisciani_inference_2022} has been used on hypergraphs with up to
$\sim7\times10^3$ nodes and hyperedges of order up to $26$. Both methods store
and update a membership vector with $B_n$ entries for every node, so that, with
the orders of the hyperedges included, each iteration takes a time $O(NDB_n)$
for the latter, where $D$ is the maximum order, and $O(NB_n+K)$ for the former,
since every hyperedge of order $d$ requires $O(d)$ operations. This is
comparable to the size of the data, $K$, only if the number of groups is at most
of the order of the average degree of the nodes, $K/N$ (divided by $D$ for the
latter), and is much larger than it if the number of groups exceeds this value.
With the algorithm used in the main text, on the other hand, we are able to
cluster networks with $\sim10^7$ edges, $\sim10^6$ nodes and a maximum factor
degree of $\sim10^6$ into up to $\sim10^4$ groups (determined by the data),
which would have been prohibitive with any of the other algorithms mentioned.

As mentioned in Sec.~\ref{sec:inference}, the improved algorithmic complexity
for the tensorial SBM is a consequence of adhering closely to its description as
a bipartite graph. The alternative of treating a hypergraph as a wholly
different class of combinatorial object, e.g.\ as an adjacency tensor indexed by
all sets of nodes of a given order, is what introduces the dependence on the
number of such sets, and on the number of types they could have, which is
responsible for the cost of most of the algorithms above.

\section{Computational cost of moving a node in the tensorial SBM}\label{app:move-cost}

As mentioned in Sec.~\ref{sec:inference}, the inference algorithm is the same
for both models, and they differ only in the cost of moving a node from one
group to another, which we analyze here.

Consider a move of node $i$ from group $r$ to group $s$. For the bipartite SBM,
the change in the description length depends only on the edge counts between
groups $r$ and $s$ and the groups of the neighbors of $i$, together with the
sizes and degree terms of groups $r$ and $s$. It can therefore be computed in
time $O(k^n_i)$~\cite{peixoto_efficient_2014}, independently of the number of
groups and of the orders of the hyperedges that contain $i$. For the tensorial
SBM, the same terms are present (with singleton factor groups), but in addition
every hyperedge $c$ that contains node $i$ changes its type from $\rho(c)$ to
$\rho'(c)$, with $m_r(\rho'(c))=m_r(\rho(c))-m_i(c)$ and
$m_s(\rho'(c))=m_s(\rho(c))+m_i(c)$, which changes the type histogram $\bm e$.
Computing the change in the term $-\sum_\rho\ln e_\rho!$ requires the counts of
the old and new types. A type is a multiset of groups, and therefore obtaining
$\rho'(c)$ explicitly and looking up its count in a hash table takes a time
proportional to its number of distinct groups, i.e.\ to the composition size of
Eq.~\ref{eq:chi},
\begin{equation}
    \chi(\rho) = \sum_r\mathds{1}[m_r(\rho)>0]\le\min(d, B_n),
\end{equation}
where $d$ is the order of the hyperedge. Done in this manner, evaluating the
move takes a time
\begin{equation}\label{eq:move-cost}
  O\left(\sum_{c\ni i}\chi(\rho(c))\right)\le O\left(\sum_{c\ni i}\min(|c|,B_n)\right),
\end{equation}
instead of $O(k^n_i)$. In other words, moving a node in the tensorial SBM
requires us to inspect not only the hyperedges it belongs to, but also the
composition of each of them, so that the cost of a move grows with the order of
the hyperedges. In the bipartite SBM, by contrast, a hyperedge is a node like
any other, and its composition never needs to be recomputed. In a sweep over all
nodes, each hyperedge is visited once for every one of its members, which would
lead to a cost
\begin{equation}\label{eq:sweep-cost}
  O\left(\sum_c\lambda_c|c|\,\chi(\rho(c))\right)\le O\left(\sum_c\lambda_c|c|\min(|c|,B_n)\right)
\end{equation}
per sweep, instead of $O(K)$. For hyperedges of bounded order $d\le D$ this is
only a constant factor, at most $\min(D,B_n)$, but for a broad distribution of
orders the ratio between Eq.~\ref{eq:sweep-cost} and $K$ can be as large as
$\avg{d^2}/\avg{d}$, which is dominated by the largest hyperedges.

We can remove most of this overhead by never constructing the new types
explicitly. Instead, we identify every type by a key that is linear in its
multiplicities,
\begin{equation}\label{eq:type-key}
    \psi(\rho) = \sum_rm_r(\rho)\,h(r) \mod 2^{64},
\end{equation}
where $h(r)$ is a pseudo-random odd number assigned to group $r$, and use
$\psi(\rho)$ as the identity of the type in the hash table of type counts. In
order to make accidental coincidences between the keys of different types
negligible, we compute the key twice, with two independent sets of numbers
$h(r)$, and identify a type by the resulting pair of values. The probability of
such a coincidence can be made arbitrarily small by using more values, but, as
we show below, two of them are sufficient for our purposes. When node $i$ moves
from $r$ to $s$, the key of the type of every hyperedge $c$ that contains it
changes by
\begin{equation}
    \psi(\rho') = \psi(\rho) + m_i(c)\left[h(s)-h(r)\right],
\end{equation}
which requires neither the composition of $\rho$ nor the multiplicities of $r$
and $s$ in it, and is computed in time $O(1)$. Two distinct types share the same
key only if the differences of their multiplicities, weighted by $h(r)$, vanish
modulo $2^{64}$ for both sets of numbers. Since the numbers $h(r)$ are odd, and
thus take one of $2^{63}$ values, this happens with a probability of at most
$d/2^{63}$ for each of the two sets, and hence of at most $d^2\,2^{-126}$ for
both, for hyperedges of order at most $d$. The probability that any of $Q$
lookups among $J$ types finds a wrong type is therefore at most $QJd^2/2^{126}$,
which is negligible (below $10^{-11}$) even for $Q=10^{12}$ lookups, $J=10^6$
types and orders up to $d=10^4$. With this representation, evaluating the move
takes a time
\begin{equation}\label{eq:move-cost-key}
  O(k^n_i),
\end{equation}
as in the bipartite SBM, and the compositions of the types are modified only
when a move is accepted, which takes a time $O(\chi(\rho'))$ at most. The vast
majority of the moves evaluated during the algorithm are rejected: most
candidate moves in a sweep do not decrease the description length, and of the
several candidate merges evaluated for every group only one is performed. The
cost of Eq.~\ref{eq:sweep-cost} therefore remains only as a bound for the
accepted moves, whereas the evaluation of all the others costs essentially the
same as in the bipartite SBM. For example, for hyperedges of order $500$
distributed among $2000$ groups, with an average of $\avg{\chi}\approx 440$
groups per type, incremental keys reduce the time required to evaluate a move by
a factor of approximately six, whereas for hyperedges with few groups
($\chi\approx 10$) both representations perform equally well.

For the nested prior, the types at level $l$ are themselves hyperedges among the
groups at that level. A move at the lowest level changes them only if groups $r$
and $s$ belong to different groups at level $l$, at the same cost per hyperedge,
so that the cost of Eq.~\ref{eq:move-cost} is multiplied at most by the number
of levels, which is $O(\log N)$. Furthermore, the uniform term of each level
depends on the group sizes through
$\Omega_\rho=\prod_r\multiset{n_r}{m_r(\rho)}$, so that when a group is created
or vacated at the level below, the terms of all the types that contain the
affected group change, which would naively require visiting all the hyperedges
incident on it. We avoid this by noting that for a type that occurs only once,
$e_\rho=1$, the term $\ln\multiset{\Omega_\rho}{1}=\ln\Omega_\rho$ is a sum over
groups, whose change depends only on the multiplicity $m_r(\rho)$ of the
affected group. It is therefore sufficient to keep, for every group, the number
of types that occur once with each multiplicity, and the list of types that
occur more than once, so that the change can be computed in a time proportional
to the number of distinct multiplicities and of repeated types that contain the
group. The same property also allows us to compute the change in the uniform
term due to the changed compositions without constructing the new types. When
the counts of the types change from $e_\rho$ to $e'_\rho$, we have
\begin{equation}
  \sum_\rho(e'_\rho-e_\rho)\ln\Omega_\rho = \sum_{c\ni i}\left[\ln\Omega_{\rho'(c)}-\ln\Omega_{\rho(c)}\right],
\end{equation}
where every term on the right-hand side involves only groups $r$ and $s$, and is
computed in time $O(\log\chi(\rho))$, the time needed to find their
multiplicities in the sorted composition of $\rho$. Hence, the value of
$\ln\Omega_\rho$ itself, which requires a time $O(\chi(\rho))$, is only needed
for the types with $\max(e_\rho,e'_\rho)\ge 2$, i.e.\ when the compositions of
the hyperedges are repeated, which is typically the case only for types with few
groups.

\begin{figure*}
  \includegraphics[width=\textwidth]{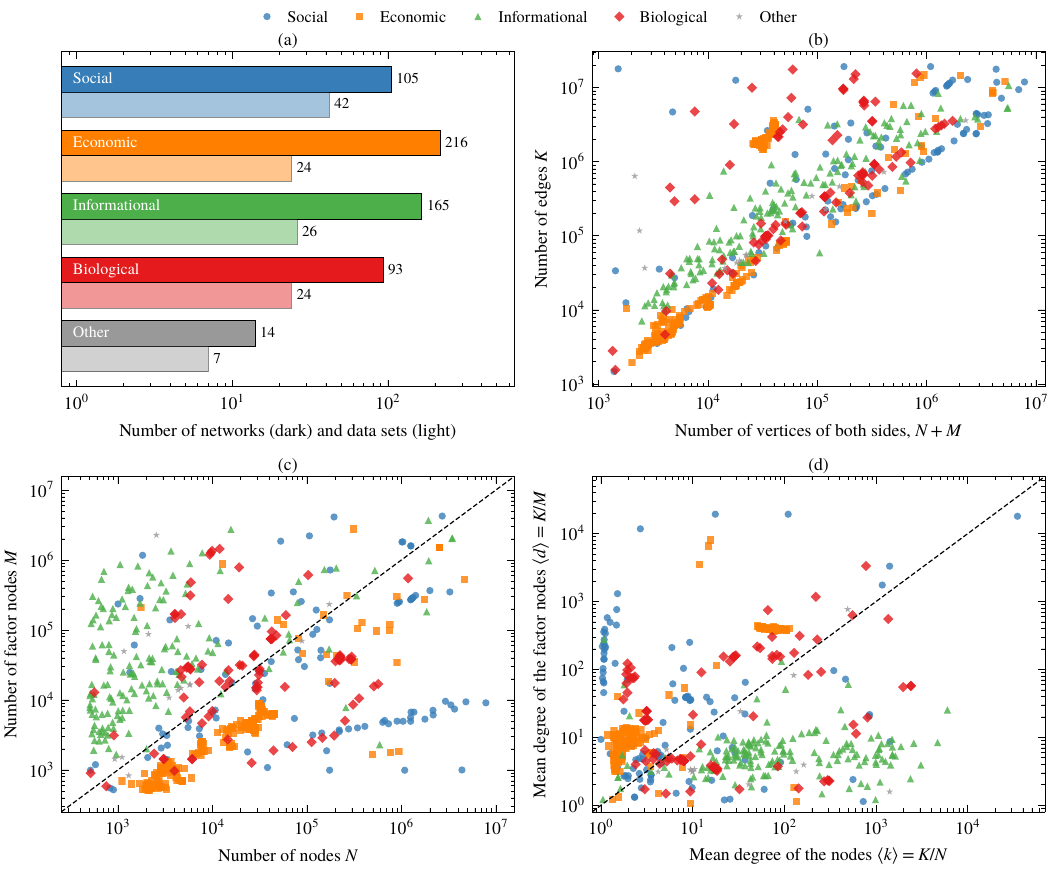}
  \caption{Composition of the corpus of empirical networks. (a) Number of
    networks and of data sets of each domain, according to the classification of
    the Netzschleuder repository. (b) Number of edges $K$ as a function of the
    total number of vertices of both sides, $N+M$. (c) Number of factor nodes
    $M$ as a function of the number of nodes $N$, in the standard orientation of
    Sec.~\ref{sec:orientation}. (d) Mean degree of the factor nodes,
    $\avg{d}=K/M$, as a function of the mean degree of the nodes, $\avg{k}=K/N$,
    in the same orientation. In (c) and (d) the dashed line marks the diagonal,
    and exchanging the two axes yields the reversed
    orientation.\label{fig:corpus}}
\end{figure*}

\begin{figure*}
  \includegraphics[width=\textwidth]{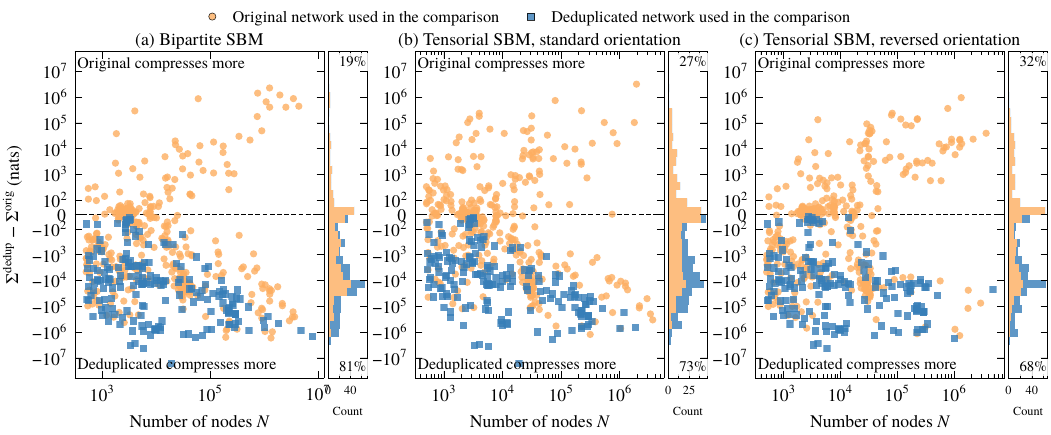}
  \caption{Difference between the description length obtained with the
    deduplicated version of each network, $\Sigma^{\text{dedup}}$, which
    includes the copy counts and the labels of Eq.~\ref{eq:dedup-labels}, and
    the one obtained with the original network, $\Sigma^{\text{orig}}$, as a
    function of the number of nodes $N$ in the standard orientation, for (a) the
    bipartite SBM, and the tensorial SBM in (b) the standard and (c) the
    reversed orientation. The symbols indicate which version of the network is
    used in the comparisons of the main text, i.e.\ the deduplicated one only if
    it yields the shorter description for every model. The histograms are as in
    Fig.~\ref{fig:gap-vs-N}.\label{fig:gap-dedup}}
\end{figure*}

\section{Empirical networks}\label{app:networks}

As mentioned in the main text, the empirical networks are the bipartite networks
of the Netzschleuder repository~\cite{peixoto_netzschleuder_2020} with at least
$500$ non-isolated vertices on each side (nodes and factor nodes). They are
listed in Table~\ref{tab:networks}, with their total numbers of vertices $V$,
i.e.\ of both sides, and of edges $K$ (multiedges counted). The two sides of the
bipartition are labeled according to the standard orientation of
Sec.~\ref{sec:orientation}, so that side $a$ holds the nodes and side $b$ the
factor nodes, and for each of them the table gives what its vertices represent,
their number $n$, and their mean degree $\langle k\rangle$ (excluding isolated
vertices). It also gives the fractions $f_0$, $f_1$ and $f_2$ of the vertices of
each side with degree $0$, $1$ and $2$, and the fraction $f_\text{dup}$ of its
vertices of degree at least $2$ whose neighbors (with multiplicities) are the
same as those of another vertex of the same side.

The corpus consists of $593$ networks that belong to $123$ data sets, and we
show its composition in Fig.~\ref{fig:corpus}. According to the classification
of the repository, the economic networks are the most numerous, followed by the
informational, the social and the biological ones, with only a few networks in
other domains. Several data sets are collections of many networks of the same
kind, e.g.\ snapshots in time or different regions, so that the number of data
sets is distributed differently among the domains, with the social ones being
the most numerous, and the other three main domains being represented by similar
numbers of data sets (Fig.~\ref{fig:corpus}a). The networks span around four
orders of magnitude in size, both in the number of vertices and of edges
(Fig.~\ref{fig:corpus}b). In the standard orientation, the factor nodes
outnumber the nodes in some of the networks, and are outnumbered by them in the
others (Fig.~\ref{fig:corpus}c), and the mean degree of the factor nodes and the
mean degree of the nodes, which exchange their roles in the reversed
orientation, both range from close to one to more than $10^4$
(Fig.~\ref{fig:corpus}d).

The standard orientation of every network, i.e.\ the side that is taken to hold
the factor nodes, is chosen as described in Sec.~\ref{sec:orientation}.

\section{Orientation of the networks}\label{app:orientation}

The asymmetry of the tensorial SBM with respect to the orientation
(Sec.~\ref{sec:orientation}) is due entirely to the group structure, and not to
the difference between the degrees of the two sides by itself, as we can see by
considering the tensorial SBM with all nodes in a single group, $B_n=1$. In this
case there is only one type for each order, so that the type counts reduce to
the numbers $E_d$ of hyperedges of each order, and the model amounts to a
configuration model, where the stubs of the nodes are matched uniformly at
random with the slots of the hyperedges. Whatever compression is obtained is
then due to the degree correction and to the order distribution alone, i.e.\ to
the prior for the degrees of the nodes (Eq.~\ref{eq:degree-prior}) and to the
description of the orders of the hyperedges (Eqs.~\ref{eq:type-assignment}
and~\ref{eq:order-prior}). These have the same form, since both describe a
sequence of $N$ degrees or of $M$ orders that add up to $K$ via its histogram,
and the joint probability becomes
\begin{multline}\label{eq:single-group}
  P(\A,\bb^n) = \frac{\prod_ik^n_i!\prod_jk^f_j!}{K!\prod_{ij}A_{ij}!}
  \times\frac{\prod_k\eta_k!}{N!\,q(K,N)}\\
  \times\frac{\prod_dE_d!}{M!\,q(K,M)}\times\frac{1}{N},
\end{multline}
where the last term, $1/N$, is the partition prior of
Eq.~\ref{eq:partition-prior}. Except for this term, this expression is unchanged
if the nodes and the hyperedges are exchanged, and therefore the description
lengths of the two orientations differ only by $\ln(N/M)$. Furthermore, the
bipartite SBM with a single group on each side has exactly the same form, with
one additional factor of $1/M$ for the partition of the factor nodes, so that
its description length is larger by $\ln M$. Hence, without group structure the
three alternatives are the same model, and both the orientation and the choice
between the tensorial and the bipartite SBM matter only to the extent that
groups are found. For the networks considered in the main text this is almost
always the case, since the tensorial SBM finds a single group in only a few of
the cases.

The choice of orientation is almost never considered in the literature on
community detection with tensorial
models~\citemix{ke_community_2026,badalyan_structure_2024,ruggeri_message-passing_2024}{chien_community_2018,ke_community_2026,chodrow_generative_2021-1,contisciani_inference_2022,ruggeri_community_2023,sales-pardo_hyperedge_2023,badalyan_structure_2024,ruggeri_message-passing_2024},
where the hyperedges of each data set are fixed from the outset, without
justification, and the opposite orientation is not examined. Outside this
literature, Aksoy \etal.~\citesm{aksoy_hypernetwork_2020} have pointed out that
which objects are designated as the vertices and which as the hyperedges may be
arbitrary, and have analyzed each hypergraph together with its reversed
orientation. Within the aforementioned literature, to our knowledge, the only
exceptions are Ref.~\cite{brusa_model-based_2024}, where it is noted that the
two orientations of a bipartite network yield different hypergraphs, which is
offered there as a reason to regard bipartite models as inadequate for
hypergraphs, without consideration of which of them should be modeled, and
Ref.~\cite{peixoto_graphs_2026}, where it is observed that, since the supposed
``interactions'' that the hyperedges are meant to represent are left
unspecified, it would be equally valid to model, e.g., the authors as hyperedges
of their papers, although this alternative is never pursued.

The standard orientation of each network follows the conventions of the
literature on ``higher-order
networks''~\cite{benson_simplicial_2018,battiston_networks_2020,chodrow_generative_2021-1},
which, although no general rule is precisely stated, consistently treats as a
hyperedge the group, container, event or record that brings several entities
together, with the nodes being the entities that recur across them: a paper is a
hyperedge of its authors, a bill of its sponsors, an email of its sender and
recipients, a shopping trip of the products bought, a recipe of its ingredients,
a drug of its substances, and so on. Where the same or an analogous data set has
been used as a hypergraph before, we follow whatever choice was made then. For
the remaining data sets we carry over the closest analogue, so that a work is a
hyperedge of its creators, a committee, board, club or team of its members, a
roll call of its voters, an event or a place of its participants, an attribute
(such as a genre, category or word) of the entities that have it, a reaction of
its chemical species, a parasite of its hosts, and a sample of the taxa observed
in it. The least certain of these choices concerns data of users and items
(ratings, purchases, listening histories and the like), where, following the
usual treatment of shopping and review data, we take each user as a hyperedge of
its items, although the opposite reading is also common. In
Table~\ref{tab:networks} the two sides of every network are labeled according to
this orientation, with side $a$ holding the nodes and side $b$ the hyperedges.
As mentioned in Ref.~\cite{peixoto_graphs_2026}, each of these readings can be
inverted without becoming any less meaningful: an author is just as well a
``container'' of the papers they have written, which then become the ``items''
that recur across the authors; likewise, a legislator groups the bills they
sponsor, a person the emails they send and receive, a product the shopping trips
in which it was bought, an ingredient the recipes that use it, and a substance
the drugs that contain it. Neither kind of entity is intrinsically the ``group''
and the other its ``member,'' which renders these \emph{a priori} preferences
largely subjective. Indeed, as we show in Sec.~\ref{sec:model-comparison},
departing from the convention leads more often than not to a more parsimonious
description of the data with the tensorial SBM, according to the objective MDL
criterion.

\begin{figure*}
  \includegraphics[width=\textwidth]{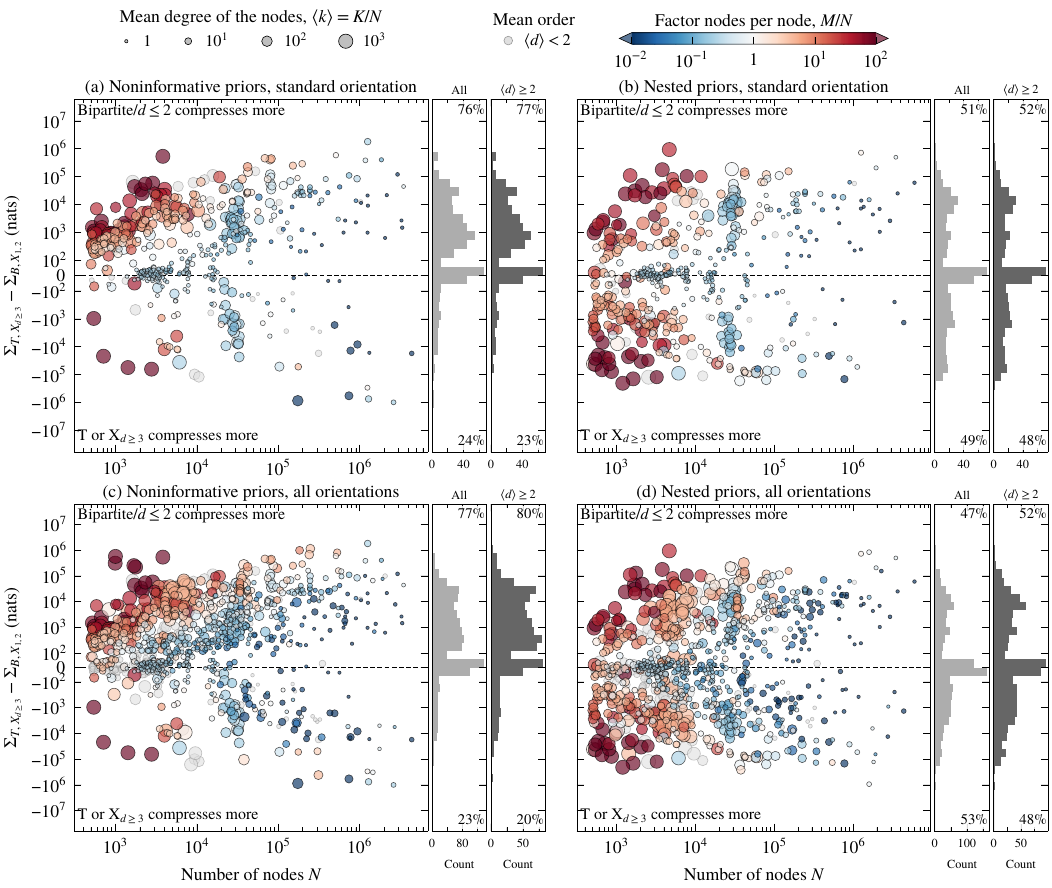}
  \caption{Difference of description length
    $\Sigma_{T,X_{d\ge3}}-\Sigma_{B,X_{1,2}}$ between the best of the models
    with a tensorial part, i.e.\ the pure tensorial SBM and the mixed SBM with
    maximum order $d\ge3$, and the best of the models without one, i.e.\ the
    pure bipartite SBM and the mixed SBM with $d\le2$, as a function of the
    number of nodes $N$, with every model in the standard orientation (top), and
    in all orientations, i.e.\ with every network shown twice, once in each
    orientation (bottom), and with all models using the noninformative priors
    (a,~c) and the nested priors (b,~d). The symbols and the histograms are as
    in Fig.~\ref{fig:gap-vs-N}, for the orientation of the tensorial model that
    is shown.\label{fig:gap-mixed}}
\end{figure*}

\section{Duplicated vertices}\label{app:dedup}

Many of the networks of Table~\ref{tab:networks} contain duplicated vertices,
i.e.\ vertices of degree at least two with exactly the same neighbors as another
vertex of the same side. When that side holds the factor nodes, these are
repeated hyperedges. Such vertices can be described without any reference to the
large-scale structure, by removing all but one copy of each on both sides, which
we repeat, alternating between the two sides, until no duplicates remain, and
recording the number $c_i$ of original vertices that each remaining vertex $i$
stands for. This amounts to a generative model for the original network $\bm A$,
where we first generate a deduplicated network $\bm A'$ from one of the models
considered, then the copy counts $\bm c^s=\{c^s_i\}$ of the vertices of each
side $s\in\{1,2\}$, and finally the assignment of the labels of the original
vertices to the copies, with a likelihood
\begin{equation}\label{eq:dedup-likelihood}
  P(\bm A) = P(\bm A')\prod_{s}n'_s!\,
  P(\bm c^s|n_s,n'_s)\,\frac{\prod_ic^s_i!}{n_s!},
\end{equation}
where $n_s$ and $n'_s$ are the numbers of original and remaining vertices of
side $s$, and $P(\bm A')$ is the joint probability of the deduplicated network
and its partition according to the model in question, e.g.\
Eq.~\ref{eq:tensorial-joint} together with Eq.~\ref{eq:labels} for the tensorial
SBM. The number $n'_s$ of remaining vertices is one further parameter of this
description, at a cost of at most $\log_2n_s$ bits for each side, which is
negligible and which we omit. The copy counts of each side are $n'_s$ positive
integers that add up to $n_s$, which we generate in the same manner as the
degrees in Eq.~\ref{eq:degree-prior}, i.e.
\begin{equation}\label{eq:dedup-counts}
  P(\bm c|n,n') = \frac{\prod_cm_c!}{n'!}\,q(n-n',n')^{-1},
\end{equation}
where we omit the index of the side, and $m_c$ is the number of vertices with
$c$ copies. This corresponds to choosing first the histogram of the counts,
uniformly among the $q(n-n',n')$ partitions of the $n-n'$ additional copies into
at most $n'$ parts, and then its assignment to the vertices. The last factor of
Eq.~\ref{eq:dedup-likelihood} is the probability of the labeling, chosen
uniformly among the $n!/\prod_ic_i!$ ways to distribute the original labels
among the sets of copies, which is needed since the models describe labeled
networks, and the factor $n'!$ accounts for the labelings of the deduplicated
network that give the same original network, all of which are equally likely.
The description length of the original network is therefore
\begin{equation}\label{eq:dedup-labels}
  \Sigma = \Sigma' + \sum_s\left[-\log_2P(\bm c^s|n_s,n'_s) +
  \log_2\frac{n_s!}{n'_s!\prod_ic^s_i!}\right],
\end{equation}
where $\Sigma'$ is the description length of the deduplicated network (in nats,
as in Sec.~\ref{sec:empirical}, if natural logarithms are used instead), and it
can be compared directly with the description length of a model that is fitted
to the original network. We do not remove the duplicated vertices of degree one,
i.e.\ those attached to the same single neighbor, since we found that this
rarely leads to a shorter description.

In Fig.~\ref{fig:gap-dedup} we show the difference between the description
lengths obtained with the two versions of each network, for each model taken
separately. The deduplicated version yields the shorter description for most
networks and for every model, more often for the bipartite SBM than for the
tensorial SBM in either orientation, and the reduction is typically much larger
than the increase observed in the remaining cases, which is the cost of
describing copy counts that the model would have captured by itself. Since we
require the same version for all models, and include in this requirement the
mixed SBM for every maximum order, we use the deduplicated version only for the
networks for which it is the shorter description for every model, shown with a
different symbol in Fig.~\ref{fig:gap-dedup}.

When the comparisons of Figs.~\ref{fig:gap-vs-N} and~\ref{fig:gap-mixed} are
repeated with the fits to the original networks only (not shown), the outcome is
the same. The tensorial SBM yields a shorter description than the bipartite SBM
only for a small fraction of the networks with the noninformative priors, and
for a minority of them with the nested priors, both in the standard orientation
and, with a larger share, when all orientations are considered. The best of the
models with a tensorial part of order above two yields a shorter description
than the best of those without one for a minority of the networks with the
noninformative priors, and for slightly more than half of them with the nested
priors, in the standard orientation as well as for all orientations. The share
of the tensorial models with the nested priors is therefore somewhat larger than
with the deduplicated networks, since most of the networks for which the
preferred model changes do so from the tensorial to the bipartite SBM when the
duplicates are removed. This is consistent with the analysis of
Sec.~\ref{sec:comparison}, since repeated hyperedges are repeated compositions,
which are what the tensorial SBM describes most efficiently, so that describing
them separately removes part of its advantage.

\begin{figure*}
  \begin{overpic}[width=\textwidth]{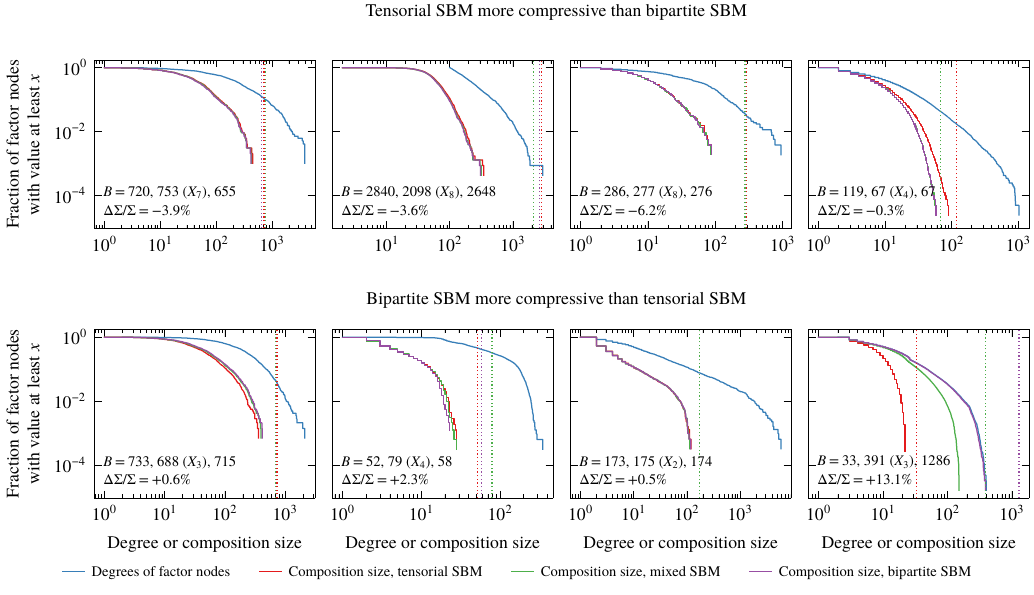}
    \put(20.50,52.1){\makebox(0,0)[b]{\fontsize{6}{7}\selectfont\ns{sider/side_effect_frequencies}}}
    \put(43.17,52.1){\makebox(0,0)[b]{\fontsize{6}{7}\selectfont\ns{foursquare_nyc_tokyo/TKY}}}
    \put(65.83,52.1){\makebox(0,0)[b]{\fontsize{6}{7}\selectfont\ns{uci_forum}}}
    \put(88.50,52.1){\makebox(0,0)[b]{\fontsize{6}{7}\selectfont\ns{epinions_massa/ratings}}}
    \put(20.50,26.4){\makebox(0,0)[b]{\fontsize{6}{7}\selectfont\ns{sider/side_effects}}}
    \put(43.17,26.4){\makebox(0,0)[b]{\fontsize{6}{7}\selectfont\ns{transfermarkt/player_club}}}
    \put(65.83,26.4){\makebox(0,0)[b]{\fontsize{6}{7}\selectfont\ns{gwas_catalog/2021}}}
    \put(88.50,26.4){\makebox(0,0)[b]{\fontsize{6}{7}\selectfont\ns{congress_bills/house}}}
  \end{overpic}
  \caption{Degree distribution of the factor nodes, i.e.\ the fraction of the
    factor nodes with a degree at least as large as the value on the horizontal
    axis (blue), and the fraction with a composition size, i.e.\ the number of
    distinct groups among their members, at least as large, according to the
    best fit of the nested tensorial SBM (red), of the nested mixed SBM (green)
    and of the nested bipartite SBM (purple), in the standard orientation, for
    networks with a broad degree distribution of the factor nodes where the pure
    tensorial SBM has a shorter description length than the pure bipartite SBM
    (top row) and a longer one (bottom row). The networks, with their names
    given above each panel, are the bipartite networks between, in the top row
    from left to right, drugs and their side effects
    (\ns{sider/side_effect_frequencies})~\citesm{kuhn_sider_2016}, users of a
    location-based social network and the venues in Tokyo where they checked in
    (\ns{foursquare_nyc_tokyo/TKY})~\citesm{yang_modeling_2015}, topics of an
    online forum and the users who posted in them
    (\ns{uci_forum})~\citesm{opsahl_triadic_2013}, and users of a consumer
    review site and the products they rated
    (\ns{epinions_massa/ratings})~\citesm{massa_trust-aware_2007}, and in the
    bottom row another version of the network between drugs and side effects
    (\ns{sider/side_effects})~\citesm{kuhn_sider_2016}, football clubs and their
    players (\ns{transfermarkt/player_club})~\citesm{dcaribou_football_2026},
    traits and the genetic variants associated with them
    (\ns{gwas_catalog/2021})~\citesm{cerezo_nhgri-ebi_2025}, and bills of the
    U.S. House of Representatives and the legislators who sponsored or
    cosponsored them
    (\ns{congress_bills/house})~\citesm{fowler_connecting_2006,fowler_legislative_2006},
    where in each case the kind of vertex named first corresponds to the factor
    nodes. The dotted vertical lines mark the number of node groups $B$ of each
    model, which is given in the legends, for the pure tensorial SBM, the mixed
    SBM with the selected value of $d$, and the pure bipartite SBM, in this
    order, together with the relative difference $\Delta\Sigma/\Sigma$ of the
    description length of the pure tensorial SBM with respect to the bipartite
    one.\label{fig:order-composition}}
\end{figure*}

\begin{figure*}
  \includegraphics[width=\textwidth]{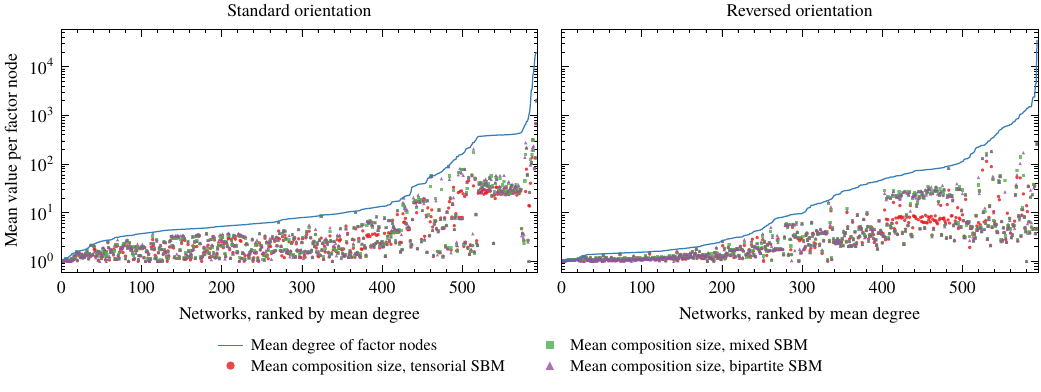}
  \caption{Mean degree of the factor nodes, i.e.\ the mean order of the
    hyperedges (blue line), and mean composition size, i.e.\ the mean number of
    distinct groups among the members of a hyperedge, according to the best fit
    of the nested tensorial SBM (red), of the nested mixed SBM with the selected
    value of $d$ (green), and of the nested bipartite SBM (purple), for every
    network of the corpus, in the standard (left) and in the reversed
    orientation (right), where in each panel the networks are ranked according
    to the mean degree of their factor nodes.\label{fig:composition-stats}}
\end{figure*}

\section{Models with and without a tensorial part}\label{app:mixed-gap}

In Fig.~\ref{fig:gap-mixed} we compare the best of the models with a tensorial
part, i.e.\ the pure tensorial SBM and the mixed SBM with $d\ge3$, with the best
of the models without one, i.e.\ the pure bipartite SBM and the mixed SBM with
$d=1$ and $d=2$. In the standard orientation (Figs.~\ref{fig:gap-mixed}a and~b),
a model with a tensorial part is preferred for a minority of the networks with
the noninformative priors, and for around half of them with the nested priors.
When all orientations are considered, with every network counted twice
(Figs.~\ref{fig:gap-mixed}c and~d), these fractions remain essentially the same,
with $53\%$ of the cases for the nested priors. Therefore, with the nested
priors the models with and without a tensorial part are selected about equally
often. Unlike in the comparison between the two pure models, this changes little
when the networks with a mean order below two are left out (second histograms of
Fig.~\ref{fig:gap-mixed}), since a model with a tensorial part is then selected
in $48\%$ of the cases, both in the standard and in all orientations. This
outcome does not depend on the removal of the duplicated vertices, as we show in
App.~\ref{app:dedup}, where we repeat this comparison with the original networks
only.

When every network is given the same weight, instead of every factor node or
edge (Figs.~\ref{fig:selected}c and f), on average most of the factor nodes of a
network are either partitioned into groups or hyperedges of order one, in
comparable proportions, and few are hyperedges of order two, whereas the
fraction that are hyperedges of orders from three to eight is small, and
decreases steadily with the order, and so is the fraction of those of order
above eight, which occur only where the pure tensorial SBM is selected. The
hyperedges of order above two therefore amount on average to a larger fraction
of the factor nodes of a network than what is obtained when the factor nodes of
all networks are summed, but which remains a small minority. For the edges the
two ways of counting agree more closely, since on average the majority of the
edges of a network belong to partitioned factor nodes, and only a small fraction
to hyperedges of order above two, although these are now divided more evenly
between the orders from three to eight and those above eight. The two
orientations differ mostly in how the factor nodes that are not tensorial are
described, with around half of the factor nodes partitioned in the standard
orientation, as opposed to one third in the reversed one, where the hyperedges
of order one are the most common instead.

\section{Composition of the larger hyperedges}\label{app:composition}

The internal structure of the larger hyperedges can be inspected directly from
the inferred partitions. In Fig.~\ref{fig:order-composition} we show, for
networks with a broad degree distribution of the factor nodes, and according to
the node partitions of the pure tensorial, the mixed and the pure bipartite SBM,
the distribution of the number of distinct groups to which the members of a
hyperedge belong, i.e.\ the size of its composition,
\begin{equation}\label{eq:chi}
  \chi(\rho) = \sum_r\mathds{1}[m_r(\rho)>0],
\end{equation}
where $m_r(\rho)$ is the number of members of the hyperedge in group $r$. This
quantity is the counterpart, for a single hyperedge, of the number $g$ of groups
among which the members of the hyperedges are distributed in the analysis of
Sec.~\ref{sec:nested-role}, with which the redundancy of the tensorial code
grows, even with the nested prior. In every case the composition sizes of the
pure tensorial SBM are substantially smaller than the orders, by a large factor
for the largest hyperedges, so that many members of a hyperedge share the same
group. On average, the members of a hyperedge therefore belong to only a small
fraction of the groups of its network. The exception are the largest hyperedges,
which in most of these networks have members in more than half of the groups.
This holds in the same manner for the networks where the pure tensorial SBM
provides a shorter description than the pure bipartite SBM and for those where
it does not, and hence the breadth of these distributions alone is not what
determines which of the models is selected. The node partitions of the mixed SBM
and of the pure bipartite SBM yield for the most part the same distributions as
those of the pure tensorial SBM, with the exception of the networks where the
number of groups that they identify is substantially different. The largest of
these differences occurs for \ns{congress_bills/house}, where the pure bipartite
SBM divides the nodes into $1286$ groups, instead of the $33$ of the pure
tensorial SBM, so that most members of a hyperedge belong to different groups,
and the composition sizes are close to the orders themselves. This is also the
network of Fig.~\ref{fig:order-composition} with the largest difference between
the description lengths of the two models.

The same comparison for the entire corpus is shown in
Fig.~\ref{fig:composition-stats}, where the mean composition size of each
network, according to the node partitions of the pure tensorial, the mixed and
the pure bipartite SBM, is given together with the mean degree of its factor
nodes, i.e.\ the mean order of its hyperedges, in both orientations. For all
three models, which for the most part yield similar values, the mean composition
size increases far more slowly than the mean order, and for the networks with
the largest hyperedges it is smaller by one or more orders of magnitude, so that
the pattern seen in Fig.~\ref{fig:order-composition} is not specific to the
networks selected there. More importantly, the ratio between these two
quantities is closely related to the outcome of the model selection, as we
discuss in App.~\ref{app:predict}.

\begin{figure*}
  \includegraphics[width=\textwidth]{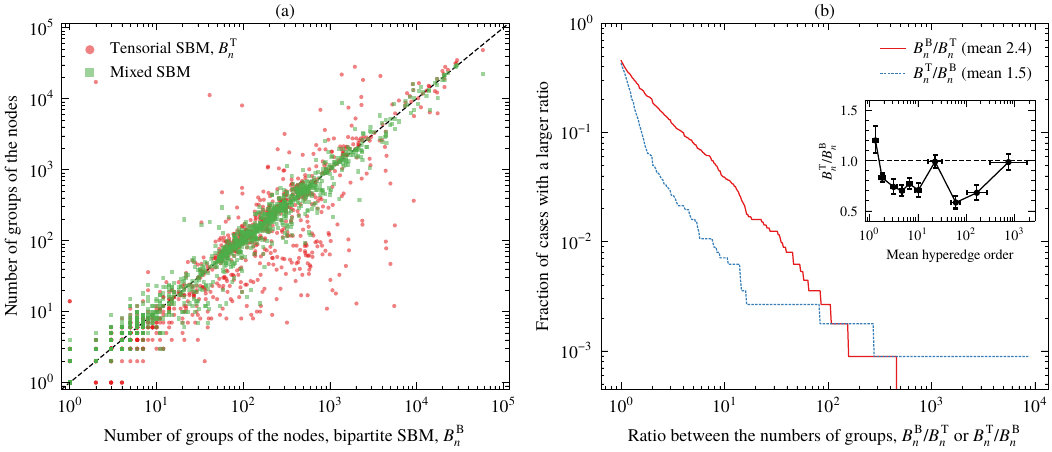}
  \caption{(a) Number of groups of the nodes according to the best fit of the
    nested tensorial SBM, $B_n^{\text{T}}$ (red), and of the nested mixed SBM
    with the selected value of $d$ (green), as a function of the number of
    groups of the nodes according to the best fit of the nested bipartite SBM,
    $B_n^{\text{B}}$, for every network of the corpus, counted once in each of
    its orientations. The dashed line marks the diagonal. (b) Fraction of the
    same cases where the ratio $B_n^{\text{B}}/B_n^{\text{T}}$ exceeds the value
    on the horizontal axis, i.e.\ where the tensorial SBM has fewer groups than
    the bipartite SBM by more than this factor (solid red line), and where the
    inverse ratio $B_n^{\text{T}}/B_n^{\text{B}}$ exceeds the same value, i.e.\
    where it has more groups (dotted blue line). The values in the legend are
    the geometric means of the respective ratio among the cases where it is
    larger than one. The inset shows the geometric mean of
    $B_n^{\text{T}}/B_n^{\text{B}}$ over all cases as a function of the mean
    order of the hyperedges, for groups of cases of equal size ordered by the
    mean order, with vertical error bars that correspond to the standard error,
    and horizontal ones to the standard deviation of the mean order within each
    group.\label{fig:groups}}
\end{figure*}

\section{Numbers of groups}\label{app:groups}

In Fig.~\ref{fig:groups} we compare the numbers of groups that the models
identify, for the entire corpus. The number of groups of the nodes identified by
the mixed SBM follows closely the one identified by the pure bipartite SBM,
whereas the one identified by the pure tensorial SBM deviates from it more
often, and by larger amounts (Fig.~\ref{fig:groups}a). These deviations occur in
both directions with almost the same frequency, since the pure tensorial SBM
identifies fewer groups than the pure bipartite SBM in slightly less than half
of the cases, and more groups in a similar fraction, as can be seen from the
values at which the two curves of Fig.~\ref{fig:groups}b begin, at a ratio of
one. However, the deviations are not of the same size in the two directions, as
the remainder of these curves shows. A deviation that exceeds a given ratio is
several times more frequent when the pure tensorial SBM identifies the smaller
number of groups than when it identifies the larger one, for all but the largest
ratios, which occur only for a few networks, and the number of groups is smaller
by a factor of $2.4$ on average in the former direction, and larger by a factor
of $1.5$ in the latter. This asymmetry is not a matter of the size of the
hyperedges, as we show in the inset of Fig.~\ref{fig:groups}b. The ratio between
the numbers of groups of the pure tensorial and of the pure bipartite SBM is
larger than one on average only for the networks with the smallest hyperedges,
with a mean order below two, and falls below one for larger hyperedges, but it
does not decrease any further as the mean order increases, and returns to values
close to one for some of the largest orders, without a discernible tendency. The
larger number of groups for the smallest hyperedges is in agreement with
App.~\ref{app:resolution}, according to which the tensorial SBM can resolve more
groups than the bipartite SBM when the hyperedges are concentrated in few types,
since the latter needs to describe a partition of the factor nodes as well.

Therefore, with the nested priors both models identify comparable numbers of
groups for most networks, as expected from App.~\ref{app:resolution}, according
to which the maximum number of groups of neither model is limited by the order
of the hyperedges. The loss of resolution of the tensorial SBM that we have
anticipated in Sec.~\ref{sec:nested-role} for diverse compositions is not
observed as a systematic reduction of the number of groups, nor as one that
increases with the order of the hyperedges, but as a minority of networks for
which it is substantially smaller.

\begin{figure}
  \centering
  \includegraphics[width=0.86\columnwidth]{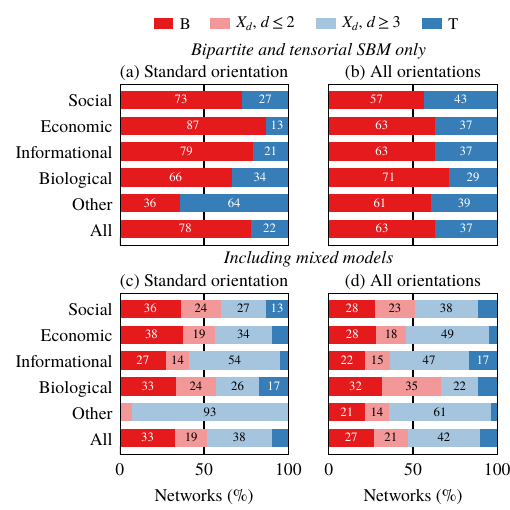}\\[1ex]
  \includegraphics[width=0.86\columnwidth]{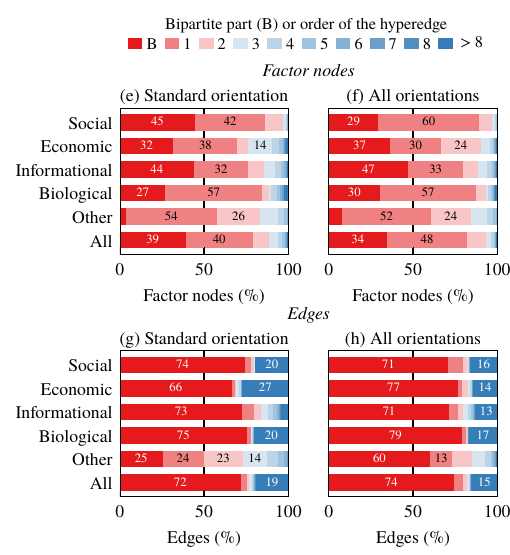}
  \caption{Fraction of the networks of each domain for which each model yields
    the shortest description length, according to the classification of the
    Netzschleuder repository (App.~\ref{app:networks}). In panels (a) and (b)
    only the pure bipartite SBM (B) and the pure tensorial SBM (T) are compared
    with each other, as in Fig.~\ref{fig:gap-vs-N}, (a) in the standard
    orientation and (b) for all orientations. Panels (c) and (d) show the same
    for the best of all the models of Fig.~\ref{fig:selected}a, with the mixed
    SBM divided into those without a tensorial part ($d\le2$) and with one
    ($d\ge3$), (c) in the standard orientation and (d) for all orientations.
    Panels (e) and (f) show, for the same cases as (c) and (d), the fraction of
    the factor nodes of the networks of each domain that the selected model
    describes as a factor node that is partitioned into groups (B), or as a
    hyperedge of each order, as in Fig.~\ref{fig:selected}b, and panels (g) and
    (h) show the same for the edges of the bipartite networks. The numbers are
    percentages, omitted for the smallest segments, and the vertical line marks
    one half.\label{fig:domain}}
\end{figure}

\section{Model selection across domains}\label{app:domain}

The outcome of the model selection is not specific to a kind of data, as we show
in Fig.~\ref{fig:domain}, where the counts of Fig.~\ref{fig:selected} are
divided according to the domain of the networks. When only the bipartite and the
pure tensorial SBM are compared with each other (Figs.~\ref{fig:domain}a and b),
the pure bipartite SBM yields the shorter description for the majority of the
cases of each of the four main domains, by a wide margin in the standard
orientation, and, except for the biological networks, by a smaller one when all
orientations are considered. Among all models (Figs.~\ref{fig:domain}c and d),
the pure tensorial SBM is the one with the shortest description for only a small
fraction of the cases of every domain, most of which are divided between the
pure bipartite SBM and the mixed models. Among the four main domains, the models
with a tensorial part are selected most often for the informational networks,
where they amount to the majority of the cases, whereas for the other three they
are selected in about half of the cases, or fewer, and least often for the
biological networks when all orientations are considered.

In terms of the factor nodes (Figs.~\ref{fig:domain}e and f), however, the
hyperedges of order above two are a small minority in every domain, the factor
nodes being divided for the most part between hyperedges of order one and
partitioned factor nodes, in proportions that vary with the domain. The edges
(Figs.~\ref{fig:domain}g and h), on the other hand, belong in their large
majority to partitioned factor nodes in each of the four main domains, and most
of the remaining ones to hyperedges of order above eight.

The differences between the domains are furthermore not robust with respect to
the orientation. In the direct comparison, the pure tensorial SBM is the better
model most often for the biological networks in the standard orientation, but
least often when all orientations are considered, whereas for the economic
networks, for which it is the better model least often in the standard
orientation, its share becomes comparable to that of the other domains. Hence,
the domain of a network is not a better indication of which model compresses it
best than the choice of its hyperedges is, and for none of the domains is the
pure tensorial SBM the appropriate default. We note that these fractions are
sensitive to the composition of the corpus, since the domains contain very
different numbers of data sets and of networks per data set
(App.~\ref{app:networks}).

\section{Predictability of the most compressive model}\label{app:predict}

Here we examine whether it is possible to anticipate which model yields the
shortest description of a network from its basic properties, without fitting any
of them, as summarized in Sec.~\ref{sec:small-differences}. To this end, we
train a random forest classifier~\citesm{breiman_random_2001} on $16$ statistics
of each network, which characterize its size, its density and the distribution
of the degrees of its two kinds of vertex, and which we describe in detail in
App.~\ref{app:features}. We consider four targets, namely
\begin{enumerate}
\item which of the pure bipartite, the mixed (with any value of $d$) and the
  pure tensorial SBM is the most compressive,
\item which of the pure bipartite and the pure tensorial SBM is the more
  compressive of the two,
\item whether the most compressive model has a tensorial part of order above
  two, and
\item which of the two orientations yields the shorter description with the pure
  tensorial SBM.
\end{enumerate}
For the first three targets we consider all orientations, as above, so that
every network is counted twice, once in each orientation, with the statistics of
the two kinds of vertex exchanged accordingly. We evaluate the classifier by the
balanced accuracy, i.e.\ the mean over the classes of the fraction of networks
of each class that are correctly classified, obtained with five-fold
cross-validation, where the networks of the same data set are always kept in the
same fold, so that the classifier is never tested on a network that is closely
related to those it was trained on.

We also include a second set of features that are available only after the
models are fitted, and that therefore describe the outcome rather than
anticipate it, i.e.\ the numbers of groups inferred by each model, together with
$17$ summaries of the distribution of the types of the hyperedges in the
tensorial fit, which quantify how diverse the compositions are and how often
they are repeated, and which include the fraction of the hyperedges that have a
rigidly repeated composition, according to Eq.~\ref{eq:rigid} (see
App.~\ref{app:features}). For the fourth target, we use instead the number of
groups and the same $17$ summaries of the tensorial fit in each of the two
orientations.

\begin{table}
  \footnotesize\setlength{\tabcolsep}{2.5pt}%
  \begin{ruledtabular}
    \begin{tabular}{l
        S[table-format=1.3(2), mode=math]
        S[table-format=1.3(2), mode=math]
        S[table-format=1.3(2), mode=math]
        S[table-format=1.2, mode=math]}
      & \multicolumn{2}{c}{Random forest} & & \\
      Target & {Network} & {With fits} & {Tree} & {Chance} \\
      \hline
      Bipartite, mixed or tensorial & 0.615(8) & 0.617(10) & 0.500(15) & 0.33 \\
      Bipartite or tensorial & 0.754(11) & 0.763(7) & 0.649(20) & 0.50 \\
      Tensorial part with $d\ge3$ & 0.648(8) & 0.690(9) & 0.617(13) & 0.50 \\
      Orientation, tensorial SBM & 0.820(35) & 0.815(10) & 0.646(60) & 0.50 \\
      \hline
      \multicolumn{5}{l}{Bipartite or tensorial, single threshold}\\
      \quad Mean degree & & 0.689(2) & & 0.50 \\
      \quad Degree / composition size & & 0.714(2) & & 0.50 \\
      \quad Rigidly repeated fraction & & 0.626(2) & & 0.50 \\
    \end{tabular}
  \end{ruledtabular}
  \caption{Balanced accuracy of the prediction of which model yields the
    shortest description of a network in a given orientation, and of which of
    the two orientations yields the shorter description with the tensorial SBM,
    with a random forest classifier, from the statistics of the network alone
    and from these together with the statistics of the fits, and with a decision
    tree of depth three, from the statistics of the network, as described in the
    text. The last three rows correspond to the rules with a single threshold of
    Fig.~\ref{fig:degree-rule}. The values are averages over $20$ repetitions of
    a five-fold cross-validation with the networks of the same data set kept in
    the same fold, and the numbers in parentheses are the standard deviations
    between the repetitions, in units of the last digit.\label{tab:predict}}
\end{table}

\begin{figure}
  \includegraphics[width=\columnwidth]{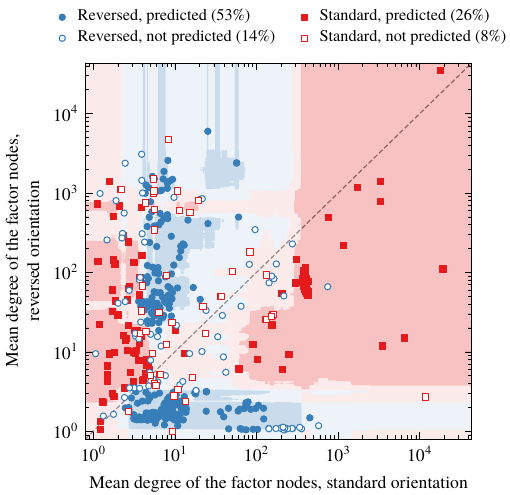}
  \caption{Mean degree of the factor nodes in the reversed orientation as a
    function of their mean degree in the standard orientation, i.e.\ the mean
    degrees of the two kinds of vertex of each of the empirical networks, with
    symbols that indicate which of the two orientations yields the shorter
    description with the nested tensorial SBM. The background shows the
    orientation that is predicted from these two statistics alone, and the
    filled symbols are the networks for which this prediction is correct, when
    it is made without the networks of their own data set. The dashed line marks
    the diagonal, below which the factor nodes of the reversed orientation have
    the smaller mean degree.\label{fig:orientation-predict}}
\end{figure}

\begin{figure}
  \includegraphics[width=\columnwidth]{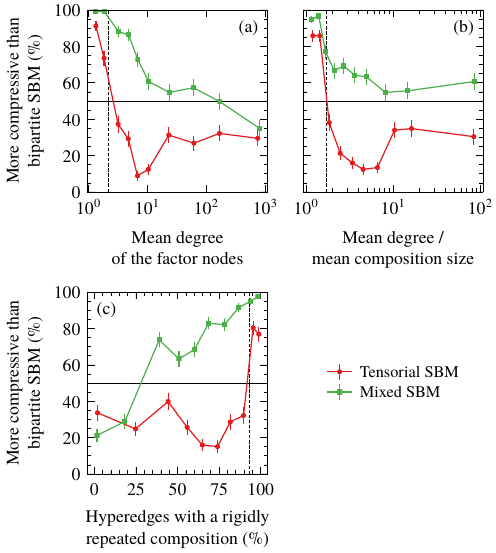}
  \caption{Fraction of the networks, counted once in each of their orientations,
    where the tensorial SBM (red) and the mixed SBM with the selected value of
    $d$ (green) are more compressive than the bipartite SBM, as a function of
    (a) the mean degree of the factor nodes, (b) the ratio between this degree
    and the mean composition size of the respective model, as in
    Fig.~\ref{fig:composition-stats}, and (c) the fraction of the hyperedges
    that have a rigidly repeated composition (Eq.~\ref{eq:rigid}), according to
    the node groups of the respective model. Each point corresponds to a tenth
    of the networks, ordered by the quantity on the horizontal axis, and the
    error bars to the standard error of the fraction. The vertical dashed lines
    mark the threshold of the rule that predicts the tensorial SBM to be the
    more compressive one below it in (a) and (b), and above it in (c), and the
    horizontal lines one half of the networks.\label{fig:degree-rule}}
\end{figure}

As we show in Table~\ref{tab:predict}, the statistics of the network anticipate
the most compressive model only in part, with a balanced accuracy of $0.62$
among the three kinds of model, against $0.33$ for a random guess, and of $0.65$
for whether a tensorial part of order above two is of any use, against $0.50$.
The comparison between the bipartite and the tensorial SBM is more predictable,
with an accuracy of $0.75$. The features obtained from the fits change these
values only marginally, so that even the inferred numbers of groups and the
diversity of the compositions that are found do not determine which model is the
more compressive one. This includes the features that measure how often the
compositions are repeated (features 5 to 11 and 19 of the fits in
Table~\ref{tab:features}), the fraction of the hyperedges for which they are
rigidly repeated, in the sense of Eq.~\ref{eq:rigid} (features 20 and 21), and
how far their entropy is from the value that would be obtained if the members of
a hyperedge were distributed among the groups independently of each other
(features 16 to 18). This is not very surprising, since these quantities are
themselves the outcome of the regularization that the description length imposes
on each model, and are therefore not independent of the comparison that they are
meant to predict.

The orientation that yields the shorter description with the tensorial SBM is
predicted with an accuracy of $0.82$. This prediction relies mostly on the mean
orders of the hyperedges in the two orientations, which we show in
Fig.~\ref{fig:orientation-predict}, together with the prediction that is
obtained from these two statistics alone, which is correct for $79\%$ of the
networks.

The outcome is not simply a matter of which orientation has the larger
hyperedges, since the networks for which each of the orientations is the better
one are found on both sides of the diagonal, in agreement with what we have seen
in Fig.~\ref{fig:gap-orientation}b. Instead, what matters are the extremes of
the mean order in each orientation. An orientation with very small hyperedges,
i.e.\ with a mean order of at most around three, tends to be the better one,
almost always when it is the reversed one, and for most of the remaining
networks when it is the standard one. This is the regime where, according to
Sec.~\ref{sec:comparison}, the tensorial SBM describes the compositions at the
smallest cost. The standard orientation is also almost always the better one for
the networks where its hyperedges are very large, with a mean order in the
hundreds, and those of the reversed orientation are not small. Between these
extremes, the reversed orientation is the better one for the majority of the
networks, on both sides of the diagonal, so that the mean orders do not decide
the outcome.

The accuracy of this prediction also reflects in part the composition of the
corpus, since the networks of the same data set tend to share the same outcome.
Although the networks of the same data set are never divided between the
training and the test sets, the accuracy is therefore dominated by the data sets
that contribute the most networks, e.g.\ the $216$ economic networks belong to
only $24$ data sets (Fig.~\ref{fig:corpus}a).

Furthermore, none of the four outcomes is reliably determined by a simple rule
on the statistics of the network, given that a decision tree of depth three,
which amounts to a rule with at most three thresholds for each network, reaches
only modest accuracies, of at most $0.65$, for the four targets under the same
cross-validation (Table~\ref{tab:predict}). The comparison between the bipartite
and the tensorial SBM is to some extent an exception, since the mean degree of
the factor nodes alone already yields with a single threshold a larger accuracy,
of $0.69$, than the tree of depth three with all statistics for the same target,
since the additional thresholds of the latter adapt to the data sets used for
training, and do not hold for the others. According to this threshold, the
tensorial SBM is the more compressive one when this degree is below
approximately two, as we show in Fig.~\ref{fig:degree-rule}a.

This threshold has a direct interpretation, since a mean order below two implies
that more than half of the hyperedges are of order one or two, i.e.\ node
covariates and the edges of a graph. Therefore, the networks for which the pure
tensorial SBM is the more compressive of the two pure models in the large
majority of the cases are those where, as discussed in
Sec.~\ref{sec:mixed-empirical}, most of what it describes is not tensorial. For
the networks with larger hyperedges it is the more compressive one only for a
minority, which is smallest for mean orders between five and ten
(Fig.~\ref{fig:degree-rule}a). This is the reason for what we have seen in
Fig.~\ref{fig:gap-vs-N}, where the networks with a mean order below two, which
are far more numerous in the reversed orientation than in the standard one
(Fig.~\ref{fig:orientation-predict}), account for most of the cases that the
tensorial SBM gains when all orientations are considered.

The same dependence is seen with the ratio between the mean degree of the factor
nodes and the mean composition size of the tensorial fit, which measures how
many members of a hyperedge share the same group on average, and which we show
in Fig.~\ref{fig:degree-rule}b. This ratio is not independent of the mean order,
since a hyperedge of order one has a composition of size one, so that the ratio
is close to one for the networks with the smallest hyperedges. This can be seen
in Fig.~\ref{fig:composition-stats}, where the mean composition size coincides
with the mean order at its lower end. Accordingly, when the ratio is close to
one the tensorial SBM is the more compressive one for the large majority of the
networks, which corresponds to the first limit of Sec.~\ref{sec:asymptotic},
where the possible compositions are few, and each of them is repeated many
times.

As soon as the hyperedges are a few times larger than their compositions, i.e.\
when several of their members share the same group, this is reversed, and the
tensorial SBM is the more compressive one for only a small minority of the
networks, with most of the change occurring before the ratio reaches two. This
is in agreement with the limit of large order of Sec.~\ref{sec:nested-role},
according to which the tensorial code requires at least twice as many bits as
the bipartite one to describe the compositions, even with the nested prior
(Eq.~\ref{eq:limit-order-nested}). Above this point, however, the dependence is
weak and not monotonic, since the fraction of networks where the tensorial SBM
is the more compressive one increases again to around a third for the largest
ratios, i.e.\ for the hyperedges that are the most concentrated in few groups
relative to their order. This is consistent with the same limit, where the
excess of the tensorial code for a given order increases with the number $g$ of
groups among which the members of a hyperedge are distributed. For the mixed SBM
the decrease is more gradual, and the fraction never falls below one half, since
for the hyperedges of larger order this model falls back to the bipartite
description.

Therefore, the tensorial parameterization is favored mostly when the hyperedges
are small, whereas large hyperedges, whose members are for the most part
concentrated on a number of groups far smaller than their order
(Fig.~\ref{fig:composition-stats}), are in most cases better described as factor
nodes that are themselves clustered. A single threshold on this ratio yields an
accuracy of $0.71$, which is similar to the one obtained with the mean degree
alone, and not far from the one obtained with all statistics, with the tensorial
SBM being the more compressive one when the ratio is below approximately $1.7$
(dashed line in Fig.~\ref{fig:degree-rule}b). Hence, this ratio identifies
reliably only the networks where the tensorial SBM is very likely to be the
better choice, whereas for the remaining ones, which are the majority, the
bipartite SBM is the more compressive one in most but not all cases. Therefore,
we find no simple statistic of a network that is able to reliably \emph{predict}
which model compresses it best, and the choice between them needs to be made by
fitting them and comparing their description lengths.

The same comparison can be made in terms of the condition which, according to
Sec.~\ref{sec:nested-role}, determines whether the tensorial SBM describes the
compositions efficiently, i.e.\ with the fraction of the hyperedges that have a
rigidly repeated composition (Eq.~\ref{eq:rigid}), which we show in
Fig.~\ref{fig:degree-rule}c. The tensorial SBM is the more compressive one for
the large majority of the networks only when almost all hyperedges fulfill this
condition, which is the case for the networks where most hyperedges are of order
one and two, since these fulfill it for the most part (Fig.~\ref{fig:regime}).
Otherwise it is the more compressive one for a minority of the networks, without
a consistent dependence on this fraction, and this minority still amounts to
around a third of the networks where almost no hyperedge fulfills the condition.
Accordingly, a single threshold on this fraction yields an accuracy of only
$0.63$, lower than the one obtained with the mean degree alone
(Table~\ref{tab:predict}). For the mixed SBM, on the other hand, the fraction of
the networks where it is more compressive than the bipartite SBM increases with
the fraction of the hyperedges that have a rigidly repeated composition, and it
is below one half only where few of them do.

According to these results, the tensorial SBM is the more compressive model
mostly in the first limit of Sec.~\ref{sec:comparison}, i.e.\ for hyperedges of
low order, for which the possible types are few and repeated many times, which
in practice means hyperedges of order one and two. For larger hyperedges the
bipartite SBM is the more compressive one for most networks, as expected from
the limit of large order. The minority of them for which the tensorial SBM
remains the more compressive one is not identified by the rigid repetition of
the compositions, which is the situation where, according to
Sec.~\ref{sec:nested-role}, this model would be the most suitable, given that
the fraction of the hyperedges that fulfill Eq.~\ref{eq:rigid} neither separates
these networks from the others (Fig.~\ref{fig:degree-rule}c) nor improves the
prediction, as we have seen above, and that compositions that are repeated in
this manner are essentially absent for the hyperedges of large order
(Fig.~\ref{fig:regime}).

As we discussed in Sec.~\ref{sec:small-differences}, the differences of
description length that we have found are statistically significant, despite
their small effect size, and the limited predictability is consistent with this.
If the two kinds of model captured fundamentally different kinds of structure,
we would expect a large effect size, i.e.\ differences of compression that are
substantial, for the networks that contain the structure that only one of them
is able to describe, and we could also expect these networks to be recognizable,
at least from the statistics of their hyperedges or from the properties of the
fits. Instead, the effect size is small, since the compression that is gained
amounts to a small fraction of the description length, and what can be
anticipated is mostly the comparison between the two pure models, via the order
of the hyperedges. Whether a tensorial part of order above two is of any use,
which is the outcome that concerns the tensors themselves, is anticipated with
an accuracy of only $0.65$ (Table~\ref{tab:predict}), and depends to a large
extent on details of each network that are not captured by the properties that
we have considered.

This is what we should expect given the results of
Sec.~\ref{sec:mixed-empirical}, according to which most of the factor nodes of a
network are best described without a tensor, i.e.\ either as factor nodes that
are partitioned into groups or as hyperedges of order one and two, even when the
model that is selected is a mixed SBM with a tensorial part. Since the tensors
then describe only a small minority of the factor nodes and of the edges,
whether a model with a tensorial part is selected is decided by a small portion
of the network, and it is therefore not surprising that the outcome cannot be
anticipated from statistics that characterize the network as a whole. Together
with the small effect sizes, and with the fact that the inferred partitions
differ between models about as much as between independent fits of the same
model, this is consistent with the models not doing a fundamentally different
job at modeling the data, but instead providing nearly equivalent descriptions
of the same structure, which differ only at the margins.

\section{Features used to predict the most compressive model}\label{app:features}

\begin{table*}
  \begin{ruledtabular}
    \begin{tabular}{lll}
      \multicolumn{3}{l}{\emph{Statistics of the network}}\\
      \hline
      1--3 & Numbers of nodes, hyperedges and edges & $N$, $M$, $K$\\
      4 & Density & $K/NM$\\
      5--6 & Mean degree of each kind of vertex & $\avg{k}$\\
      7--8 & Median degree of each kind of vertex & $k_{\text{med}}$\\
      9--10 & Maximum degree of each kind of vertex & $k_{\text{max}}$\\
      11--12 & Coefficient of variation of the degrees of each kind of vertex & $\sigma_k/\avg{k}$\\
      13--14 & Fraction of the vertices of each kind with degree one & $P(k=1)$\\
      15--16 & Fraction of the vertices of each kind with degree at most two & $P(k\le2)$\\
      \hline
      \multicolumn{3}{l}{\emph{Statistics of the fits}}\\
      \hline
      1--2 & Numbers of groups of the nodes and of the factor nodes, bipartite SBM & $B_n$, $B_f$\\
      3 & Number of groups, tensorial SBM & $B_n$\\
      4 & Number of groups, mixed SBM & $B_n$\\
      5 & Entropy of the types, relative to its maximum & $H/\ln M$\\
      6 & Same, conditioned on the orders & $(H-H_o)/(\ln M-H_o)$\\
      7 & Fraction of distinct types & $S/M$\\
      8 & Same, in excess of the number of distinct orders & $(S-S_o)/(M-S_o)$\\
      9 & Fraction of the hyperedges with a type that occurs only once & $S_1/M$\\
      10 & Effective number of types per hyperedge & $\mathrm{e}^H/M$\\
      11 & Probability that two hyperedges have different types & $1-\sum_\rho(e_\rho/M)^2$\\
      12 & Conditional entropy relative to the mean logarithm of the number of possible types & $(H-H_o)/\avg{\ln\multiset{B_n}{d}}$\\
      13 & Fraction of the hyperedges of order at least two inside a single group & $P(\chi_j=1|k^f_j\ge2)$\\
      14 & Mean relative composition size & $\avg{(\chi_j-1)/[\min(k^f_j,B_n)-1]}$\\
      15 & Entropy of the multiplicity patterns & $H_p/\ln M$\\
      16 & Reduction of the conditional entropy with respect to independent memberships & $1-\min[(H-H_o)/Z,1]$\\
      17 & Same, without the limit for each order & $1-\min[(H-H_o)/C,1]$\\
      18 & Same as 16, in absolute terms & $Z-(H-H_o)$\\
            19 & Mean number of hyperedges per type & $M/S$\\
      20 & Fraction of the hyperedges with a rigidly repeated composition (Eq.~\ref{eq:rigid}) & $M_{\text{r}}/M$\\
      21 & Same, for the hyperedges of order above two & $M_{\text{r}}^{>2}/M^{>2}$\\
    \end{tabular}
  \end{ruledtabular}
  \caption{Features used to predict the most compressive model in
    App.~\ref{app:predict}, with the symbols defined in the text of this
    section. Features 5 to 21 of the fits refer to the best fit of the nested
    tensorial SBM.\label{tab:features}}
\end{table*}

In this section we define the features used by the classifiers of
App.~\ref{app:predict}, which we list in Table~\ref{tab:features}. The first set
consists of statistics of the network that are available before any model is
fitted. For a network with $N$ nodes, $M$ hyperedges and $K$ edges in the
orientation that is considered, these are the sizes $N$, $M$ and $K$, the
density $K/NM$ of the bipartite graph, and, for each of the two kinds of vertex,
i.e.\ for the degrees $k^n_i$ of the nodes and for the degrees $k^f_j$ of the
factor nodes, the mean, the median and the maximum degree, the coefficient of
variation of the degrees, i.e.\ the ratio between their standard deviation and
their mean, and the fractions of the vertices with degree one and with degree at
most two. In the reversed orientation the same statistics are used with the
roles of the two kinds of vertex exchanged.

The second set consists of statistics of the fits. The first four are the
numbers of groups that are inferred, namely the numbers of groups of the nodes,
$B_n$, and of the factor nodes, $B_f$, of the best fit of the nested bipartite
SBM, and the number of groups of the nodes of the best fits of the nested
tensorial SBM and of the nested mixed SBM with the selected maximum order. The
remaining $17$ statistics summarize how the hyperedges are distributed among the
types according to the best fit of the nested tensorial SBM, with $B_n$ groups.
They are functions of the type counts $e_\rho$ of Eq.~\ref{eq:erho}, with
$\sum_\rho e_\rho=M$, and of the numbers $E_d$ of hyperedges of order $d$, from
which we obtain the number $S$ of distinct types that occur, i.e.\ with
$e_\rho>0$, the number $S_1$ of those that occur only once, the number $S_o$ of
distinct orders, and the entropies of the distributions of the types and of the
orders,
\begin{equation}
  H = -\sum_\rho\frac{e_\rho}{M}\ln\frac{e_\rho}{M},\qquad
  H_o = -\sum_d\frac{E_d}{M}\ln\frac{E_d}{M}.
\end{equation}
Since the order of a hyperedge is determined by its type, we have $H\ge H_o$,
and the difference $H-H_o$ is the entropy of the types conditioned on the
orders, i.e.\ the entropy of how the members of the hyperedges are distributed
among the groups, once their orders are known. Both entropies are at most $\ln
M$, a value that is reached when every hyperedge has a type or an order of its
own. Features 5 to 12 of Table~\ref{tab:features} compare these quantities with
their largest possible values, and are therefore small when the same types are
repeated many times, and close to one when most hyperedges have a type that is
not shared with any other. In feature 12 the reference is instead the logarithm
of the number of types that are possible for a hyperedge of order $d$ with $B_n$
groups (Eq.~\ref{eq:ntypes}), averaged over the hyperedges, so that it measures
the fraction of the space of types that is in use.

Features 13 to 15 describe the composition of the individual hyperedges. The
first is the fraction of the hyperedges of order at least two whose members all
belong to the same group. The second is based on the composition size
$\chi_j=\chi(\rho(c_j))$ of hyperedge $j$ (Eq.~\ref{eq:chi}), i.e.\ the number
of distinct groups to which its members belong, which lies between one and
$\min(k^f_j,B_n)$, and is given by the mean of the fraction
$(\chi_j-1)/[\min(k^f_j,B_n)-1]$ over the hyperedges of order at least two,
which is zero if every one of them lies inside a single group, and one if their
members belong to as many groups as possible. The third is the entropy $H_p$ of
the distribution of the hyperedges among the multiplicity patterns, where the
pattern of a hyperedge is its composition without the labels of the groups,
i.e.\ the multiset of the nonzero multiplicities $\{m_r(\rho)\}$, so that, e.g.,
the hyperedges with two members in one group and one member in another all have
the same pattern, whichever the two groups are.

Finally, features 16 to 18 compare the conditional entropy of the types with the
value that would be expected if the members of the hyperedges were distributed
among the groups independently of each other. In this case a hyperedge of order
$d$ would have the type $\rho$ with the multinomial probability
\begin{equation}
  P(\rho|d) = d!\prod_r\frac{p_r^{m_r(\rho)}}{m_r(\rho)!},
\end{equation}
where $p_r=e_r/K$ is the fraction of the edges that are incident on the nodes of
group $r$. From it we compute the mean of $-\ln P(\rho(c_j)|k^f_j)$ over all
hyperedges, $C$, and over the hyperedges of each order $d$, $C_d$, with
$C=\sum_dE_dC_d/M$. Since the entropy of the types of the $E_d$ hyperedges of
order $d$ cannot exceed $\ln E_d$, we also consider the value where the
contribution of each order is limited to its maximum,
\begin{equation}
  Z = \sum_d\frac{E_d}{M}\min(C_d,\ln E_d).
\end{equation}
Features 16 and 17 are the relative reduction of the conditional entropy with
respect to $Z$ and to $C$, respectively, which are zero if the types are as
diverse as expected from the sizes of the groups alone, and one if the type of
every hyperedge is determined by its order, and feature 18 is the same reduction
with respect to $Z$ in absolute terms, in nats per hyperedge. Feature 19 is the
mean number of hyperedges per type, and the last two features are the fractions
of the hyperedges that have a rigidly repeated composition, where $M_{\text{r}}$
is the number of hyperedges that fulfill Eq.~\ref{eq:rigid} with the hierarchy
of the node groups of the same fit, and $M^{>2}$ and $M_{\text{r}}^{>2}$ are the
number of hyperedges of order above two and the number of those among them that
fulfill it, with the fraction taken to be one if there are none. For the fourth
target of App.~\ref{app:predict}, i.e.\ the orientation that yields the shorter
description with the tensorial SBM, the statistics of the fits are the number of
groups and features 5 to 21 for the best fit of the nested tensorial SBM in each
of the two orientations.

\onecolumngrid
\vspace{2ex}
\renewcommand{\appendixname}{App.}
{\tiny\setlength{\tabcolsep}{1.6pt}\renewcommand{\arraystretch}{0.62}
\setlength{\LTcapwidth}{\textwidth}
\begin{longtable}{>{\tiny}l >{\tiny}r >{\tiny}r >{\tiny}l >{\tiny}r >{\tiny}r >{\tiny}r >{\tiny}r >{\tiny}r >{\tiny}r >{\tiny}l >{\tiny}r >{\tiny}r >{\tiny}r >{\tiny}r >{\tiny}r >{\tiny}r >{\tiny}l >{\tiny}l}
\caption{Bipartite networks of the corpus, from the Netzschleuder repository~\cite{peixoto_netzschleuder_2020}, with their sizes and the statistics of their two sides (see \appendixname~\ref{app:networks}). The columns give the name of the network in the repository, linked to its entry there, its total number of vertices $V$ and of edges $K$ (multiedges counted), and, for each of the two sides of the bipartition, where in the standard orientation (Sec.~\ref{sec:orientation}), and when tensorial models are used, the vertices of side $a$ are interpreted as the nodes and those of side $b$ as the hyperedges, what its vertices represent, their number $n$, their mean degree $\langle k\rangle$ (isolated vertices excluded), the fractions $f_0$, $f_1$ and $f_2$ of them with degree $0$, $1$ and $2$, and the fraction $f_\text{dup}$ of those of degree at least $2$ that have the same neighbors as another vertex of the same side. The last two columns give the model with the shortest description length in the standard and in the reversed orientation, respectively, among the bipartite SBM (B), the mixed SBM with maximum order $d$ (X$_d$) and the tensorial SBM (T), all with the nested priors, where a dagger indicates that the deduplicated version of the network is used (\appendixname~\ref{app:dedup}).\label{tab:networks}}\\
\toprule
Network & $V$ & $K$ & Side $a$ & $n_a$ & $\langle k\rangle_a$ & $f_0$ & $f_1$ & $f_2$ & $f_\text{dup}$ & Side $b$ & $n_b$ & $\langle k\rangle_b$ & $f_0$ & $f_1$ & $f_2$ & $f_\text{dup}$ & Std. & Rev. \\
\midrule
\endfirsthead
\toprule
Network & $V$ & $K$ & Side $a$ & $n_a$ & $\langle k\rangle_a$ & $f_0$ & $f_1$ & $f_2$ & $f_\text{dup}$ & Side $b$ & $n_b$ & $\langle k\rangle_b$ & $f_0$ & $f_1$ & $f_2$ & $f_\text{dup}$ & Std. & Rev. \\
\midrule
\endhead
\bottomrule
\endfoot
\ns{a_blue_start} & \num{2369378} & \num{12812086} & users & \num{2003536} & 6.4 & .00 & .55 & .16 & .10 & starter packs & \num{365842} & 35.0 & .00 & .00 & .00 & .03 & B$^\dagger$ & B$^\dagger$ \\
\ns{acl_anthology/authorship} & \num{138979} & \num{230432} & authors & \num{65694} & 3.5 & .00 & .59 & .15 & .05 & papers & \num{73285} & 3.2 & .01 & .16 & .26 & .16 & B$^\dagger$ & X$_3$$^\dagger$ \\
\ns{actor_movie} & \num{511463} & \num{1470404} & actors & \num{383640} & 3.8 & .00 & .64 & .12 & .02 & movies & \num{127823} & 11.5 & .00 & .07 & .06 & .00 & B & X$_3$ \\
\ns{allset_3d_objects/modelnet40} & \num{24622} & \num{61555} & objects & \num{12311} & 5.0 & .00 & .12 & .14 & .06 & neighborhoods & \num{12311} & 5.0 & .00 & .00 & .00 & .14 & X$_6$$^\dagger$ & X$_1$$^\dagger$ \\
\ns{allset_3d_objects/ntu2012} & \num{4024} & \num{10060} & objects & \num{2012} & 5.0 & .00 & .09 & .13 & .08 & neighborhoods & \num{2012} & 5.0 & .00 & .00 & .00 & .19 & X$_5$$^\dagger$ & B$^\dagger$ \\
\ns{amazon_reviews/music_blues} & \num{1800} & \num{10499} & reviewers & \num{1106} & 9.5 & .00 & .09 & .17 & .06 & products & \num{694} & 15.1 & .00 & .00 & .12 & .01 & B & X$_5$ \\
\ns{aminer_cross_domain/data_mining} & \num{5620} & \num{6176} & authors & \num{3350} & 1.8 & .00 & .70 & .15 & .11 & papers & \num{2270} & 2.7 & .01 & .13 & .35 & .11 & X$_6$$^\dagger$ & X$_3$$^\dagger$ \\
\ns{aminer_cross_domain/database} & \num{10671} & \num{14706} & authors & \num{5612} & 2.6 & .00 & .64 & .14 & .06 & papers & \num{5059} & 2.9 & .01 & .20 & .27 & .11 & B$^\dagger$ & X$_2$$^\dagger$ \\
\end{longtable}}

\twocolumngrid

\clearpage
\onecolumngrid
\section*{References cited only in the Supplemental Material}
\twocolumngrid

\supplementaryreferences

\end{document}